\documentclass[preprint,12pt]{elsarticle}

\ifdefined\pdfminorversion\pdfminorversion=7\fi

\journal{Physics Reports}
\newpageafter{author}

\biboptions{sort&compress}

\usepackage{array}
\usepackage{amsmath}
\usepackage{amssymb}
\usepackage{mathrsfs}
\usepackage{graphicx}
\usepackage[section]{placeins}
\usepackage{needspace}
\usepackage{youngtab}
\usepackage{young}
\usepackage{ytableau}
\usepackage{tikz}
\usepackage{xcolor}
\usepackage[hidelinks]{hyperref}
\usetikzlibrary{decorations.pathmorphing,decorations.markings,trees,shapes}

\numberwithin{equation}{section}
\allowdisplaybreaks[2]
\makeatletter
\renewcommand*\l@subsection{\@dottedtocline{2}{1.5em}{3.2em}}
\makeatother
\makeatletter
\let\ytableau@normalfcolorbox\fcolorbox@YT
\def\fcolorbox@YT#1#2{%
  \compare@@YT{#1}{blueoutline}%
  \ifeq@YT
    \lower\fboxrule\vbox{%
      \ifodd\fboxrule\kern1sp \fi
      \kern0.5\fboxrule
      \hbox{%
        \kern\fboxrule
        \color{blue}#2\rules@YT{v}%
      }%
      \kern-0.5\fboxrule
      \color{blue}\rules@YT{h}%
    }%
  \else
    \compare@@YT{#1}{blacknoleft}%
    \ifeq@YT
      \lower\fboxrule\vbox{%
        \ifodd\fboxrule\kern1sp \fi
        \kern0.5\fboxrule
        \hbox{%
          \kern\fboxrule
          #2%
          \kern-\dimexpr\boxdim@YT + \fboxrule\relax
          \kern\boxdim@YT
          \vrule@YT
        }%
        \kern-0.5\fboxrule
        \rules@YT{h}%
      }%
    \else
      \ytableau@normalfcolorbox{#1}{#2}%
    \fi
  \fi
}
\makeatother

\hypersetup{
  pdftitle={Scattering-Amplitude Methods in Effective Field Theory},
  pdfauthor={Ziyu Dong; Teng Ma; Jing Shu; Zizheng Zhou},
  pdfsubject={Physics Reports review on scattering-amplitude methods in effective field theory},
  pdfkeywords={effective field theory; scattering amplitudes; on-shell methods; amplitude bases; renormalization group; EFT matching; positivity bounds}
}

\newcommand{\vev}[1]{\langle #1 \rangle}
\newcommand{\ket}[1]{| #1 \rangle}

\newcommand{\antiket}[1]{| #1 ]}
\newcommand{\antibra}[1]{[ #1 |}

\begin{document}

\hypersetup{pageanchor=false}

{%
  \hfuzz=3pt
  \begin{frontmatter}

    \title{Scattering-Amplitude Methods in Effective Field Theory}

    \author[ictp]{Ziyu Dong}
    \ead{zdong@ictp.it}
    \author[ictpap,taiji]{Teng Ma}
    \ead{mateng@ucas.ac.cn}
    \author[pku,chep,laser]{Jing Shu}
    \ead{jshu@pku.edu.cn}
    \author[itp,ucas]{Zizheng Zhou}
    \ead{zhouzizheng@itp.ac.cn}

    \address[ictp]{The Abdus Salam ICTP, Strada Costiera 11, 34135 Trieste, Italy}
    \address[ictpap]{International Centre for Theoretical Physics Asia-Pacific (ICTP-AP), University of Chinese Academy of Sciences (UCAS), Beijing 100190, China}
    \address[taiji]{Taiji Laboratory for Gravitational Wave Universe, University of Chinese Academy of Sciences (UCAS), Beijing 100190, China}
    \address[pku]{School of Physics and State Key Laboratory of Nuclear Physics and Technology, Peking University, Beijing 100871, China}
    \address[chep]{Center for High Energy Physics, Peking University, Beijing 100871, China}
    \address[laser]{Beijing Laser Acceleration Innovation Center, Huairou, Beijing 101400, China}
    \address[itp]{CAS Key Laboratory of Theoretical Physics, Institute of Theoretical Physics, Chinese Academy of Sciences, Beijing 100190, China}
    \address[ucas]{School of Physical Sciences, University of Chinese Academy of Sciences, Beijing 100049, China}

    \begin{abstract}
      { On-shell scattering amplitudes provide an efficient framework for constructing effective field theories (EFTs) and computing quantum corrections. Momentum conservation and the on-shell conditions eliminate many redundancies among local operators. In gauge theories, summing only over physical states in unitarity cuts avoids the cancellations associated with unphysical polarizations. We review the rapid progress in applying these methods to EFTs with both massless and massive particles. The classification of local amplitudes by particle content and symmetry has led to explicit bases of independent interactions. Matching and renormalization can now be carried out directly in these bases. The helicity and partial-wave structure of amplitudes reveals selection rules for operator mixing and for interference in collider observables. In classical gravity, scattering amplitudes relate the spin and internal structure of compact objects to their motion and radiation. Even without a specific ultraviolet theory, dispersion relations and the S-matrix bootstrap constrain EFT coefficients under suitable assumptions about high-energy scattering. }
    \end{abstract}


  \end{frontmatter}
  \clearpage
}

\hypersetup{pageanchor=true}

{%
  \hfuzz=3pt
  \tableofcontents
  \clearpage
}

\section{Introduction}
\label{sec1}

Effective field theory (EFT) describes physics at a given resolution. When the characteristic energies and momenta are well below a heavy threshold, the effects of the heavy particles can be encoded in local interactions among the light fields. Symmetries restrict these interactions, and power counting orders their contributions to low-energy predictions~\cite{Wilson:1970ag,Appelquist:1974tg,Weinberg:1978kz,Polchinski:1983gv,Georgi:1993mps}.

To use this expansion, we need to know which interactions are independent, how their coefficients arise and evolve, and which combinations can be measured. On-shell amplitudes relate these questions to the quantum numbers of physical states.

A contribution can vanish for quite different physical reasons. For four identical massless scalars, Bose symmetry requires a two-derivative contact amplitude to be proportional to $s+t+u$, which vanishes on shell. There is therefore no independent four-scalar contact interaction at this order. By contrast, two independent operators may fail to mix at one loop because of helicity selection rules~\cite{Cheung:2015aba}. An interference term can even be present in the differential cross section but disappear upon integration. In $WZ$ production, for example, integrating over the full azimuthal angle of the $Z$ decay products can wash out the interference~\cite{Azatov:2017kzw,Panico:2017frx}.

The last two examples illustrate the role of the helicity and angular dependence of the on-shell amplitudes~\cite{Li:2022tec}. For a two-particle cut to contribute to one-loop mixing, the amplitudes on either side must share at least one intermediate state with compatible helicities. By orthogonality, only partial waves common to both amplitudes survive the angular integration~\cite{Jiang:2020sdh,Baratella:2020lzz}. In $WZ$ production, the azimuthal dependence of the $Z$ decay amplitudes tells us how to weight events to isolate the interference that would otherwise average to zero~\cite{Panico:2017frx}.

An amplitude begins with physical external states, specified by momenta, spin representations, and internal quantum numbers. Spinor-helicity variables encode their Lorentz and little-group covariance directly~\cite{Xu:1986xb,Mangano:1990by,Dixon:1996wi,Elvang:2013cua,Cheung:2017pzi}. In gauge theories, unitarity cuts sum over physical intermediate states, avoiding the cancellations between unphysical polarizations and ghosts in covariant gauges. Gluon amplitudes at fixed helicity can be remarkably simple compared with the individual Feynman diagrams~\cite{Parke:1986gb}. This observation motivated much of the early work on modern on-shell methods~\cite{Witten:2003nn,Cachazo:2004kj}.

At tree level, lower-point amplitudes fix the residues of light-particle poles. If the amplitude vanishes at infinity under a suitable complex shift of the momenta, one can reconstruct it from these residues by recursion~\cite{Britto:2004ap,Britto:2005fq}. At loop level, unitarity cuts express discontinuities as phase-space integrals of products of lower-order amplitudes~\cite{Bern:1994zx,Britto:2004nc}. In an EFT, factorization and unitarity leave room for independent local terms. These contacts are polynomial in momenta and external wavefunctions, or in spinor contractions, and contain new short-distance information.

In constructing an EFT operator basis, one must eliminate redundancies arising from the equations of motion (EOM) and integration by parts (IBP). In the on-shell formulation, external wavefunctions satisfy the free equations of motion, and total derivatives vanish by momentum conservation~\cite{Henning:2017fpj}. For a given set of external particles, it remains to construct a basis of local amplitudes consistent with Lorentz invariance, internal symmetries, and particle statistics~\cite{Li:2022tec}.

Hilbert series determine the number of independent operators at a given mass dimension~\cite{Henning:2015alf,Henning:2017fpj}. For matching and matrix-element calculations, however, one needs an explicit basis. In an early application of on-shell methods to EFT, Shadmi and Weiss~\cite{Shadmi:2018xan} constructed amplitudes for a Higgs-like scalar coupled to gluons. For massless external particles, Henning and Melia~\cite{Henning:2019enq} showed how to construct a basis of local polynomials by harmonic analysis on the kinematic Grassmannian. They used Young tableaux to construct the harmonics as spinor polynomials with the little-group weights fixed by the external helicities.

In parallel, Ma et al.~\cite{Ma:2019gtx} constructed on-shell amplitude bases for the Standard Model EFT (SMEFT) at dimensions five and six and mapped them to the corresponding operators. To impose the required permutation symmetries, one combines the Lorentz structures with gauge and flavor tensors~\cite{Li:2022tec}. Li et al.~\cite{Li:2020gnx} and Murphy~\cite{Murphy:2020rsh} independently constructed complete dimension-eight SMEFT bases.

Nonlinearly realized symmetries can relate interactions with different numbers of fields. In Goldstone theories, an Adler zero can fix a higher-point contact in terms of lower-point couplings. Any additional contact term must then vanish on its own when any one Goldstone momentum becomes soft. Low and Yin~\cite{Low:2019ynd} used these local amplitudes, known as \emph{soft blocks}, as seeds for the soft bootstrap. In chiral perturbation theory, one can construct a basis of these blocks order by order in momenta~\cite{Low:2022qny}. Adler zeros and enhanced soft behavior permit recursion when the shifted amplitude satisfies the appropriate boundary conditions~\cite{Cheung:2014dqa,Cheung:2015ota,Cheung:2016drk,Cheung:2018oki}. These symmetry constraints restrict independent interactions, whereas EOM and IBP relations identify redundant descriptions of the same interaction.

Massive spinor-helicity variables describe the physical spin states as tensors of the massive little group~\cite{Arkani-Hamed:2017jhn}. Durieux et al.~\cite{Durieux:2019eor} used this formalism to construct electroweak EFT amplitudes. In subsequent work, they classified the independent four-point contact terms for massive scalars, fermions, and vectors~\cite{Durieux:2020gip}. For general masses and spins, one can use Young tableaux~\cite{Dong:2021vxo,Dong:2022genericMassSpin} or the graph construction of De~Angelis~\cite{DeAngelis:2022amplitudebases}. Resolving mass-dependent relations identifies the lowest operator dimension at which each independent contact can appear.

In electroweak physics, amplitude relations test how the symmetry is realized. Higgs EFT (HEFT) treats the physical Higgs as a singlet under the nonlinearly realized electroweak symmetry. In SMEFT the Higgs and the Goldstone bosons form a linearly transforming doublet. Expanding a single operator about the vacuum then correlates amplitudes that can be independent in HEFT. These relations can be derived by on-shell Higgsing or by studying the high-energy limits of amplitudes in the mass basis~\cite{Dong:2022mcv,Liu:2023jbq,Balkin:2021dko}. Multi-Higgs amplitudes provide further tests through their kinematic structures and power counting~\cite{Grober:2025multiHiggs}.

A separate power-counting question arises for heavy particles at small recoil. A derivative can supply either a heavy rest momentum or a small residual momentum~\cite{Jenkins:1990jv,Aoude:2020onz}. Expanding relativistic contacts in the residual momenta shows why interactions of the same canonical dimension can enter at different orders in nonrelativistic EFT~\cite{Dong:2026StaticRecoil}.

The coefficients of these independent contacts encode short-distance dynamics. Matching determines them by requiring agreement between low-energy amplitudes in the ultraviolet (UV) theory and the EFT. With the same low-energy inputs and infrared (IR) prescription, their common long-distance contributions cancel in the difference. At one loop, cuts identify light-particle discontinuities and expansion by regions separates the hard and soft contributions~\cite{Beneke:1997zp,Cohen:2020fcu,Cohen:2020qvb}. Once the lower-point interactions have been matched, projecting the local remainder onto the amplitude basis gives the new Wilson coefficients~\cite{LiZhou:2023OnshellMatching,Chala:2024EfficientOnshell,Dong:2025EffOnshell}. This can avoid a separate reduction of redundant operators. Rational terms, evanescent effects, and the subtraction scheme can still affect the finite result.

Even if a coefficient vanishes at the matching scale, other interactions can generate it at lower scales through renormalization group evolution (RGE). Form factors specify the local insertion, and unitarity relates the scale dependence to products of simpler amplitudes and form factors~\cite{Caron-Huot:2016cwu,Jiang:2020mhe}. Extracting the UV running requires separating IR singularities with a consistent choice of regulator and subtraction scheme. At one loop, incompatible helicities or particle content can make a cut vanish. If the selection rule excludes all contributions at this order, it predicts a zero in the anomalous-dimension matrix before loop integration~\cite{Cheung:2015aba,Jiang:2020sdh,Baratella:2020lzz}. Applications include general bosonic gauge EFTs and substantial dimension-eight SMEFT sectors~\cite{Aebischer:2025bosonic,Wu:2025hly,DasBakshi:2026dim8fermions}.

Even when the intermediate helicities agree, partial waves of different angular momentum are orthogonal~\cite{Jiang:2020sdh,Baratella:2020lzz}. A common partial wave is necessary for overlap but does not by itself guarantee mixing. The same channel labels relate a local interaction to the spin of a possible tree-level UV exchange~\cite{Li:2022abx,Li:2023pfw}. Crossed exchanges must first be reexpressed in the channel being analyzed.

An independent interaction can also be hidden by the measurement. In high-energy diboson production, the leading tree-level Standard Model (SM) and dimension-six amplitudes can occupy disjoint transverse-helicity sectors~\cite{Azatov:2016sqh}. If the bosons are treated as stable, summing over these helicities gives no interference. Different polarizations can, however, lead to the same decay products. Their azimuthal distributions retain the relative helicity phases and can recover linear sensitivity to the dimension-six couplings~\cite{Azatov:2017kzw,Panico:2017frx}. Radiation, mass effects, and off-shell kinematics can also change the helicity overlap~\cite{Falkowski:2016cxu,Aoude:2019interference,Degrande:2023iob,Hwang:2023wad}. The choice of observable therefore matters for the truncation of the EFT expansion. When the leading interference is absent, the square of the dimension-six amplitude may be important. At the same order in the inverse cutoff, the SM amplitude can interfere with amplitudes containing one dimension-eight insertion or two dimension-six insertions~\cite{LHCEFTWG:2022truncation}.

In classical gravity, universal graviton exchange and local couplings describing spin and finite size enter the scattering amplitudes of compact objects~\cite{Goldberger:2004jt}. The classical limit of the elastic amplitude gives the conservative part of the impulse and the corresponding scattering angle~\cite{Cheung:2018wkq,Kosower:2018adc}. Matching to a conservative potential requires subtracting iterations of lower-order interactions~\cite{Bern:2019nnu,Bern:2021dqo,Bern:2025gpm}. The same spin and finite-size couplings enter amplitudes for real graviton emission. From these amplitudes one can calculate the momentum carried away by gravitational waves. Predicting a waveform for a bound system requires additional information about the orbital dynamics.

In both particle physics and gravity, matching expresses the Wilson coefficients in terms of the parameters of a given UV theory. Even when that theory is unknown, analyticity, unitarity, and suitable high-energy behavior constrain combinations of these coefficients through dispersion relations~\cite{Adams:2006sv,Remmen:2020vts,Bellazzini:2020moments,ArkaniHamed:2020blm}. Crossing symmetry yields null constraints relating different channels~\cite{Tolley:2020gtv,Caron-Huot:2020cmc,Du:2021byy}. The resulting bounds can help distinguish SMEFT from HEFT~\cite{Remmen:2024hep} and constrain dimension-eight quartic gauge interactions~\cite{ChangChenZhou:2026aqgc}. A point in the allowed region need not admit a UV completion. The numerical S-matrix bootstrap can narrow this region further by imposing nonlinear partial-wave unitarity~\cite{Paulos:2017fhb,EliasMiro:2022xaa}. Both methods depend on the IR prescription, especially at loop level or in the presence of long-range forces~\cite{Peng:2025rnh,Bellazzini:2025longrange}.

We review how on-shell methods can be used to construct effective theories, simplify loop calculations, compute physical observables, and constrain their possible ultraviolet completions. Our discussion focuses on perturbative amplitudes in SMEFT, HEFT, Goldstone and generic gauge EFTs, massive-particle and nonrelativistic EFTs, and weak-field gravitational EFT\@.

Sections~\ref{sec:onshell-foundations} and~\ref{sec:recursion} introduce on-shell kinematics, factorization, and soft limits. Readers familiar with these tools can start with the construction of local amplitude bases in Secs.~\ref{sec:amplitude_operator_bases}--\ref{sec:massive_eft_bases}. Sections~\ref{sec:matching-onshell}--\ref{sec:partial-waves-selection} address matching, running, and partial-wave selection rules. Sections~\ref{sec:collider-helicity-eft}, \ref{sec:classical-gravity-amplitudes}, and~\ref{sec:positivity-consistency} apply these methods to collider observables, compact-object gravity, and UV-consistency constraints. Section~\ref{sec:synthesis-outlook} discusses open questions.

\section{On-shell kinematics and local EFT amplitudes}
\label{sec:onshell-foundations}

An on-shell EFT starts with its physical external states. Their mass shells and little-group representations fix the kinematic variables and the covariance of the amplitudes. At three points, these conditions restrict the allowed interaction structures. At higher multiplicity, lower-point amplitudes fix the factorization residues, leaving the independent EFT coefficients in pole-free local structures.

\subsection{External states and spinor-helicity kinematics}

We take all momenta to be outgoing. Crossing an incoming particle to an outgoing antiparticle reverses its momentum and conjugates its internal representation. Each external momentum satisfies \(p_i^2=m_i^2\). Translation invariance lets us separate the momentum-conserving delta function from the dynamical amplitude,
\begin{equation}
  S_{\alpha\beta} =\delta_{\alpha\beta} +i(2\pi)^4\delta^{(4)}\!\left(\sum_{i=1}^{n}p_i\right)
  \mathcal M_n(1,\ldots,n) .
  \label{eq:stripped_amplitude_convention}
\end{equation}
We use the mostly-minus metric and $S=1+iT$. Thus a connected Feynman diagram evaluates to $i\mathcal M_n$. Unless a source convention is stated explicitly, $\mathcal A_n$ and the color- or flavor-ordered $A_n$ also omit this overall $i$. Lehmann--Symanzik--Zimmermann (LSZ) reduction removes the external propagators while retaining the external polarization or spinor wavefunctions in \(\mathcal M_n\). Equation~\eqref{eq:stripped_amplitude_convention} then factors out the overall momentum-conserving delta function. We call \(\mathcal M_n\) the ``invariant amplitude''; ``amputated'' refers to the LSZ operation. We avoid ``stripped amplitude'' because it can refer to either convention. The invariant amplitude lives on the on-shell momentum-conservation surface and has mass dimension \(4-n\) in four dimensions. Crossing gives its different physical channels from the same analytic object, without introducing a separate off-shell expression for each process.

For four points, this surface can be described by Mandelstam invariants. The all-outgoing momenta satisfy \(\sum_{i=1}^{4}p_i=0\), with
\begin{equation}
  \begin{gathered}
    s=(p_1+p_2)^2,\qquad
    t=(p_1+p_3)^2,\qquad
    u=(p_1+p_4)^2,\\
    s+t+u=\sum_{i=1}^{4}m_i^2 .
  \end{gathered}
  \label{eq:all_outgoing_mandelstam_foundations}
\end{equation}
For massless external legs, the last relation reduces to \(s+t+u=0\). Crossing a state with charge or spin also conjugates its internal representation and maps its external helicity. Wigner's classification describes spin through the little group that leaves the momentum fixed: massless finite-spin states are labelled by helicity, and a massive spin-\(s\) state belongs to the spin-\(s\) representation of \(SU(2)\)~\cite{Wigner:1939cj,Cheung:2017pzi,Arkani-Hamed:2017jhn}. Spinor-helicity variables implement these transformation rules directly, so only physical polarizations enter.

In four dimensions a momentum is represented by the bispinor \(p_{\alpha\dot\alpha}=p_\mu\sigma^\mu_{\alpha\dot\alpha}\). For a massless momentum this matrix has rank one and factorizes as
\begin{equation}
  p_{\alpha\dot\alpha}=\ket{p}_{\alpha}\antibra{p}_{\dot\alpha} .
  \label{eq:massless_momentum_factorization}
\end{equation}
For complex momenta the two spinors are independent. For real Lorentzian momenta they are related by complex conjugation, up to conventions. A one-parameter rescaling leaves their product unchanged, so little-group covariance fixes the homogeneous transformation of a helicity amplitude,
\begin{equation}
  \ket{i}\longrightarrow w_i^{-1}\ket{i},\qquad \antiket{i}\longrightarrow w_i\antiket{i},\qquad
  \mathcal M_n\longrightarrow w_i^{2h_i}\mathcal M_n .
  \label{eq:massless_little_group_covariance}
\end{equation}
For each leg, this transformation law fixes the difference between the net numbers of angle and square spinors in the amplitude.

We build the covariant structures from the Lorentz-invariant contractions
\begin{equation}
  \vev{ij}=\epsilon^{\alpha\beta}\ket{i}_{\beta}\ket{j}_{\alpha}, \qquad [ij]=\epsilon^{\dot\alpha\dot\beta}
  \antiket{i}_{\dot\beta}\antiket{j}_{\dot\alpha}, \qquad 2p_i\!\cdot p_j=\vev{ij}[ji] .
  \label{eq:spinor_brackets_and_dot_product}
\end{equation}
Each spinor has mass dimension \(1/2\), and each bracket therefore has dimension one. The antisymmetric spinor metrics are \(\epsilon^{\alpha\beta}\) and \(\epsilon^{\dot\alpha\dot\beta}\); we denote polarization vectors by \(\varepsilon^\pm_\mu\). In bispinor form, momentum conservation reads
\begin{equation}
  \sum_i\ket{i}_{\alpha}\antiket{i}_{\dot\alpha}=0 .
  \label{eq:spinor_momentum_conservation_foundations}
\end{equation}
The two-dimensionality of the chiral spinor space gives Schouten's identity,
\begin{equation}
  \vev{ij}\vev{kl}+\vev{ik}\vev{lj}+\vev{il}\vev{jk}=0 .
  \label{eq:spinor_identities_foundations}
\end{equation}
Square brackets satisfy the analogous Schouten identity. These identities relate spinor expressions with the same on-shell kinematics; they impose no additional dynamics. Reducing local polynomials by these relations is part of constructing an independent contact-amplitude basis. Eq.~\eqref{eq:four_fermion_schouten_fierz} and Subsec.~\ref{subsec:massless-harmonic-quotient} carry out this reduction in explicit EFT bases.

The usual polarization vectors also have a spinor representation. For a massless vector, a choice of reference spinor \(q\) gives
\begin{equation}
  \varepsilon^{-}_{\alpha\dot\alpha}(p;q) =\sqrt{2}\frac{\ket{p}_{\alpha}\antiket{q}_{\dot\alpha}}{[pq]},
  \qquad \varepsilon^{+}_{\alpha\dot\alpha}(p;q)
  =\sqrt{2}\frac{\ket{q}_{\alpha}\antiket{p}_{\dot\alpha}}{\vev{qp}} .
  \label{eq:massless_polarizations_foundations}
\end{equation}
Changing \(q\) shifts \(\varepsilon^\mu\) by a multiple of \(p^\mu\), so independence of the reference spinor is the Ward identity. A physical amplitude can therefore be expressed in little-group-covariant spinor variables without a gauge-dependent choice of polarizations~\cite{Kleiss:1985yh,Dixon:1996wi,Elvang:2013cua}.

For a massive momentum, the factorization in Eq.~\eqref{eq:massless_momentum_factorization} has a rank-two counterpart. We introduce the massive little-group index \(I=1,2\) and write
\begin{equation}
  \begin{gathered}
    p_{\alpha\dot\alpha}
    =\ket{p^I}_{\alpha}\antibra{p_I}_{\dot\alpha},\\
    \vev{i^I j^J}=\epsilon^{\alpha\beta}
    \ket{i^I}_{\beta}\ket{j^J}_{\alpha},
    \qquad
    [i^I j^J]=\epsilon^{\dot\alpha\dot\beta}
    \antiket{i^I}_{\dot\beta}\antiket{j^J}_{\dot\alpha} .
  \end{gathered}
  \label{eq:massive_spinor_variables_foundations}
\end{equation}
The spinors may be normalized so that \(\det(\ket{p^I}_{\alpha})\det(\antiket{p_I}_{\dot\alpha})=m^2\). Their two chiral components satisfy
\begin{equation}
  p_{\alpha\dot\alpha}\antiket{p^I}^{\dot\alpha} =m\ket{p^I}_{\alpha},
  \qquad p^{\dot\alpha\alpha}\ket{p^I}_{\alpha} =m\antiket{p^I}^{\dot\alpha} .
  \label{eq:massive_dirac_foundations}
\end{equation}
An \(SU(2)\) change of spin basis leaves the massive-spinor factorization unchanged. The amplitude transforms covariantly, with open little-group indices labelling physical spin states. A spin-\(s\) leg carries \(2s\) symmetric indices. Eq.~\eqref{eq:massive_dirac_foundations} relates the two chiralities through a mass factor, allowing the massive-spin amplitude to be written as a symmetric tensor \(\mathcal M^{I_1\cdots I_{2s}}\). Boldface notation for a massive leg suppresses these indices when they are not needed explicitly. The index structure alone does not fix the interaction. For massive particles of spin greater than one, little-group covariance allows several three-point structures and does not single out a minimal coupling~\cite{Arkani-Hamed:2017jhn}.

In the high-energy limit, the tensor resolves into \(2s+1\) helicity components. For a massive vector in a spontaneously broken gauge theory, the equivalence theorem relates the helicity-zero component to a Goldstone amplitude. A generic massive state need not admit this Goldstone interpretation. Sec.~\ref{sec:massive_eft_bases} develops the EFT bases and their detailed relation in SMEFT and HEFT~\cite{Dittmaier:1998nn,Badger:2005zh,Arkani-Hamed:2017jhn,Dong:2021vxo,DeAngelis:2022amplitudebases}.

The kinematic tensor must be combined with the internal quantum numbers before imposing permutation symmetry. Exchanging identical legs acts on momenta, spinors, little-group indices, and internal indices together. The full amplitude is symmetric for identical bosons and antisymmetric for identical fermions. Parity exchanges \(\vev{ij}\) with \([ji]\) and flips helicities; charge conjugation acts on the internal representation. Thus gauge, flavor, and color tensors are part of the Bose or Fermi symmetry condition. In non-abelian calculations we may factor out these tensors and use color-ordered partial amplitudes, while retaining the permutation constraint on the complete external state.

For pure-gluon tree amplitudes, let \(A_i\) denote adjoint color indices. The trace decomposition is
\begin{equation}
  \begin{split}
    \mathcal A_n^{\rm tree}(\{p_i,h_i,A_i\})
    &=g^{n-2}\!\sum_{\sigma\in S_n/Z_n}
    {\rm Tr}\!\left(
    T^{A_{\sigma(1)}}\cdots T^{A_{\sigma(n)}}
    \right)\\
    &\hspace{1.5cm}\times
    A_n\!\left(\sigma(1)^{h_{\sigma(1)}},\ldots,
    \sigma(n)^{h_{\sigma(n)}}\right) .
  \end{split}
  \label{eq:color_ordered_decomposition_foundations}
\end{equation}
A structure-constant basis gives an equivalent decomposition for this tree sector. General EFT interactions may also carry additional single- or multi-trace color tensors. The partial amplitude \(A_n\) has a cyclic ordering, so its tree-level physical poles involve only cyclically adjacent momenta. This lets us reduce color and kinematic structures separately. The exchange symmetry still acts on the complete external states~\cite{Mangano:1990by}. In the four-gluon calculation of Eq.~\eqref{eq:four_gluon_mhv_recursion}, cyclic adjacency selects the factorization channel.

\subsection{Three-point amplitudes and derivative counting}

At three points, real massless momenta are forced to be collinear by momentum conservation. The spinor products then vanish, leaving degenerate kinematics. Allowing complex momenta gives two branches,
\begin{equation}
  [12]=[23]=[31]=0 \qquad\hbox{or}\qquad \vev{12}=\vev{23}=\vev{31}=0 .
  \label{eq:three_point_kinematic_branches}
\end{equation}
On each branch, Lorentz invariance and the little-group weights in Eq.~\eqref{eq:massless_little_group_covariance} fix the spinor dependence up to a coupling. With total helicity \(H\equiv h_1+h_2+h_3\), the angle-bracket solution applies for \(H<0\) and the square-bracket solution for \(H>0\). For \(H\neq0\),
\begin{align}
  A_3(1^{h_1},2^{h_2},3^{h_3}) &=g\,\vev{12}^{h_3-h_1-h_2} \vev{23}^{h_1-h_2-h_3} \vev{31}^{h_2-h_3-h_1},
  && H<0, \notag\\
  A_3(1^{h_1},2^{h_2},3^{h_3}) &=\widetilde g\,[12]^{-h_3+h_1+h_2} [23]^{-h_1+h_2+h_3} [31]^{-h_2+h_3+h_1},
  && H>0 .
  \label{eq:general_massless_three_point_amplitude}
\end{align}
For \(H=0\) the total helicity no longer selects a branch. A scalar cubic interaction, for example, gives a constant amplitude. For \(H\neq0\) the spinor monomial has mass dimension \(|H|\). Since a four-dimensional three-point amplitude has mass dimension one, its coefficient has dimension \(1-|H|\). Consider the following gauge and gravitational amplitudes.

\begin{align}
  \mathcal A_3^{\rm YM}(1^-,2^-,3^+) &=g\,f^{A_1A_2A_3} \frac{\vev{12}^{3}}{\vev{23}\vev{31}},
  & [g]&=0, \notag\\
  \mathcal A_3^{F^3}(1^+,2^+,3^+) &=\frac{C_{F^3}}{\Lambda^2} f^{A_1A_2A_3}[12][23][31],
  & [C_{F^3}/\Lambda^2]&=-2, \notag\\
  \mathcal A_3^{\rm GR}(1^-,2^-,3^+) &=\kappa_{\rm grav}\, \frac{\vev{12}^{6}}{\vev{23}^{2}\vev{31}^{2}},
  & [\kappa_{\rm grav}]&=-1 .
  \label{eq:three_point_dimension_examples}
\end{align}

The Yang--Mills structure has \(|H|=1\), giving a dimensionless coupling. The all-plus \(F^3\) and gravitational \(--+\) structures have larger spinor dimension and require dimensionful coefficients. Internal symmetries and particle statistics further restrict the allowed couplings. The product \([12][23][31]\) is antisymmetric under an odd exchange and can be combined with the antisymmetric color tensor \(f^{A_1A_2A_3}\). For identical abelian gauge bosons, the corresponding local three-photon interaction vanishes. The helicity structure of the nonabelian \(F^3\) interaction also determines which production amplitudes can interfere at a collider, as discussed in Subsec.~\ref{subsec:observable-expansion-noninterference}.

The inverse brackets in the Yang--Mills amplitude arise from complex three-point kinematics; they are not propagator poles. Three-point locality therefore does not require polynomiality in both chiral spinor spaces. At higher multiplicity, a pole-free contact term does have a polynomial representation once spurious denominators and algebraic identities have been removed.

\subsection{Local amplitudes and EFT power counting}

At four points a tree-level residue is a product of three-point amplitudes summed over the exchanged states. At higher multiplicity the same factorization also involves amplitudes with more than three legs. For a subset \(I\) of external legs, define \(P_I^\mu=\sum_{i\in I}p_i^\mu\) and \(s_I=P_I^2\). At tree level, a pole at \(s_I=M_a^2\) signals a physical intermediate state. Its residue is a sum of products of lower-point amplitudes over the physical helicity or massive little-group states,
\begin{equation}
  \lim_{s_I\to M_a^2}(s_I-M_a^2)\,\mathcal M_n =-\sum_{\lambda_a} \mathcal M_L(\ldots,(-P_I)^{-\lambda_a})\,
  \mathcal M_R(P_I^{\lambda_a},\ldots) ,
  \label{eq:factorization_residue_foundations}
\end{equation}
The sign follows from $(i\mathcal M_L)i/(s_I-M_a^2)(i\mathcal M_R) =-i\mathcal M_L\mathcal M_R/(s_I-M_a^2)$, with the crossed-state contraction understood. For a crossed massless momentum we choose $\lambda_{-p}=i\lambda_p$ and $\widetilde\lambda_{-p}=i\widetilde\lambda_p$; fermion-ordering signs are retained in the state sum. Here crossing pairs the massless internal helicities on the two sides; for a massive state, its little-group indices are contracted across the two subamplitudes. Choosing a representation of the pole terms with these residues, we can write the tree amplitude as
\begin{equation}
  \mathcal M_n^{\rm tree} =\mathcal M_n^{\rm poles}+\mathcal M_n^{\rm local} .
  \label{eq:pole_local_split_foundations}
\end{equation}

Adding a local polynomial to \(\mathcal M_n^{\rm poles}\) and subtracting it from \(\mathcal M_n^{\rm local}\) leaves the amplitude unchanged. Once the pole terms have been chosen, independent contact interactions can be specified by the coefficients in the second term.

In an EFT, a contribution associated with an operator of dimension \(d\) can be written schematically in this pole-free sector as
\begin{equation}
  \mathcal M_{n,d}^{\rm local} =\frac{1}{\Lambda^{d-4}}\sum_a c_a\, \mathcal B_a^{(d)}(1,\ldots,n) .
  \label{eq:local_contact_construction_foundations}
\end{equation}
Each \(\mathcal B_a^{(d)}\) is a complete local polynomial of mass dimension \(d-n\), including its spinor, massive little-group, and internal indices. Sec.~\ref{sec:amplitude_operator_bases} gives the systematic construction and the precise locality condition~\cite{Ma:2019gtx,Dong:2021vxo,DeAngelis:2022amplitudebases}.

Multiplying a local generator by a Mandelstam invariant adds two powers of momenta, corresponding to two additional derivatives in the operator. The resulting contacts are reduced using momentum conservation, Schouten and Gram identities, internal-tensor relations, and Bose or Fermi statistics. Terms proportional to the free equations of motion vanish on the external wavefunctions. A total derivative gives the sum of external momenta, which vanishes by momentum conservation. Thus equations of motion (EOM) and integration by parts (IBP) become relations among local on-shell polynomials, without separate manipulations of off-shell fields.

Consider two identical massless scalars and two photons. The invariants of Eq.~\eqref{eq:all_outgoing_mandelstam_foundations} obey \(s+t+u=0\), and the local contacts with equal photon helicities are
\begin{align}
  \mathcal M_4(\phi_1\phi_2\gamma_3^+\gamma_4^+) &=\frac{[34]^2}{\Lambda^2}P_+(s,t,u), \notag\\
  \mathcal M_4(\phi_1\phi_2\gamma_3^-\gamma_4^-) &=\frac{\vev{34}^2}{\Lambda^2}P_-(s,t,u) .
  \label{eq:phi2f2_contact_tower_foundations}
\end{align}
The invariant factors can then be expanded in derivative order,
\begin{equation}
  P_\pm(s,t,u) =c_0^\pm+c_1^\pm\frac{s}{\Lambda^2} +\frac{c_2^\pm s^2+c_3^\pm(t^2+u^2)}{\Lambda^4}+\cdots .
  \label{eq:phi2f2_invariant_tower_foundations}
\end{equation}
The brackets carry the photon little-group weights. The symmetric polynomials order the derivative expansion and enforce both \(1\leftrightarrow2\) scalar exchange and \(3\leftrightarrow4\) photon exchange, each interchanging \(t\) and \(u\). If \(\phi\) is even under combined charge conjugation and parity (CP), parity exchanges the two helicity sectors. Their sum and, up to the conventional factor of \(i\), their difference give the CP-even and CP-odd combinations associated with \(\phi^2F_{\mu\nu}F^{\mu\nu}\) and \(\phi^2F_{\mu\nu}\widetilde F^{\mu\nu}\). Mixed-helicity contacts need two additional momentum insertions, so they start two derivatives higher.

\section{Factorization, recursion, and local terms in EFT}
\label{sec:recursion}

How much of a tree amplitude can we reconstruct from its factorization poles? A complex shift of the external momenta can put an internal line on shell at a finite value of the shift parameter \(z\). The residue there follows from lower-point amplitudes. The behavior at infinity determines what information, including possible local EFT interactions, is still needed.

\subsection{Factorization and Britto--Cachazo--Feng--Witten (BCFW) recursion}

Consider a complex deformation of the external momenta,
\begin{equation}
  \hat p_i^\mu(z)=p_i^\mu+z r_i^\mu .
  \label{eq:complex_momentum_deformation}
\end{equation}
Preserving the external mass shells and total momentum requires
\begin{equation}
  \sum_i r_i^\mu=0,\qquad r_i^2=0,\qquad p_i\!\cdot r_i=0 .
  \label{eq:shift_constraints}
\end{equation}
For a set \(I\) of external legs, write \(\hat P_I(z)=P_I+zR_I\), where \(P_I=\sum_{i\in I}p_i\) and \(R_I=\sum_{i\in I}r_i\). When \(R_I^2=0\) and \(P_I\!\cdot R_I\ne0\), the propagator denominator for a particle of mass \(M_I\) is linear in \(z\),
\begin{equation}
  \hat P_I^2(z)-M_I^2 =2P_I\!\cdot R_I\,(z-z_I),\qquad z_I=\frac{M_I^2-P_I^2}{2P_I\!\cdot R_I} .
  \label{eq:propagator}
\end{equation}
The factorization channel is therefore a simple pole at \(z=z_I\), with its residue fixed by tree-level unitarity,
{
\begin{equation}
  \lim_{z\to z_I}\bigl(\hat P_I^2(z)-M_I^2\bigr)\mathcal A_n(z) =-\sum_{\lambda_I}
  \mathcal A_L\bigl(\ldots,(-\hat P_I)^{-\lambda_I}\bigr) \mathcal A_R\bigl(\hat P_I^{\lambda_I},\ldots\bigr) ,
  \label{eq:factorization_under_shift}
\end{equation}
}
where the two massless internal helicities are paired by crossing; for a massive intermediate state, the corresponding little-group indices are contracted across the two subamplitudes.

Applying Cauchy's theorem to \(\mathcal A_n(z)/z\) gives
\begin{equation}
  \mathcal A_n(0) =-\sum_{z_I\ne0}\operatorname*{Res}_{z=z_I}\frac{\mathcal A_n(z)}{z}
  +B_\infty .
  \label{eq:cauchy_amplitude_recursion}
\end{equation}

\begin{figure}[htbp]
  \centering
  \includegraphics[width=0.88\linewidth]{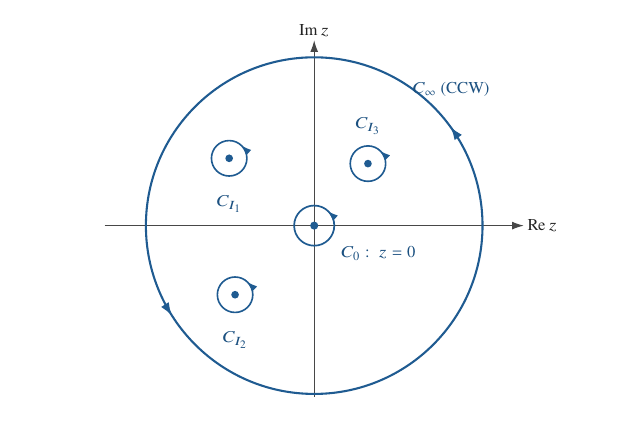}
  \caption{Cauchy contours for BCFW recursion. The small counterclockwise contour $C_0$ surrounds the physical point $z=0$, while the contours $C_I$ surround finite factorization poles $z_I$. Deforming $C_0$ to the counterclockwise large circle $C_\infty$ and subtracting the pole contours $C_I$ gives $B_\infty=(2\pi i)^{-1}\oint_{C_\infty}dz\,\mathcal A_n(z)/z$ and hence Eq.~\eqref{eq:cauchy_amplitude_recursion}; the boundary term need not vanish.}
  \label{fig:bcfw_complex_plane}
\end{figure}

Fig.~\ref{fig:bcfw_complex_plane} shows how the contour is deformed, retaining the possible boundary term.

For shifts with a single simple pole in each shifted propagator, substituting the factorized residues gives
{
\begin{equation}
  \mathcal A_n(0) =-\sum_I\sum_{\lambda_I} \frac{\mathcal A_L(z_I)\mathcal A_R(z_I)}{P_I^2-M_I^2}
  +B_\infty .
  \label{eq:factorized_amplitude_recursion}
\end{equation}
}

For the chosen deformation, \(B_\infty\) comes from the contour at infinity. When it vanishes, lower-point amplitudes reconstruct the full amplitude. Otherwise the finite-pole residues remain known, but a boundary contribution is still missing. In the full theory, this term is set by the large-\(z\) behavior and is generally shift dependent. For the large-\(z\) analysis of tree amplitudes in gauge theory and gravity, see Ref.~\cite{Arkani-Hamed:2008bsc}.

A truncated EFT does not fix that physical asymptotic behavior: increasing \(|z|\) eventually takes the shifted invariants above its cutoff. One may still continue the EFT expression algebraically in \(z\). The resulting contour term records what that deformation misses, including independent local contacts. It cannot be identified with the ultraviolet boundary term of the unknown completion.

{For scalar three-point amplitudes $g_L$ and $g_R$, Cauchy's theorem reconstructs the exchange as
\begin{equation}
  -\operatorname*{Res}_{z=z_I}\frac{\mathcal A_4(z)}{z} =-\frac{g_Lg_R}{P_I^2-M_I^2} .
  \label{eq:scalar_exchange_cauchy_reconstruction}
\end{equation}
}
The deformation leaves the propagator physics unchanged. It expresses the exchange channel as a residue calculated from two on-shell three-point amplitudes.

For massless external legs, the standard two-line BCFW shift takes a simple spinor form~\cite{Britto:2004ap,Britto:2005fq}. Shifting legs \(i\) and \(j\) while leaving the unshown spinors unchanged, we take
\begin{equation}
  |\hat i]=|i]+z|j],\qquad |\hat j\rangle=|j\rangle-z|i\rangle .
  \label{eq:bcfw_two_line_shift}
\end{equation}
Only channels that separate the shifted legs depend on \(z\). For the four-point \((1,4)\) shift,
\begin{equation}
  |\hat1]=|1]+z|4],\qquad |\hat4\rangle=|4\rangle-z|1\rangle ,
  \label{eq:bcfw_14_shift_example}
\end{equation}
the color-ordered channel \(P_{12}\) satisfies
\begin{equation}
  \hat P_{12}^2(z)=\langle12\rangle\bigl([21]+z[24]\bigr),\qquad z_{12}=-\frac{[21]}{[24]} .
  \label{eq:bcfw_four_point_pole_location}
\end{equation}
The shift fixes the pole location; the lower-point amplitudes supply its residue.

\begin{figure}[htbp]
  \centering
  \includegraphics[width=0.90\linewidth]{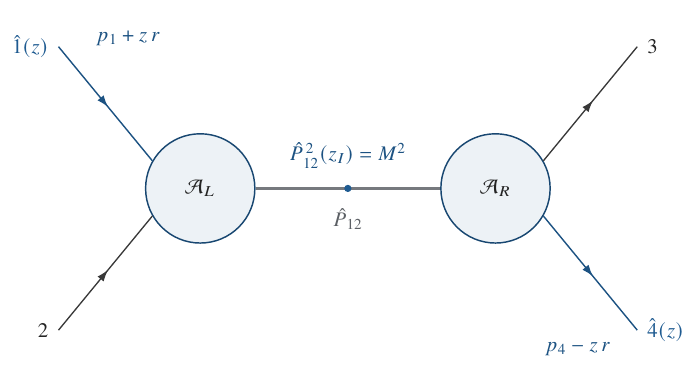}
  \caption{BCFW factorization under a two-line shift. Legs 1 and 4 carry the complex deformations $\hat p_1=p_1+z r$ and $\hat p_4=p_4-z r$ directly on their external lines. At the pole $\hat P_{12}^2(z_{12})=M^2$, the residue factorizes into the on-shell subamplitudes $\mathcal A_L(z_{12})$ and $\mathcal A_R(z_{12})$; the reconstruction retains the possible boundary contribution $B_\infty$.}
  \label{fig:bcfw_factorization}
\end{figure}

In Fig.~\ref{fig:bcfw_factorization}, the arrows mark the deformations of the external legs. The internal line denotes the channel that goes on shell at $z=z_{12}$, where the residue factorizes.

For broad classes of Yang--Mills and gravitational tree amplitudes, suitable helicity shifts give a vanishing \(B_\infty\). The required large-\(z\) behavior follows from cancellations that are hidden in individual diagrams~\cite{Arkani-Hamed:2008owk}.

{For the color-ordered Yang--Mills example, the coupling-stripped three-point amplitudes are
\[
  A_3(1^-,2^-,3^+) =\frac{\langle12\rangle^3}{\langle23\rangle\langle31\rangle},
  \qquad A_3(1^+,2^+,3^-) =-\frac{[12]^3}{[23][31]}.
\]
}
For the color-ordered four-gluon maximally helicity-violating amplitude, only the \(12\) channel separates the shifted legs \(1\) and \(4\). At the pole \(z=z_{12}\) of Eq.~\eqref{eq:bcfw_four_point_pole_location}, the internal momentum \(\hat P_{12}=\hat p_1+p_2\) is null. {The residue is
\begin{equation}
  \operatorname*{Res}_{z=z_{12}}\frac{\mathcal A_4(z)}{z} =\frac{1}{s_{12}}
  \mathcal A_3(\hat1^-,2^-,-\hat P_{12}^{+}) \mathcal A_3(\hat P_{12}^{-},3^+,\hat4^+) .
  \label{eq:bcfw_four_point_residue_framework}
\end{equation}
}
The two factors are the angle-bracket and square-bracket three-point solutions of Eq.~\eqref{eq:general_massless_three_point_amplitude}, respectively. {Explicitly,
\begin{equation}
  \mathcal A_L=- \frac{\langle\hat1\,2\rangle^3} {\langle2\,\hat P_{12}\rangle\langle\hat P_{12}\,\hat1\rangle},
  \qquad \mathcal A_R=- \frac{[3\,\hat4]^3} {[\hat4\,\hat P_{12}][\hat P_{12}\,3]} .
  \label{eq:bcfw_four_point_three_point_factors}
\end{equation}
}
At the pole, \([21]+z_{12}[24]=0\) and \(\hat P_{12}=-(\hat p_3+\hat p_4)\) is null. Momentum conservation and the three-point branch relations eliminate the internal spinor products. The result contains only external brackets,

\begin{equation}
  \mathcal A_4(1^-,2^-,3^+,4^+) =\frac{\langle12\rangle^4}
  {\langle12\rangle\langle23\rangle\langle34\rangle\langle41\rangle} .
  \label{eq:four_gluon_mhv_recursion}
\end{equation}
We have suppressed the overall gauge coupling and color normalization~\cite{Parke:1986gb,Britto:2004ap,Britto:2005fq}. Color ordering selected the allowed pole, little-group covariance fixed the numerator weight, and factorization supplied the propagator structure. A higher-derivative local correction with the same external states has no factorization pole, so this argument does not fix its coefficient.

The infrared limits used in Standard Model calculations follow the same factorization logic. When a positive-helicity gluon \(s\) becomes soft between adjacent hard legs \(a\) and \(b\),
\begin{equation}
  \mathcal A_{n+1}(\ldots,a,s^+,b,\ldots) \xrightarrow{p_s\to0}
  \frac{\langle ab\rangle}{\langle as\rangle\langle sb\rangle} \mathcal A_n(\ldots,a,b,\ldots) .
  \label{eq:radiative_soft_factorization}
\end{equation}
The negative-helicity expression is its square-bracket counterpart. When two massless legs become collinear, \(p_a\simeq zP\) and \(p_b\simeq(1-z)P\), the singular part instead has the form
\begin{equation}
  \begin{gathered}
    \mathcal A_n(\ldots,a,b,\ldots)
    \xrightarrow{a\parallel b}\\
    \sum_h {\rm Split}^{\rm tree}\bigl(a,b\to P^h;z\bigr)
    \mathcal A_{n-1}(\ldots,P^h,\ldots) .
  \end{gathered}
  \label{eq:universal_collinear_factorization}
\end{equation}
For adjacent positive-helicity gluons, the tree splitting factor is
\begin{equation}
  {\rm Split}^{\rm tree}\bigl(a^+,b^+\to P^+;z\bigr) =\frac{1}{\sqrt{z(1-z)}\,\langle ab\rangle} .
  \label{eq:tree_split_plus_plus_example}
\end{equation}
These soft and collinear limits are universal in gauge theory, as are their quantum electrodynamics (QED) counterparts~\cite{Weinberg:1965nx,Kosower:1999xi,Dixon:1996wi}.

The infrared singularities described by these factors must be separated when extracting a finite hard function or a matching coefficient. Local EFT interactions pose a different problem for recursion. They can contribute to \(B_\infty\) without producing any finite pole in \(z\). For example, a \(\lambda\phi^4\) contact is constant under a two-line shift and has no finite \(z\)-pole. Its entire contribution therefore comes from the contour term in this algebraic reconstruction. For a nonconstant example, a local \(D^4\phi^4/\Lambda^4\) interaction among massless scalars gives
\begin{equation}
  \mathcal A_4(0) =\frac{c_4}{\Lambda^4}\left(s^2+t^2+u^2\right),\qquad s+t+u=0 .
  \label{eq:d4phi4_contact_amplitude}
\end{equation}
Under \(p_1(z)=p_1+zr\) and \(p_2(z)=p_2-zr\), take \(r\) to be null and orthogonal to both shifted momenta. The invariant \(s\) then stays fixed while \(t\) and \(u\) acquire opposite linear shifts: \(t(z)=t+2z\,r\!\cdot p_3\) and \(u(z)=u-2z\,r\!\cdot p_3\). Consequently,
\begin{equation}
  \mathcal A_4(z) =\frac{8c_4(r\!\cdot p_3)^2}{\Lambda^4}z^2+\mathcal O(z) .
  \label{eq:d4phi4_boundary_growth}
\end{equation}
The continued truncated expression grows at \(z\to\infty\); this is not a prediction for the ultraviolet-complete amplitude. Factorization leaves this contact coefficient independent. At a fixed EFT order, lower-point amplitudes fix the exchange terms, leaving pole-free terms to be expanded in a basis with the required little-group covariance, mass dimension, internal symmetries, and particle statistics.

Further infrared or high-energy input can sometimes constrain these local terms. Broken gauge theories impose high-energy relations among massive amplitudes. For nonlinearly realized symmetries, enhanced single-soft behavior supplies another boundary condition and can permit recursion even when an ordinary BCFW shift fails.

\subsection{Adler zeros and soft recursion}
\label{sec:soft-bootstrap}
\label{subsec:adler-zero}

The single-soft limit used here sends the momentum of one external Goldstone, or another symmetry-protected low-energy scalar, to zero in a tree amplitude. We write the Goldstone (pion) as \(\pi^a\), with flavor or internal-symmetry index \(a\), and denote its momentum by \(q\). This is separate from soft gauge-boson radiation and from a soft momentum region in a factorization theorem or method-of-regions expansion.

For \(p_i\to\tau p_i\), define the single-soft degree by
\begin{equation}
  \mathcal A_n(\ldots,\tau p_i,\ldots)=\mathcal O(\tau^\sigma), \qquad \tau\to0 .
  \label{eq:soft_degree_definition}
\end{equation}
The exponent \(\sigma\) is a physical S-matrix property. It expresses part of the nonlinear symmetry constraints as conditions on local amplitudes and their Wilson coefficients.

Adler's soft-pion condition~\cite{Adler:1964um} has a simple form in Goldstone EFTs when the soft leg encounters no cubic pole and the nonlinear transformation has no relevant linear term,
\begin{equation}
  \mathcal A_{n+1}\bigl(\pi^a(q),1,\ldots,n\bigr)=\mathcal O(q), \qquad q\to0 ,
  \label{eq:adler_zero_review}
\end{equation}
up to explicit symmetry-breaking corrections. The zero constrains the sum of pole and contact terms. More general nonlinear realizations can have a nonvanishing soft limit fixed by lower-point amplitudes~\cite{Kampf:2019soft}.

In the $O(N+1)/O(N)$ nonlinear sigma model with decay constant $f$, the leading four-point amplitude is
\begin{equation}
  \mathcal A_4(\pi^a,\pi^b,\pi^c,\pi^d) =\frac{1}{f^2}\left( \delta^{ab}\delta^{cd}s
  +\delta^{ac}\delta^{bd}t +\delta^{ad}\delta^{bc}u\right) .
  \label{eq:four_pion_adler}
\end{equation}
When one massless momentum becomes soft, \(s,t,u=\mathcal O(\tau)\), so this amplitude has \(\sigma=1\). A constant \(\lambda\phi^4\) contact fails that test. Such a contact is allowed in a generic scalar EFT, but not for an exact Goldstone scalar.

Enhanced soft behavior can supply the boundary information missing from ordinary recursion~\cite{Cheung:2014dqa,Cheung:2015ota}. To use it, deform every external momentum as
\begin{equation}
  \hat p_i(z)=(1-a_i z)p_i, \qquad \sum_i a_i p_i=0 ,
  \label{eq:all_line_soft_shift}
\end{equation}
which preserves the on-shell conditions and momentum conservation. For generic kinematics in \(D\) dimensions, a nontrivial solution with unequal \(a_i\) exists only for \(n>D+1\). Thus in four dimensions the first useful rescaling shift is at six points; lower-point amplitudes serve as seeds. For soft degree \(\sigma\), the zeros at \(z=1/a_i\) enter the factor
\begin{equation}
  F_n(z)=\prod_{i=1}^n(1-a_i z)^\sigma .
  \label{eq:soft_subtraction_factor}
\end{equation}
Provided \(\mathcal A_n(z)/F_n(z)\) vanishes at infinity, Cauchy's theorem gives
\begin{equation}
  \mathcal A_n(0) =-\sum_I \operatorname*{Res}_{z=z_I} \frac{\mathcal A_n(z)}{zF_n(z)} .
  \label{eq:soft_recursion_schematic}
\end{equation}
The residues again contain products of lower-point amplitudes divided by the shifted propagator. The known soft zeros now remove the boundary polynomial that ordinary recursion left undetermined.

We can check the large-\(z\) condition by counting momentum powers. For a local \(n\)-point amplitude with \(m\) powers of momenta,
\begin{equation}
  \frac{\mathcal A_n(z)}{zF_n(z)} \sim z^{m-n\sigma-1} .
  \label{eq:soft_recursion_boundary_power_count}
\end{equation}
The contour at infinity contributes nothing when \(m<n\sigma\). Leading nonlinear sigma model (NLSM) amplitudes have \(m=2\) and \(\sigma=1\), and leading Dirac--Born--Infeld (DBI) amplitudes have \(m=n\) and \(\sigma=2\), so both meet the falloff condition. The inequality is the relevant check: a soft zero may constrain a local EFT interaction without making every amplitude recursively constructible.

At six points, soft recursion fixes the NLSM contact term as well as the poles. We use the flavor-ordered normalization
\begin{equation}
  A_4(1,2,3,4)=s_{12}+s_{23} .
  \label{eq:nlsm_flavor_ordered_seed_soft}
\end{equation}
For ordering \((1,2,3,4,5,6)\) the channels are \(I=123,234,345\). Define \(\hat P_I(z)=\sum_{i\in I}(1-a_i z)p_i\) and let \(z_{I,+}\) and \(z_{I,-}\) be the two roots of \(\hat P_I^2(z)=0\). {Soft-subtracted recursion gives
\begin{equation}
  A_6 =\sum_I\ \sum_{\pm} \operatorname*{Res}_{z=z_{I,\pm}} \frac{A_4^{L}(z)A_4^{R}(z)} {zF_6(z)\hat P_I^2(z)} .
  \label{eq:nlsm_six_point_soft_recursion}
\end{equation}
}
Evaluating the residues gives
{
\begin{align}
  A_6 &=-\frac{(s_{12}+s_{23})(s_{45}+s_{56})}{s_{123}} -\frac{(s_{23}+s_{34})(s_{56}+s_{61})}{s_{234}}
  \nonumber\\
  &\quad-\frac{(s_{34}+s_{45})(s_{61}+s_{12})}{s_{345}} \nonumber\\
  &\quad+\left(s_{12}+s_{23}+s_{34}+s_{45}+s_{56}+s_{61}\right) .
  \label{eq:nlsm_six_point_explicit_result}
\end{align}
}
The four-point seed fixes the residues. To see why the last line is needed, take \(p_6\to0\) at generic hard momenta. Momentum conservation gives \(s_{123}\to s_{45}\) and \(s_{345}\to s_{12}\). The middle pole term vanishes, and the other two sum to \(-(s_{12}+s_{23}+s_{34}+s_{45})\). The contact term cancels precisely this contribution. Ordinary factorization would have left it undetermined. The full result is independent of the shift parameters \(a_i\).

Adler's zero gives the Goldstone condition \(\sigma=1\). Faster vanishing is called an enhanced single-soft limit in the EFT-recursion literature: DBI and the ordinary Galileon have \(\sigma=2\), and the special Galileon has \(\sigma=3\)~\cite{Cheung:2016drk}. Their enhanced limits follow from special nonlinear symmetries. They provide boundary cases for recursion, rather than generic assumptions about EFT amplitudes.

If we now add a local interaction while keeping the lower-point amplitudes fixed, the pole terms cannot change. The new contact must therefore satisfy the soft condition on its own. Low and Yin introduced such local amplitudes, called \emph{soft blocks}, as seeds for the soft bootstrap~\cite{Low:2019ynd}. Dai et al.\ enumerated them through order \(p^{10}\) in chiral perturbation theory (ChPT) with massless quarks and no external sources~\cite{Dai:2020cpk}. For a local seed \(\mathcal A_n^{\rm local}=\sum_\alpha c_\alpha B_\alpha\), expand each element on leg \(i\) as \(B_\alpha(\ldots,\tau p_i,\ldots)=\sum_{r\geq0}\tau^r B_{\alpha,i}^{(r)}\). Soft degree \(\sigma\) requires
\begin{equation}
  \sum_\alpha c_\alpha B_{\alpha,i}^{(r)}=0, \qquad r=0,\ldots,\sigma-1 ,
  \label{eq:soft_block_linear_constraints}
\end{equation}
on every external leg. The solutions are the kernel of the single-soft map on the general local basis, so no new amplitude space is needed.

For the six-pion example in Sec.~\ref{sec:massless_eft_bases}, we follow the four-dimensional spinor construction of Ref.~\cite{Low:2022qny}. At order \(p^6\), the Adler conditions restrict the kinematic basis before the final projection onto chiral flavor traces. The same test can be applied to electroweak Goldstones in HEFT when their symmetry realization implies a soft zero. There is no universal soft zero for the Higgs or for generic SMEFT operators. In a photon EFT, combining helicity conservation with DBI behavior of a dimensionally reduced scalar amplitude can similarly isolate a Born--Infeld-like direction~\cite{Cheung:2018oki}. This last constraint is specialized, rather than a general condition on photon operators. For simultaneous breaking of spacetime and internal symmetries, mixing among Goldstone modes can instead produce nonvanishing soft limits~\cite{Bianchi:2016viy}. The soft theorem must then be derived for that symmetry-breaking pattern before it is used in recursion.

\subsection{Sewing and generalized unitarity}
\label{subsec:sewing-unitarity}

If a recursion shift fails, we can still sew lower-point amplitudes in each physical channel and add the most general local remainder,
\begin{equation}
  \mathcal A_n^{\rm tree} =\sum_{I,a}\frac{\mathcal R_{I,a}}{P_I^2-M_a^2}
  +\mathcal C_n .
  \label{eq:tree_sewing_pole_local_form}
\end{equation}
The residue $\mathcal R_{I,a}$ is fixed by lower-point amplitudes. The sum runs over the physical states of particle \(a\), and \(\mathcal C_n\) is a pole-free contact amplitude. The completed result must have the correct residue in every channel, with spurious and reference-spinor singularities cancelling.

For massive scalar QED, consider a photon of momentum \(p_3\) and an equal-mass scalar of momentum \(p_1\). Define the massive spinor-helicity variable \(x\) by
\[
  x\lambda_{3\alpha} =\frac{p_{1\alpha\dot\alpha}\tilde\lambda_3^{\dot\alpha}}{m}.
\]
The minimally coupled scalar--photon three-point amplitudes have helicity weights
\[
  \mathcal M_3(\phi\phi^\ast\gamma^+)\propto e m x, \qquad
  \mathcal M_3(\phi\phi^\ast\gamma^-)\propto \frac{e m}{x}.
\]
The variable \(x\) describes three-point kinematics and is not another physical degree of freedom. We sew the two scalar-exchange channels; reference independence then eliminates \(x\) from the kinematic form of the minimal Compton amplitude,
\begin{equation}
  \mathcal M(1_\phi,2^-,3^+,4_{\phi^\ast}) \propto e^2\frac{\langle2|(p_1-p_4)|3]^2} {(s_{12}-m^2)(s_{13}-m^2)} .
  \label{eq:massive_scalar_qed_compton}
\end{equation}
Here $s_{1j}=(p_1+p_j)^2$. The reference choices in individual residues cancel only after combining the crossed channels with the gauge-required local completion~\cite{Arkani-Hamed:2017jhn}. Higher-dimensional polarizability contacts have independent EFT coefficients. Massive BCFW shifts can reconstruct some massive amplitudes when sufficiently many massless gauge legs are available; channel-by-channel sewing applies more generally~\cite{Badger:2005zh}.

At loop level, sewing leads to generalized unitarity. The two-particle contribution to a physical-channel discontinuity is a physical-state sum of lower-order amplitudes,
\begin{equation}
  \left.\operatorname{Disc}_I\mathcal A^{(L)}\right|_{2\text{-particle}}
  =i\sum_{\ell=0}^{L-1}\sum_{\mathrm{states}} \mathcal A_L^{(\ell)} \bigl(\mathcal A_R^{(L-1-\ell)}\bigr)^* ,
  \label{eq:generalized_unitarity_sewing}
\end{equation}
with the Lorentz-invariant cut phase space and identical-state symmetry factors understood. Here $\operatorname{Disc}f=f(s+i0)-f(s-i0)$, and both factors use physical in/out assignments. Crossing the conjugate states gives all-outgoing sewing. Cutting additional propagators decomposes these factors further. Four-dimensional cuts can determine integral coefficients but can miss rational terms. Local counterterms also require a choice of subtraction scheme~\cite{Bern:1994zx,Britto:2004nc}.

For matching, the same light-particle cuts occur in the full theory and in the EFT at the order being matched. Hard regions of graphs with a heavy scale are Taylor-expanded in light masses and external momenta to obtain local matching coefficients. The soft regions are reproduced by EFT loop graphs. They cancel in the full-theory minus EFT difference when both calculations use the same infrared regulator and renormalization scheme. The remaining local hard contribution is then projected onto an amplitude basis~\cite{Beneke:1997zp}.

\section{EFT operators and on-shell amplitude bases}
\label{sec:amplitude_operator_bases}

Once the pole terms have been specified, the new interactions at a given multiplicity reside in the local remainder. We can enumerate them using gauge-covariant fields and derivatives or construct their on-shell matrix elements as local spinor polynomials. The equations of motion and integration by parts have simple counterparts on shell, so it is often convenient to reduce the polynomials first. For fixed field content and EFT order, the LSZ map pairs each independent contact with an operator class once both sets are complete and the algebraic and statistics relations have also been imposed.

Henning, Lu, Melia and Murayama used Hilbert series to count SMEFT operators~\cite{Henning:2015alf} and related operator bases to $S$-matrix kinematics~\cite{Henning:2017fpj}. Henning and Melia constructed explicit harmonics on the kinematic Grassmannian ~\cite{Henning:2019enq}. Shadmi and Weiss constructed amplitudes for scalar and vector couplings to gluons~\cite{Shadmi:2018xan}, and Ma, Shu and Xiao organized dimension-five and dimension-six SMEFT interactions as local amplitudes~\cite{Ma:2019gtx}. At dimension eight, Li et al.~\cite{Li:2020gnx} and Murphy~\cite{Murphy:2020rsh} gave explicit SMEFT bases. Section~\ref{sec:massive_eft_bases} discusses extensions to massive particles~\cite{Dong:2021vxo,DeAngelis:2022amplitudebases}.

\subsection{The operator--amplitude dictionary}

Write the EFT Lagrangian as
\begin{equation}
  \mathcal L_{\rm EFT} = \mathcal L_{\rm ren} + \sum_{d>4}\sum_a \frac{C_a^{(d)}}{\Lambda^{d-4}}\,
  \mathcal O_a^{(d)} .
\end{equation}
For fixed external states, the tree-level local contact generated by \(\mathcal O_a^{(d)}\) is its LSZ-amputated on-shell matrix element at zero insertion momentum, $\sum_i p_i=0$,
\begin{equation}
  \mathcal A_{\mathcal O_a}(1,\ldots,n) = \langle 1\ldots n|\mathcal O_a(0)|0\rangle_{\rm amp} .
\end{equation}
After stripping the Wilson coefficient and the momentum-conserving delta function, the contact amplitude is a polynomial in spinors, momenta, and masses with mass dimension \(d-n\). Thus, for fixed field content and fixed \(d\),
\begin{equation}
  \mathcal A_{n,\rm local}^{(d)} = \sum_a c_a\,\mathcal B_a^{(d)}(1,\ldots,n),
  \qquad [\mathcal B_a^{(d)}]=d-n ,
  \label{eq:contact_basis_definition}
\end{equation}
where each \(\mathcal B_a^{(d)}\) is local and the set is independent after imposing all on-shell relations. The \(c_a\) are the coefficients of the chosen contact amplitude in this basis. Their relation to the Lagrangian Wilson coefficients \(C_a^{(d)}\) depends on the operator normalization and on the explicit factor \(\Lambda^{4-d}\) in the Lagrangian.

Each basis element combines a Lorentz/little-group covariant built from spinors and momenta with an invariant gauge, color, or flavor tensor. We can keep these factors separate for bookkeeping, but locality and permutation symmetry must hold for their complete product. A kinematic factor can, for instance, acquire an exchange sign that is compensated by its internal tensor.

For four identical massless scalars, the contact amplitude is a symmetric polynomial in the Mandelstam variables of Eq.~\eqref{eq:all_outgoing_mandelstam_foundations}, namely \(s,t,u\) with \(s+t+u=0\). Up to normalization, the first nonzero structures are
\begin{equation}
  \mathcal A_4^{(d=4)}=1, \qquad \mathcal A_4^{(d=8)}=s^2+t^2+u^2, \qquad \mathcal A_4^{(d=10)}=stu .
  \label{eq:four_scalar_contact_basis_intro}
\end{equation}
At \(d=6\), Bose symmetry allows only a linear polynomial proportional to \(s+t+u\), which vanishes on shell. The two higher-derivative polynomials in Eq.~\eqref{eq:four_scalar_contact_basis_intro}, \(s^2+t^2+u^2\) and \(stu\), generate the full ring of symmetric polynomials subject to this relation. Their products give contacts with more derivatives. An Adler zero also excludes an independent constant contact at fixed lower-point data, see Subsec.~\ref{subsec:adler-zero}. If cubic couplings are present, the exchange terms proportional to \(1/s\), \(1/t\), or \(1/u\) belong to the pole part of the amplitude.

In two-component notation, the Lorentz dictionary follows from the sigma-matrix and metric conventions of Sec.~\ref{sec:onshell-foundations}. A Lorentz vector is written as the bispinor \(V_{\alpha\dot\alpha}=\sigma^\mu_{\alpha\dot\alpha}V_\mu\); in particular, \(D_{\alpha\dot\alpha}=\sigma^\mu_{\alpha\dot\alpha}D_\mu\). On a massless external leg the derivative becomes the factorized momentum in Eq.~\eqref{eq:massless_momentum_factorization}. We decompose the antisymmetric tensor \(F_{\mu\nu}\) into self-dual and anti-self-dual spinors \(F_{\alpha\beta}\) and \(\bar F_{\dot\alpha\dot\beta}\) through \(F_{\alpha\beta}=(\sigma^{\mu\nu})_{\alpha\beta}F_{\mu\nu}\) and \(\bar F_{\dot\alpha\dot\beta}=(\bar\sigma^{\mu\nu})_{\dot\alpha\dot\beta} F_{\mu\nu}\), up to convention-dependent normalization. The displayed indices are Lorentz indices. Any gauge or flavor indices are separate internal indices.

The two chiral index types arise because the complexified Lorentz algebra is the direct sum of two commuting chiral factors,
\begin{equation}
  \mathfrak{so}(3,1)_{\mathbb C} \simeq \mathfrak{sl}(2,\mathbb C)_L \oplus \mathfrak{sl}(2,\mathbb C)_R .
  \label{eq:complexified_lorentz_algebra}
\end{equation}
The left summand in Eq.~\eqref{eq:complexified_lorentz_algebra} acts on undotted indices and the right summand on dotted indices. A tensor with \(n_L\) symmetrized undotted and \(n_R\) symmetrized dotted indices therefore belongs to \((j_L,j_R)=(n_L/2,n_R/2)\). For example, \(F_{\alpha\beta}=F_{(\alpha\beta)}\) has two undotted indices and hence transforms as \((1,0)\), whereas \(D_{\alpha\dot\alpha}\) has one index of each type and transforms as \((1/2,1/2)\). Applying the same counting rule gives the elementary building-block dictionary

\begin{equation}
  \begin{array}{ccl@{\qquad}ccl}
    F_{\alpha\beta} &:& (1,0),
    & \bar F_{\dot\alpha\dot\beta} &:& (0,1),\\[2pt]
    \psi_{\alpha} &:& (1/2,0),
    & \bar\psi_{\dot\alpha} &:& (0,1/2),\\[2pt]
    D_{\alpha\dot\alpha} &:& (1/2,1/2),
    & \phi &:& (0,0).
  \end{array}
\end{equation}
Here a bar labels the dotted Lorentz representation; with complex on-shell momenta it need not be interpreted as numerical complex conjugation. On an external massless leg these objects are replaced by
\begin{align}
  F_{\alpha\beta}(p) &\longrightarrow \lambda_\alpha\lambda_\beta, & \bar F_{\dot\alpha\dot\beta}(p)
  &\longrightarrow \widetilde\lambda_{\dot\alpha}\widetilde\lambda_{\dot\beta}, \nonumber\\
  \psi_\alpha(p) &\longrightarrow \lambda_\alpha, & \bar\psi_{\dot\alpha}(p)
  &\longrightarrow \widetilde\lambda_{\dot\alpha}, \nonumber\\
  D_{\alpha\dot\alpha} &\longrightarrow p_{\alpha\dot\alpha} =\lambda_\alpha\widetilde\lambda_{\dot\alpha} .
  \label{eq:correspondence}
\end{align}
These substitutions fix the little-group weights before derivative dressings and internal tensors are considered.

The dimension-five Weinberg operator~\cite{Weinberg:1979sa} generates an $LLHH$ contact. With the lepton doublets on legs 1 and 2 and the Higgs doublets on legs 3 and 4, the spinor representation is, up to an overall normalization~\cite{Ma:2019gtx},
\begin{equation}
  \mathcal A_{LLHH}^{(d=5)} = \langle12\rangle \left( \epsilon_{a_1a_3}\epsilon_{a_2a_4}
  + \epsilon_{a_1a_4}\epsilon_{a_2a_3} \right) .
  \label{eq:weinberg_amplitude_basis}
\end{equation}
The spinor bracket contracts the two undotted Lorentz indices. The epsilon tensors form the weak-\(SU(2)\) singlet; the sum of the two pairings is the gauge tensor required when the identical Higgs legs are assigned to legs 3 and 4. In the two-component convention used here, the corresponding operator representative is
\begin{equation}
  \mathcal O_{LLHH}^{pr} = \epsilon_{ab}\epsilon_{cd}\epsilon^{\alpha\beta} L_{p\alpha}^{a}L_{r\beta}^{c}H^bH^d .
\end{equation}
Under the simultaneous exchange \((1,p,a_1)\leftrightarrow(2,r,a_2)\), the gauge tensor is symmetric and \(\langle12\rangle\) is antisymmetric. The fermionic exchange relation then requires a flavor tensor symmetric under \(p\leftrightarrow r\). The Lorentz, gauge, flavor, and statistics projections must all act on this same contact structure.

One gauge-invariant operator can also contribute to several helicity sectors. We can see this in a two-gluon contact.

Applying the replacement rules to \(H^\dagger H G^A_{\mu\nu}G^{A\mu\nu}\) and \(H^\dagger H G^A_{\mu\nu}\widetilde G^{A\mu\nu}\) separates their helicity sectors. For scalar legs 1 and 2 and gluon legs 3 and 4, the dimension-six contacts are, up to a common normalization,
\begin{align}
  \mathcal A_4(H_i,H^{\dagger j},g_3^{A+},g_4^{B+}) &= \frac{\delta_i{}^j\delta^{AB}}{\Lambda^2}
  (C_{HG}+iC_{H\widetilde G})[34]^2, \nonumber\\
  \mathcal A_4(H_i,H^{\dagger j},g_3^{A-},g_4^{B-}) &= \frac{\delta_i{}^j\delta^{AB}}{\Lambda^2}
  (C_{HG}-iC_{H\widetilde G})\langle34\rangle^2 .
  \label{eq:hhgg_helicity_dictionary}
\end{align}
There is no mixed-helicity \(g^+g^-\) local contact at \(d=6\). It needs two additional momentum insertions and first appears at \(d=8\), with minimal kinematic factor \(\langle4|p_1|3]^2\) for the ordering shown. The empty sector at fixed \(d\) follows from the basis constraints, without invoking a dynamical zero. The CP-even and CP-odd coefficients enter the holomorphic and anti-holomorphic combinations in Eq.~\eqref{eq:hhgg_helicity_dictionary}.

The \((++)\) and \((--)\) contacts each span a one-dimensional helicity sector. Together they span the same two-dimensional space as the CP eigenstates. This change of basis relates a calculation at fixed helicity to the running of the CP-even and CP-odd coefficients.

Returning from contacts to operators requires gauge completion across field multiplicities. Expanding a gauge-invariant operator in component fields and covariant derivatives can give several vertices whose Wilson coefficients are linked. In renormalizable Yang--Mills theory, for example, gauge symmetry fixes the cubic and quartic vertices in terms of the same coupling. A contact for specified external states extracts one component of the gauge completion; it does not define a new off-shell operator.

Reversing Eq.~\eqref{eq:correspondence} determines an operator only modulo identities. On each external leg, the spinors required by its helicity reconstruct the scalar, chiral fermion, or chiral field strength. Each extra pair \(\lambda_{i\alpha}\widetilde\lambda_{i\dot\alpha}\) reconstructs a covariant derivative \(D_{\alpha\dot\alpha}\) on that building block, and the internal invariant tensor gives the gauge and flavor contractions. Repeated derivatives are projected onto symmetric Lorentz tensors, since their antisymmetric parts reduce through \([D_\mu,D_\nu]\propto F_{\mu\nu}\). IBP and the field equations remove total derivatives and EOM terms. An independent contact thus labels an equivalence class of local operators. It does not specify a unique off-shell monomial. A Lagrangian basis chooses one representative per class, as the Warsaw basis does for dimension-six SMEFT~\cite{Grzadkowski:2010es}.

For a massive leg this correspondence also contains massive little-group indices and the on-shell relations \(p^2=m^2\) and \(p_{\alpha\dot\alpha}\widetilde\lambda^{\dot\alpha I} =m\lambda_{\alpha}^{I}\). Consequently some derivative structures reduce to mass-dressed lower-derivative structures before independent contacts are counted. Sec.~\ref{sec:massive_eft_bases} develops this enlarged dictionary.

\subsection{Basis redundancies}

To obtain an independent basis, we quotient the candidate operators by EOM, IBP, algebraic, and statistics relations. EOM insertions become inverse external propagators on shell, and IBP becomes total-momentum conservation. Schouten or Fierz identities remove further Lorentz dependencies; gauge and flavor tensors obey analogous finite-dimensional relations. Young-tableau methods build many of these algebraic restrictions into the enumeration. The Bose or Fermi projection then acts once on the complete kinematic--internal product. It is not an additional independent representation identity~\cite{Henning:2017fpj,DeAngelis:2022amplitudebases}.

For a massless real scalar, consider the identity
\begin{equation}
  \partial_\mu(\phi^3\partial^\mu\phi) = 3\phi^2(\partial_\mu\phi)(\partial^\mu\phi)
  + \phi^3\Box\phi .
\end{equation}
The identity relates the two-derivative four-scalar monomials by a total derivative. The massless EOM removes the term containing \(\Box\phi\). On shell the same relation is
\begin{equation}
  \mathcal A_4^{(d=6)} \propto \sum_{i<j}p_i\!\cdot p_j = \frac12\left(\sum_i p_i\right)^2
  - \frac12\sum_i p_i^2 = s+t+u =0 .
  \label{eq:four_scalar_eom_ibp_example}
\end{equation}
The two off-shell monomials therefore supply no independent dimension-six contact. EOM and IBP remove the same operator direction that momentum conservation removes on shell. For massive fields, the relations contain masses and can shift lower-derivative couplings, while leaving the independent S-matrix parameter space unchanged. These induced shifts must respect the EFT truncation. A field redefinition at order \(1/\Lambda^2\) can also shift coefficients at order \(1/\Lambda^4\); dropping those higher-order shifts when removing an EOM operator would compare inequivalent truncations.

For four left-handed Weyl fermions, the three pairings \(\langle12\rangle\langle34\rangle\), \(\langle13\rangle\langle42\rangle\), and \(\langle14\rangle\langle23\rangle\) obey
\begin{equation}
  \langle12\rangle\langle34\rangle + \langle13\rangle\langle42\rangle + \langle14\rangle\langle23\rangle
  =0 .
  \label{eq:four_fermion_schouten_fierz}
\end{equation}
Before including gauge and flavor tensors, only two Lorentz contractions are independent. The relation usually called a Fierz identity in operator language is the Schouten identity of the two-dimensional spinor space in amplitude language.

Internal tensors have linear relations of their own. The \(SU(2)\) identity \(\epsilon_{ab}\epsilon_{cd}=\epsilon_{ac}\epsilon_{bd} -\epsilon_{ad}\epsilon_{bc}\), for instance, relates the singlet contractions in the \(LLHH\) example. For color tensors, the Jacobi relation plays the same role for products of structure constants. These identities remove duplicate contractions, without imposing a dynamical condition on the amplitude. More generally, allowed Young shapes exclude over-antisymmetrization in the Lorentz, gauge, or flavor space, and a semistandard-tableau basis keeps independent representatives.

For field strengths, the Bianchi identity \(D_{[\mu}F_{\nu\rho]}=0\) is equivalent to \(D_\mu\widetilde F^{\mu\nu}=0\). It removes contractions containing the divergence of a dual field strength. The covariant-derivative commutator \([D_\mu,D_\nu]\propto F_{\mu\nu}\) replaces an antisymmetrized derivative pair by a field strength, with its proportionality factor set by the convention for \(D_\mu\). A candidate can therefore move between apparent derivative and field-strength classes without changing its on-shell equivalence class. At high multiplicity, four-dimensional Gram identities also remove dependent Mandelstam polynomials before the statistics projection.

After these reductions, we impose particle statistics on the full kinematic--internal product. A kinematic factor need not be symmetric on its own, since an internal tensor can compensate its exchange sign. The complete product must have the Bose or Fermi symmetry of the external states. Repeated fields also restrict the allowed Young symmetry of flavor indices. Flavor multiplicities therefore cannot be obtained by multiplying a distinguishable-leg count by the number of flavors. The resulting local tensor space is the quotient by all these relations. We next construct explicit representatives and check their locality.

\subsection{Tensor structures and locality}

Locality belongs to the complete contact in Eq.~\eqref{eq:contact_basis_definition}: each \(\mathcal B_a^{(d)}\) must be a polynomial in spinors, momenta, and masses, with the required little-group and internal indices. One may organize it using a chosen set of Lorentz/little-group tensors,
\begin{equation}
  \mathcal B_a^{(d)} = \sum_r \mathcal T_r(\lambda,\widetilde\lambda,m)\, f_{ra}(\{s_I\},\{m_i^2\}) .
  \label{eq:structure}
\end{equation}
We can write \(\mathcal T_r=\mathcal K_r(\lambda,\widetilde\lambda,m)\,\mathcal G_r\), with \(\mathcal K_r\) a polarization-carrying kinematic tensor and \(\mathcal G_r\) an invariant gauge, color, or flavor tensor. The coefficient \(f_{ra}\) is Lorentz invariant. Eq.~\eqref{eq:structure} decomposes the complete contact; it does not require locality term by term.

For massless particles of fixed helicity, the little group acts by a phase. A simple helicity sector often has a single spinor covariant, with the remaining freedom expressed by polynomial dressings in independent Mandelstam invariants. This simplification need not hold in other sectors. A massive spin-\(s_i\) leg carries a symmetric rank-\(2s_i\) \(SU(2)\) little-group tensor, so several massive legs give \(\prod_i(2s_i+1)\) polarization components. That many tensors may span the amplitude at generic kinematics. Generic spanning alone does not ensure that every local contact is a single tensor times a Mandelstam polynomial.

A tensor \(\mathcal T_r\) may itself carry nonzero mass dimension. For a homogeneous term,
\begin{equation}
  [\mathcal T_r]+[f_{ra}]=d-n .
\end{equation}
Different tensor structures need not carry the same dimension, and a kinematic tensor basis chosen only to span generic polarizations may contain denominators. The decomposition can then display denominators in the tensors, the solved coefficient functions \(f_{ra}\), or both, even when the complete contact is a local polynomial.

Schematically, suppose
\begin{equation}
  \mathcal T_1=\frac{N_1}{s}, \qquad \mathcal T_2=\frac{N_2}{s}, \qquad N_1+N_2=sP .
  \label{eq:spurious_tensor_pole_example}
\end{equation}
The sum \(\mathcal T_1+\mathcal T_2=P\) is local, although its two terms do not display locality separately. The apparent pole at \(s=0\) comes from the chosen coordinates and is not a factorization channel. In a polynomial-module description, the generators themselves are local polynomials. Invariant Mandelstam polynomials dress them to span the contact space, with all relations among generators imposed. Working directly with spinor polynomials thus keeps locality explicit~\cite{Henning:2017fpj,DeAngelis:2022amplitudebases}.

Multiplying a complete local generator by an invariant Mandelstam polynomial of mass dimension \(2k\) gives a higher-order contact,
\begin{equation}
  \mathcal B_a^{(d+2k)} = Q_k(\{s_I\})\,\mathcal B_a^{(d)} .
\end{equation}
Mandelstam factors raise the derivative order. For massive states, however, \(p_i^2=m_i^2\) and the massive EOM can reduce some momentum insertions to mass-dressed lower-derivative structures. The chosen EFT power counting determines the order assigned to these mass-dressed terms. We must still reduce each product by momentum conservation, Gram or Schouten relations, and identical-particle symmetry. Higher dimensions can also admit new tensor generators, so a basis need not consist entirely of descendants of the lowest-dimensional ones.

In the \(H^\dagger HGG\) sector, the equal-helicity contacts of Eq.~\eqref{eq:hhgg_helicity_dictionary} can be dressed with symmetric Mandelstam polynomials at higher dimension. The dimension-eight mixed-helicity polynomial \(\langle3|p_1|4]^2\delta^{AB}\) is a new generator: neither dimension-six contact can generate it by such a dressing. These expressions are manifestly local. Any denominators introduced by a different tensor presentation must cancel in the complete contact.

The three-gluon contact must also obey Bose statistics. Its all-plus Lorentz factor changes sign under an odd exchange,
\begin{equation}
  [12][23][31] \xrightarrow{1\leftrightarrow2} -[12][23][31] .
  \label{eq:f3_permutation_product_check}
\end{equation}
Under the same exchange, the non-abelian color tensor transforms as \(f^{abc}\to-f^{abc}\). The signs cancel in the complete kinematic--color product, giving the required Bose symmetry. Three identical photons have no such internal tensor, so the analogous local structure is forbidden. The construction in Sec.~\ref{sec:massless_eft_bases} therefore imposes permutation symmetry on the full tensor product from the outset. The Lorentz factor alone does not define a physical basis element~\cite{Dixon:1996wi,Elvang:2013cua}.

A Hilbert series checks the number of structures at fixed field content and mass dimension. To project a calculated amplitude onto them we also need explicit representatives with definite normalization and flavor assignments. Sections~\ref{sec:massless_eft_bases} and~\ref{sec:massive_eft_bases} construct these representatives, allowing for relations among the tensors with Mandelstam-polynomial coefficients.

\subsection{Physical, Green's, and regulated bases}
\label{subsec:regulated-loop-bases}

Translating a physical amplitude basis into a physical operator basis, such as the dimension-six SMEFT Warsaw basis, requires matching normalizations, flavor conventions and gauge completions. A further issue arises when a loop calculation passes through a larger set of local structures. Off-shell Green's functions can distinguish operators related by the EOM, and dimensional regularization can distinguish structures that coincide in four dimensions.

Loop calculations often pass through a Green's basis. It removes algebraic and IBP relations but retains EOM-related operators, so local off-shell one-particle-irreducible vertices can be represented before field redefinitions. Functional matching and loop counterterms use this intermediate space~\cite{Chala:2021green,Ren:2022wqb}. Its coefficients must eventually be converted to an independent physical operator or amplitude basis. Secs.~\ref{sec:matching-onshell} and~\ref{sec:rge-onshell} use this distinction to compare off-shell and on-shell calculations.

An EOM-related coefficient in a Green's basis is not an extra observable. In a scalar EFT, suppose the intermediate Lagrangian contains
\begin{equation}
  \Delta\mathcal L = \frac{C_{\rm EOM}}{\Lambda^2}\phi^3\Box\phi + \frac{C_6}{\Lambda^2}\phi^6 .
  \label{eq:green_basis_scalar_direction}
\end{equation}
The first coefficient contributes to off-shell vertices, but its four-point on-shell contact vanishes by Eq.~\eqref{eq:four_scalar_eom_ibp_example}. A local redefinition
\begin{equation}
  \phi \longrightarrow \phi+\frac{\alpha}{\Lambda^2}\phi^3 ,
  \label{eq:green_basis_scalar_redefinition}
\end{equation}
with \(\alpha\) chosen appropriately removes that direction and shifts other local couplings, including \(C_6\). The S-matrix is unchanged. The same redefinition also induces higher-dimensional terms, so basis conversion must be performed consistently with the EFT truncation.

An on-shell matching calculation can project directly onto independent contacts, avoiding this last EOM reduction. For massive states the contact basis must already incorporate the mass-dependent EOM relations.

Field-space geometry expresses the invariance under the scalar field redefinition above in coordinate-independent terms. For a two-derivative scalar EFT,
\begin{equation}
  \mathcal L = \frac12 g_{ij}(\phi) \partial_\mu\phi^i\partial^\mu\phi^j
  -U(\phi),
  \label{eq:field_space_geometry_lagrangian_review}
\end{equation}
a nonderivative field redefinition is a coordinate transformation on the scalar target space. The function \(g_{ij}\) transforms as a metric.

In Riemann normal coordinates about a stationary vacuum, scalar contact interactions can be organized by covariant derivatives of \(U\) and by the curvature of \(g_{ij}\); for example, the on-shell three-scalar building block is proportional to
\begin{equation}
  \mathcal V_{ijk}\big|_{\rm on\text{-}shell} =-U_{;(ijk)} .
  \label{eq:field_space_three_vertex_review}
\end{equation}
In the four-scalar amplitude, the Riemann tensor governs the derivative part. Noncovariant connection terms multiply the background EOM or inverse external propagators and drop out on shell. Geometry expresses this field-coordinate invariance without introducing S-matrix degrees of freedom~\cite{Alonso:2015fsp,Alonso:2016oah,Cohen:2021ucp,Cheung:2021yog}.

Functional geometry extends this field-coordinate interpretation to derivative field redefinitions on the full field-configuration space~\cite{Cohen:2022uuw,Cohen:2024bml,CohenLiZhang:2025geometry}.

So far the physical bases use four-dimensional external states. They are the target spaces for tree-level observables and the renormalized Wilson coefficients quoted at the end of a calculation. Loop matching and running require an intermediate regulated space. In dimensional regularization, with \(D=4-2\epsilon\), the four-dimensional Fierz, Schouten, and Gram identities do not close the local-counterterm space. Closure under $D$-dimensional renormalization requires evanescent directions~\cite{Dugan:1990df,Herrlich:1994kh}; see Subsec.~\ref{subsec:d-dimensional-double-cuts} and Sec.~\ref{sec:rge-onshell}.

Let $Q_i$ denote the physical operators corresponding to the on-shell basis. A regulated Lorentz structure $R_a^{(D)}$ can be decomposed according to a chosen projection prescription as
\begin{equation}
  R_a^{(D)} =P_{ai}(\epsilon)Q_i+E_a, \qquad E_a\xrightarrow{D\to4}0.
  \label{eq:regulated_physical_evanescent_split}
\end{equation}

The $E_a$ are evanescent operators. They vanish under the strict four-dimensional tree-level projection, but in general must be kept until renormalization. Their definition is not unique. For a single evanescent direction $E$ and physical direction $Q$, this freedom allows the finite redefinition
\begin{equation}
  E'=E+\epsilon rQ, \qquad \frac{z}{\epsilon}E' =\frac{z}{\epsilon}E+zrQ .
  \label{eq:evanescent_scheme_redefinition}
\end{equation}
The $\mathcal O(\epsilon)$ change leaves the four-dimensional tree projection intact, while the UV pole produces the finite physical counterterm $zrQ$. Admissible choices of $E_a$ therefore specify different renormalization schemes for the physical basis. They do not add four-dimensional interactions~\cite{Herrlich:1994kh,Aebischer:2022evanescent}.

At one loop, the conversion takes the schematic form
\begin{equation}
  C_{\rm phys}^{(1)} =C_{\rm reg}^{(1)}+C_E^{(0)}\Delta_{\rm ev} .
  \label{eq:evanescent_matching_shift}
\end{equation}
The finite conversion $\Delta_{\rm ev}$ is fixed by the UV pole from a one-loop insertion of the tree-level evanescent interaction. With several physical and evanescent directions, Eq.~\eqref{eq:evanescent_matching_shift} becomes a matrix relation~\cite{FuentesMartin:2022evanescent}. Wilson coefficients and matrix elements must use the same $D$-dimensional continuation and subtraction prescription. After renormalization we project back onto the physical on-shell basis. Subsec.~\ref{subsec:d-dimensional-double-cuts} and Sec.~\ref{sec:rge-onshell} give the dimensional-sewing and RGE implementations.

Once an independent physical basis is fixed, a UV hypothesis may restrict its coefficients to a subspace. This imposes a physical restriction, beyond the equivalent S-matrix descriptions above. Dimension-eight universal SMEFT is an example. Before applying the Standard Model EOM, universality is naturally expressed with a much smaller set of bosonic operators. Some already belong to a standard physical basis. Higher-derivative bosonic terms are instead traded by the EOM for correlated combinations that also contain fermionic operators~\cite{Corbett:2024fkk}.

Using the same convention, the gauge and Higgs equations read
\begin{align}
  D_\mu B^{\mu\nu} &= -\frac{i g'}{2} H^\dagger\!\overleftrightarrow D^{\nu}\!H
  -J_B^\nu,
  \label{eq:universal_hypercharge_eom_review}\\
  (D^2H^\dagger)_j &= \lambda v^2 H^\dagger_j -2\lambda(H^\dagger H)H^\dagger_j
  -J_{Hj}.
  \label{eq:universal_higgs_eom_review}
\end{align}
Here \(J_B^\nu\) is the hypercharge fermion current and \(J_{Hj}\) is the Yukawa source in the Higgs EOM\@. Reducing to the general physical basis can turn a higher-derivative bosonic operator into Higgs-current or fermion-current operators. For instance, \((D^2H^\dagger H)(H^\dagger H)^2\) reduces to scalar-potential terms and the Yukawa-current contact \(J_{Hj}H^j(H^\dagger H)^2\). Universality thus survives EOM reduction as relations among bosonic and fermionic Wilson coefficients.

A measurement may be sensitive to only some of these combinations. The projection onto a particular process is generally noninvertible, even when the full physical basis is known, see Sec.~\ref{sec:collider-helicity-eft}.

\section{Local EFT amplitude bases for massless particles}
\label{sec:massless_eft_bases}

For fixed massless fields and operator dimension, many spinor polynomials have the right helicity weights but represent the same contact. Harmonic analysis on the kinematic Grassmannian gives a way to choose one representative of each kinematic class ~\cite{Henning:2017fpj,Henning:2019enq}. Young diagrams specify the representations and semistandard tableaux give explicit polynomials. Only after combining them with gauge and flavor tensors do we know which linear combinations have the required particle statistics ~\cite{Li:2020gnx,Li:2022tec}.

\subsection{Kinematic quotients and harmonic representatives}
\label{subsec:massless-harmonic-quotient}

Start with labeled legs, before imposing identical-particle statistics. For $n$ massless legs, the angle brackets are the two-by-two minors of the spinor matrix $\lambda_{\alpha i}$. Where the matrix has rank two, its rows span a plane in $\mathbb C^n$ and the minors give its homogeneous Pl\"ucker coordinates on $G_2(\mathbb C^n)$. The minors are not independent: the Pl\"ucker relations are precisely the angle-bracket Schouten identities. The square brackets obey their own Schouten identities. A separate relation couples the two chiralities: integration by parts sets a total derivative to zero, and its amplitude carries the total momentum
\begin{equation}
  \sum_{i=1}^{n} \ket{i}_{\alpha}\antiket{i}_{\dot\alpha}=0 .
\end{equation}
The free equations of motion are already implemented by the on-shell wavefunctions. It remains to identify Lorentz-invariant polynomials that differ by Schouten identities or by terms proportional to total momentum. At operator dimension $d$ and fixed helicities $\{h_i\}$, this identification is the graded quotient
\begin{equation}
  \left\{\text{local massless amplitudes}\right\}_{d,\{h_i\}} = \frac{
  \mathbb C[\lambda_i,\widetilde\lambda_i]_{d-n,\{h_i\}} }{ \left(\text{Schouten identities},\ \sum_i p_i=0\right)
  } .
\end{equation}
The numerator is shorthand for Lorentz-invariant contractions of mass dimension $d-n$, with weight $t_i^{-2h_i}$ on leg $i$ under the little-group rescaling $\lambda_i\to t_i\lambda_i$, $\widetilde\lambda_i\to t_i^{-1}\widetilde\lambda_i$. Schouten identities are relations among formal brackets; if the spinor components are used directly, those identities already hold. Taking the quotient does not set each leg momentum to zero. It removes terms proportional to their sum, with the appropriate Lorentz contractions.

The quotient tells us when two polynomials are equivalent but does not yet pick a representative. The harmonic construction selects polynomials orthogonal to total-momentum descendants, namely polynomials with a factor of $P_{\alpha\dot\alpha}=\sum_i(p_i)_{\alpha\dot\alpha}$. With the inner product of this construction, multiplication by $P_{\alpha\dot\alpha}$ has the adjoint
\begin{equation}
  K_{\alpha\dot\alpha} = -\sum_{i=1}^{n} \frac{\partial}{\partial\lambda_i^\alpha}
  \frac{\partial}{\partial\widetilde\lambda_i^{\dot\alpha}} .
\end{equation}
Thus the harmonic representative satisfies $K_{\alpha\dot\alpha}f=0$. For example, $[12][34]$ is annihilated by $K$ because it contains no angle spinors. In four dimensions $K$ is the special conformal generator. Under conformal--helicity duality, the Lorentz-scalar primaries relevant here correspond to harmonics on the kinematic Grassmannian~\cite{Henning:2019mcv}. It is the operator that is a Lorentz scalar. Its constituent fields can carry spin, as the example $[12][34]$ illustrates. The interacting EFT need not be conformal.

Four-scalar contacts show how the kinematic relations and Bose symmetry act at different steps. One relation among the spinor coordinates is
\begin{equation}
  \vev{12}\vev{34} - \vev{13}\vev{24} + \vev{14}\vev{23} =0 ,
  \label{eq:four_point_plucker_relation}
\end{equation}
This Schouten identity holds even before imposing momentum conservation. The separate relation among the four-point Mandelstam variables is
\begin{equation}
  s+t+u=0 .
  \label{eq:four_point_mandelstam_ibp_quotient}
\end{equation}
It follows from $s+t+u=2p_1\cdot(p_2+p_3+p_4)$ and $p_1^2=0$. A general two-derivative contact before the identical-particle projection can be written as
\begin{equation}
  \mathcal A_{\phi^4D^2} = c_s s+c_t t+c_u u .
  \label{eq:scalar_d2_contact_before_quotient}
\end{equation}
For four identical scalars, leg exchanges permute $s,t,u$. Averaging the linear polynomial over those exchanges makes it proportional to $s+t+u$, so no two-derivative contact survives. At four derivatives there is instead a nonzero symmetric representative,
\begin{equation}
  \mathcal A_{\phi^4D^4} = c\left(s^2+t^2+u^2\right).
  \label{eq:scalar_d4_harmonic_contact}
\end{equation}

To count such contacts at every order, let $N_r$ be the number of independent Bose-symmetric classes of Mandelstam degree $r$. The Hilbert series $H(q)=\sum_{r\geq0}N_rq^r$ counts them, with each power of $q$ representing two derivatives~\cite{Henning:2015alf,Henning:2017fpj}. In the four-scalar case the symmetric polynomials are generated by the elementary symmetric combinations of $s,t,u$. The degree-one combination vanishes, so the independent generators can be taken as $s^2+t^2+u^2=-2(st+tu+us)$ and $stu$. Their degrees give
\begin{equation}
  H_{\phi^4}(q) = \frac{1}{(1-q^2)(1-q^3)} = 1+q^2+q^3+q^4+q^5+2q^6+\cdots ,
  \label{eq:four_scalar_hilbert_series}
\end{equation}

The constant term counts the zero-derivative contact, the coefficient of $q$ vanishes, and the coefficient of $q^2$ reproduces the four-derivative example. The two terms at $q^6$ come from cubing the degree-two generator and squaring the degree-three generator. These algebraically independent generators are called \emph{primary invariants}. In more general invariant rings, polynomials in the primaries need to be multiplied by a finite list of \emph{secondary invariants} to span the full space. Here \emph{primary} refers to a generator of an invariant ring, not to a conformal primary.

For five identical scalars in four dimensions, the parity-even Mandelstam sector has the Hilbert series~\cite{Henning:2017fpj}
\begin{equation}
  H_{\phi^5}^{\mathrm{even}}(q) = \frac{1+q^6+q^7+q^8+q^9+q^{15}} {(1-q^2)(1-q^3)(1-q^4)(1-q^5)(1-q^6)} .
  \label{eq:five_scalar_hilbert_series}
\end{equation}
The denominator gives primary degrees $2,3,4,5,6$. For example, there are four monomials in these primaries at degree six, from the partitions $6$, $4+2$, $3+3$, and $2+2+2$. The numerator adds one more independent contact there. It also supplies the identity and secondary module elements of degrees $7,8,9,15$. This count excludes parity-odd Levi--Civita contractions. The Hilbert series tells us at which degrees to look for new structures; to write their spinor polynomials explicitly, we turn to tableaux.

\subsection{Young tableaux and physical projection}

The harmonic construction can be used without solving $K_{\alpha\dot\alpha}f=0$ separately for every candidate polynomial. An auxiliary $U(n)$ acts on leg labels and organizes the spinor contractions into representations. A Young \emph{diagram} is the shape specifying one such representation. Filling the boxes with leg labels gives a Young \emph{tableau}; the associated tensor has the row symmetries and column antisymmetries of the diagram. The independent fillings are semistandard Young tableaux (SSYTs): entries weakly increase along rows and strictly increase down columns. This is a rule for choosing kinematic representatives, not a particle-statistics condition.

Angle and square brackets carry conjugate leg-index representations. To write both using columns of the same index orientation, dualize the antisymmetric pair of angle-bracket indices with the auxiliary $SU(n)$ Levi--Civita tensor. This does not change the spinor chirality. We follow Refs.~\cite{Dong:2021vxo,Dong:2022mcv,Dong:2022genericMassSpin,Dong:2024darkphoton}: a white two-box column represents a square bracket, whereas a blue column of height \(n-2\) represents a dualized angle bracket. With $\epsilon^{12\cdots n}=+1$ and an unrestricted sum over the antisymmetric pair \(i,j\), define \(\mathcal E^{k_1\cdots k_{n-2}ij}\equiv \epsilon^{k_1\cdots k_{n-2}ij}/2\); the factor \(1/2\) avoids counting \((i,j)\) and \((j,i)\) twice. At four points both kinds of column have height two, so the color distinguishes their meaning:

\begin{equation}
  \begingroup
    \ytableausetup{boxsize=13pt}
    \Yvcentermath1
    \begin{array}{ccl}
      \vcenter{\hbox{$\begin{ytableau}
        i \\
        j
      \end{ytableau}$}}
      &\longleftrightarrow&
      [ij],
      \\[14pt]
      \vcenter{\hbox{$\begin{ytableau}
        *(blueoutline)k \\
        *(blueoutline)l
      \end{ytableau}$}}
      &\longleftrightarrow&
      \mathcal E^{klij}\vev{ij}.
    \end{array}
  \endgroup
  \label{eq:young_bracket_dictionary}
\end{equation}
For example, a white column labeled $1,4$ reads $[14]$, whereas a blue column with the same labels reads $\langle23\rangle$. The labels in the blue column are the complement of the angle-bracket pair; the color encodes no gauge or flavor index. One may instead dualize the square brackets~\cite{Henning:2019enq}; the two dictionaries should not be mixed in the same tableau.

If there are $a$ angle brackets and $b$ square brackets, then $a+b=d-n$ by dimension and $b-a=\sum_i h_i$ by the total little-group weight. These numbers fix the blue and white column counts in the primary diagram. The helicity of each leg further restricts its label multiplicity: dualizing the $a$ angle brackets makes label $i$ appear $a+2h_i$ times in the filled diagram. For a purely square-bracket contact, the dictionary requires only white columns, for example
\begin{equation}
  \begingroup
    \ytableausetup{boxsize=13pt}
    \Yvcentermath1
    \vcenter{\hbox{$\begin{ytableau}
      i & k \\
      j & l
    \end{ytableau}$}}
    \quad\longleftrightarrow\quad
    [ij][kl].
  \endgroup
  \label{eq:young_pure_square_dictionary}
\end{equation}
Each white column is read from top to bottom as a square bracket. The row ordering then determines whether the resulting filling is already semistandard or needs to be rewritten. Adding derivatives can enlarge the diagram and create additional fillings; one cannot in general enumerate the higher-dimensional basis just by dressing old contacts with Mandelstam variables.

Rewriting a non-semistandard filling in the basis is called straightening. For a mixed blue--white example, the relevant identity is momentum conservation. Below $\simeq$ identifies representatives of the same quotient class. Reading the first column as $\langle23\rangle$ and the white columns as $[14]$ and $[34]$ gives the semistandard filling
\begin{equation}
  \begingroup
    \ytableausetup{boxsize=13pt}
    \Yvcentermath1
    [14]\vev{23}[34]
    =
    \mathcal E^{14ij}\vev{ij}\,[14][34]
    \simeq
    \vcenter{\hbox{$\begin{ytableau}
      *(blueoutline)1 & *(blacknoleft)1 & 3 \\
      *(blueoutline)4 & *(blacknoleft)4 & 4
    \end{ytableau}$}}
  \endgroup
  \label{eq:mixed_blue_white_young_example}
\end{equation}
The alternative product $[14]^2\langle12\rangle$ has a blue column labeled $3,4$. Its top row starts with $3,1$, so this filling is not semistandard. It reduces to the previous one in the quotient:
\begin{equation}
  \begingroup
    \ytableausetup{boxsize=13pt}
    \Yvcentermath1
    [14]^2\vev{12}
    \simeq
    \vcenter{\hbox{$\begin{ytableau}
      *(blueoutline)3 & *(blacknoleft)1 & 1 \\
      *(blueoutline)4 & *(blacknoleft)4 & 4
    \end{ytableau}$}}
    =
    \vcenter{\hbox{$\begin{ytableau}
      *(blueoutline)1 & *(blacknoleft)1 & 3 \\
      *(blueoutline)4 & *(blacknoleft)4 & 4
    \end{ytableau}$}}.
  \endgroup
  \label{eq:mixed_young_fock_reduction}
\end{equation}
The same step in spinor notation replaces $p_1$ by $-p_2-p_3-p_4$ inside the spinor sandwich:
\begin{equation}
  [14]^2\vev{12} = -[14]\langle2|p_1|4] = [14]\langle2|(p_2+p_3+p_4)|4] = [14]\vev{23}[34].
  \label{eq:mixed_young_momentum_conservation}
\end{equation}
The $p_2$ and $p_4$ terms vanish because they contain $\langle22\rangle$ and $[44]$, respectively. Thus the diagrammatic reduction implements the same IBP relation, not a new constraint.

For comparison, straightening within a single column type can implement Schouten without invoking momentum conservation. For four right-handed Weyl fermions, there are three ways to pair the four square spinors:
\begin{equation}
  \begingroup
    \ytableausetup{boxsize=13pt}
    \Yvcentermath1
    \begin{array}{rclcl}
      v_1 &\longleftrightarrow& \vcenter{\hbox{$\begin{ytableau}1&3\\2&4\end{ytableau}$}}
      &\longleftrightarrow& [12][34],\\[14pt]
      v_2 &\longleftrightarrow& \vcenter{\hbox{$\begin{ytableau}1&2\\3&4\end{ytableau}$}}
      &\longleftrightarrow& [13][24],\\[14pt]
      v_3 &\longleftrightarrow& \vcenter{\hbox{$\begin{ytableau}1&2\\4&3\end{ytableau}$}}
      &\longleftrightarrow& [14][23].
    \end{array}
  \endgroup
  \label{eq:four_fermion_young_dictionary}
\end{equation}
The first two fillings are semistandard in the ordering \(1<2<3<4\). The third is not, and straightening its lower row gives precisely the Schouten relation
\begin{equation}
  \begingroup
    \ytableausetup{boxsize=13pt}
    \Yvcentermath1
    \vcenter{\hbox{$\begin{ytableau}1&3\\2&4\end{ytableau}$}}
    -\vcenter{\hbox{$\begin{ytableau}1&2\\3&4\end{ytableau}$}}
    +\vcenter{\hbox{$\begin{ytableau}1&2\\4&3\end{ytableau}$}}=0
    \qquad\Longleftrightarrow\qquad
    v_1-v_2+v_3=0 .
  \endgroup
  \label{eq:young_reduction_four_right}
\end{equation}
The resulting Lorentz space $\mathcal V_L$ has basis $v_1,v_2$. It is not yet the physical space. To see the effect of statistics, take legs $1,2$ to be identical fermions of one species and $3,4$ identical fermions of another. First track just the kinematic part: each exchange swaps the indicated labels in every bracket, so $(12)v_2=[23][14]=v_3=-v_1+v_2$. The full action on this two-element basis is
\begin{equation}
  \begin{array}{c|cc}
    & v_1 & v_2\\
    \hline
    (12) & -v_1 & -v_1+v_2\\
    (34) & -v_1 & -v_1+v_2
  \end{array}
  \label{eq:four_fermion_permutation_action}
\end{equation}
Now suppose the internal tensor is symmetric under each exchange. The Lorentz polynomial $V=a v_1+b v_2$ must then provide the Fermi minus sign. Its $v_2$ coefficient is unchanged by either exchange, so antisymmetry requires $b=0$. The surviving Lorentz factor is
\begin{equation}
  V_{\rm allowed} = [12][34].
  \label{eq:four_fermion_projected_result}
\end{equation}
For a general internal tensor, the symmetry must be tested on $\mathcal V_L\otimes\mathcal V_{\rm gauge}\otimes\mathcal V_{\rm flavor}$, where the last two factors supply the invariant gauge and flavor contractions. Let $S_k$ be the permutation group of $k$ repeated legs of the same field type. For $\pi\in S_k$, the operator $\Pi_\pi$ applies that same permutation to the labels of all three factors:
\[
  \Pi_\pi = \Pi_\pi^L\otimes\Pi_\pi^{\rm gauge} \otimes\Pi_\pi^{\rm flavor}.
\]
Averaging over these simultaneous relabelings, with the permutation sign for fermions, projects onto the required exchange symmetry:

\begin{equation}
  \mathcal P_{\mathrm{B/F}}
  =
  \frac{1}{k!}
  \sum_{\pi\in S_k}
  \eta_\pi\,\Pi_\pi,
  \qquad
  \eta_\pi=
  \begin{cases}
    1,&\text{bosons},\\
    \operatorname{sgn}(\pi),&\text{fermions}.
  \end{cases}
  \label{eq:diagonal_bose_fermi_projector}
\end{equation}

For two repeated legs, the average is $\mathcal P_B=(1+\Pi_{12})/2$ or $\mathcal P_F=(1-\Pi_{12})/2$. In the fermion example, replacing the symmetric internal factor by an antisymmetric one would remove $[12][34]$ from that exchange sector: the two minus signs give a symmetric product. Conversely, a symmetric kinematic factor can then survive. For several repeated flavors, Young symmetrizers organize the possible exchange types of the separate tensors~\cite{Henning:2019enq,Li:2022tec}; the sign of the full product still determines which combinations are physical.

A soft limit can also relate different tableau amplitudes. In chiral perturbation theory (ChPT) with massless quarks, a soft block vanishes when any one Goldstone momentum goes to zero~\cite{Low:2019ynd,Dai:2020cpk}. Individual tableau amplitudes need not obey this Adler zero, so we impose it on their linear combination. For the six-pion example we follow the four-dimensional construction of Ref.~\cite{Low:2022qny}. Related constructions apply to the Goldstone sector of HEFT~\cite{Sun:2022ssa,Sun:2022snw}. Subsection~\ref{subsec:adler-zero} explains the role of the soft condition in recursion.

Start with six labeled scalars. The $y$-basis consists of the semistandard tableau representatives of their local kinematics, before flavor and statistics are included. At two derivatives there are nine independent Mandelstam variables. To read $s_{24}$ in the same column convention as above, put $2,4$ in the white column and the four complementary labels in the blue column. This exchanges the angle and square roles of the dualized and ordinary columns relative to the source convention:

\begin{equation}
  \begingroup
    \ytableausetup{boxsize=13pt}
    \Yvcentermath1
    \vcenter{\hbox{$\begin{ytableau}
      *(blueoutline)1 & *(blacknoleft)2 \\
      *(blueoutline)3 & *(blacknoleft)4 \\
      *(blueoutline)5 \\
      *(blueoutline)6
    \end{ytableau}$}}
    \quad\longleftrightarrow\quad
    -\vev{24}[24]=s_{24}.
  \endgroup
  \label{eq:chpt_tableau_s24}
\end{equation}

The blue column contributes $-\langle24\rangle$, since $\epsilon^{135624}=-1$, and the white column contributes $[24]$. The four blue boxes encode one bracket, not four additional spinors. At higher derivative order, a product of Mandelstam variables can be a valid contact without its filling being semistandard. For example, the following arrow rewrites the contact in $y$-basis coordinates:

\begin{equation}
  s_{26}s_{45} \;\longrightarrow\; s_{24}s_{56}+s_{25}s_{46} - \left( \vev{24}[46]\vev{65}[52]
  +\text{c.c.} \right).
  \label{eq:chpt_tableau_reduction}
\end{equation}

Here c.c. denotes the complex-conjugate spinor chain. The right-hand side is a change of representatives, not a condition that the original monomial vanish. At six derivatives the labeled space contains 205 structures. To see how a soft limit acts on an individual representative, consider the element numbered 95 in the enumeration of Ref.~\cite{Low:2022qny}:

\begin{equation}
  \mathcal M^{\rm y}_{95} \sim [56]^2[23]\vev{25}\vev{36}\vev{56}.
  \label{eq:chpt_phi6d6_representative}
\end{equation}

The symbol $\sim$ leaves an overall normalization unspecified. This polynomial vanishes when $p_3$ is soft because it contains $[23]\langle36\rangle$. It contains no spinors of leg 1, so this argument does not make it vanish when leg 1 is soft. For a general six-point basis element $i$, any surviving $p_3\to0$ polynomial must be reduced in the five-point kinematics of legs $1,2,4,5,6$. Expanding in that 40-element basis defines the matrix $\mathsf S_3$:
\begin{equation}
  \mathcal M_i^{\rm y} \xrightarrow{p_3\to0} \sum_{j=1}^{40}(\mathsf S_3)_{ij}\, \mathcal M_j^{\rm y(5)} .
  \label{eq:chpt_single_soft_map}
\end{equation}
The 149 nonzero rows are not 149 independent constraints: their images can cancel in a linear combination. If $c_i$ multiplies the six-point representative $i$, the coefficients of its soft limit are the entries of $\mathsf S_3^Tc$. Requiring them to vanish for every leg gives $\mathsf S^Tc=0$, with $\mathsf S=(\mathsf S_1\ \cdots\ \mathsf S_6)$ of size $205\times240$. The common kernel has dimension 25. An example in it is $s_{12}s_{34}s_{56}$, which vanishes when any one of the six momenta is soft because each label occurs in a Mandelstam factor.

Table~\ref{tab:massless_soft_basis_counts} distinguishes the 149 nonzero one-leg evaluations from the 25 independent combinations that vanish in \emph{all} six limits. The latter count concerns kinematics only. Combining these soft blocks with the chiral flavor traces and imposing the simultaneous permutation symmetry gives the physical ChPT basis~\cite{Low:2022qny}.

\begin{table}[htbp]
  \centering
  \caption{Counts in the $\phi^6D^6$ soft-limit construction, before the final chiral flavor-trace projection~\cite{Low:2022qny}.}
  \label{tab:massless_soft_basis_counts}
  \begin{tabular}{lr}
    \hline
    Construction & Count \\
    \hline
    Complete six-point $y$-basis & 205 \\
    Nonzero rows after taking one leg soft & 149 \\
    Independent five-point basis elements & 40 \\
    Common kernel of all six single-soft maps & 25 \\
    \hline
  \end{tabular}
\end{table}

\subsection{Constructing massless EFT bases}
\label{subsec:massless-eft-basis-construction}

We can now assemble a basis at fixed field content and operator dimension. Generate the kinematic representatives, tensor them with the allowed gauge singlets and flavor structures, and apply the projector in Eq.~\eqref{eq:diagonal_bose_fermi_projector} to each set of repeated fields. The independent projected combinations span the physical contact space:

\begin{equation}
  \mathcal V_{\rm EFT} = \operatorname{Im}\mathcal P_{\mathrm{B/F}} \left( \mathcal V_L \otimes
  \mathcal V_{\rm gauge} \otimes \mathcal V_{\rm flavor} \right) \equiv \left[
  \mathcal V_L\otimes\mathcal V_{\rm gauge} \otimes\mathcal V_{\rm flavor} \right]_{\rm statistics}.
  \label{eq:massless_eft_projected_space}
\end{equation}

Here the subscript $\mathrm{statistics}$ denotes the image of the projector, not a further tensor factor. Different inputs can give the same projected contact, so one retains a linearly independent set of outputs. Once their normalization is fixed, their coefficients can be translated into a Lagrangian convention.

The color-singlet $H^\dagger HGG$ example from Sec.~\ref{sec:amplitude_operator_bases} shows why the construction must be repeated at higher dimension. We first find the lowest dimension allowed by the helicities and then dress the resulting structures with momentum invariants~\cite{Durieux:2019siw}. Put the Higgs legs on $1,2$ and the gluons on $3,4$. Consider the monomial
\begin{equation}
  [34]^m\langle3|p_1|4]^n .
\end{equation}
Here $m,n$ are nonnegative exponents. The square bracket has weight $t_3^{-1}t_4^{-1}$, whereas the sandwich has weight $t_3t_4^{-1}$ and is neutral on leg 1 because $p_1$ is invariant. Matching the gluon weights $t_i^{-2h_i}$ gives
\begin{equation}
  -2h_3=n-m, \qquad -2h_4=-n-m,
  \label{eq:hhgg_little_group_weights}
\end{equation}
The monomial has mass dimension $m+2n$, so a four-point contact of this form comes from dimension $d=4+m+2n$. The $(+,+)$ solution is $(m,n)=(2,0)$ and the $(-,-)$ contact uses the conjugate polynomial. Multiplying by the singlets gives the two dimension-six contacts, where $i,j$ label Higgs $SU(2)_L$ indices and $A,B$ label adjoint $SU(3)_c$ indices:
\begin{equation}
  \delta^i{}_j\delta^{AB}[34]^2, \qquad \delta^i{}_j\delta^{AB}\vev{34}^{\,2}.
\end{equation}
Each equal-helicity channel has one dimension-six seed. Multiplying by a Mandelstam polynomial adds derivatives without changing the helicities. For the $(+,+)$ channel the resulting contacts have the form
\begin{equation}
  \delta^i{}_j\delta^{AB}[34]^2 P_+(s,t,u), \qquad P_+(s,t,u)=P_+(s,u,t),
\end{equation}

The gluon exchange $3\leftrightarrow4$ leaves the seed and its color tensor unchanged and interchanges $t$ and $u$, giving the symmetry condition on $P_+$. At dimension eight the polynomial is linear; $t+u=-s$ leaves just $s[34]^2$ up to normalization and the internal tensor. The same argument holds for the conjugate channel. But Eq.~\eqref{eq:hhgg_little_group_weights} also admits the mixed-helicity solution $(-,+)$, with $(m,n)=(0,2)$. Its polynomial has dimension four, so a distinct contact appears at dimension eight:

\begin{equation}
  \delta^i{}_j\delta^{AB} \langle3|p_1|4]^2 ,
\end{equation}
Gluon exchange relates it to the $(+,-)$ channel. No dressing of an equal-helicity seed can generate it, because Mandelstam factors carry zero little-group weight on every leg. Thus the dimension-eight basis contains both dressed lower-order seeds and a new helicity tensor.

Returning to the dimension-six pair, let $C_{++}$ and $C_{--}$ multiply the square- and angle-bracket contacts, respectively, with the internal singlets understood. CP exchanges the helicity structures. In the chosen field-strength normalization, the sum and difference give the CP-even and CP-odd coordinates:

\begin{equation}
  C_{HG} = \frac{C_{++}+C_{--}}{2}, \qquad C_{H\widetilde G} = \frac{C_{++}-C_{--}}{2i}.
  \label{eq:hhgg_algorithm_cp_projection}
\end{equation}

This rotation changes the coordinates of the dimension-six interaction, not the number of contacts. Identifying the coordinates with coefficients of a particular Lagrangian still requires its field-strength normalization, gauge completion, and Hermitian-conjugation convention.

For the full SMEFT the same construction is carried out for every field content, using the singlets of $SU(3)_c\times SU(2)_L\times U(1)_Y$ and the appropriate flavor tensors. Hilbert-series counts check how many independent contacts the construction should produce~\cite{Henning:2015alf,Henning:2017fpj}. At dimension five the Weinberg contact in Sec.~\ref{sec:amplitude_operator_bases} illustrates the dictionary; at dimension six the complete representatives can be mapped to the Warsaw basis~\cite{Grzadkowski:2010es}. At dimension eight one must also allow new Lorentz and internal contractions, as in the example above for the Lorentz factor~\cite{Li:2020gnx,Murphy:2020rsh}.

The massless kinematic quotient also applies outside SMEFT. What changes is the field content and the constraints on the contacts: the ChPT example combined flavor tensors with the Adler zero, while axion-like and massless gravitational EFTs require the structures appropriate to their own fields~\cite{Low:2022qny,Song:2023lxf,Li:2023dhk}.

Once the field content and symmetry conditions are fixed, tableau, monomial, permutation-adapted, and Casimir-adapted bases give different coordinates on the same contact space. Comparing coefficients requires an explicit linear conversion~\cite{Li:2020zfq,Li:2022tec}; determining their values requires matching or other dynamical input. For massive particles the kinematic step itself changes: the polynomials carry $SU(2)$ little-group indices and obey mass-dependent relations. Sec.~\ref{sec:massive_eft_bases} develops that construction.

\section{Local EFT amplitude bases for massive particles}
\label{sec:massive_eft_bases}

For a massive particle of spin $s$, the $2s+1$ spin components transform together under the little group $SU(2)$. At each order in derivatives we must construct a tensor with this transformation law. The separation of kinematic and internal tensors in Sec.~\ref{sec:amplitude_operator_bases} still applies.

Durieux, Kitahara, Machado, Shadmi and Weiss constructed four-point contacts for massive scalars, spin-$1/2$ fermions and vectors. They first reduced the spinor structures, then dressed them with Lorentz invariants and removed the resulting dependencies~\cite{Durieux:2020gip}. De Angelis used graphs to encode spinor contractions in a four-dimensional algorithm for arbitrary masses, spins and multiplicities~\cite{DeAngelis:2022amplitudebases}. Here we extend the Young-tableau construction of Sec.~\ref{sec:massless_eft_bases} to massive contacts ~\cite{Dong:2021vxo,Dong:2022genericMassSpin} and track the lowest operator dimension at which each structure appears ~\cite{Dong:2022genericMassSpin,Dong:2022mcv,Dong:2024darkphoton}. For a heavy pair near rest we must also determine the leading power of recoil momentum. For electroweak processes we ask which contacts can descend from gauge-invariant amplitudes before symmetry breaking ~\cite{Aoude:2019tzn,Durieux:2019eor,Balkin:2021dko,Liu:2023jbq,Goldberg:2024vvp}.

\subsection{Massive little-group tensors and local bases}
\label{subsec:massive-local-bases}

A basis of massive contacts must specify both which structures are independent and the lowest dimension at which each occurs. The second question matters because the massive equations of motion can trade a momentum insertion for a mass times a spinor of the opposite chirality. To see where this trade enters, consider a leg of mass $m_i$ and spin $s_i$. Its spin states form a symmetric rank-$2s_i$ tensor of $SU(2)_i$. We use the spinors of Eqs.~\eqref{eq:massive_spinor_variables_foundations} and~\eqref{eq:massive_dirac_foundations}: $I=1,2$ labels the massive little group, whereas dotted and undotted indices label Lorentz spinors. Let $l_i$ count the left-handed spinors used to represent this tensor:

\begin{equation}
  \varepsilon_i^{(l_i)} = \lambda_i^{\{I_1}\cdots\lambda_i^{I_{l_i}} \widetilde\lambda_i^{I_{l_i+1}}\cdots
  \widetilde\lambda_i^{I_{2s_i}\}}, \qquad l_i=0,\ldots,2s_i.
  \label{eq:massive_epsilon_li}
\end{equation}
We suppress Lorentz spinor indices; braces symmetrize the open little-group indices. For every allowed integer $l_i$, the tensor $\varepsilon_i^{(l_i)}$ has $2s_i$ totally symmetric open $SU(2)_i$ indices and contains all $2s_i+1$ physical spin states. Thus $l_i$ labels Lorentz chirality, not magnetic spin projection. The different representatives keep track of the momentum and mass factors relating them through the EOM. For a massive vector they are
\begin{equation}
  \varepsilon_i^{(0)}=\widetilde\lambda_i\widetilde\lambda_i, \qquad
  \varepsilon_i^{(1)}=\lambda_i\widetilde\lambda_i, \qquad \varepsilon_i^{(2)}=\lambda_i\lambda_i.
  \label{eq:massive_vector_components}
\end{equation}
The spinors carry the non-Abelian little-group transformation directly, so no gauge-redundant polarization vector is needed.

\begin{figure}[htbp]
  \centering
  \includegraphics[width=10cm]{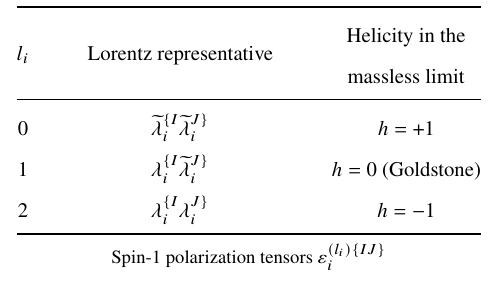}
  \caption{Massive-vector chirality representatives and their massless-limit helicities. Before the limit, each polarization tensor retains two symmetric open $SU(2)$ little-group indices and all three massive spin states. At leading order in $m_i/E$, only the indicated helicity component survives in each spinor tensor. The Goldstone label assumes that the vector mass arises from spontaneous gauge-symmetry breaking.}
  \label{fig:massive_vector_helicity_sectors}
\end{figure}

Figure~\ref{fig:massive_vector_helicity_sectors} shows how these three representatives resolve different helicities at high energy. Before the limit, each still describes a full spin-one tensor.

In the massless limit $m_i/E\to0$, the leading component of $\varepsilon_i^{(l_i)}$ is proportional to $\lambda_i^{l_i}\widetilde\lambda_i^{2s_i-l_i}$ and has helicity
\begin{equation}
  h_i=s_i-l_i .
  \label{eq:massive_li_helicity}
\end{equation}
The amplitude limit includes the kinematic polynomial and its mass factors as well as the polarization tensor. At fixed external helicities, a spin-$s_i$ leg reduces in its $h_i=\pm s_i$ components to the corresponding massless-helicity amplitudes, provided the massless limit is smooth. A strictly massless vector has only two transverse helicities. For a vector whose mass comes from broken gauge symmetry, the physical longitudinal amplitude obeys the equivalence theorem,
\begin{equation}
  \mathcal A(V_L^a,\ldots) =\mathcal A(\pi^a,\ldots)+\mathcal O(m_V/E).
  \label{eq:massive_equivalence_theorem}
\end{equation}
Here $E\gg m_V$, and $\pi^a$ is the Goldstone boson of the broken generator $a$. The relation is understood up to the usual wave-function and phase conventions. We discuss this limit further in Sec.~\ref{subsec:onshell-higgsing}. Goldstone soft conditions restrict the dynamics of an already complete massive basis; they are model dependent and are not kinematic identities in the basis construction~\cite{Dittmaier:1998nn,Badger:2005zh,Arkani-Hamed:2017jhn,Dong:2021vxo,DeAngelis:2022amplitudebases}.

The massive Dirac equations in Eq.~\eqref{eq:massive_dirac_foundations} convert a left-handed polarization spinor into a momentum acting on a right-handed one, or conversely, with a factor of $m_i$. Every component in Eq.~\eqref{eq:massive_epsilon_li} can therefore be written with $2s_i$ right-handed polarization spinors. No physical polarization is lost: powers of momentum and mass move between the polarization tensor and the kinematic polynomial. This gives a common starting point for the complete $B\!\cdot\!H$ construction~\cite{Dong:2021vxo,Dong:2022mcv,Dong:2022genericMassSpin}.

In this notation, $B$ contains the right-handed polarization spinors and all open massive little-group indices. For one spin-$s$ leg, its elementary tensor is

\begin{equation}
  B^{I_1\ldots I_{2s}}_{\dot\alpha_1\ldots\dot\alpha_{2s}} = \widetilde\lambda^{\{I_1}_{\dot\alpha_1}\cdots
  \widetilde\lambda^{I_{2s}\}}_{\dot\alpha_{2s}}.
  \label{eq:massive_b_tensor}
\end{equation}
The factor $H$ contains massive momenta, massless-leg spinors, and the dotted Lorentz indices contracted with those of $B$. It is neutral under every massive little group. The local amplitude then has the expansion
\begin{equation}
  \mathcal A_{\rm local}^{\{I\}} = \sum_a B_a^{\{I\}}{}_{\dot\alpha_1\ldots\dot\alpha_r}
  H_a^{\dot\alpha_1\ldots\dot\alpha_r} (p_i,\lambda_j,\widetilde\lambda_j),
  \label{eq:massive_bh_basis}
\end{equation}

where $i$ and $j$ label massive and massless legs, respectively, and $a$ labels the allowed Lorentz-tensor contractions.

The contraction pairs the dotted Lorentz indices of $B$ and $H$ to form a Lorentz scalar. It leaves the $SU(2)_i$ indices open, so the result still transforms as a spin-$s_i$ state on each massive leg. Decomposing the polarization-spinor product into irreducible right-handed Lorentz tensors enumerates the allowed $B$ factors.

For a given $B$, the matching $H$ is constructed from the massless-limit $U(N)$ SSYTs of Sec.~\ref{sec:massless_eft_bases}. Momentum conservation implements the IBP quotient; on-shell conditions and Schouten identities are already built into these independent representatives. Restoring massive momenta by a fixed prescription gives a complete and independent $B\!\cdot\!H$ basis. Minimal operator dimension still requires a comparison between polarization representatives.

The all-right-handed choice in $B$ can hide factors of $m_i$ in momenta and same-leg contractions, making the operator dimension appear higher than necessary. In our normalization,
\begin{equation}
  \langle i^I i^J\rangle\propto m_i\epsilon^{IJ}, \qquad [i^I i^J]\propto m_i\epsilon^{IJ},
  \label{eq:massive_same_leg_mass}
\end{equation}

while a momentum acting on a polarization spinor gives, for example,

\begin{equation}
  \lambda_k^\alpha p_{i,\alpha\dot\alpha} \widetilde\lambda_i^{I\dot\alpha} = m_i\langle k\,i^I\rangle .
  \label{eq:massive_eom_hidden_mass_reduction}
\end{equation}
A same-leg bracket supplies a mass insertion, and the EOM can reduce a momentum acting on a polarization spinor to such an insertion. Counting the momentum in Eq.~\eqref{eq:massive_eom_hidden_mass_reduction} as a derivative before reducing it would overestimate the required operator dimension. The $B\!\cdot\!H$ basis is still complete and independent; a different polarization representative displays the same contact at lower dimension. After electroweak symmetry breaking, this also distinguishes mass insertions from derivatives in EFT power counting.

To display the lower-dimensional representatives, we allow both spinor chiralities from the outset. For a fixed choice $\{l_i\}$ in Eq.~\eqref{eq:massive_epsilon_li}, $C_{\{l_i\}}$ collects the right-handed polarization spinors. The remaining spinors and momenta form $F_{\{l_i\}}$:
\begin{equation}
  \begin{aligned}
    C_{\{l_i\}}&\equiv
    \prod_{i\in\mathrm{massive}}
    \bigl(\widetilde\lambda_i^{I}\bigr)^{2s_i-l_i},
    \\
    \mathcal A_{\{l_i\}}&=
    C_{\{l_i\}}\!\cdot
    F_{\{l_i\}}
    \!\left(\prod_{i\in\mathrm{massive}}
    \bigl(\lambda_i^{I}\bigr)^{l_i};
    p_i,\lambda_j,\widetilde\lambda_j\right).
  \end{aligned}
  \label{eq:massive_capital_cf_factors}
\end{equation}
Powers of polarization spinors mean symmetrized products in their open little-group indices. The factor $C_{\{l_i\}}$ contains $2s_i-l_i$ right-handed spinors from each massive leg, while $F_{\{l_i\}}$ contains its $l_i$ left-handed spinors, all momenta, and all massless-leg spinors. A spin-$s_i$ leg gives $2s_i+1$ sectors, and $\{l_i\}$ labels their Cartesian product for several massive legs.

Different choices of $\{l_i\}$ can describe the same contact. A massive EOM can trade a momentum contracted with a polarization spinor in one sector for $m_i$ times a spinor of the opposite chirality in another. We first reduce the kinematics within each sector, then compare the sectors in a common auxiliary basis before restoring the massive spin indices:
\[
  \begin{aligned}
    \bigl\{B\!\cdot\!H\bigr\}
    &=\bigl\{C\!\cdot\!F\bigr\}_{\{l_i=0\}}
    \subset
    \bigcup_{\{l_i\}}\bigl\{C\!\cdot\!F\bigr\}_{\{l_i\}}
    \\
    &\xrightarrow{\;F\to f\;}
    \bigcup_{\{l_i\}}\bigl\{C\!\cdot f\bigr\}_{\{l_i\}}
    \xrightarrow{\;i'\to i\;}
    \bigcup_{\{l_i\}}\bigl\{c\!\cdot f\bigr\}^{\rm ind}_{\{l_i\}}
    \\
    &\xrightarrow{\rm massification}
    \bigl\{\mathcal M\bigr\}^{\rm min}.
  \end{aligned}
\]
The $\{l_i=0\}$ sector is the complete $B\!\cdot H$ basis. The other sectors supply alternative representatives, not additional physical directions. Lowercase $f$ denotes the kinematic representative after the massless quotient; lowercase $c$ indicates that the auxiliary polarization labels have been identified and the cross-sector dependence removed. The superscript $\mathrm{min}$ refers to operator dimension after the independent directions are lifted back to massive kinematics.

One way to remove the repetitions is to expand candidates in the independent $B\!\cdot\!H$ basis and retain linearly independent coordinate vectors in increasing operator dimension~\cite{Dong:2022mcv,Dong:2022genericMassSpin}. Following Ref.~\cite{Dong:2024darkphoton}, we compare the candidates in the massless quotient and then restore massive kinematics.

The first reduction replaces $F_{\{l_i\}}$ by its independent $U(N)$-SSYT representatives $f_{\{l_i\}}$. Left-handed polarization spinors use the ordinary massless label $i$. A right-handed spinor can come either from a momentum in $f_{\{l_i\}}$ or from a polarization in $C_{\{l_i\}}$. We distinguish the latter by a temporary label $i'$:
\begin{equation}
  C_{\{l_i\}}\!\cdot\!f_{\{l_i\}} \;\sim\; \left[\prod_{i\in\mathrm{massive}}
  \bigl(\widetilde\lambda_{i'}\bigr)^{2s_i-l_i}\right] \cdot f_{\{l_i\}} \!\left(\lambda_i^{l_i};
  \lambda_k,\widetilde\lambda_k\right).
  \label{eq:massive_cf_massless_factors}
\end{equation}
The primed entries are bookkeeping copies in the extended ordered alphabet $1<\cdots<N<N'<\cdots<1'$, confined to the white columns from $C$. They add no external legs or physical $U(N)$ weights. Keeping the copies distinct preserves the auxiliary contraction $[ii']$ until the sectors are compared.
\begin{equation}
  p_{i,\alpha\dot\alpha}\, \widetilde\lambda_{i'}^{\dot\alpha} = [ii']\lambda_{i,\alpha} \;\longrightarrow\;
  m_i\lambda_{i,\alpha}^I .
  \label{eq:massive_primed_eom_factor}
\end{equation}
Little-group indices are suppressed here. Under massification, $[ii']$ becomes a same-leg bracket proportional to $m_i$. The relation in Eq.~\eqref{eq:massive_primed_eom_factor} then identifies a higher-dimensional representative in one sector with a lower-dimensional one in another.

The primed labels have served their purpose once the candidates have been constructed. To compare sectors, we identify each primed label with its physical leg and express the resulting tableaux in the same semistandard basis:
\begin{equation}
  \bigcup_{\{l_i\}} \bigl\{C\!\cdot\!f\bigr\}_{\{l_i\}} \xrightarrow[\mathrm{SSYT\ reduction}]{\,i'\to i\,}
  \bigcup_{\{l_i\}} \bigl\{c\!\cdot\!f\bigr\}^{\rm ind}_{\{l_i\}} .
  \label{eq:massive_c_lowercase_reduction}
\end{equation}
In the auxiliary polynomial the replacement sends $[ii']$ to $[ii]=0$. In the massive amplitude, however, the corresponding contraction supplies a mass, as in Eq.~\eqref{eq:massive_primed_eom_factor}. The zero therefore removes a mass-dressed representative whose contact is already present at lower dimension; it does not set the massive amplitude to zero. Schouten identities can hide the same dependence. Expressing the candidates in one tableau basis makes it possible to discard zero and dependent coordinate vectors before lifting the survivors.

Massification replaces each auxiliary massless spinor by $\lambda_i^I$ or $\widetilde\lambda_i^I$ in its assigned polarization sector and restores the open little-group indices:
\begin{equation}
  \bigl\{c\!\cdot\!f\bigr\}^{\rm ind}_{\{l_i\}} \xrightarrow{\text{massification}}
  \bigl\{\mathcal M\bigr\}^{\rm min}_{\{l_i\}} \equiv \bigl\{C\!\cdot\!F\bigr\}^{\rm min}_{\{l_i\}}.
  \label{eq:massive_cf_massification}
\end{equation}
Several lifts of the open little-group indices can share a massless limit. After quotienting and rank reduction, they differ only by EOM-equivalent terms and represent the same basis direction~\cite{Dong:2024darkphoton}. Taking the union over sectors gives a complete, independent set of massive local contacts, each represented at its lowest operator dimension.

Consider the four-point contact $V_1V_2\phi_3\phi_4$, with distinguishable massive vectors on legs 1 and 2 and massless scalars on legs 3 and 4. The scalars simplify the kinematics, while the two vectors allow a nontrivial cross-sector EOM reduction. Write $d_{\rm br}$ for the bracket degree, counting one for each angle or square bracket. We take the longitudinal sector at bracket degree four:
\begin{equation}
  (l_1,l_2)=(1,1), \qquad d_{\rm br}\equiv\deg_{\rm br}(\mathcal M)=4 .
  \label{eq:massive_cf_vvss_example_data}
\end{equation}
Bracket degree measures the spinor polynomial, whereas $[\mathcal M_N]=4-N$ is the canonical dimension of the invariant amplitude. With $l_1=l_2=1$, each vector supplies one left- and one right-handed polarization spinor and has leading high-energy helicity zero. The two right-handed spinors belong to $C_{11}$. The left-handed spinors and the scalar momenta belong to $F_{11}$; labels 3 and 4 therefore enter through momentum spinors, not scalar polarizations.

In this example, the comparison reduces six candidate polynomials to three independent directions. The first step enumerates the candidates while the polarization labels are still distinct. Assign $1'$ and $2'$ to the right-handed polarization spinors. The physical four-leg quotient has the $2\times4$ rectangular $U(4)$ Young shape. Before identifying labels, its fillings use the extended alphabet $1<2<3<4<4'<3'<2'<1'$ with content $\{1,2,3,3,4,4,2',1'\}$. The unprimed entries $1,2$ come from left-handed vector spinors; each scalar momentum supplies one angle and one square spinor; $1',2'$ label the right-handed vector spinors in $C_{11}$. White columns encode square brackets and blue dualized columns encode angle brackets. The six semistandard fillings give
\begin{equation}
  \begin{aligned}
    q_1&=\langle12\rangle\langle34\rangle[34][2'1'],&
    q_2&=\langle12\rangle\langle34\rangle[3\,2'][4\,1'],\\
    q_3&=\langle14\rangle\langle24\rangle[4\,2'][4\,1'],&
    q_4&=\langle13\rangle\langle23\rangle[3\,2'][3\,1'],\\
    q_5&=\langle13\rangle\langle24\rangle[34][2'1'],&
    q_6&=\langle13\rangle\langle24\rangle[3\,2'][4\,1'] .
  \end{aligned}
  \label{eq:massive_cf_vvss_example_candidates}
\end{equation}

The first candidate factorizes as
\begin{equation}
  \begin{aligned}
    f_{11}^{(1)}&=\langle12\rangle\langle34\rangle[34],\\
    C_{11}\!\cdot\!f_{11}^{(1)}&=[2'1']\,f_{11}^{(1)}=q_1 .
  \end{aligned}
  \label{eq:massive_cf_vvss_example_factorization}
\end{equation}
Other candidates also allow contractions between primed polarization spinors and momentum spinors. The label-identification test applies to all six.

The second step identifies $1'\to1$ and $2'\to2$. Schouten identities and four-point momentum conservation then express all six polynomials in a common quotient basis:
\begin{equation}
  \begin{aligned}
    b_1&=\langle34\rangle^2[34]^2,\\
    b_2&=\langle24\rangle\langle34\rangle[24][34],\\
    b_3&=\langle24\rangle^2[24]^2 .
  \end{aligned}
  \label{eq:massive_cf_vvss_example_quotient_basis}
\end{equation}
Leg 1 drops out of this choice of $b_i$ through four-point momentum conservation; the external state remains present. In this common basis, the six candidates have coordinates
\begin{equation}
  (q_1,\ldots,q_6)\longmapsto (-b_1,\,-b_1-b_2,\,-b_2-b_3,\,-b_2-b_3,\,b_2,\,b_2+b_3).
  \label{eq:massive_cf_vvss_example_rank}
\end{equation}
The rank is three: the images of $q_1,q_2,q_3$ successively supply $b_1,b_2,b_3$, and the other images lie in their span. In particular, $q_3$ and $q_4$ have the same image. The last step lifts the chosen $q_1,q_2,q_3$ by restoring their open $SU(2)_1\times SU(2)_2$ indices:
\begin{equation}
  \begin{aligned}
    M_1&=\langle\mathbf1\mathbf2\rangle\langle34\rangle[34]
    [\mathbf2\mathbf1],\\
    M_2&=\langle\mathbf1\mathbf2\rangle\langle34\rangle
    [3\,\mathbf2][4\,\mathbf1],\\
    M_3&=\langle\mathbf1\,4\rangle\langle\mathbf2\,4\rangle
    [4\,\mathbf2][4\,\mathbf1] .
  \end{aligned}
  \label{eq:massive_cf_vvss_example_lifts}
\end{equation}
Bold labels carry open massive little-group indices. The $M_i$ are lifts of the selected $q_i$, not of the individual coordinate polynomials $b_i$. The $b_i$ serve only to test independence in the auxiliary quotient.

To recover the operator dimension, we must include the external-state normalization. A bare massive-vector wavefunction is normalized as \(\varepsilon_i^\mu\sim \langle\mathbf i|\sigma^\mu|\mathbf i]/m_i\), whose inverse mass is not a derivative. Let $n_A$ count these inverse-mass factors. Here $N=4$ and $n_A=2$, the latter counting one factor per vector. Restoring canonical field dimensions gives
\begin{equation}
  d_{\mathcal O} =d_{\rm br}+N-n_A =4+4-2=6 .
  \label{eq:massive_cf_vvss_example_operator_dimension}
\end{equation}
Thus all three surviving contact structures first occur at operator dimension six in this block.

\begin{figure}[htbp]
  \centering
  \includegraphics[width=0.88\linewidth]{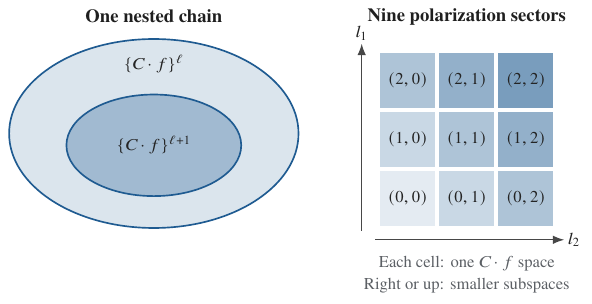}
  \caption{Cross-sector EOM quotient for two massive vectors. Each right-panel cell is one candidate $C\!\cdot f$ space labeled by $(l_1,l_2)$; moving right or up selects a smaller nested subspace. Darker blue indicates increasing $\ell=l_1+l_2$: equal-shade cells remain distinct and need not be mutually nested. The left panel shows a single comparable chain, for which the quotient of adjacent $C\!\cdot f$ spaces gives the independent lowercase $c\!\cdot f$ layer; the shaded annulus depicts a choice of complementary representatives.}
  \label{fig:massive_sector_quotient}
\end{figure}

Table~\ref{tab:massive_cf_vvss_example_tableaux} displays these three quotient directions. With the convention of Sec.~\ref{sec:massless_eft_bases}, a white column $(i,j)$ gives $[ij]$. A blue column is dualized by the four-index Levi--Civita tensor to give the complementary angle bracket.
\begin{table}[htbp]
  \centering
  \caption{The three quotient directions in the $(l_1,l_2)=(1,1)$ block of $V_1V_2\phi_3\phi_4$. White columns encode square brackets; blue columns encode the complementary angle brackets obtained by Levi--Civita dualization. With the fixed orientation used here, a blue $(1,3)$ column gives $-\langle24\rangle$, so the middle tableau represents $-b_2$ and spans the same direction as $b_2$.}
  \label{tab:massive_cf_vvss_example_tableaux}
  \begingroup
    \ytableausetup{boxsize=13pt}
    \renewcommand{\arraystretch}{1.2}
    \Yvcentermath1
    \begin{tabular}{c@{\hspace{2em}}c@{\hspace{2.7em}}c}
      \hline
      direction & polynomial & SSYT representative\\[2pt]
      \hline
      \noalign{\vskip 4pt}
      $b_1$ & $\langle34\rangle^2[34]^2$ &
      $\vcenter{\hbox{$\color{black}\begin{ytableau}
        *(blueoutline)1 & *(blueoutline)1 & *(blacknoleft)3 & 3 \\
        *(blueoutline)2 & *(blueoutline)2 & 4 & 4
      \end{ytableau}$}}$\\[8pt]
      $-b_2$ & $-\langle24\rangle\langle34\rangle[24][34]$ &
      $\vcenter{\hbox{$\color{black}\begin{ytableau}
        *(blueoutline)1 & *(blueoutline)1 & *(blacknoleft)2 & 3 \\
        *(blueoutline)2 & *(blueoutline)3 & 4 & 4
      \end{ytableau}$}}$\\[8pt]
      $b_3$ & $\langle24\rangle^2[24]^2$ &
      $\vcenter{\hbox{$\color{black}\begin{ytableau}
        *(blueoutline)1 & *(blueoutline)1 & *(blacknoleft)2 & 2 \\
        *(blueoutline)3 & *(blueoutline)3 & 4 & 4
      \end{ytableau}$}}$\\
      \noalign{\vskip 4pt}
      \hline
    \end{tabular}
  \endgroup
\end{table}
\FloatBarrier
The table summarizes the polynomial directions for one block; it does not impose a further projection. To construct the full two-vector basis, the same procedure compares the nine candidate spaces
\begin{equation}
  \bigl\{C\!\cdot f\bigr\}_{(l_1,l_2)}, \qquad l_1,l_2=0,1,2,
  \label{eq:two_vector_cf_sectors}
\end{equation}
before imposing gauge, flavor, and identical-particle constraints. Figure~\ref{fig:massive_sector_quotient} explains where overlaps can arise. Its inclusions refer to spaces embedded by the EOM in common $B\!\cdot H$ coordinates, with the mass factors retained. Bare massless polynomials in different helicity sectors do not have these inclusions.

On the right, increasing either $l_i$ selects a nested subspace. For example, $(1,1)$ is reached from $(0,0)$ through $(1,0)$. In contrast, $(1,0)$ and $(0,1)$ have the same $\ell=l_1+l_2$ but are not comparable componentwise. The left panel shows one nested chain: the shaded complement represents directions left after quotienting by the inner subspace. The shading on the right labels $\ell$, not operator dimension.
\FloatBarrier Identical-particle statistics must be imposed on the Lorentz-reduced
space. Exchanging identical vectors sends $(l_1,l_2)$ to $(l_2,l_1)$. The diagonal statistics projector of Eq.~\eqref{eq:diagonal_bose_fermi_projector} therefore acts on momenta, massive spinors, little-group indices, and internal tensors together. For two legs, its kinematic action is
\begin{equation}
  X_\pm(1,2) = \frac12\bigl[X(1,2)\pm X(2,1)\bigr].
  \label{eq:massive_two_particle_projector}
\end{equation}
The gauge and flavor factors determine which of these kinematic combinations gives the required Bose or Fermi symmetry. The same projection applies at higher spin and multiplicity once EOM relations between polarization sectors have been removed.

\subsection{Nonrelativistic EFT power counting}
\label{subsec:nonrelativistic-pair-grading}

Two contacts of the same canonical dimension can enter at different orders in a nearly static process. A derivative on a relativistic heavy field can supply its rest momentum $Mv^\mu$, whereas one on a light field supplies a soft momentum of order $k\ll M$. The rest-momentum factor does not raise the soft order. Jenkins and Manohar separated rest and residual momenta in the heavy-fermion formulation of baryon ChPT~\cite{Jenkins:1990jv}. Aoude, Haddad and Helset introduced on-shell heavy-particle variables for arbitrary spin~\cite{Aoude:2020onz}. To assign a recoil order to each relativistic contact we follow Ref.~\cite{Dong:2026StaticRecoil}.

Let $\widehat P_i$ and $\widehat P_f$ be the physical initial and final momenta of an equal-mass heavy state. Choose a common velocity $v^\mu$ with $v^2=1$. Crossing the final state to leg 2 defines the all-incoming variables
\begin{equation}
  P_1=\widehat P_i, \qquad P_2=-\widehat P_f, \qquad p_+=P_1+P_2, \qquad p_-=P_1-P_2 .
  \label{eq:review_heavy_pair_p_pm}
\end{equation}
Here $p_+=\widehat P_i-\widehat P_f$ is the physical momentum transfer and $p_-=\widehat P_i+\widehat P_f$ contains the large rest momentum. Write the physical momenta symmetrically about $Mv^\mu$ as
\begin{equation}
  P_1=Mv+\frac{k}{2}+\mathcal O(k^2/M), \qquad -P_2=Mv-\frac{k}{2}+\mathcal O(k^2/M).
  \label{eq:review_heavy_pair_static_recoil}
\end{equation}
The omitted terms correct the common energy at order $k^2/M$. The two on-shell conditions consequently imply $v\!\cdot k=\mathcal O(k^2/M)$ and hence
\begin{equation}
  p_+=k+\mathcal O(k^2/M)=\mathcal O(k), \qquad p_-=2Mv+\mathcal O(k^2/M)=\mathcal O(M).
  \label{eq:review_heavy_pair_soft_hard_momenta}
\end{equation}
The crossing sign on leg 2 is why the rest momentum cancels in $p_+$ and adds in $p_-$. We use this convention throughout Subsec.~\ref{subsec:auxiliary-current-partial-waves}.

The same separation must be made for spinor contractions. For a spin-$\frac12$ pair, let $\xi^I$ be a reference spinor at the common static velocity, with the factor $\sqrt M$ extracted from the massive spinor. The opposite recoil momenta of the two physical states give opposite boost corrections:
\begin{equation}
  \begin{aligned}
    \lambda_1^I
    &=\sqrt M\left[\xi^I+
    \frac{k\!\cdot\!\sigma\,v\!\cdot\!\bar\sigma}{4M}\,\xi^I
    +\mathcal O(k^2/M^2)\right],\\
    \lambda_2^I
    &=\sqrt M\left[\xi^I-
    \frac{k\!\cdot\!\sigma\,v\!\cdot\!\bar\sigma}{4M}\,\xi^I
    +\mathcal O(k^2/M^2)\right],
  \end{aligned}
  \label{eq:review_heavy_pair_spinor_expansion}
\end{equation}
with analogous expressions for square spinors. The leading terms agree, while the recoil corrections have opposite signs. Relating the dotted and undotted static spinors through $v\!\cdot\sigma$ gives the combinations
\begin{equation}
  x^{IJ}\equiv[\mathbf1^I\mathbf2^J] -\langle\mathbf1^I\mathbf2^J\rangle,
  \qquad y^{IJ}\equiv[\mathbf1^I\mathbf2^J] +\langle\mathbf1^I\mathbf2^J\rangle .
  \label{eq:review_heavy_pair_xy}
\end{equation}
Their leading scaling is
\begin{equation}
  x^{IJ}\sim\mathcal O(M), \qquad y^{IJ}\sim\mathcal O(k).
  \label{eq:review_heavy_pair_xy_scaling}
\end{equation}
Both combinations have one spinor bracket and hence the same bracket degree. With the all-incoming crossing convention, the difference $x^{IJ}$ retains the static term, while it cancels in the sum $y^{IJ}$. The relativistic operator dictionary makes this distinction explicit ~\cite{Dong:2026StaticRecoil}:
\begin{equation}
  x^{IJ}\ \longleftrightarrow\ \bar\Psi^I\Psi^J, \qquad y^{IJ}\ \longleftrightarrow\ \bar\Psi^I\gamma_5\Psi^J,
  \label{eq:review_heavy_pair_xy_dictionary}
\end{equation}
where $\Psi$ is a relativistic Dirac field. Define the heavy field by $N=e^{iMv\cdot x}\tfrac{1+\not v}{2}\Psi$, removing the rest-mass phase so that derivatives on $N$ carry only residual momenta. The scalar bilinear reduces at leading order to $\bar NN$, whereas the pseudoscalar is proportional to $M^{-1}\partial_\mu(\bar N S^\mu N)$, up to the phase convention; $S^\mu$ is the heavy-particle spin operator. The two relativistically normalized heavy external wavefunctions together supply one factor of $M$. Thus $x$ starts at $\mathcal O(M)$, while the residual derivative divided by $M$ in $y$ leaves $\mathcal O(k)$. This common external normalization is counted once, not as an additional mass factor in the heavy-field operator. With the spin axis along recoil, the leading $x^{IJ}$ tensor is a singlet proportional to $\epsilon^{IJ}$, while $y^{IJ}$ is the recoil-sensitive triplet component. Hard powers cannot be assigned to angle and square brackets separately, since two terms that each appear to be $\mathcal O(M)$ can combine into a term beginning at $\mathcal O(k)$. Momentum polynomials must be counted with the same care. For light or residual momenta $p_r$ and $p_s$,
\begin{equation}
  \begin{aligned}
    p_-^2&=\mathcal O(M^2),
    & p_-\!\cdot p_r&=\mathcal O(Mk),\\
    p_+^2&=\mathcal O(k^2),
    & p_+\!\cdot p_r,\;p_r\!\cdot p_s&=\mathcal O(k^2).
  \end{aligned}
  \label{eq:review_heavy_pair_invariant_scaling}
\end{equation}
For a complex light scalar $\phi$, the $\phi$ and $\phi^\dagger$ legs are distinguishable. The following schematic correspondences illustrate the momentum prefactors in a local $\bar\Psi\Psi\phi^\dagger\phi$ contact, with the common heavy-bilinear scaling factored out:
\begin{equation}
  \begin{aligned}
    2P_1\!\cdot P_2
    &\ \longleftrightarrow\
    M^2v^2\,\bar\Psi\Psi\phi^\dagger\phi
    &&\sim\mathcal O(M^2),\\
    p_-\!\cdot(p_3-p_4)
    &\ \longleftrightarrow\
    (\bar\Psi i\overleftrightarrow{\partial^\mu}\Psi)
    (i\phi^\dagger\overleftrightarrow{\partial_\mu}\phi)
    &&\sim\mathcal O(Mk),\\
    2p_3\!\cdot p_4
    &\ \longleftrightarrow\
    \bar\Psi\Psi\,\partial^\mu\phi^\dagger\,\partial_\mu\phi
    &&\sim\mathcal O(k^2).
  \end{aligned}
  \label{eq:review_heavy_pair_derivative_examples}
\end{equation}
Here $a\overleftrightarrow{\partial_\mu}b \equiv a\partial_\mu b-(\partial_\mu a)b$, and overall normalization factors are suppressed. In the middle line, the derivative acts on the relativistic field and supplies $p_-\simeq2Mv$. Removing the rest-mass phase gives
\[
  \bar\Psi i\overleftrightarrow{\partial^\mu}\Psi =2Mv^\mu\bar NN
  +\bar N i\overleftrightarrow{\partial^\mu}N+\cdots,
\]
where the omitted terms contain the eliminated small component. The hard factor $M$ comes from the phase, not from a residual derivative on $N$. After absorbing it into the low-energy coefficient, only the light-field derivative raises the soft order. Both derivatives in the last line are soft. We make this separation after EOM, Schouten, and momentum-conservation reduction, since these relations can recombine terms and cancel static contributions~\cite{Dong:2026StaticRecoil}.

To count the remaining powers of $M$, we first resolve the pair into states of definite total angular momentum $J_{12}$. In the static limit, both heavy momenta are proportional to $v^\mu$ and share the same rest-frame rotation group. Its $SU(2)$ double cover acts on both legs. We couple the pair to an auxiliary spin-$J_{12}$ current through a local three-point tensor. The current organizes the angular dependence without introducing a propagating state. Removing the current polarization leaves $2J_{12}$ heavy-spinor indices in the part of the numerator coupled to it, giving a factor $M^{J_{12}}$. Each additional Lorentz-singlet heavy-spinor pair contraction with a nonzero static limit, such as $x$ in Eq.~\eqref{eq:review_heavy_pair_xy}, adds another factor $\mathcal O(M)$. The remaining spinors, light momenta, and soft-transfer $p_+$ dependence make up the recoil-dependent residual block. Section~\ref{subsec:auxiliary-current-partial-waves} gives the construction; here we use it for nonrelativistic EFT power counting. Let $d_{\rm br}$ denote the mass dimension of the relativistic spinor polynomial. Each angle or square bracket counts one, as in Eq.~\eqref{eq:massive_cf_vvss_example_data}. The integer $n_x$ counts additional Lorentz-singlet factors $x$, each linear in the heavy mass $M$, beyond the spin-$J_{12}$ current. Restoring external fields converts polynomial dimension to operator dimension, as in Eq.~\eqref{eq:massive_cf_vvss_example_operator_dimension}. The low-energy counting likewise needs a correction $\Delta_{\rm field}$ for field or building-block weights absent from the on-shell representative. The chiral building block $u_\mu$ contains a Goldstone-field gradient: its low-energy weight and momentum representative each carry one power of momentum, so its correction is zero. The external-source field-strength combinations $f_{\pm}^{\mu\nu}$ have weight two but spinor wavefunctions of mass dimension one, so each adds one to $\Delta_{\rm field}$. The powers of $M$ and of low momentum are then
\begin{equation}
  d_M=J_{12}+n_x, \qquad d_\chi=d_{\rm br}-d_M+\Delta_{\rm field}.
  \label{eq:review_heavy_pair_grading}
\end{equation}
Subtracting $d_M$ removes the kinematic powers of the heavy mass that can be absorbed into the low-energy coefficient. The remaining weight $d_\chi$ is the chiral order in heavy-baryon $\chi$PT, or the soft-momentum order in the nonrelativistic EFT. The independent leading low-momentum terms supply the graded basis; the original covariant contacts give their relativistic completions.

The $J_{12}=0$ channel recovers the $x,y$ example directly. Both tensors in Eq.~\eqref{eq:review_heavy_pair_xy} have $d_{\rm br}=1$ and $\Delta_{\rm field}=0$. The static singlet $x$ has $n_x=1$, giving
\[
  d_M=1,\qquad d_\chi=1-1=0.
\]
The combination $y$ has no singlet factor proportional to $M$, so
\[
  d_M=0,\qquad d_\chi=1-0=1.
\]
This agrees with Eq.~\eqref{eq:review_heavy_pair_xy_dictionary}: the scalar bilinear is leading order, while the spin-dependent combination needs one recoil insertion. Canonical dimension does not distinguish them, since $x$ and $y$ have the same relativistic bracket degree.

Scalar prefactors made from $x$ or $y$ occur only in unsaturated channels, $J_{12}<s_1+s_2$, where the current does not resolve all components of the two intrinsic spins. A factor $x$ changes $d_M$; $y$ starts at recoil order and raises $d_\chi$ instead. For a spin-$\frac12$ pair, only $J_{12}=0$ is unsaturated. At $J_{12}\geq1$, the current resolves the triplet, so the universal power of $M$ is $d_M=J_{12}$. When starting from canonical operator dimension, first use the amplitude--operator dictionary to obtain $d_{\rm br}$. Substituting operator dimension directly into Eq.~\eqref{eq:review_heavy_pair_grading} would give the wrong counting.

Static--recoil factorization assigns a soft order to contacts that are already independent under the massive EOM. Only the heavy-pair block requires a heavy-mass expansion. The two heavy states must admit a common near-static description. For nearly degenerate masses one must count the mass splitting as a low-energy scale. A transition that releases energy of order $M$ lies outside this expansion.

\subsection{On-shell Higgsing and the SMEFT--HEFT relation}
\label{subsec:onshell-higgsing}

A contact allowed by the broken-phase symmetries need not descend from an electroweak-gauge-invariant interaction in SMEFT. On-shell Higgsing tests this origin by relating the high-energy helicity and Goldstone components to gauge-invariant parent amplitudes ~\cite{Balkin:2021dko}. The massive basis lists the kinematically allowed contacts; the parent amplitudes determine which coefficient combinations SMEFT can generate at a given EFT order.

The kinematic step is the spinor replacement, or bolding, used in the massification of Eq.~\eqref{eq:massive_cf_massification}. The extra input is the parent: its gauge tensor and Higgs insertions must respect $SU(3)_c\times SU(2)_L\times U(1)_Y$. For a spin-one leg, the three spinor replacements can be written as

\begin{equation}
  \begin{aligned}
    \widetilde\lambda_i\widetilde\lambda_i
    &\longrightarrow
    \widetilde{\boldsymbol\lambda}_i^{\{I}
    \widetilde{\boldsymbol\lambda}_i^{J\}},
    & l_i&=0,\\
    \lambda_i\widetilde\lambda_i
    &\longrightarrow
    \boldsymbol\lambda_i^{\{I}
    \widetilde{\boldsymbol\lambda}_i^{J\}},
    & l_i&=1,\\
    \lambda_i\lambda_i
    &\longrightarrow
    \boldsymbol\lambda_i^{\{I}
    \boldsymbol\lambda_i^{J\}},
    & l_i&=2.
  \end{aligned}
  \label{eq:vector_bolding_cf_categories}
\end{equation}

The first and third lines come from massless field-strength helicities and give the leading high-energy transverse components. Their massive completions retain the full little-group tensor. In the middle line, $p_i=\lambda_i\widetilde\lambda_i$ must instead enter a scalar parent amplitude as a momentum insertion. Only a derivatively coupled scalar structure of this form can be promoted to the longitudinal vector component. For the $n\geq4$ construction used here, this condition applies to the independent vector contact, not the full Goldstone amplitude. A massless scalar contact without an explicit $p_i$ insertion can come from the high-energy limit of the factorizable massive amplitude, where a longitudinal numerator cancels an apparent pole. Goldstone equivalence therefore requires matching the contact and pole contributions together; see Appendix A of Ref.~\cite{Balkin:2021dko}. The allowed parents of all three components are already distinguished in the unbroken theory.

The parent gauge tensor is projected onto the physical states $W^\pm$, $Z$, $\gamma$, and $g$. A lower-point contact can also inherit contributions from a parent with $n_H$ additional Higgs legs. The part that survives when these momenta vanish contributes a factor $v^{n_H}$, where $v$ is the electroweak vacuum expectation value. This accounts for the VEV-suppressed terms in a broken-phase coefficient. Massive little-group covariance fixes the subleading helicity components. In the high-energy description, they can also be recovered from amplitudes with soft Higgs legs attached through factorization channels~\cite{Balkin:2021dko}. Retaining the gauge tensor means that one unbroken coefficient can contribute to several broken-phase processes and polarization components, relating their coefficients.

In SMEFT, the physical Higgs and three Goldstones belong to one linearly transforming doublet. This correlates gauge tensors, polarization components, and powers of $v/\Lambda$. HEFT realizes electroweak symmetry nonlinearly on the Goldstones and treats the physical Higgs as a singlet. Coefficients sharing a SMEFT parent need no longer obey the linear-doublet relations, although unbroken low-energy symmetries can still relate them. SMEFT thus occupies a restricted subspace of the general HEFT amplitude space~\cite{Dong:2022mcv,Liu:2023jbq}.

The process $VV\to hh$ illustrates the difference between classifying contacts and constraining a full amplitude. In massless high-energy kinematics, the transverse contact structures allowed by little-group weights take the following form, before imposing relations from electroweak parent amplitudes:

\begin{equation}
  \begin{split}
    \mathcal A(V_1^+,V_2^+,h_3,h_4)
    &=[12]^2F_{++}(s,t),
    \\
    \mathcal A(V_1^-,V_2^-,h_3,h_4)
    &=\langle12\rangle^2F_{--}(s,t),
    \\
    \mathcal A(V_1^-,V_2^+,h_3,h_4)
    &=\langle1|p_3|2]^2F_{-+}(s,t).
  \end{split}
  \label{eq:massive_vvhh_transverse}
\end{equation}
At fixed EFT order, $F_{++}$, $F_{--}$, and $F_{-+}$ are finite polynomials in the independent Mandelstam invariants. They have no exchange poles, since Eq.~\eqref{eq:massive_vvhh_transverse} describes local contacts. Longitudinal vectors require the full amplitude: their polarization vectors scale as $E/M_V$, and pole diagrams fixed by lower-point amplitudes can cancel against local four-point terms. We examine this cancellation through the equivalent Goldstone amplitude.

Retain the leading two-derivative Goldstone--Higgs sector of HEFT,
\begin{equation}
  \begin{split}
    \mathcal L_{\pi h}
    &=
    \frac{v^2}{4}
    \left(1+2a\frac{h}{v}+b\frac{h^2}{v^2}+\cdots\right)
    \operatorname{Tr}(\partial_\mu U^\dagger\partial^\mu U)
    +\frac12(\partial_\mu h)^2+\cdots,
    \\
    U&=\exp(i\sigma^a\pi^a/v).
  \end{split}
  \label{eq:heft_goldstone_higgs_lagrangian}
\end{equation}
The matrix $U=\exp(i\sigma^a\pi^a/v)$ contains the Goldstone fields. The dimensionless constants $a$ and $b$ multiply one- and two-Higgs insertions in their derivative interaction. Expansion gives a $\pi\pi hh$ contact proportional to $b$, together with an exchange contribution from two $\pi\pi h$ vertices proportional to $a^2$. At high energy their leading sum is
\begin{equation}
  \mathcal A_{\rm LO}(\pi^a\pi^b\to hh) = \delta^{ab}\frac{a^2-b}{v^2}s
  +\mathcal O(m_h^2/v^2,m_V^2/v^2).
  \label{eq:pipi_to_hh_heft}
\end{equation}
LO here is the high-energy, tree-level two-derivative HEFT result. Higher-derivative contacts and loops enter at their respective chiral orders. Mass-dependent terms are smaller than the generic $s/v^2$ growth by $m^2/s$, but can survive when that growth cancels. The Standard Model choice $a=b=1$ cancels the $s/v^2$ term. In general HEFT, $a$ and $b$ are independent low-energy constants, so $a^2-b$ measures a nonlinear Higgs-sector direction. SMEFT correlates their deviations order by order, since $h$ and the Goldstones share one doublet. Equation~\eqref{eq:pipi_to_hh_heft} describes the longitudinal component of the same process as the transverse contacts in Eq.~\eqref{eq:massive_vvhh_transverse}~\cite{Buchalla:2013rka,Liu:2023jbq}.

In the massive-spinor description, the exchange term and the local term needed for the cancellation can be tracked separately. The label $\mathrm{fac}$ denotes the local four-point term tied to the lower-point couplings by the SMEFT high-energy condition. The label $\mathrm{CT}$ denotes an independent four-point contact, and $00$ selects the two-longitudinal-vector component. With $\bar\Lambda$ the cutoff of the general HEFT derivative expansion, the leading high-energy terms are~\cite{Liu:2023jbq}
\begin{equation}
  \mathcal A(W_L^+W_L^-\to hh) \sim -\left[ C_{WWhh}^{00,\mathrm{fac}}
  +\frac12\bigl(C_{WWh}^{00}\bigr)^2 \right]\frac{s}{M_W^2} -C_{WWhh}^{00,\mathrm{CT}}\frac{s}{\bar\Lambda^2}
  +\cdots .
  \label{eq:wwhh_high_energy_review}
\end{equation}
Sewing two \(WWh\) amplitudes fixes the contribution proportional to \((C_{WWh}^{00})^2\). The local coefficient labeled \(\mathrm{fac}\) then cancels its unsuppressed \(E^2/M_W^2\) growth in the SMEFT regime $M_W\sim v\ll E\ll\Lambda$. Requiring this cancellation in the sum gives

\begin{equation}
  C_{WWhh}^{00,\mathrm{fac}} = -\frac12\bigl(C_{WWh}^{00}\bigr)^2.
  \label{eq:wwhh_smeft_relation_review}
\end{equation}
This cancellation leaves the independent coefficient $C_{WWhh}^{00,\mathrm{CT}}$ undetermined. Its presence and EFT order follow from the allowed parent contacts. In HEFT the coefficients are more general because the linear-doublet constraint is absent and $v$ need not be parametrically below $\bar\Lambda$.

The four-vector example isolates a different effect: how a gauge-invariant parent fixes coefficients of genuinely local structures. At dimension eight, four-field-strength parents need no extra soft Higgs legs, so their leading broken-phase contributions are of order $v^0/\Lambda^4$. For $\mathcal A(W^-_1W^-_2W^+_3W^+_4)$, write the independent unbroken all-plus and two-plus--two-minus coefficients as $c_1^{4W_+}$, $c_2^{4W_+}$, and $c_2^{2W_+2W_-}$. Bolding the massless spinors and projecting the $SU(2)_L$ gauge tensors onto charged states gives the all-square structures
\begin{align}
  \mathcal A_{\rm CT} \supset{}& 2c_2^{4W_+} [\mathbf{1}\mathbf{2}]^2[\mathbf{3}\mathbf{4}]^2 \nonumber\\
  &+ (c_1^{4W_+}+c_2^{4W_+}) \left( [\mathbf{1}\mathbf{3}]^2[\mathbf{2}\mathbf{4}]^2
  + [\mathbf{1}\mathbf{4}]^2[\mathbf{2}\mathbf{3}]^2 \right),
  \label{eq:vvp_wwww_all_square}
\end{align}
Each bold bracket carries massive little-group indices, which are symmetrized on each vector leg in the full product. The direct pairing $(12)(34)$ selects $2c_2^{4W_+}$, while the two crossed pairings select the same combination $c_1^{4W_+}+c_2^{4W_+}$. The analogous charged-state projection of the mixed-helicity parent gives
\begin{equation}
  \mathcal A_{\rm CT} \supset \frac32c_2^{2W_+2W_-} [\mathbf{1}\mathbf{2}]^2\langle\mathbf{3}\mathbf{4}\rangle^2.
  \label{eq:vvp_wwww_mixed}
\end{equation}
Complex conjugation and the appropriate charge relabeling give the angle-bracket conjugates. The factor $3/2$ and the common coefficient combinations in Eq.~\eqref{eq:vvp_wwww_all_square} follow from the unbroken gauge tensors and charged-state projection~\cite{Goldberg:2024vvp}. A generic HEFT basis admits these broken-phase contacts; requiring a SMEFT origin imposes the displayed relations among their coefficients.

\section{EFT matching from on-shell amplitudes}
\label{sec:matching-onshell}

We now use the contact basis to determine the Wilson coefficients that remain when particles of mass \(M\) are integrated out. At a scale \(\mu\) near \(M\), we require the renormalized amplitudes in the two theories to agree for the same light external states and helicities at low momentum,

\begin{equation}
  \left.\mathcal A_{\rm full}^{\rm ren}(p_i;M,\mu)\right|_{p_i\ll M} = \mathcal A_{\rm EFT}^{\rm ren}(p_i;\mu),
  \label{eq:matching_condition_revised}
\end{equation}

order by order in loops and \(p_i/M\). In Eq.~\eqref{eq:matching_condition_revised}, both theories must use the same renormalized inputs, external-state normalization, infrared prescription, and subtraction scheme. We expand the local contact part in the complete on-shell bases of Secs.~\ref{sec:amplitude_operator_bases}--\ref{sec:massive_eft_bases},

\begin{equation}
  \mathcal A_{\rm EFT}^{\rm local} = \sum_i C_i(\mu)\,\mathcal B_i(\lambda,\widetilde\lambda).
  \label{eq:matching_basis_revised}
\end{equation}

The matching problem is to isolate the short-distance information that fixes these coefficients. At tree level, expanding a heavy propagator produces local contacts. At loop level, the full amplitude also contains long-distance propagation of light particles, which the EFT must reproduce. Subtracting the EFT contribution leaves the new local interaction only after lower-point couplings, pole masses, residues, and finite parameter shifts have been matched consistently. Locality is a property of this complete remainder, not of each full-theory diagram ~\cite{LiZhou:2023OnshellMatching,Chala:2024EfficientOnshell}.

Off-shell diagrammatic and functional matching approach the same coefficients through a Green's basis or covariant-derivative expansion. These retain manifest gauge covariance and off-shell information until EOM and IBP reduction~\cite{Henning:2014wua,Henning:2016lyp,Cohen:2020fcu,Cohen:2020qvb}. An on-shell basis removes EOM-redundant external-state directions at the start. Once reduced to the same physical basis, with the same scheme and inputs, the two descriptions give the same Wilson coefficients. For example, after integrating out neutralinos and charginos by a covariant derivative expansion, Han et al.\ checked the bosonic dimension-six SMEFT predictions for the $h\gamma\gamma$ coupling and electroweak oblique parameters against a direct one-loop calculation in the full theory~\cite{Han:2017cfr}.

\subsection{Matching and the hard region}
\label{subsec:matching-hard-soft}

\begin{figure}[htbp]
  \centering
  \includegraphics[width=0.94\linewidth]{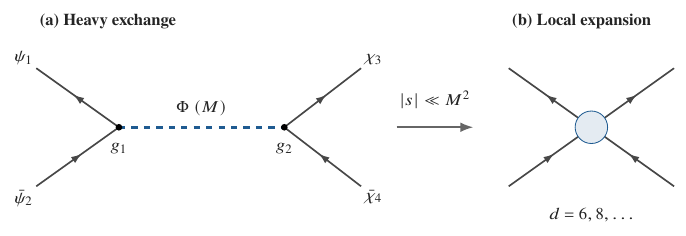}
  \caption{Heavy-scalar exchange and its low-energy contact expansion. The scalar $\Phi$ couples to the two fermion bilinears through $g_1$ and $g_2$. For $|s|\ll M^2$, its propagator generates the dimension-six four-fermion contact and derivative descendants in Eq.~\eqref{eq:tree_heavy_scalar_expansion_revised}, represented by the blue circular blob. Both panels have the same external-state assignment.}
  \label{fig:heavy_scalar_contact_expansion}
\end{figure}

At tree level we can compare the expansion of a heavy propagator with eliminating the same field in the Lagrangian. Let $\Phi$ be a real gauge-singlet scalar of mass $M$, and let $\psi$ and $\chi$ be two distinct light Dirac fermions whose masses are neglected. With the usual kinetic and mass terms for $\Phi$, take the interaction

\begin{equation}
  \mathcal L_{\rm int} = -g_1\Phi\,\bar\psi\psi -g_2\Phi\,\bar\chi\chi .
\end{equation}
The couplings $g_1$ and $g_2$ are dimensionless. The scalar and fermion bilinears are gauge singlets, leaving only the Lorentz structure to identify. In the all-outgoing convention, the chiral component with helicities $\psi^-_1\bar\psi^-_2\chi^-_3\bar\chi^-_4$ is nonzero. Its scalar-exchange numerator selects
\begin{equation}
  \mathcal B_{4f}=\langle12\rangle\langle34\rangle .
  \label{eq:tree_heavy_scalar_basis}
\end{equation}
Each leg appears once, giving the required little-group weights. The scalar bilinears fix the pairing $12|34$; other four-fermion interactions can select different contractions. The remaining factor depends on $s=(p_1+p_2)^2$, the invariant carried by the heavy propagator. In the $S=1+iT$ convention, with the momentum-conservation delta function removed from the matrix element of $T$, the exchange amplitude is

\begin{equation}
  \mathcal A_{\rm full}^{\rm tree} = -\frac{g_1g_2}{s-M^2}\,\mathcal B_{4f},
\end{equation}

which has a single-particle pole at the heavy mass $s=M^2$. For $|s|\ll M^2$, the pole can be expanded into local terms:

\begin{equation}
  \mathcal A_{\rm full}^{\rm tree} = \frac{g_1g_2}{M^2}\,\mathcal B_{4f}
  + \frac{g_1g_2}{M^4}\,s\mathcal B_{4f} +\mathcal O(M^{-6}).
  \label{eq:tree_heavy_scalar_expansion_revised}
\end{equation}
Figure~\ref{fig:heavy_scalar_contact_expansion} displays this low-energy expansion with the external states held fixed.

The term $\mathcal B_{4f}/M^2$ fixes the dimension-six contact in this helicity channel; $s\mathcal B_{4f}/M^4$ fixes its $s$-channel dimension-eight derivative descendant. The EFT basis treats them as independent interactions, but this particular UV exchange correlates their coefficients through $g_1g_2$ and $M$. The spinor polynomial fixes the external-state structure, while each power of $s$ adds two derivatives.

The same contacts follow by eliminating $\Phi$ before taking matrix elements. Define the singlet current $J=g_1\bar\psi\psi+g_2\bar\chi\chi$ and write $\mathcal L_\Phi=\frac12(\partial\Phi)^2-\frac12M^2\Phi^2-\Phi J$. The classical equation gives $\Phi=-(M^2+\Box)^{-1}J$. Substituting this solution back into the Lagrangian yields
\begin{equation}
  \Delta\mathcal L_{\rm eff} = \frac12 J\frac{1}{M^2+\Box}J = \frac{J^2}{2M^2}
  - \frac{J\Box J}{2M^4} +\mathcal O(M^{-6}).
  \label{eq:heavy_scalar_eom_functional_match}
\end{equation}

The cross term in $J^2$ is the dimension-six representative

\begin{equation}
  \Delta\mathcal L_{\rm eff} \supset \frac{g_1g_2}{M^2} (\bar\psi\psi)(\bar\chi\chi).
  \label{eq:heavy_scalar_eom_cross_operator}
\end{equation}
In the chosen helicity channel, this operator has a matrix element proportional to $\mathcal B_{4f}$. The next term of Eq.~\eqref{eq:heavy_scalar_eom_functional_match} gives $s\mathcal B_{4f}/M^4$ after integration by parts and the light-field equations of motion. Both routes contain the same information: off shell, we choose a representative and evaluate its matrix element; on shell, we read off the independent physical polynomial.

The tree example admits a Taylor expansion around $s=0$ because its only propagating singularity is the heavy pole. A loop containing light particles can instead have a threshold at low energy. Its logarithms and discontinuities describe light propagation, not a new local contact. With one heavy scale $M$ and generic soft external momenta $p_i$, expansion by regions separates the short- and long-distance contributions at one loop ~\cite{Beneke:1997zp}:
\begin{equation}
  \left.\mathcal A_{\rm full}^{(1)}\right|_{p_i\ll M} = \mathcal A_{\rm hard}^{(1)}
  + \mathcal A_{\rm soft}^{(1)}.
  \label{eq:hard_soft_split_revised}
\end{equation}
In the hard region, $\ell\sim M$, the external scales can be Taylor expanded, producing a local series in $p_i/M$. In the soft region, $\ell\sim p_i$, the heavy propagators contract to local vertices but light propagators remain dynamical. They retain the infrared poles, thresholds, and logarithms reproduced by EFT loops. Here ``soft'' refers to loop momentum, not soft emission or an Adler zero.

This two-region split assumes the stated hierarchy. Additional collinear or potential scales require their own regions. At higher loops, different loop momenta can also occupy different regions; mixed hard--soft contributions reproduce EFT loops containing lower-order matching coefficients.

We compute the hard contribution by expanding the integrand before integration. For $\ell\sim M$ and a soft momentum $p$, expand the heavy denominator as

\begin{equation}
  \frac{1}{(\ell+p)^2-M^2} \simeq \frac{1}{\ell^2-M^2} \sum_{r=0}^{N}
  \left(-\frac{2\ell\cdot p+p^2}{\ell^2-M^2}\right)^r,
  \label{eq:hard_region_propagator_expansion}
\end{equation}

\begin{figure}[htbp]
  \centering
  \includegraphics[width=0.80\linewidth]{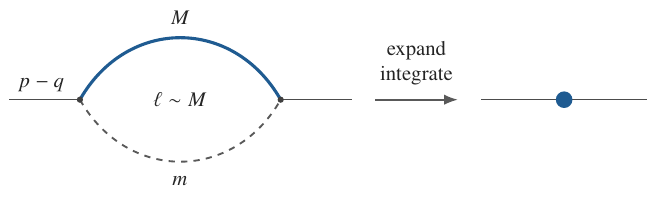}
  \caption{Heavy--light loop and the local representation of its hard-region contribution. The solid blue line is the heavy propagator of mass $M$, and the dashed gray line is the light propagator of mass $m$. For $\ell\sim M$ and $m,|p|,|q|\ll M$, Eqs.~\eqref{eq:hard_region_propagator_expansion} and~\eqref{eq:hard_region_light_propagator_expansion} specify the propagator expansions. The point on the right represents the resulting local series after loop integration.}
  \label{fig:hard_region_propagators}
\end{figure}

The light propagator in the same loop is expanded in the soft momentum $q$ and light mass $m$:

\begin{equation}
  \frac{1}{(\ell+q)^2-m^2} \simeq \frac{1}{\ell^2}\sum_{r=0}^{N}
  \left(-\frac{2\ell\cdot q+q^2-m^2}{\ell^2}\right)^r .
  \label{eq:hard_region_light_propagator_expansion}
\end{equation}
The derivative order determines how many terms to retain in each series. Figure~\ref{fig:hard_region_propagators} depicts the local representation of the integrated hard contribution. Expanding all numerators and denominators consistently leaves vacuum-type integrals with scale $M$. Their coefficients are local spinor and Mandelstam polynomials, displaying the powers of $1/M$ and the derivative order before basis projection. We could instead reduce the unexpanded amplitude to scalar masters and expand those at large mass. Both routes agree for the same regulator, subtraction prescription, and EFT truncation.

The region expansion identifies the short-distance contribution; the matching equation determines its renormalized coefficient in the chosen physical basis. Write $C_i=C_i^{(0)}+C_i^{(1)}+\cdots$, with the loop normalization included in $C_i^{(1)}$. The tree coefficients are already fixed. Using common renormalized inputs and external-state normalization gives
\begin{equation}
  \sum_i C_i^{(1)}(\mu)\,\mathcal B_i = \left[ \left.\mathcal A_{\rm full}^{(1),\rm ren}\right|_{p_i\ll M}
  - \mathcal A_{\rm EFT}^{(1),\rm ren}[C^{(0)}] \right]_{\rm local}.
  \label{eq:one_loop_matching_difference}
\end{equation}
The EFT loop on the right uses only interactions already determined at lower order. In dimensional regularization, it reproduces the soft region when both theories use the same infrared and $D$-dimensional operator prescriptions. Reducing the EFT to a four-dimensional physical basis also requires the finite evanescent conversion in this difference; the hard region alone need not give the coefficient in that basis~\cite{Chala:2024EfficientOnshell}. The subscript $\mathrm{local}$ denotes the remainder after accounting for reducible poles fixed by lower-point matching. Light thresholds and logarithms cancel between the full theory and the EFT; discarding them diagram by diagram would bypass that check. A residual nonanalytic term signals a mismatch in lower-point amplitudes, parameter or residue shifts, or the infrared prescription. The explicit subtraction is particularly useful with nonzero light masses, a different regulator, or evanescent structures ~\cite{Chala:2024EfficientOnshell}.

A single-basis-element example makes the cancellation explicit. Suppose the low-energy full-theory amplitude has a hard coefficient $h_0(M,\mu)$ and a nonanalytic light contribution $L(s,\mu)$ multiplying a single basis element $\mathcal B$. The already matched tree coefficient generates an EFT loop with the same light function:
\begin{equation}
  \begin{aligned}
    \mathcal A_{\rm full}^{(1)}
    &=\mathcal B\,[h_0(M,\mu)+L(s,\mu)],\\
    \mathcal A_{\rm EFT}^{(1)}[C^{(0)}]
    &=\mathcal B\,L(s,\mu).
  \end{aligned}
  \label{eq:matching_light_loop_subtraction}
\end{equation}
The function $L$ can contain an infrared pole, $\log(\mu^2/(-s))$, and the corresponding threshold discontinuity. Light states and already matched lower-order interactions generate it on both sides. Subtracting $L$ leaves the one-loop coefficient $C_{\mathcal B}^{(1)}=h_0$. The hard-region expansion thus identifies the local matching contribution, and cancellation of the common soft term checks the subtraction. To calculate the hard remainder, we turn to cuts and dispersion relations.

\subsection{Loop matching from cuts and dispersion}

The hard remainder can be obtained without evaluating every loop diagram separately. We compare two uses of on-shell data. Generalized unitarity first reconstructs the master-integral coefficients, after which a low-energy expansion gives the matching contribution. Momentum-dilation dispersion instead selects one low-energy order directly from poles and discontinuities. The difference is which intermediate information is reconstructed, not which EFT coefficient is being matched.

At one loop, generalized unitarity starts from the scalar-master decomposition
\begin{equation}
  \mathcal A^{(1)} = \sum_k c_k I_k+R .
  \label{eq:pv_decomp_matching_revised}
\end{equation}

The masters $I_k$ are known scalar boxes, triangles, bubbles, and tadpoles; the unknowns are their kinematic coefficients $c_k$ and the rational remainder $R$ not carried by them. Tadpoles and kinematically independent bubbles have no discontinuity in an external scattering invariant and need separate treatment, discussed in Subsec.~\ref{subsec:d-dimensional-double-cuts}. For a cut-carrying master, a physical-channel discontinuity fixes its coefficient once contributions from other masters sharing that cut have been separated. In a two-particle channel with total momentum $P$, unitarity gives
\begin{equation}
  \begin{aligned}
    \operatorname{Disc}_{P^2}\mathcal A^{(1)}
    ={}&
    i\sum_X\frac{1}{S_X}
    \int d\mathrm{LIPS}(\ell_1,\ell_2;P) \\
    &\times
    \mathcal A_{\rm L}^{(0)}(\mathrm{in}\to X)
    \mathcal A_{\rm R}^{(0)}(\mathrm{out}\to X)^* .
  \end{aligned}
  \label{eq:unitarity_two_particle_cut}
\end{equation}
We define $\operatorname{Disc}\mathcal A\equiv\mathcal A(P^2+i0)-\mathcal A(P^2-i0)$, using $S=1+iT$ as above. The two-particle states $X=(\ell_1,\ell_2)$ are summed over species, helicities, and internal quantum numbers. Their identical-particle symmetry factor is $S_X$, and $d\mathrm{LIPS}$ is the Lorentz-invariant phase-space measure. The tree amplitudes use physical in/out kinematics; writing both in all-outgoing form requires crossing the cut states on the conjugate side. These products replace a loop discontinuity by simpler tree amplitudes. Different cuts distinguish the master topologies. On a shared double cut, box and triangle contributions must be subtracted before extracting the bubble coefficient~\cite{Bern:1994zx,Britto:2004nc,Ossola:2006us,Badger:2008cm}. We then reconstruct the masters, expand below heavy thresholds, combine with the EFT amplitude, and project onto the physical basis. These further steps are needed to turn cut data into Wilson coefficients. Four-dimensional cuts can miss rational terms, whose dimensional completion is discussed in Subsec.~\ref{subsec:d-dimensional-double-cuts}.

A lepton-dipole example shows that this decomposition can reveal a zero before the full loop amplitude is reconstructed. The local helicity structure is allowed; the cancellation arises between two heavy-state cuts. Here $\ell$ denotes the Standard Model lepton doublet, not loop momentum, and $e$ denotes the charged-lepton singlet. In two-component notation, the local dipole amplitude with a negative-helicity photon is
\begin{equation}
  \mathcal A_{\rm dipole} (1_\ell,2_e,3_{\gamma^-},4_H) = \frac{C_\gamma}{M^2}\,q_e
  \langle13\rangle\langle23\rangle .
  \label{eq:dipole_matching_example_revised}
\end{equation}

Here $M$ is only the reference scale used to make $C_\gamma$ dimensionless. For this benchmark we follow the photon-vertex normalization of Ref.~\cite{DelleRose:2022ygn}, $\mathcal L_{\rm int}=(q_e/\sqrt2)A_\mu\bar f\gamma^\mu f$; the charge factor and dipole coefficient must be converted together when another normalization is used. The example of Ref.~\cite{DelleRose:2022ygn} adds a vector-like singlet $S$ and doublet $L$ with masses $M_S$ and $M_L$. The relevant Weyl interactions are

\begin{equation}
  \mathcal L\supset -y_L\ell S\widetilde H-y_R L e H-y'_V L S\widetilde H
  -M_S\,SS^c-M_L\,LL^c+\mathrm{h.c.}, \qquad \widetilde H=i\sigma_2H^* ,
  \label{eq:dipole_vectorlike_interactions}
\end{equation}

where Lorentz and gauge contractions are suppressed, and the alternative coupling $y_V\widetilde H^\dagger L^cS^c$ is set to zero. As in the source calculation, the Yukawa couplings are taken real and the tree-level light-lepton Yukawa coupling is set to zero. The limit $p_H\to0$ is used only to extract the local dipole coefficient. In that limit, heavy lines adjacent to the zero-momentum Higgs insertion carry the same momentum; if $M_S\ne M_L$, they cannot both satisfy their on-shell conditions. The relevant box cut therefore vanishes. In this infrared-finite configuration the associated triangle coefficient also vanishes, leaving the two heavy--light bubble cuts. The cut that places $S$ on shell gives

\begin{equation}
  \frac{\Delta C_\gamma^{(S)}}{M^2} = \frac{y_Ly_Ry'_V}{32\pi^2(M_S^2-M_L^2)} .
  \label{eq:dipole_natural_zero_s_cut}
\end{equation}

The $L$-cut is obtained by the simultaneous relabeling $S\leftrightarrow L$, $M_S\leftrightarrow M_L$, and $\ell\leftrightarrow e$. The numerator is unchanged but $M_S^2-M_L^2$ changes sign, so the two bubble contributions obey

\begin{equation}
  \Delta C_\gamma^{(S)}+\Delta C_\gamma^{(L)} =0 .
  \label{eq:dipole_natural_zero_sum}
\end{equation}

Thus the allowed dipole polynomial receives two equal and opposite coefficients. The zero follows from the relation between the cuts, not from the absence of a local dipole structure. It applies to the stated $y'_V$ sector; other vector-like lepton couplings generate different cuts and need a separate matching calculation.

The master-integral route reconstructs more information than is needed for a single derivative order. A dispersion relation can target that order without first assembling the full master-integral representation. For massless light external states, scale every independent Mandelstam invariant by the same complex parameter $z$, holding invariant ratios and internal heavy masses fixed~\cite{DeAngelis:2023bmd}:

\begin{equation}
  s_I\longrightarrow z\,s_I, \qquad \mathcal A(s_I)\longrightarrow\mathcal A(z).
  \label{eq:momentum_dilation_revised}
\end{equation}

This converts the low-energy expansion into an expansion in one variable. For scalars at fixed loop order, write $\mathcal A_{\rm local}(z)=\sum_{n\geq0}z^n\mathcal A_{\rm local}^{(n)}$. For spinning states, the amplitude is first decomposed into independent homogeneous spinor tensors and invariant coefficient functions. Both types of external spinor scale as $z^{1/4}$ and each bracket as $z^{1/2}$. Factoring out the tensor's known scaling leaves an integer Mandelstam degree $n$ for each coefficient function. The following contour formulas apply to those functions separately. Cauchy's formula selects one analytic local term:

\begin{equation}
  \mathcal A_{\rm local}^{(n)} = \operatorname*{Res}_{z=0} \frac{\mathcal A_{\rm local}(z)}{z^{n+1}} .
  \label{eq:dilation_residue_revised}
\end{equation}

The local series is analytic, but the unexpanded loop amplitude need not be: a light threshold at $z=0$ leaves terms such as $z^n\log(-z)$ even after massless poles are removed. A regulated contour avoids taking a Taylor coefficient at that branch point. Center it at $z=-\delta$, with $\delta>0$, use the kernel $(z+\delta)^{-n-1}$, and match the full-theory and EFT contour integrals~\cite{DeAngelis:2023bmd}.

Common massless poles cancel between the two theories. The order of limits then matters for the loop contours. For massless light states in dimensional regularization, the limit $\delta\to0$ is taken where the EFT integrals over $z$ converge, followed by analytic continuation to $D=4-2\epsilon$ near four dimensions. The EFT-loop contour contribution then vanishes; this does not set the EFT amplitude at fixed momentum to zero. The expansion in $\epsilon$ is performed only after these operations.

Deforming this regulated contour relates the desired low-energy coefficient to the singularities of the full theory. Heavy one-particle poles occur at $z_*=M_I^2/s_I$, multiparticle states give cuts, and large-$z$ behavior can leave a boundary term. The source derivation uses form factors with timelike momentum injected by a local operator, placing physical-sheet cuts on the positive $z$ axis. In scattering amplitudes, crossing and analytic continuation fix their locations and orientations. Cancelling the common infrared terms gives the schematic matching formula

\begin{equation}
  \begin{aligned}
    \mathcal A_{\rm EFT}^{(n)}={}&-
    \sum_{\mathrm{poles}}
    \operatorname*{Res}_{z=z_*}\frac{\mathcal A_{\rm full}(z)}{z^{n+1}}\\
    &+\frac{1}{2\pi i}
    \int_{\mathrm{cuts}}\frac{dz}{z^{n+1}}
    \operatorname{Disc}_z\mathcal A_{\rm full}(z)
    +\mathcal A_\infty^{(n)}.
  \end{aligned}
  \label{eq:dilation_matching_master_revised}
\end{equation}
The pole term uses factorization data; the cut term uses discontinuities through lower-point products such as Eq.~\eqref{eq:unitarity_two_particle_cut}. The boundary term $\mathcal A_\infty^{(n)}$ has a vanishing loop part in the massless, dimensionally regulated prescription of Ref.~\cite{DeAngelis:2023bmd}. Equation~\eqref{eq:dilation_matching_master_revised} uses unshifted kernels only with the ordered limit specified above. It extracts a derivative order without reconstructing the full loop amplitude. A light mass or dimensionful infrared regulator requires retaining the EFT contour contribution, as in Eq.~\eqref{eq:one_loop_matching_difference}. For massive external states, a separate dilation must preserve their on-shell conditions; Eq.~\eqref{eq:momentum_dilation_revised} does not do so at fixed masses.

A scalar bubble illustrates how a single cut gives a sequence of local contacts. Take a massless scalar $\phi$ and a heavy scalar $\Phi$ of mass $M$, with constant tree amplitude $\mathcal A(\phi\phi\phi\Phi)=g_4$. The mixed $\phi\Phi$ cut starts at $s'=M^2$, where $s'=zs$ in the physical $s$ channel. Its integrated two-body phase space is $(1-M^2/s')/(8\pi)$. Since the two cut particles are distinct, there is no identical-particle symmetry factor. Equation~\eqref{eq:unitarity_two_particle_cut} therefore gives $\operatorname{Disc}\mathcal A_s^{(1)} =i g_4^2(1-M^2/s')/(8\pi)$ above threshold. The dispersion integral selects the spectral moment
\[
  \begin{aligned}
    \int_{M^2}^{\infty}\frac{ds'}{(s')^{n+1}}
    \left(1-\frac{M^2}{s'}\right)
    &=\frac{1}{M^{2n}}\left(\frac1n-\frac1{n+1}\right)\\
    &=\frac{1}{M^{2n}n(n+1)},\qquad n>0.
  \end{aligned}
\]
Multiplying by $g_4^2s^n/(16\pi^2)$ and adding the crossed channels gives~\cite{DeAngelis:2023bmd}
\begin{equation}
  \mathcal A_{\rm EFT,4}^{(1,n)} = \frac{g_4^2}{16\pi^2n(n+1)} \sum_{x\in\{s,t,u\}} \left(\frac{x}{M^2}\right)^n .
  \label{eq:scalar_bubble_tower_revised}
\end{equation}

The kernel weights the same spectral density differently for each $n$, so no new cut calculation is needed at each derivative order. The superscript $(1,n)$ labels one loop and polynomial degree $n$. At $n=1$, the sum vanishes by $s+t+u=0$. The first nonzero derivative term is $n=2$, $g_4^2(s^2+t^2+u^2)/(96\pi^2M^4)$. At $n=0$, the spectral integral instead behaves as $\int^\infty ds'/s'$ at its upper endpoint and is logarithmically UV divergent. The marginal $\phi^4$ coefficient therefore needs dimensional regularization and subtraction; it cannot be obtained by substituting $n=0$ into the finite-moment formula.

In this massless, dimensionally regulated example, the EFT-loop contours are scaleless and no explicit EFT integral remains. Light masses or a different infrared regulator would require keeping that integral in the subtraction.

\subsection{Dimensional sewing and rational terms}
\label{subsec:d-dimensional-double-cuts}

We construct physical amplitude bases with four-dimensional external states, but regulate loop integrals in $D=4-2\epsilon$ dimensions. Even when a cut determines the coefficient of a bubble at $\epsilon=0$, a strictly four-dimensional calculation can miss a finite rational term after integration~\cite{Bern:2010qa}. To see why, consider a cut coefficient $c=c_0+\epsilon c_1$ multiplying a divergent master $I=I_{-1}/\epsilon+I_0$:
\begin{equation}
  cI =\frac{c_0I_{-1}}{\epsilon}+c_0I_0+c_1I_{-1} +\mathcal O(\epsilon).
  \label{eq:matching_finite_rational_term}
\end{equation}
The pole converts the order-$\epsilon$ coefficient into the finite term $c_1I_{-1}$. Taking the four-dimensional limit of the cut before integration sets $c_1$ aside and loses this term.

Dimensional sewing retains both the extra-dimensional momentum and the internal-state algebra. The momentum part can be handled with four-dimensional spinors: split the internal momentum into a four-dimensional part and an orthogonal $(-2\epsilon)$-dimensional part:
\begin{equation}
  \ell=\bar\ell+\widetilde\ell, \qquad \bar\ell\cdot\widetilde\ell=0, \qquad
  \widetilde\ell^{\,2}=-\widetilde\mu^2, \qquad \ell^2=m^2\ \Longrightarrow\ \bar\ell^{\,2}=m^2+\widetilde\mu^2 .
  \label{eq:matching_dimensional_mass_shift}
\end{equation}

Here $D=4-2\epsilon$ and $\widetilde\mu^2$ is an integration variable, not the renormalization scale $\mu$. A cut line of mass $m$ therefore has four-dimensional kinematics with effective mass squared $m^2+\widetilde\mu^2$; the physical external masses are unchanged. This shift accounts for the momentum decomposition. The numerator and state sum must still use the chosen dimensional scheme, since the internal polarizations can supply order-$\epsilon$ terms independently of the mass shift.

\begin{figure}[htbp]
  \centering
  \includegraphics[width=0.88\linewidth]{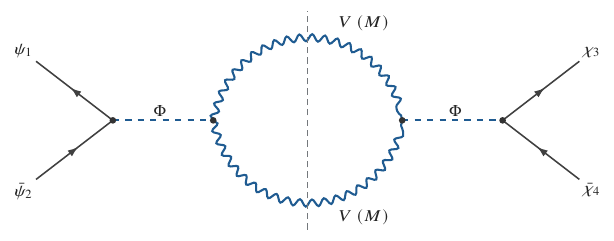}
  \caption{Two-vector cut of the heavy-scalar self-energy contribution to four-fermion matching. The blue dashed segments are scalar propagators $\Phi$, and the blue wavy lines are the two heavy vectors $V$, with both heavy masses equal to $M$. The vertical dashed line puts the two vectors on shell, separating the graph into the two tree amplitudes whose $D$-dimensional polarization sums enter Eq.~\eqref{eq:massive_vector_d_dimensional_bubble_coefficient}.}
  \label{fig:matching_vector_self_energy_cut}
\end{figure}

The internal polarization sum is the source of the finite term in the following example. Add a real massive vector $V_\mu$ to the heavy-scalar model of Subsec.~\ref{subsec:matching-hard-soft}. With canonical kinetic terms, take both heavy masses to be $M$ and the interactions~\cite{Dong:2025EffOnshell}
\[
  \mathcal L_{\rm int} =-g\Phi V_\mu V^\mu -g_1\Phi\bar\psi\psi-g_2\Phi\bar\chi\chi .
\]
Here $[g]=1$, while $g_1,g_2$ are dimensionless. Consider the same massless external states $\psi^-_1\bar\psi^-_2\chi^-_3\bar\chi^-_4$ and $s=(p_1+p_2)^2$. Two vector lines form a self-energy bubble on the exchanged $\Phi$ propagator. The $s$-channel cut sews the trees $\psi\bar\psi\to VV$ and $\chi\bar\chi\to VV$; its threshold is $s=4M^2$. Figure~\ref{fig:matching_vector_self_energy_cut} shows this contribution and its two-particle cut.
Each tree contains one scalar propagator. We extract the common factor
\[
  \frac{2g^2g_1g_2\langle12\rangle\langle34\rangle}{(s-M^2)^2}.
\]
Each $\Phi VV$ vertex supplies a factor $2g$, and the identical-vector loop has symmetry factor $1/2$, giving the displayed $2g^2$. The overall loop normalization is also removed. The coefficient below is therefore a reduced, dimensionless vector-state contraction, not the full amplitude coefficient.

On the cut, $\ell_1+\ell_2=p_1+p_2$ and $\ell_1^2=\ell_2^2=M^2$, so $\ell_1\!\cdot\ell_2=(s-2M^2)/2$. Contracting the massive-vector polarization sums in the $D$-dimensional internal-state prescription gives
\[
  \left(-g_{[D]}^{\mu\nu} +\frac{\ell_1^\mu\ell_1^\nu}{M^2}\right) \left(-g^{[D]}_{\mu\nu}
  +\frac{\ell_{2\mu}\ell_{2\nu}}{M^2}\right) =D-2+\frac{(\ell_1\!\cdot\ell_2)^2}{M^4}.
\]
Here $g_{[D]\,\mu}{}^\mu=D$. After reduction and channel projection, this contraction multiplies the equal-mass scalar bubble $I_2(s;M^2,M^2)$, giving the reduced coefficient
\begin{equation}
  c_2(D) =D-1-\frac{s}{M^2}+\frac{s^2}{4M^4} =3-2\epsilon-\frac{s}{M^2}+\frac{s^2}{4M^4}.
  \label{eq:massive_vector_d_dimensional_bubble_coefficient}
\end{equation}
A pole $I_{-1}/\epsilon$ in that bubble combines with the $-2\epsilon$ coefficient to leave $-2I_{-1}$, multiplied by the same extracted factors. Setting $D=4$ before integration loses this finite term. It comes from the internal-state contraction, without adding a physical external polarization. Below the heavy pole, expanding $(s-M^2)^{-2}$ turns this term into local four-fermion contributions proportional to $\mathcal B_{4f}$ and its derivative dressings. Thus a term invisible to the strictly four-dimensional cut can shift the matching coefficients.

In a general channel the sewn trees need not isolate a single bubble as they do here. Restoring the cut propagators gives an integrand that can be reduced to the common scalar-integral basis. Contributions from boxes and triangles sharing a double cut are subtracted before assigning the rest to the bubble. This separation is performed before the four-dimensional limit, so the rational terms retain the dimensional coefficients of their parent integrals~\cite{Dong:2025EffOnshell}.

Keeping the dimensional cut data does not fix contributions with no discontinuity in a variable scattering invariant. Tadpoles and kinematically independent bubbles (KIBs) require a separate local subtraction prescription. For massless external legs, one on-shell-like prescription absorbs tadpoles into local counterterms and uses the equal-mass bubble at $p^2=0$ as a subtraction constant ~\cite{Dong:2025EffOnshell}:
\begin{equation}
  I_2(p^2;M^2,M^2) \longrightarrow I_2(p^2;M^2,M^2)-I_2(0;M^2,M^2).
  \label{eq:kib_subtraction_revised}
\end{equation}
The subtraction changes the constant part of the bubble but leaves its discontinuity and momentum dependence intact. A different subtraction point or tadpole convention changes the finite local terms, so coefficients can be compared only after the corresponding scheme conversion. With this prescription fixed, the hard expansion and the EFT subtraction give the local remainder to be projected onto the physical basis.

\subsection{Physical-basis projection}
\label{subsec:matching-algorithm}

Extracting a new $n$-point coefficient requires two steps. First, isolate the local $n$-point remainder by accounting for the propagation already predicted by lower-point matching. Then express that remainder in an independent basis with fixed normalization. The first step matters even after the hard expansion: a matched lower-point interaction can still be joined to another vertex by a light propagator. The reducible pole part has the form
\begin{equation}
  \mathcal A_n^{\rm red} = -\sum_{P,\,X} \mathcal A_{\rm L}(\ldots,P^X) \frac{1}{P^2-m_X^2}
  \mathcal A_{\rm R}((-P)^{\bar X},\ldots),
  \label{eq:matching_reducible_pole_subtraction}
\end{equation}
where $P$ runs over factorization channels and $X$ over intermediate light states, with crossed state $\bar X$. The sign follows from $(i\mathcal A_{\rm L})\,i/(P^2-m_X^2)\,(i\mathcal A_{\rm R})$ in the convention $S=1+iT$. Two-point matching fixes $m_X$ and the residue normalization. Lower-point matching supplies the two subamplitudes, including the loop-order assignments that contribute at the order in question.

This formula specifies the poles, not the analytic terms. A numerator proportional to $P^2-m_X^2$ cancels the propagator and leaves a local term. Reducible diagrams, including those induced by field redefinitions, can therefore matter even when the final answer is a contact. In the chosen matching convention, the common pole part cancels between the two theories, while any surviving analytic difference enters the local remainder~\cite{LiZhou:2023OnshellMatching}.

Locality does not yet make the remaining structures independent. Momentum identities, statistics, and internal symmetries can relate them. A scalar example shows this reduction without any spinor or gauge tensors.

For four identical massless scalars, the first two nonzero derivative structures that are fully crossing symmetric can be chosen as

\begin{equation}
  \mathcal B^{(8)}=s^2+t^2+u^2, \qquad \mathcal B^{(10)}=stu .
  \label{eq:scalar_matching_projection_basis}
\end{equation}
The superscripts give the canonical dimensions of the four-scalar operators. A hard calculation might return
\begin{equation}
  \mathcal A_{\rm hard} = \frac{a}{M^4}(s^2+t^2+u^2) + \frac{1}{M^6} \left[b\,stu+c\,(s^3+t^3+u^3)\right]
  +\mathcal O(M^{-8}).
  \label{eq:scalar_matching_projection_raw}
\end{equation}

where $a$, $b$, and $c$ are dimensionless after the displayed powers of $M$ have been extracted. Momentum conservation and the massless on-shell conditions imply $s+t+u=0$, and hence

\begin{equation}
  s^3+t^3+u^3=3stu,
  \label{eq:mandelstam_projection_identity}
\end{equation}

so the independent coefficients are

\begin{equation}
  C^{(8)}=\frac{a}{M^4}, \qquad C^{(10)}=\frac{b+3c}{M^6}.
  \label{eq:scalar_matching_projected_coefficients}
\end{equation}
Only $b+3c$ can be read from an on-shell amplitude at dimension ten. Treating $stu$ and $s^3+t^3+u^3$ as two independent directions would leave an artificial ambiguity between $b$ and $c$. For spinning particles, the reduction also uses spinor identities and separates the allowed little-group and internal-symmetry tensors.

The $H^\dagger HGG$ example shows why the projection is performed in definite helicity sectors. Legs 1 and 2 are $H$ and $H^\dagger$; legs 3 and 4 are gluons, whose helicities label the subscripts. Suppressing the common weak and color singlet tensors, the local remainder after subtraction can start with
\begin{equation}
  \mathcal A_{\rm hard}^{HHgg}
  :\quad
  \begin{aligned}
    \mathcal A_{++}&=a_{++}[34]^2+\cdots,\\
    \mathcal A_{--}&=a_{--}\langle34\rangle^2+\cdots,\\
    \mathcal A_{-+}&=a_{-+}\langle3|p_1|4]^2+\cdots .
  \end{aligned}
  \label{eq:hhgg_matching_projection}
\end{equation}
The square- and angle-bracket structures give the $++$ and $--$ dimension-six contacts; Eq.~\eqref{eq:hhgg_helicity_dictionary} rotates their coefficients into the CP-even and CP-odd combinations $C_{HG}$ and $C_{H\widetilde G}$. The mixed-helicity polynomial $\langle3|p_1|4]^2$ needs two more powers of momentum and first occurs at dimension eight. Mandelstam dressings of the equal-helicity contacts also raise the dimension.

These projections assume the finite local remainder has already been assembled in the chosen scheme. An $\mathcal O(\epsilon)$ evanescent structure multiplying a $1/\epsilon$ pole can survive in the finite local remainder. The evanescent prescription, tadpole/KIB convention, parameter redefinitions, and target basis must therefore be fixed at this stage. Converting the resulting coefficients to another basis for the same physical amplitudes is a separate step, as discussed in Subsec.~\ref{subsec:regulated-loop-bases}.

When the basis is large, exact kinematic evaluations can replace symbolic reduction of the polynomial. We evaluate the local remainder and each normalized basis element at the same on-shell momenta. Rational solutions of the on-shell and momentum-conservation constraints allow exact arithmetic; complex momenta can avoid degenerate helicity configurations. The $N_{\rm pt}$ evaluations give the linear system

\begin{equation}
  \mathcal A_{\rm match}^{\rm local}(p^{(a)}) = \sum_i C_i\,\mathcal B_i(p^{(a)}),
  \qquad a=1,\ldots,N_{\rm pt}.
  \label{eq:rational_kinematics_matching_system}
\end{equation}

Here $p^{(a)}$ denotes the $a$-th exact kinematic point. The matrix $B_{ai}=\mathcal B_i(p^{(a)})$ must have full column rank, requiring at least as many independent evaluations as basis elements. Extra points test the solution and can expose structures outside the declared span. They test consistency rather than prove completeness, which follows from the analytic basis construction~\cite{Chala:2024EfficientOnshell}.

The numerical values refer to the chosen amplitude normalization, operator basis and order in the heavy-mass expansion. Even with the same four-dimensional basis, calculations in different subtraction schemes can require a finite conversion.

\section{On-shell renormalization group evolution}
\label{sec:rge-onshell}

A Wilson coefficient can vanish at the matching scale \(M\) and still contribute to a measurement at a lower scale \(\mu\). Other operators can generate it through mixing in the light-field EFT, as in dimension-six Higgs analyses~\cite{Elias-Miro:2013mua}. At one loop, the logarithms that govern this evolution can be extracted by sewing a tree form factor to a tree amplitude across a two-particle cut~\cite{Baratella:2020dvw}. The form factor identifies the operator inserted on one side of the cut. To read off the mixing into a second operator we must separate the infrared contribution and project the local UV pole onto its matrix element.

\subsection{Renormalization conventions}
\label{subsec:form-factor-rge}

When operators mix, the scale dependence of the coefficients cancels that of the matrix elements in the sum over operators; an individual term in that sum need not be invariant. To fix the direction of mixing, take the operators and Wilson coefficients as column vectors, so the interaction has the form $C^T\mathcal O$. In \(D=4-2\epsilon\) dimensions, the renormalized EFT Lagrangian is
\begin{equation}
  \mathcal L_{\rm EFT} =\mathcal L_{\rm light} +\sum_i C_i(\mu)\,\mathcal O_i(\mu).
  \label{eq:rge_eft_lagrangian_convention}
\end{equation}

Here \(C_i\) multiplies the renormalized operator \(\mathcal O_i\). Define the operator counterterm matrix by

\begin{equation}
  \mathcal O_{i,0}=Z_{ij}\mathcal O_j(\mu), \qquad Z_{ij}=\delta_{ij}+\frac{Z^{(1)}_{ij}}{\epsilon}+\cdots,
  \label{eq:rge_operator_counterterm_convention}
\end{equation}

At fixed bare quantities, differentiation of $\mathcal O_0=Z\mathcal O$ gives $\mu\,d\mathcal O/d\mu=-Z^{-1}(\mu\,dZ/d\mu)\mathcal O$. Invariance of $C^T\mathcal O$ then fixes the sign and index order of the coefficient equation:

\begin{equation}
  \gamma_{ij} \equiv \left(Z^{-1}\mu\frac{dZ}{d\mu}\right)_{ji}, \qquad \mu\frac{dC_i}{d\mu}=\gamma_{ij}C_j.
  \label{eq:rge_coefficient_equation}
\end{equation}
Thus $\gamma_{ij}$ measures the contribution of source coefficient $C_j$ to the running of target coefficient $C_i$.

If \(\gamma_{ij}\) is held fixed at its leading perturbative value, integration between the matching scale \(M\) and the measurement scale \(\mu\) gives

\begin{equation}
  C_i(\mu) =C_i(M) +\gamma_{ij}C_j(M) \log\frac{\mu}{M}+\cdots.
  \label{eq:rge_matching_to_running}
\end{equation}
For example, if $C_i(M)=0$ and only source $C_j(M)$ contributes to its running, the logarithmic term is the leading value of $C_i(\mu)$. Its sign relative to $\gamma_{ij}C_j(M)$ is negative for $\mu<M$. To resum the logarithms, solve the evolution equation with the running marginal couplings included in $\gamma_{ij}$. For a coupling $g$, this running is determined by $\beta_g=\mu\,dg/d\mu$.

\begin{figure}[htbp]
  \centering
  \includegraphics[width=0.76\linewidth]{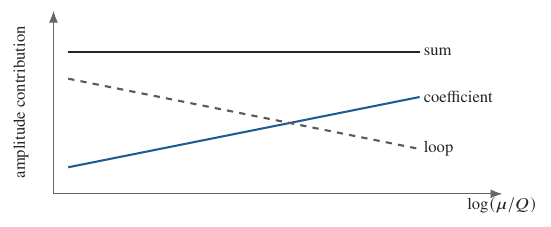}
  \caption{Schematic cancellation of renormalization-scale dependence at fixed perturbative order. The Wilson-coefficient contribution and the renormalized loop contribution have compensating logarithms of $\mu/Q$, where $Q$ is a fixed physical scale. Their sum is independent of $\mu$ through the retained order. The vertical normalization is arbitrary.}
  \label{fig:rge_scale_cancellation}
\end{figure}

The running of an individual coefficient depends on the basis and subtraction scheme. In a physical amplitude the scale dependence cancels after summing over the mixing operators,

\begin{equation}
  \mu\frac{d}{d\mu} \left[ \sum_i C_i(\mu)\, \mathcal A_{\mathcal O_i}(\mu) \right]=0.
  \label{eq:rge_physical_amplitude_invariance}
\end{equation}
Figure~\ref{fig:rge_scale_cancellation} illustrates this cancellation for a fixed-order amplitude component.

Here $\mathcal A_{\mathcal O_i}$ is the renormalized matrix element of the insertion without its coefficient. Heavy-particle effects are encoded in the boundary values $C_i(M)$; the ultraviolet poles that determine their subsequent evolution are calculated in the light-field theory.

The pure Yang--Mills beta function provides a simple benchmark for comparing the conventional and on-shell extractions. In a conventional calculation, \(Z_{ij}\) is extracted from Green functions in a counterterm space closed under renormalization. That space may contain gauge-dependent representatives, EOM redundancies, and evanescent structures before reduction to a physical operator basis. The complete dimension-six SMEFT calculation follows this route~\cite{Jenkins:2013zja,Jenkins:2013wua,Alonso:2013hga}. For the Yang--Mills benchmark, the background-field Ward identity $Z_g Z_A^{1/2}=1$ relates coupling renormalization to that of the background gauge field. Here $Z_g$ and $Z_A$ are the corresponding renormalization factors, and \(C_A\) below is the quadratic Casimir of the adjoint representation. In the modified minimal subtraction \(\bigl(\overline{\mathrm{MS}}\bigr)\) scheme, the transverse background-field two-point function yields
\begin{equation}
  Z_A =1+\frac{g^2}{16\pi^2} \frac{11C_A}{3\epsilon}+\cdots.
  \label{eq:ym_conventional_z_factors}
\end{equation}
The Ward identity now gives $g_0^2=\mu^{2\epsilon}g^2/Z_A$ up to a scale-independent convention factor. Holding $g_0$ fixed and differentiating before taking $\epsilon\to0$ gives
\begin{equation}
  \mu\frac{dg^2}{d\mu} =-\frac{2g^4}{16\pi^2}\frac{11C_A}{3} +\mathcal O(g^6),
  \label{eq:ym_beta_conventional}
\end{equation}
The negative coefficient is the reference value for the on-shell calculation~\cite{Caron-Huot:2016cwu}. In that calculation the intermediate states are physical, and the main step is to separate the ultraviolet running from infrared singularities.

\subsection{Form factors and unitarity cuts}
\label{subsec:rge-onshell-form-factors}

The cut must distinguish which local interaction is inserted from how its outgoing particles scatter. The form factor supplies the first piece: it is the matrix element for $\mathcal O$ to create an on-shell state from the vacuum,
\begin{equation}
  F_{\mathcal O}(1,\ldots,n) =\langle p_1,\ldots,p_n|\mathcal O(0)|0\rangle .
  \label{eq:rge_form_factor_definition}
\end{equation}
The external labels include momentum, helicity, species, and internal quantum numbers. Unlike a scattering amplitude with no insertion, this matrix element allows the operator to inject momentum $q=\sum_i p_i$. In a massless theory, a logarithm such as $\log(-q^2/\mu^2)$ relates two operations: varying $\mu$ probes its scale dependence, while crossing the timelike cut probes the same coefficient through its discontinuity. Let $F$ collect the form factors coupled by unitarity and let $S$ act on their on-shell states. The dilatation operator \(\mathcal D=\sum_i p_i^\mu\partial/\partial p_i^\mu\) generates a common complex rescaling of the external momenta. Analytic continuation around that rescaling cut, combined with \(F=S F^*\), gives~\cite{Caron-Huot:2016cwu}
\begin{equation}
  e^{-i\pi \mathcal D}F^*=S F^*.
  \label{eq:smatrix_dilatation_revised}
\end{equation}
Here $F^*$ is the anti-time-ordered form factor, not the result of conjugating only the external spinor polynomial. The left-hand side continues it across the cut; the right-hand side implements that change by scattering physical states.

\begin{figure}[htbp]
  \centering
  \includegraphics[width=0.58\linewidth]{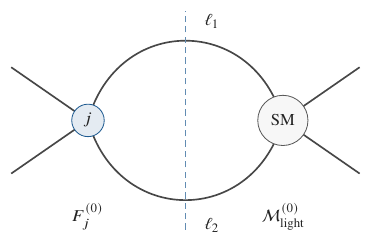}
  \caption{Representative two-particle contribution to the convolution $\mathcal M^{(0)}\otimes F_j^{(0)}$. The blue circle marks the source operator insertion $\mathcal O_j$ and the gray circle denotes the complete renormalizable light-theory tree amplitude. The vertical dashed line cuts the two intermediate states, whose species, helicities, and internal quantum numbers are summed and whose phase space is integrated.}
  \label{fig:form_factor_two_particle_cut}
\end{figure}

For the one-loop relation, consider a minimal form factor: its tree matrix element has the smallest external multiplicity at which the operator contributes. Take its tree normalization to be independent of the marginal couplings, so that $\beta_g\partial_g F^{(0)}$ drops out of the Callan--Symanzik equation. If infrared (IR) evolution is multiplicative, write it as $\gamma_{\rm IR}$ and denote the ultraviolet anomalous dimension of the insertion by $\gamma_{\mathcal O}$. The common rescaling acts on the logarithms as $-\mu\partial_\mu$ at fixed couplings. After the tree scaling has been factored out, expanding $S=1+i\mathcal M$ gives
\begin{equation}
  \left(\gamma_{\mathcal O}^{(1)} -\gamma_{\rm IR}^{(1)}\right)F_{\mathcal O}^{(0)}
  =-\frac{1}{\pi}\, \mathcal M^{(0)}\otimes F_{\mathcal O}^{(0)}.
  \label{eq:form_factor_master_revised}
\end{equation}
Figure~\ref{fig:form_factor_two_particle_cut} shows the two tree objects sewn in the convolution.

The convolution sums physical intermediate states and integrates their Lorentz-invariant phase space. It gives the difference $\gamma_{\mathcal O}^{(1)}-\gamma_{\rm IR}^{(1)}$ after multiplication by the prefactor and projection onto the tree form factor, so the cut alone is not the UV answer. In gauge theories, for example, collinear configurations can produce singular angular endpoints even for a UV-finite insertion. If the tree form factor depends on $g$, retain the $\beta_g\partial_g$ term; if the IR evolution correlates color structures, treat $\gamma_{\rm IR}$ as a matrix on the form-factor vector. When several operators share the external states, the UV result for a source is resolved into their independent tree form factors, giving one column of the mixing matrix.

For the Yang--Mills benchmark the convolution reduces to a two-gluon phase-space integral. In its center-of-momentum frame, the energy of each cut gluon is fixed; only the direction of the pair is integrated. Take the external spinors as a reference pair and rotate them while holding $p_1+p_2=p_{1'}+p_{2'}$ fixed:
\begin{equation}
  \begin{pmatrix}|1'\rangle\\ |2'\rangle\end{pmatrix}
  =
  \begin{pmatrix}
    \cos\theta&-e^{i\phi}\sin\theta\\
    e^{-i\phi}\sin\theta&\cos\theta
  \end{pmatrix}
  \begin{pmatrix}|1\rangle\\ |2\rangle\end{pmatrix}.
  \label{eq:ym_form_factor_phase_space}
\end{equation}

The square spinors undergo the conjugate rotation, so both intermediate momenta remain real on the physical integration contour. The normalized angular measure is

\begin{equation}
  \int\frac{d\Omega}{4\pi} =\int_0^{2\pi}\frac{d\phi}{2\pi} \int_0^{\pi/2}2\sin\theta\cos\theta\,d\theta.
  \label{eq:ym_form_factor_phase_space_measure}
\end{equation}
The physical polar angle is $2\theta$, so the limits $\theta=0$ and $\theta=\pi/2$ align the cut gluons with the reference pair in the original and exchanged order, respectively. The azimuthal average keeps only terms with zero net $\phi$ phase.

For the Yang--Mills beta function, the inserted operator is the Lagrangian density. Let \(A,B\) be adjoint color indices. With \(\mathcal L=-G^A_{\mu\nu}G^{A\mu\nu}/(4g^2)\), the two-negative-helicity tree form factor is
\begin{equation}
  F_{\mathcal L}^{(0)}(1_-^A,2_-^B) =\frac12\delta^{AB}\langle12\rangle^2.
  \label{eq:ym_lagrangian_form_factor}
\end{equation}
The color singlet and helicity weight are carried by $\delta^{AB}$ and $\langle12\rangle^2$, respectively. Sewing this form factor to the four-gluon tree amplitude gives the angular factor $1/(\sin^2\theta\cos^2\theta)$. The two endpoints are infrared, so we use the conserved stress tensor as a reference insertion: its UV anomalous dimension vanishes, but its two-gluon form factor has the same IR anomalous dimension. Normalize each convolution by its own tree form factor before taking their difference. The stress-tensor contribution then subtracts $(\cos^8\theta+\sin^8\theta)/(\cos^2\theta\sin^2\theta)$, cancelling both endpoint singularities~\cite{Caron-Huot:2016cwu}:
\begin{equation}
  \begin{aligned}
    \gamma_{\mathcal L}^{(1)}
    &=-\frac{2g^2C_A}{16\pi^2}
    \int_0^{\pi/2}
    2\sin\theta\cos\theta\,d\theta\,
    \frac{1-\cos^8\theta-\sin^8\theta}
    {\cos^2\theta\sin^2\theta}
    \\
    &=-\frac{2g^2}{16\pi^2}\frac{11C_A}{3}.
    \label{eq:ym_form_factor_gamma}
  \end{aligned}
\end{equation}
The integral can now be done directly: $x=\sin^2\theta$ turns the subtracted angular factor into $4-2x(1-x)$ on $0\le x\le1$, which integrates to $11/3$. To convert the running of the Lagrangian insertion into that of the coupling, write $\beta(g^2)=\mu\,dg^2/d\mu$ and use $\gamma_{\mathcal L}=g^2\partial_{g^2}[\beta(g^2)/g^2]$. With the perturbative boundary condition $\beta(g^2)/g^2\to0$ as $g\to0$, this gives
\begin{equation}
  \beta(g^2) =-\frac{2g^4}{16\pi^2}\frac{11C_A}{3},
  \label{eq:ym_beta_onshell_revised}
\end{equation}
The coefficient agrees with the conventional ultraviolet-pole calculation. In the on-shell calculation it emerges from an angular convolution of physical tree data after cancellation of the common infrared endpoints. This is the same separation needed for an EFT insertion.

The same UV information can be extracted from a one-loop scattering amplitude by identifying the scalar integrals that carry UV poles. In a massless theory reduced to four-dimensional scalar boxes, triangles, and bubbles, the boxes and triangles are UV finite, although they can be IR divergent. The bubble at $K^2\ne0$ instead contains a UV pole and a channel logarithm with the same coefficient:
\begin{equation}
  I_2(K^2) =\frac{1}{(4\pi)^2} \left( \frac{1}{\epsilon} +\log\frac{\mu^2}{-K^2}+\cdots \right).
  \label{eq:rge_scalar_bubble_uv}
\end{equation}
Thus the discontinuity of the bubble logarithm determines its UV pole once the box and triangle cuts have been separated. For a single insertion of $\mathcal O_j$, the two-particle cut sews a tree amplitude with that insertion to a renormalizable light-theory tree amplitude, allowing the insertion on either side:
\begin{equation}
  \begin{aligned}
    c_2(K)
    &=8\pi\,\operatorname{Rat}\!\left[
    \sum_X\frac{1}{S_X}\int d\mathrm{LIPS}_2\,\mathcal U_j(X)
    \right],\\
    \mathcal U_j(X)
    &=\mathcal A_{\mathcal O_j,L}^{(0)}\mathcal A_{{\rm light},R}^{(0)*}
    +\mathcal A_{{\rm light},L}^{(0)}\mathcal A_{\mathcal O_j,R}^{(0)*}.
  \end{aligned}
  \label{eq:bubble_coeff_rge_revised}
\end{equation}
Here $L$ and $R$ have the physical incoming and outgoing assignments of Eq.~\eqref{eq:unitarity_two_particle_cut}. The cut states are labeled by $X$, with identical-particle symmetry factor $S_X$. Include each allowed placement of the EFT insertion once. The normalization follows from $\operatorname{Disc}I_2=i/(8\pi)$ and $\operatorname{Disc}\mathcal A=i\sum_X S_X^{-1}\int d\mathrm{LIPS}_2\, \mathcal U_j(X)$, with $\operatorname{Disc}f=f(K^2+i0)-f(K^2-i0)$. Here \(\operatorname{Rat}\) denotes the bubble projection of the integrated cut, after separating box and triangle contributions. It does not reconstruct rational terms of the full loop amplitude.

At \(K^2=0\), a massless external-leg bubble is scaleless. Its vanishing in dimensional regularization represents cancellation between a UV pole and a collinear IR pole, not the absence of a UV pole. The nonzero-channel cuts do not see that cancellation. The universal external-leg collinear factors supply the missing contribution~\cite{Jiang:2020mhe}.

After separating the UV and IR contributions, a second question remains: which operator absorbs the local UV pole? The answer is obtained by expanding the pole in independent contact polynomials for the given external states. For a target operator \(\mathcal O_i\), write its contact amplitude as
\begin{equation}
  \mathcal M_i =C_i K_i(\langle ab\rangle,[ab]), \qquad [K_i]=[\mathcal O_i]-n_{\rm field}(\mathcal O_i),
  \label{eq:general_gauge_template_contact}
\end{equation}
where \([X]\) is the canonical mass dimension, \(n_{\rm field}(\mathcal O_i)\) is the number of external fields, and \(K_i\) is the local spinor polynomial carrying the required helicity weight. If the internal contractions have not yet been expanded in an invariant-tensor basis, \(C_i\) in this intermediate notation may carry gauge or flavor indices. After the expansion, its components are the scalar Wilson coefficients used in Eq.~\eqref{eq:rge_eft_lagrangian_convention}. For a left-chiral field-strength spinor \(F_L\), the lowest-derivative seed polynomials include

\begin{equation}
  \begin{aligned}
    F_{1L}F_{2L}\phi_3\phi_4
    &:\quad \langle12\rangle^2,
    \\
    F_{1L}\psi_{2L}\psi_{3L}\phi_4
    &:\quad \langle12\rangle\langle13\rangle,
    \\
    F_{1L}F_{2L}F_{3L}
    &:\quad \langle12\rangle\langle23\rangle\langle31\rangle.
  \end{aligned}
  \label{eq:general_gauge_template_seeds}
\end{equation}
The first two seeds are four-point contacts; the third is a three-point contact. Their bracket degrees give the dimensions in Eq.~\eqref{eq:general_gauge_template_contact}. Exchanging angle and square brackets gives the opposite chirality. We project the local cut residue onto these seed polynomials.

The same projection can be made directly in the form-factor calculation. For the case where the IR subtraction is diagonal in the chosen structures, the target component of Eq.~\eqref{eq:form_factor_master_revised} can be written as

\begin{equation}
  \begin{aligned}
    \left(\gamma_{ij}-\delta_{ij}\gamma_i^{\rm IR}\right)F_i
    &=-\frac{1}{\pi}\Biggl[
    \sum_{\mathrm{states}}\int d\mathrm{LIPS}_2\,
    \mathcal M(\ldots,x,y)
    \\
    &\quad\times F_j(-y,-x,\ldots)
    \Biggr]_{F_i}.
  \end{aligned}
  \label{eq:general_gauge_template_cut}
\end{equation}
Here $F_j$ is the source tree form factor and $F_i$ is the target tree form factor. The arguments $(-y,-x)$ denote the cut legs crossed to the form-factor side; the sum includes the allowed helicities and internal labels. The notation $[\cdots]_{F_i}$ keeps the full term proportional to $F_i$, including the polynomial itself. Its coefficient gives $\gamma_{ij}-\delta_{ij}\gamma_i^{\rm IR}$; adding back the known IR term yields $\gamma_{ij}$. Lorentz and internal tensors can be reduced separately, but the statistics projection acts on their product.

The projection can be organized without fixing a particular gauge group. Consider the self-mixing of \(\phi^2F^2\). Take legs \(1_a,2_b\) as scalars and cut legs \(x_C,y_D\) as negative-helicity gauge bosons. Lowercase labels are scalar-representation indices; uppercase labels are adjoint indices. Helicity fixes the minimal form factor to
\begin{equation}
  F_{\phi^2F^2}^{(L)} (1_a,2_b,x_C^-,y_D^-) =-2\,[C_{\phi^2F^2}]^{CD}_{ab}\langle xy\rangle^2.
  \label{eq:general_gauge_phi2F2_helicity_filter}
\end{equation}
The spinor factor \(\langle xy\rangle^2\) has the target helicity weight, and \([C_{\phi^2F^2}]^{CD}_{ab}\) is the internal tensor being renormalized. Choose external gauge-boson legs \(3,4\) and set \(p_x+p_y=p_3+p_4\). We can integrate the cut using complex variables \(z,\bar z\) instead of explicit polar angles:
\begin{equation}
  \begin{pmatrix}\lambda_x\\ \lambda_y\end{pmatrix}
  =
  \frac{1}{\sqrt{1+z\bar z}}
  \begin{pmatrix}1&\bar z\\-z&1\end{pmatrix}
  \begin{pmatrix}\lambda_3\\ \lambda_4\end{pmatrix},
  \qquad
  \begin{pmatrix}\widetilde\lambda_x\\ \widetilde\lambda_y\end{pmatrix}
  =
  \frac{1}{\sqrt{1+z\bar z}}
  \begin{pmatrix}1&z\\-\bar z&1\end{pmatrix}
  \begin{pmatrix}\widetilde\lambda_3\\ \widetilde\lambda_4\end{pmatrix}.
  \label{eq:general_gauge_stokes_spinors}
\end{equation}
The paired rotations preserve the on-shell conditions and total momentum, just as the angular rotation above does. The coordinate $z$ parametrizes the cut direction on the sphere, with $\bar z=z^*$ on real phase space. Stokes' theorem rewrites the two-dimensional integration as an antiderivative and a contour integral, with measure~\cite{Aebischer:2025bosonic}
\begin{equation}
  \int d\mathrm{LIPS}_2 =-\frac{1}{8\pi} \oint\frac{dz}{2\pi i} \int\frac{d\bar z}{(1+z\bar z)^2}.
  \label{eq:general_gauge_stokes_measure}
\end{equation}
The advantage of this parametrization is that the cut integrand is rational in $z,\bar z$. In this example the rational part of the antiderivative for the combined cuts yields a residue at $z=0$. The resulting local polynomial carries the same spinor factor $\langle34\rangle^2$ as the external tree contact; the remaining contractions determine the mixing among internal tensors. Thus the spinor integration can be kept separate from specifying the gauge and matter representations of a particular EFT~\cite{Aebischer:2025bosonic,Aebischer:2025fermionic}.

\begin{figure}[htbp]
  \centering
  \includegraphics[width=0.98\linewidth]{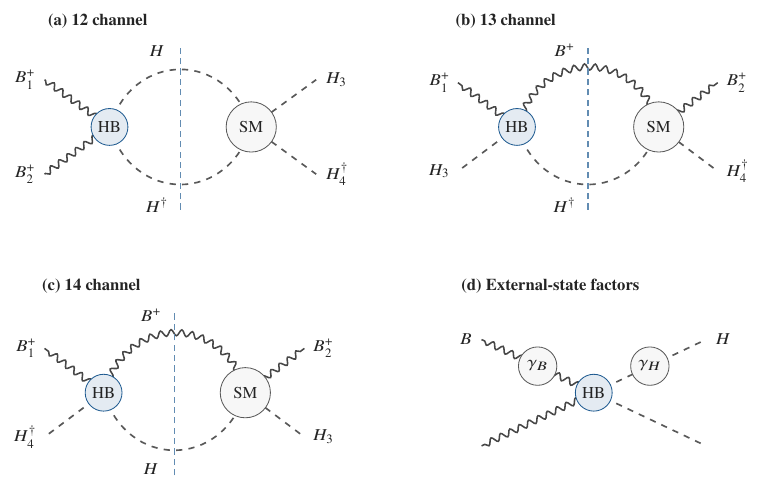}
  \caption{Two-particle channels for the self-renormalization of $\mathcal O_{HB}$. Panels (a)--(c) show the $12$, $13$, and $14$ partitions of $B_1^+B_2^+H_3H_4^\dagger$; HB marks the operator insertion and SM denotes a complete tree amplitude. Intermediate-state labels are written on the source side and crossed on the SM side. Panel (d) symbolically marks the universal collinear factors for gauge and Higgs external states, summed over all four legs. These complete the cut-visible bubble terms in Eq.~\eqref{eq:OHB_channel_bubbles} to give the ultraviolet residue in Eq.~\eqref{eq:OHB_uv_revised}.}
  \label{fig:hb_running_channels}
\end{figure}

The same external field content provides a concrete check on the bubble method: how much of the $C_{HB}$ running would be missed without the collinear contribution? Take \(\mathcal O_{HB}=H^\dagger H B_{\mu\nu}B^{\mu\nu}\) in the unbroken SMEFT. For its self-mixing, keep only the Higgs contribution to the hypercharge correction and the Higgs quartic contribution, with the normalizations \(D_\mu H=(\partial_\mu-ig_1y_hB_\mu)H\) and \(\mathcal L\supset-\lambda(H^\dagger H)^2/4\), where \(y_h=1/2\). Below, \(12,13,14\) label the \(B_1B_2\), \(B_1H_3\), and \(B_1H_4^\dagger\) two-particle channels, respectively, and \(i,j\) are weak doublet indices. We use the on-shell normalization of Ref.~\cite{Jiang:2020mhe}. With two positive-helicity hypercharge bosons, little-group scaling fixes the local target polynomial to \([12]^2\):
\begin{equation}
  \mathcal A(B_1^+,B_2^+,H_3^i,H^\dagger_{4j}) =2C_{HB}\,\delta^i_j[12]^2.
  \label{eq:OHB_amplitude_revised}
\end{equation}
The three cut partitions and the external-state completion are shown in Fig.~\ref{fig:hb_running_channels}.

The factor \(\delta^i_j\) contracts the weak indices to a singlet. We factor out the common tree normalization of two, defining reduced bubble coefficients $\widehat c_2=c_2/2$ and the reduced UV pole coefficient $\widehat C_{\rm UV}$. Sewing to the renormalizable hypercharge and Higgs amplitudes in the three independent channels gives
\begin{equation}
  \begin{aligned}
    \widehat c_2^{12}
    &=-\left(y_h^2g_1^2+\frac{3\lambda}{2}\right)
    C_{HB}\,\delta^i_j[12]^2,
    \\
    \widehat c_2^{13}=\widehat c_2^{14}
    &=-2y_h^2g_1^2 C_{HB}\,\delta^i_j[12]^2.
  \end{aligned}
  \label{eq:OHB_channel_bubbles}
\end{equation}
The \(12\) channel receives both quartic-Higgs and hypercharge contributions; the crossed \(13\) and \(14\) channels give the other two hypercharge terms. The sum therefore has a gauge factor $1+2+2=5$ in units of $y_h^2g_1^2$. In this normalization the collinear correction changes that factor by $-10/3$ and leaves the quartic contribution unchanged. The resulting reduced UV pole coefficient is
\begin{equation}
  \widehat C_{\rm UV} =-\left( \frac{5}{3}y_h^2g_1^2 +\frac{3\lambda}{2} \right)
  \frac{C_{HB}}{(4\pi)^2}\,\delta^i_j[12]^2.
  \label{eq:OHB_uv_revised}
\end{equation}
The full loop amplitude contains the pole $2\widehat C_{\rm UV}/\epsilon$; the counterterm cancels it. Translating that pole with the coefficient convention of Eq.~\eqref{eq:rge_coefficient_equation} gives
\begin{equation}
  (4\pi)^2\mu\frac{dC_{HB}}{d\mu} =2\left(\frac{5}{3}y_h^2g_1^2+\frac{3\lambda}{2}\right)C_{HB}.
  \label{eq:OHB_running_revised}
\end{equation}
The common normalization of the tree and loop polynomials cancels when the pole is projected onto the tree contact. The overall factor of two in the beta function instead comes from converting the simple pole into the one-loop scale derivative. The change from $5$ to $5/3$ is therefore an IR-subtraction effect, not a choice of operator normalization.

\subsection{Selection rules for operator mixing}
\label{subsec:bubble-rge}

Can a cut with source $\mathcal O_j$ produce the external states of target $\mathcal O_i$? For a single insertion in a massless EFT, the minimal form factors provide two tests before integration. Helicity constrains the spinor structure that sewing can produce, and field length constrains how many external legs sewing can remove. Neither test predicts the value of an entry that survives.

\begin{figure}[htbp]
  \centering
  \includegraphics[width=0.48\linewidth]{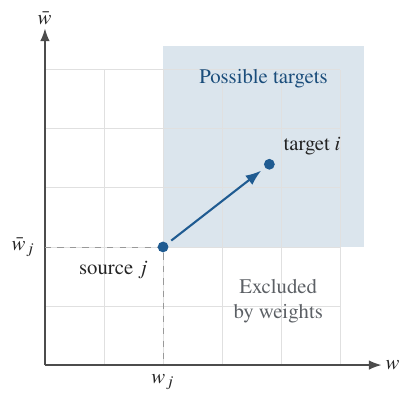}
  \caption{Holomorphic-weight condition for one-loop mixing of minimal form factors~\cite{Cheung:2015aba}. A source operator $j$ can mix into a target $i$ only in the shaded quadrant, $w_i\geq w_j$ and $\bar w_i\geq\bar w_j$. Unshaded points fail this necessary test. Gauge, flavor, length, and cut constraints further restrict the mixing.}
  \label{fig:holomorphic_weight_lattice}
\end{figure}

Alonso, Jenkins and Manohar observed an approximate holomorphic structure in the one-loop anomalous dimensions of dimension-six SMEFT operators~\cite{Alonso:2014rga}. Cheung and Shen explained many of the zeros using helicity weights~\cite{Cheung:2015aba}. For the minimal contact, let $n$ be its particle count and $h$ the sum of outgoing helicities. The two sides of a two-particle cut contribute their weights additively, except that sewing removes four legs from the total and the sewn helicities cancel in pairs. For a non-scaleless cut the renormalizable tree has at least four legs and contributes at least four units to each weight, barring nonholomorphic Yukawa configurations. The net result in the massless theory with marginal couplings is the necessary condition
\begin{equation}
  w_i\geq w_j, \qquad \bar w_i\geq\bar w_j, \qquad w=n-h, \quad \bar w=n+h.
  \label{eq:rge_holomorphic_weight_rule}
\end{equation}
For example, the all-minus gauge component of $\mathcal O_{WW}\sim H^\dagger H W_L^2$ has $n_j=4$, $h_j=-2$ and $(w_j,\bar w_j)=(6,2)$. The target $\mathcal O_{3W}\sim W_L^3$ has $n_i=3$, $h_i=-3$ and $(w_i,\bar w_i)=(6,0)$. The unbarred weight is unchanged, but the barred weight decreases, excluding $\gamma_{3W,WW}$ at one loop under the stated assumptions~\cite{Cheung:2015aba}. In Fig.~\ref{fig:holomorphic_weight_lattice}, this is a move below the source: only targets in the shaded quadrant pass both weight tests.

The shading is not a map of nonzero entries. Even there, gauge and flavor contractions can vanish, or the cut can have no angular overlap with the target. Other zeros follow from the absence of a logarithmic cut~\cite{Jiang:2020sdh}. The one-loop argument does not by itself extend to massive states or to higher loops.

Length provides a separate restriction and tells us when the one-loop zero in this example might be lifted. Let $n_j$ and $n_i$ count the fields in the minimal source and target. In the massless theory with no relevant couplings, contractions that shorten the source too far force scaleless integrals. A nonzero entry at loop order $L$ requires

\begin{equation}
  L>n_j-n_i,
  \label{eq:length_nonrenorm_condition_review}
\end{equation}
The inequality is strict~\cite{Bern:2019wie}: for $\mathcal O_{WW}\to\mathcal O_{3W}$, the difference is $4-3=1$, so $L>1$. Two loops is the first order not excluded by length, but an explicit cut is needed to decide whether the entry is nonzero there.

\begin{figure}[htbp]
  \centering
  \includegraphics[width=0.94\linewidth]{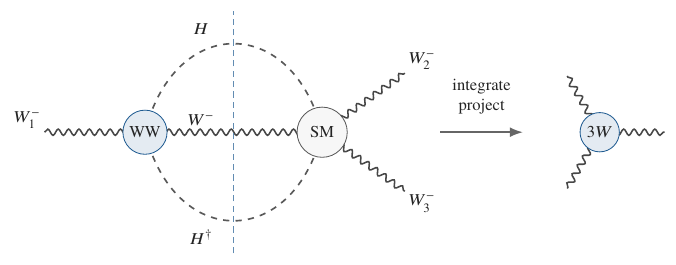}
  \caption{Three-particle cut contributing to $\mathcal O_{WW}\to\mathcal O_{3W}$ at two loops. The four-field source form factor and five-point SM tree share the $H,H^\dagger,W$ intermediate states, leaving three external negative-helicity gauge bosons. Cut-state labels refer to the source side and are crossed on the SM side. Integrating the cut and projecting its local residue onto $F_{3W}$ gives the mixing entry.}
  \label{fig:two_loop_three_particle_mixing}
\end{figure}

\Needspace{10\baselineskip}
For the two-loop calculation, the tree form factors give both the input to the cut ($F_{WW}$) and the polynomial onto which its result is projected ($F_{3W}$). In the normalization and subtraction scheme of Ref.~\cite{EliasMiro:2020tdv}, they are
\begin{align}
  F_{3W}(1_A^-,2_B^-,3_C^-) &= \frac{i}{\sqrt2}f^{ABC} \langle12\rangle\langle23\rangle\langle31\rangle,
  \nonumber\\
  F_{WW}(1_i,2_A^-,3_B^-,4_j^\ast) &=-2\delta_i^{\,j}\delta^{AB}\langle23\rangle^2.
  \label{eq:twoloop_mffs_3w_ww}
\end{align}
Figure~\ref{fig:two_loop_three_particle_mixing} displays the three-particle sewing and the target projection.

The cut joins the four-leg $F_{WW}$ to a five-leg Standard Model tree amplitude through two Higgs lines and one gauge line. This leaves $4+5-2(3)=3$ external legs, as required by the target. The three-body phase-space integral gives the local color and spinor structure of $F_{3W}$. Its coefficient in that normalization is
\begin{equation}
  \gamma_{3W,WW} =30\,\frac{g^3}{(16\pi^2)^2}.
  \label{eq:twoloop_gamma_3w_ww}
\end{equation}
Thus the first order allowed by length is also the first nonzero order for this particular pair.

Why is a tree-level helicity test still useful at this two-loop order? At the first order allowed by length, $n_j-n_i=L-1$, cuts with loop subamplitudes and terms proportional to lower-order running cannot reach the target multiplicity. Only the maximal $(L+1)$-particle cut of a tree amplitude and a tree form factor remains. For a single insertion at fixed operator dimension in a massless four-dimensional gauge EFT with spins at most one, no relevant interactions and no nonholomorphic Yukawa combinations, the amplitude contributes at least four units to each weight and sewing removes $2(L+1)$ units~\cite{Bresciani:2026allorderhelicity}. This gives
\begin{equation}
  \begin{gathered}
    n_j-n_i=L-1,\\
    w_i<w_j-2(L-1)\quad\text{or}\quad
    \bar w_i<\bar w_j-2(L-1)
    \quad\Longrightarrow\quad \gamma_{ij}^{(L)}=0 .
  \end{gathered}
  \label{eq:rge_first_allowed_loop_helicity}
\end{equation}
In the $\mathcal O_{WW}\to\mathcal O_{3W}$ example, the decrease in the barred weight is two units. This would fail the one-loop test, but saturates the two-loop bound; the unbarred weight is unchanged. The rule therefore permits the nonzero result in Eq.~\eqref{eq:twoloop_gamma_3w_ww}, whose value still comes from the integral. The zeros at the length boundary are preserved by finite renormalizations that respect the length rule. Away from this boundary, rational terms in one-loop subamplitudes can enter the two-loop cuts. A finite change of subtraction scheme can shift individual two-loop anomalous dimensions~\cite{Bern:2020ikv}.

To infer a zero of the renormalized entry from a vanishing cut, we must also account for other cuts, lower-point insertions linked by light propagators, and wavefunction or coupling counterterms. Each must be evaluated or excluded under the same assumptions.

\subsection{Regulated evolution and basis projection}
\label{subsec:rge-limitations}

A cut may be easiest to evaluate at fixed helicity even when the coefficients of interest are defined in a CP basis. After reducing the local polynomial by the tree-level identities, we can convert its coefficients between the two bases. For the equal-helicity \(H^\dagger HGG\) sector of Secs.~\ref{sec:massless_eft_bases} and~\ref{sec:matching-onshell}, let \(\vec C_\pm=(C_{++},C_{--})^T\) be the helicity coefficients and \(\vec C_{\rm CP}=(C_{HG},C_{H\widetilde G})^T\) the CP-even and CP-odd coefficients. The convention in Eq.~\eqref{eq:hhgg_algorithm_cp_projection} gives
\begin{equation}
  \vec C_{\rm CP}=P\vec C_\pm,
  \qquad
  P=\frac12
  \begin{pmatrix}1&1\\-i&i\end{pmatrix},
  \qquad
  \gamma_{\rm CP}=P\gamma_\pm P^{-1}.
  \label{eq:rge_hhgg_cp_basis_rotation}
\end{equation}
For constant $P$, the derivative acts only on $\vec C_\pm$. The factor $P$ converts the resulting scale derivative to CP coordinates, while $P^{-1}$ converts its source back to helicity coordinates. The physical interaction is unchanged. If the change of normalization absorbs a running gauge coupling, the conversion itself also runs. For the invertible transformation $\vec C'=R(g(\mu))\vec C$, differentiation gives
\begin{equation}
  \gamma' =R\gamma R^{-1} +\left(\mu\frac{dR}{d\mu}\right)R^{-1}.
  \label{eq:rge_running_basis_rotation}
\end{equation}
For one coefficient, \(C'=g^pC\) therefore implies \(\gamma'=\gamma+p\beta_g/g\). The extra term is fixed by normalization; it does not signal different physical running. Equation~\eqref{eq:rge_hhgg_cp_basis_rotation} is the scale-independent special case.

Unlike a basis rotation, projection from the regulated counterterm space removes directions. Operators proportional to the equations of motion can be redundant for on-shell matrix elements, while evanescent tensors vanish by identities specific to four dimensions. Setting the latter to zero before subtracting the poles can nevertheless discard finite terms. For example, in a fixed projection onto physical basis elements $\mathcal B_i$, suppose the projected matrix element of an evanescent tensor $E_a$ has the expansion
\begin{equation}
  E_a=\epsilon\,r_{ai}\mathcal B_i+\mathcal O(\epsilon^2),
  \label{eq:rge_evanescent_projection}
\end{equation}
Here the expansion is shorthand for the projection, not an identity in the full $D$-dimensional space. A counterterm proportional to $E_a/\epsilon$ leaves the finite physical term $r_{ai}\mathcal B_i$. It supplies no new physical operator, but its coefficient must be retained in the finite scheme conversion and can affect higher-loop running. See Subsec.~\ref{subsec:regulated-loop-bases} for the projection prescription and Subsec.~\ref{subsec:d-dimensional-double-cuts} for finite terms from dimensional sewing.

\begin{figure}[htbp]
  \centering
  \includegraphics[width=0.80\linewidth]{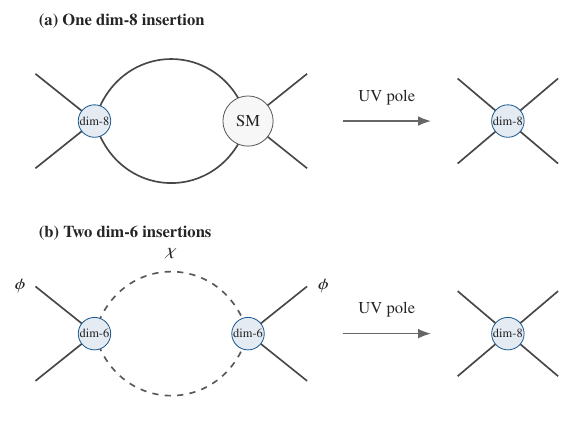}
  \caption{Linear and quadratic contributions to dimension-eight evolution. The blue circles label operator dimensions: one dimension-eight insertion dressed by renormalizable light interactions and two dimension-six insertions can both generate dimension-eight ultraviolet counterterms at order $1/\Lambda^4$. The lines represent compatible light species in representative four-point topologies. In the lower row, the two-scalar example in the text has external $\phi$ and internal $\chi$ states. The two rows correspond to the linear and quadratic terms of Eq.~\eqref{eq:dimension_eight_rge_structure}.}
  \label{fig:dimension_eight_double_insertion}
\end{figure}

Which insertions contribute to the running at order $1/\Lambda^4$? If we retain only dimension-six and dimension-eight interactions beyond the renormalizable Lagrangian, the whole cut must contain one dimension-eight insertion or two dimension-six insertions. The latter can occur on opposite sides of the cut or, when the multiplicity permits, on the same side. Suppressing the common power of $\Lambda$ gives
\begin{equation}
  \mu\frac{dC_i^{(8)}}{d\mu} =\gamma^{(8,8)}_{ij}C_j^{(8)} +\gamma^{(8,6\times6)}_{i,jk} C_j^{(6)}C_k^{(6)}.
  \label{eq:dimension_eight_rge_structure}
\end{equation}
Figure~\ref{fig:dimension_eight_double_insertion} illustrates one cut for each term.

A two-scalar example shows how the quadratic term can arise. Take two distinct massless real fields $\phi,\chi$ with a dimension-six interaction $\phi^2(\partial_\mu\chi)(\partial^\mu\chi)$. In the $s$-channel cut of four-$\phi$ scattering, each tree contact has two external $\phi$ legs and two cut $\chi$ legs. The cut momenta satisfy $k_1\cdot k_2=s/2$, so the product of the two contacts is proportional to $s^2$ and is independent of the cut angle. The bubble UV pole therefore has this same polynomial. Including the crossed channels gives $s^2+t^2+u^2$, the four-$\phi$ contact of a dimension-eight interaction $(\partial_\mu\phi\,\partial^\mu\phi)^2$. Its coefficient runs even if it vanishes at matching, provided the dimension-six source is present.

In dimension-eight SMEFT, linear dimension-eight and quadratic dimension-six insertions both generate large counterterm spaces~\cite{Chala:2021bosonicD8RGE,DasBakshi:2022bosonicD8RGE,DasBakshi:2024fermionicD8RGE,DasBakshi:2026dim8fermions}. Accettulli Huber and De Angelis used on-shell amplitudes to study SMEFT mixing through dimension eight at linear order in the effective interactions~\cite{AccettulliHuber:2021uoa}. The four-fermion sector illustrates how to project integrated cuts onto a physical basis including flavor tensors~\cite{Wu:2025hly}. Das Bakshi and Ren computed the one-loop mixing of dimension-eight four-fermion operators into two-fermion operators for interactions conserving baryon and lepton number ~\cite{DasBakshi:2026xnc}.

The two-loop results for the Higgs sector illustrate why the choice of basis matters when interpreting zeros. In the absence of gauge and Yukawa couplings, the renormalizable Higgs Lagrangian has an $O(4)$ symmetry acting on the four real components of the doublet. Henriksson, Kousvos and Roosmale Nepveu organized the six pure-Higgs operators of dimension eight into four $O(4)$ singlets and two operators in a nonsinglet representation. For a single insertion, symmetry forbids mixing between the two blocks to all loop orders. Zeros within a block can be lifted at higher loops~\cite{Henriksson:2025vyi}. Chala and L\'opez Miras computed two-loop running in this sector in a different basis~\cite{Chala:2025crd}. Comparing individual entries requires translating both results to a common physical basis and subtraction scheme, including any finite conversions.

\Needspace{6\baselineskip} %
\section{Partial waves and selection rules}
\label{sec:partial-waves-selection}

Two amplitudes can pass the helicity and length tests of Sec.~\ref{sec:rge-onshell} and still have zero angular overlap in a cut. To test this, divide the external legs into sets of sizes \(m\) and \(n\) and expand the contacts of Secs.~\ref{sec:amplitude_operator_bases}--\ref{sec:massive_eft_bases} in states of definite angular momentum \(j\) in that channel ~\cite{Jiang:2020sdh,Shu:2021generalPartialWaves}.

For a two-particle cut, the discontinuity of a one-loop amplitude has schematically the form
\begin{equation}
  \mathrm{Disc}\,\mathcal A^{1\text{-loop}}_{\mathcal I} \sim i \int d\Phi_2\,
  \mathcal A_L^{\rm tree}\bigl(\mathcal A_R^{\rm tree}\bigr)^*,
  \label{eq:partial_wave_cut_structure}
\end{equation}
with sums over cut-state species and internal quantum numbers understood. Expanding in partial waves makes the angular integral an inner product, so orthogonality can rule out overlap before integration. In the RGE formulation of Sec.~\ref{sec:rge-onshell}, an operator form factor replaces one cut factor; the angular projection is unchanged. Poincar\'e Clebsch--Gordan coefficients, Wigner functions, and the channel Pauli--Lubanski Casimir give equivalent ways to perform it. The same decomposition identifies the combinations of Wilson coefficients that a heavy particle of given spin can generate by tree-level exchange in that channel.

\subsection{Partial waves of local amplitudes}
\label{subsec:poincare-cg}

Consider massless scalar $2\to2$ scattering at fixed $s$. With $z=\cos\theta$, its angular basis is the Legendre polynomials $P_\ell(z)$, beginning with $P_0=1$, $P_1=z$, and $P_2=(3z^2-1)/2$. Since the external spins vanish, the total angular momentum is $j=\ell$. Their orthogonality extracts each component through
\begin{equation}
  A_\ell(s)=\frac{2\ell+1}{2}\int_{-1}^{1}dz\,P_\ell(z)\,A(s,z), \qquad z=\cos\theta ,
  \label{eq:scalar_legendre_projection}
\end{equation}
Here $A(s,z)=\sum_\ell A_\ell(s)P_\ell(z)$ defines the normalization. A constant $\phi^4$ contact $A=c_0$ contains only $j=0$: $A_0=c_0$ and $A_{\ell>0}=0$. A derivative contact $A=c_1(t-u)=c_1sz$ instead gives
\begin{equation}
  A_1(s)=c_1s,\qquad A_{\ell\neq1}(s)=0 ,
  \label{eq:scalar_j1_contact}
\end{equation}
before identical-particle symmetrization. Bose symmetry removes this odd component for identical scalars. A quadratic contact need not carry a single angular momentum:
\begin{equation}
  c_2s^2z^2 = c_2s^2 \left[ \frac{1}{3}P_0(z)+\frac{2}{3}P_2(z) \right].
  \label{eq:scalar_j0_j2_contact}
\end{equation}
Thus one local monomial can contain several partial waves. The task is to find the definite-$j$ combinations without changing the space of EFT interactions.

For particles with spin or for multiparticle channels, the same change of basis couples the individual states to a definite total angular momentum. It is described covariantly by Poincar\'e Clebsch--Gordan coefficients. For an $N$-particle product state $|\Psi_N\rangle_{\otimes}$, denote the coupled states by $|P,j,\sigma,a\rangle$. {The labels are the channel momentum \(P\), total angular momentum \(j\), spin projection \(\sigma\), and degeneracy label \(a\), which includes species, internal representations, and intermediate couplings. We reserve \(\ell\) for the Legendre-polynomial index in scalar \(2\to2\) scattering. In this subsection, \(C\) is a Poincar\'e Clebsch--Gordan (CG) overlap, \(\mathcal B^{j,a\to b}\) a partial-wave tensor, and \(\mathcal B_i\) an ordinary local contact-basis element. The change of basis is defined by~\cite{Shu:2021generalPartialWaves} }
\begin{equation}
  {}_{\otimes}\langle\Psi_N|P,j,\sigma,a\rangle = C^{P,j,\sigma,a}_{\{p_i,s_i,\sigma_i\}^N}
  \delta^{(4)}\!\left(P-\sum_i p_i\right).
\end{equation}
{ The delta function enforces total momentum conservation; the CG coefficient carries the angular dependence. Here \(s_i\) is the spin representation of leg \(i\), and \(\sigma_i\) its one-particle spin projection. For a massless leg, we use helicity \(h_i\). }

For two massless particles, $P=p_1+p_2$ is generically timelike in the physical channel. The CG coefficient combines their helicities into total spin $j$, represented covariantly by an auxiliary massive spinor $\chi$ carrying momentum $P$. The spinor-helicity form of the overlap $C$ is denoted $\bar C$; the bar is a label, whereas an asterisk denotes complex conjugation. Explicitly~\cite{Jiang:2020sdh,Arkani-Hamed:2017jhn}
\begin{equation}
  \bar C^j_{h_1h_2} \sim \frac{[12]^{j+h_1+h_2}}{s^{(3j+h_1+h_2)/2}} \left( \langle1\chi\rangle^{j-h_1+h_2}
  \langle2\chi\rangle^{j+h_1-h_2} \right)^{\{I_1\cdots I_{2j}\}} ,
  \label{eq:two_massless_cg_revised}
\end{equation}
{ Here \(s=P^2\), and \(\chi^I\) is the auxiliary massive spinor for timelike two-particle momentum \(P\). Its \(2j\) symmetrized \(SU(2)\) indices carry spin \(j\); this two-particle solution needs no further degeneracy label. Both powers of \(\chi\) must be non-negative. Equation~\eqref{eq:two_massless_cg_revised} therefore requires \(j\geq |h_1-h_2|\), the helicity bound used in Subsec.~\ref{subsec:selection-rules}. }

For the two-particle channels below, \(C_{\rm in/out}\) is represented by the corresponding \(\bar C_{\rm in/out}\).

The overlap coefficients now connect this state classification to an amplitude. Coupling the incoming and outgoing states separately to definite $j$ gives, for an $N\to M$ matrix element,
\begin{equation}
  {}_{\otimes}\langle\Psi_M|\mathcal M|\Psi_N\rangle_{\otimes} = \sum_{j,a,b,\sigma} \mathcal M^j_{ab}\,
  C^{P,j,\sigma,b}_{\rm out} \left(C^{P,j,\sigma,a}_{\rm in}\right)^* .
  \label{eq:partial_wave_completeness}
\end{equation}
Poincar\'e invariance permits transitions only between states with the same total channel spin. The reduced matrix element $\mathcal M^j_{ab}$ contains the interaction strength within that sector. The remaining angular dependence is the contraction of the two CG coefficients, which defines the partial-wave tensor
\begin{equation}
  \mathcal{B}^{j,a\to b}_{N\to M} \equiv \sum_\sigma C^{P,j,\sigma,b}_{\rm out}
  \left(C^{P,j,\sigma,a}_{\rm in}\right)^* .
  \label{eq:partial_wave_basis_from_cg}
\end{equation}
The labels $a$ and $b$ distinguish the incoming and outgoing degenerate partial-wave states. For multiparticle processes, the notation below suppresses the remaining independent invariants in $\mathcal M^j_{ab}$. The resulting partial-wave expansion is
\begin{equation}
  \mathcal{A}_{N\to M} = \sum_{j,a,b} \mathcal{M}^j_{ab}(s)\, \mathcal{B}^{j,a\to b}_{N\to M},
  \label{eq:partial_wave_amp_revised}
\end{equation}
where $\mathcal{M}^j_{ab}$ contains the dynamics. The partial-wave basis $\mathcal B^{j,a\to b}$ should be distinguished from the ordinary local basis representatives $\mathcal B_i$ used below.

For $2\to2$ scattering, this covariant construction ~\cite{Shu:2021generalPartialWaves,Baratella:2020lzz} reduces in the center-of-mass frame to the Jacob--Wick helicity partial-wave expansion~\cite{Jacob:1959at}. Contracting the common massive little-group indices of the two CG tensors gives a Wigner $d$-function, the rotation matrix element at fixed $j$. Let $\theta$ be the polar scattering angle. With all external momenta outgoing and $\phi$ the outgoing pair's azimuthal angle,
\begin{equation}
  \mathcal{B}^j_{h_1h_2\to h_3h_4} \propto e^{i\phi(h_{12}-h_{34})} d^j_{h_{12},h_{34}}(\theta),
  \qquad h_{ij}=h_i-h_j .
  \label{eq:wigner_d_basis_revised}
\end{equation}
The two helicity differences specify the angular-momentum projections along the incoming and outgoing pair directions. The Wigner function supplies their polar-angle dependence, while $\mathcal M^j_{ab}(s)$ carries the dynamics.

For a massless $2\to2$ scalar channel before Bose projection, $h_{12}=h_{34}=0$, and Eq.~\eqref{eq:wigner_d_basis_revised} reduces to Legendre polynomials, with $d^j_{00}(\theta)=P_j(\cos\theta)$ and $j=\ell$ in this scalar case. The first few functions are
\[
  d^0_{00}=1,\qquad d^1_{00}=\cos\theta,\qquad d^2_{00}=\frac{1}{2}(3\cos^2\theta-1).
\]
The Legendre projection and scalar contacts at the start of this subsection are therefore the spin-zero case of the CG construction. For spinning external states, Wigner functions play the same role as the Legendre polynomials.

The angular projection is transparent in a chosen frame, but an EFT basis is often given directly as covariant spinor polynomials. The channel Pauli--Lubanski operator identifies the same angular momenta without first rewriting those polynomials in scattering angles~\cite{Jiang:2020sdh}. Its square $W_{\mathcal I}^2$ acts as a channel angular-momentum operator: an eigenvector is a local combination with definite $j$. {For a channel defined by external legs \(\mathcal I\), set \(P_{\mathcal I}=\sum_{i\in\mathcal I}p_i\) and \(s_{\mathcal I}=P_{\mathcal I}^2>0\). This timelike composite system carries the same \((P_{\mathcal I},j)\) irreducible representation as the CG construction, so the Casimir identifies \(j\) without choosing a center-of-mass frame. Sum the Lorentz generators only over legs in \(\mathcal I\): }
\begin{equation}
  W_{\mathcal I,\mu}=\frac{1}{2}\epsilon_{\mu\nu\rho\sigma} P_{\mathcal I}^\nu M_{\mathcal I}^{\rho\sigma},
  \qquad W_{\mathcal I}^2=-s_{\mathcal I}j(j+1).
\end{equation}
Thus acting with $W_{\mathcal I}^2$ measures the channel spin. For example, the dimension-five contact with field content $\psi_1\phi_2\psi_3\phi_4$ has the local representative $\mathcal B=\langle13\rangle$. In the channel $\mathcal I=\{1,2\}$, with $s=(p_1+p_2)^2$, its eigenvalue equation is
\begin{equation}
  W_{\{1,2\}}^2\,\langle13\rangle = -\frac{3}{4}s\,\langle13\rangle .
\end{equation}
Comparing with $-s\,j(j+1)$ gives $j=1/2$. This contact is already a definite-spin representative, and its bracket joins a leg in $\mathcal I$ to a leg outside it. The result agrees with the helicity description: the $\psi\phi$ pair has helicity difference $1/2$, and this contact occupies its lowest allowed partial wave.

To evaluate this operator on a general spinor polynomial, represent the Lorentz generators by derivatives with respect to the external spinors. The undotted generator, summed only over the selected channel legs, is
\begin{equation}
  M_{\alpha\beta} = i\sum_{i\in\mathcal{I}} \left( \lambda_{i\alpha}\frac{\partial}{\partial\lambda_i^\beta}
  + \lambda_{i\beta}\frac{\partial}{\partial\lambda_i^\alpha} \right),
\end{equation}
{
and \(\widetilde M_{\dot\alpha\dot\beta}\) acts analogously on square spinors. Substituting these differential operators into \(W^2\) gives the compact channel Casimir used for local amplitude bases:
}
\begin{equation}
  W_{\mathcal{I}}^2(\mathcal{B}) = \mathopen{:}\!\left\{ \frac{P_{\mathcal{I}}^2}{8} \left[
  {\rm Tr}\,\tilde M_{\mathcal{I}}^2 + {\rm Tr}\,M_{\mathcal{I}}^2 \right]
  - \frac{1}{4} {\rm Tr}\!\left[ P_{\mathcal{I}}^T M_{\mathcal{I}} P_{\mathcal{I}} \tilde M_{\mathcal{I}} \right]
  \right\}\!\mathclose{:}\,\mathcal B .
  \label{eq:W2_spinor_revised}
\end{equation}
{ The colons mean that the momentum factors multiply and both differential generators act on the single polynomial $\mathcal B$ to their right. In $M^2$, the generators act successively on that polynomial, rather than separately on two amplitudes; $W^2$ is linear. A bracket with both legs on one side of the partition is invariant under that side's total Lorentz action. Channel spin is detected by bridge contractions between \(\mathcal I\) and its complement~\cite{Jiang:2020sdh}. }

Unlike the single-polynomial example, a general local sector contains several structures that mix under $W_{\mathcal I}^2$. At fixed field content and canonical dimension, its action on a complete basis $\mathcal B_i$ defines a finite matrix:
\begin{equation}
  W_{\mathcal{I}}^2\mathcal{B}_i = s_{\mathcal{I}}\sum_k \mathcal{W}_{ki}\mathcal{B}_k .
\end{equation}
The columns of $\mathcal W$ give the action on the local basis vectors, and its right eigenvectors give the linear combinations with definite angular momentum. For $\mathcal B_v=\sum_i v_i\mathcal B_i$, the condition $\mathcal Wv=\lambda v$ implies $W_{\mathcal I}^2\mathcal B_v=s_{\mathcal I}\lambda\mathcal B_v$. The eigenvalue is \(\lambda=-j(j+1)\). A one-dimensional sector such as \(\langle13\rangle\) is already diagonal; a larger sector requires only this finite matrix diagonalization.

When several eigenvectors share a value of $j$, compatible subgroup Casimirs, permutation symmetry, and internal representations distinguish them. The resulting eigenvectors are local representatives of Eq.~\eqref{eq:partial_wave_basis_from_cg}: diagonalization changes the basis, not the space of interactions. Multiparticle examples in Ref.~\cite{Jiang:2020sdh} carry nested labels such as $j_{123}$ and $j_{12}$.

This $W_{\mathcal I}^2$ eigenbasis is the covariant local realization of the Wigner basis. After both sides of a cut have been expanded in it, their angular inner product is diagonal in the total angular momentum~\cite{Shu:2021generalPartialWaves,Baratella:2020lzz},
\begin{equation}
  \int d\Phi_2\, \mathcal B^{j,a}_{\mathcal I} \left(\mathcal B^{j',a'}_{\mathcal I}\right)^* \propto \delta_{jj'}
  \qquad \text{for matching subgroup and internal labels}.
  \label{eq:partial_wave_orthogonality}
\end{equation}
The outgoing degeneracy label is suppressed in $\mathcal B_{\mathcal I}^{j,a}$. Distinct \(W_{\mathcal I}^2\) eigenvalues have zero overlap in a rotationally invariant cut. A common \(j\) permits overlap only if subgroup angular momenta, particle permutation, and internal representations also match.

\subsection{Auxiliary currents and heavy pairs}
\label{subsec:auxiliary-current-partial-waves}

For a heavy pair we can either diagonalize the Pauli--Lubanski Casimir on a complete contact basis~\cite{Jiang:2020sdh} or fix the pair angular momentum from the outset. In the latter construction an auxiliary current carries the angular momentum of the pair~\cite{Dong:2026StaticRecoil}. Sewing its indices reorganizes a local polynomial. Unlike the sewing in Subsec.~\ref{subsec:sewing-unitarity}, it introduces no propagator or physical intermediate state.

We first construct the tensors at full momentum. The separation of rest and residual momenta in heavy-particle EFT~\cite{Jenkins:1990jv,Aoude:2020onz} then lets us assign each tensor its order in recoil, as in Subsec.~\ref{subsec:nonrelativistic-pair-grading}.

Take the heavy legs as $1,2$, call the remaining $N$ legs $R$, and define $p_+=P_1+P_2=-\sum_{r\in R}p_r$. Resolve the contact amplitude into pair channels of spin $J$:
\begin{equation}
  \mathcal A_{12|R} = \sum_J\sum_{l_J=0}^{2J}\sum_a \mathcal C_{12}^{J,l_J,a}(P_1,P_2,-p_+) \odot
  \mathcal R_R^{J,l_J,a}(p_+;R).
  \label{eq:auxiliary_current_partial_wave_basis}
\end{equation}
{ The left factor is a three-point tensor with two heavy legs and an auxiliary spin-\(J\) leg of momentum \(-p_+\). For timelike \(p_+\), use massive spinors with invariant mass \(\sqrt{p_+^2}\); spacelike transfer follows by analytic continuation. The auxiliary leg represents the pair's quantum numbers and is not an additional asymptotic particle. The right factor contains the remaining \(N\) legs and the open current with momentum \(p_+\). The contraction \(\odot\) matches current polarizations to return a local polynomial, with no propagator or phase-space integral. The label \(a\) collects the other Lorentz, permutation, and internal quantum numbers.

{The left tensor uses the massive $c\!\cdot\!f$ basis of Sec.~\ref{sec:massive_eft_bases}.} If \(\chi_{p_+}\) and \(\widetilde\chi_{p_+}\) are the angle and square spinors assigned to the formal current, its \(2J+1\) chiral polarization sectors are
}
\begin{equation}
  \varepsilon_{p_+}^{(J,l_J)} \sim \bigl(\widetilde\chi_{p_+}\bigr)^{2J-l_J} \bigl(\chi_{p_+}\bigr)^{l_J},
  \qquad l_J=0,1,\ldots,2J .
  \label{eq:auxiliary_current_left_spinors}
\end{equation}
{ The chiral-polarization label \(l_J\) counts angle-current spinors; it differs from the orbital index \(\ell\) in the Legendre expansion. For \(J=1\), the sectors \(l_J=0,1,2\) are \(\widetilde\chi_{p_+}^2\), \(\widetilde\chi_{p_+}\chi_{p_+}\), and \(\chi_{p_+}^2\). Further matched angle--square pairs are insertions of \(p_{+\,\alpha\dot\alpha}\), retaining the original interaction's \(p_+^2\) and \(p_+\!\cdot p_r\) dependence. }

The right tensor must retain this derivative dependence rather than describe a physical on-shell $(N+1)$-point amplitude. Assigning the current a fixed mass and imposing its equation of motion would remove independent powers of $p_+^2$. The semistandard Young-tableau (SSYT) construction therefore represents the open current by two temporary massless labels in a parent $U(N+2)$ space. They distinguish the current chiralities during straightening while retaining $p_+^2$ and $p_+\!\cdot p_r$ as kinematic data. These labels are removed when the two tensors are sewn~\cite{Dong:2026StaticRecoil}.

{To sew the tensors, select \(2J-l_J\) square-current spinors and \(l_J\) angle-current spinors on the right. Remove these and the matching left polarization spinors, then reconnect the physical spinors that ended on the current. Schouten identities relate the admissible choices, which become changes of basis after SSYT straightening. For spin one, }
\begin{equation}
  \langle 2\mathbf J\rangle[1\mathbf J] \odot \langle 3\mathbf J\rangle[34][4\mathbf J] =
  -\langle23\rangle[34][14] .
  \label{eq:auxiliary_current_spinor_sewing}
\end{equation}
{ The bold \(\mathbf J\) marks the current position. The left angle and square spinors end on legs \(2\) and \(1\); their right partners end on \(3\) and \(4\). Removing the current endpoints joins the corresponding physical spinors. The two-label Schouten relation \([aI][bI']-[aI'][bI]=[ab][II']\) and its angle-bracket analogue implement this reconnection. Unmatched angle--square pairs remain as channel momenta, so the off-shell side retains the derivative dependence once, without duplicating or discarding it.

{This example illustrates the general construction: at fixed $(J,l_J,a)$, matching current representations are contracted to produce a local contact in that channel.} Straightening and reduction in the common local-amplitude quotient remove Schouten, momentum, and statistics redundancies. No manual subtraction of lower-spin sectors is needed. Complete left \(c\!\cdot\!f\) tensors and right \(U(N+2)\) tensors reproduce the independent parent contact space for the heavy pair. Diagonalizing \(W^2\) then checks the assigned \(J\). Fermion parity fixes whether \(J\) is integer or half-integer; helicity, identical-particle symmetry, and internal representations can exclude further sectors.

{For a nearly static pair we can now count the powers of the heavy mass and the recoil momentum, $d_M$ and $d_\chi$ of Subsec.~\ref{subsec:nonrelativistic-pair-grading}. In the all-incoming convention with $L=\{1,2\}$, $p_+=P_1+P_2$ is the residual transfer, whereas $p_-=P_1-P_2\simeq2Mv$ carries the leading heavy-mass dependence. For this purpose, write the same sewing with $J_{12}\equiv J$ and the chiral-polarization labels implicit:} }
\begin{equation}
  \mathcal A_{12R} = \sum_{J_{12},a} \mathcal A_3^{J_{12},a}(P_1,P_2,-p_+) \odot \mathcal R^{J_{12},a}(p_+;R).
  \label{eq:heavy_pair_partial_wave_sewing}
\end{equation}
{
{At each $J_{12}$, we first need the independent left tensors whose static and recoil scaling will be determined. To count them, couple the intrinsic spins $s_1,s_2$ into $S=|s_1-s_2|,\ldots,s_1+s_2$. This spin $S$ differs from the total channel angular momentum $J_{12}$: the latter also includes orbital motion. For fixed $S$ and $J_{12}$, angular-momentum addition allows orbital angular momenta $\ell=|J_{12}-S|,\ldots,J_{12}+S$. Each allowed $\ell$ gives one reduced spin--orbital coupling, so the number of structures in this sector is
\[
  (J_{12}+S)-|J_{12}-S|+1=2\min(S,J_{12})+1.
\]
Summing over $S$ gives the independent three-point tensor count} ~\cite{Dong:2026StaticRecoil}
}
\begin{equation}
  N_3(s_1,s_2,J_{12}) = \sum_{S=|s_1-s_2|}^{s_1+s_2} \bigl[2\min(S,J_{12})+1\bigr].
  \label{eq:heavy_pair_three_point_count}
\end{equation}
This counts tensor structures, not the $2J_{12}+1$ current polarizations, and precedes any parity or identical-particle restrictions. For $s_1=s_2=\frac12$, the pair has $S=0,1$. At $J_{12}=0$, these sectors allow $\ell=0$ and $\ell=1$, respectively, giving two tensors. At $J_{12}\geq1$, the $S=0$ sector allows only $\ell=J_{12}$, while $S=1$ allows $\ell=J_{12}-1,J_{12},J_{12}+1$, giving four tensors.

Fixing the channel angular momentum does not yet determine the low-energy order of each tensor. To assign that order, separate powers of the static mass $M$ from powers of the small recoil scale $k$ in the left three-point heavy-pair block. The right factor contains the transfer $p_+$ and the light-particle data; its momentum dependence is retained, with no additional heavy-particle projection. Its soft order follows from the explicit powers of these momenta.

The two spin-$\frac12$ tensors just counted at $J_{12}=0$ illustrate why this step matters. They can be chosen as $x$ and $y$ in Eq.~\eqref{eq:review_heavy_pair_xy}: $x\sim M$ survives in the static limit, whereas the static terms in $y$ cancel and $y\sim k$ begins at recoil order. Thus tensors in the same angular-momentum channel can have different low-energy orders. For $J_{12}\geq1$, the heavy spinor indices can all be attached to the current, so separate $x,y$ factors are unnecessary. The mass and recoil powers of these tensors implement the regrading described in Sec.~\ref{sec:massive_eft_bases}~\cite{Dong:2026StaticRecoil}.

\begin{figure}[htbp]
  \centering
  \includegraphics[width=0.95\linewidth]{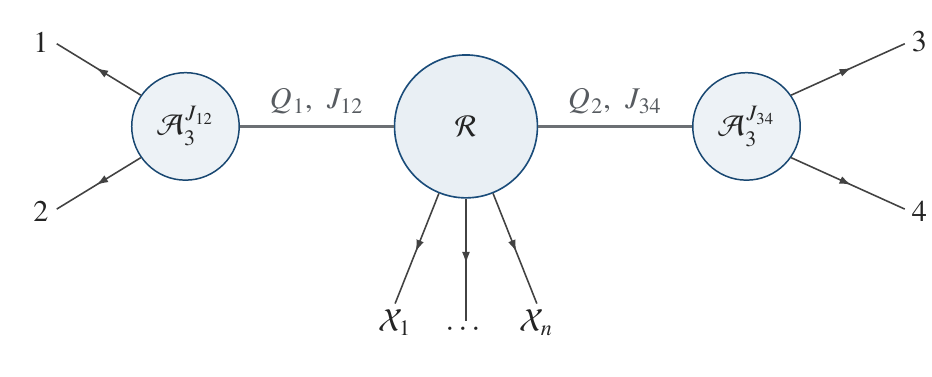}
  \caption{Auxiliary-current sewing of two heavy pairs. The blue end blobs are the two heavy-pair three-point tensors, the central blob is the residual local block, and the thick gray lines carry the auxiliary quantum numbers \((Q_1,J_{12})\) and \((Q_2,J_{34})\). The downward legs represent the optional light set \(\mathcal X\). All momenta are incoming, so \(Q_1+Q_2+K_{\mathcal X}=0\); only when \(\mathcal X\) is empty are the two current momenta equal and opposite. The gray lines are contractions, not propagators or a unitarity cut.}
  \label{fig:two_heavy_pair_sewing}
\end{figure}

The same construction extends to additional heavy pairs by introducing one auxiliary current for each pair. Each pair angular momentum is then a subchannel label, and the central block couples the currents and the remaining momentum tensors to form the full contact. {For two disjoint heavy pairs, define all-incoming momenta \(Q_1=P_1+P_2\) and \(Q_2=P_3+P_4\). If the central local block contains light legs \(\mathcal X\) with total momentum \(K_{\mathcal X}\), then \(Q_1+Q_2+K_{\mathcal X}=0\). Thus \(Q_1\) and \(Q_2\) are generally distinct. Two temporary labels for each current embed the central block with \(n\) light legs in \(U(n+4)\). The contact is }
\begin{equation}
  \mathcal A_{12|34|\mathcal X} = \sum_{J_{12},J_{34},a} \mathcal A_3^{J_{12}}(P_1,P_2,-Q_1) \odot
  \mathcal R^{a}_{J_{12}J_{34}}(Q_1,Q_2;\mathcal X) \odot \mathcal A_3^{J_{34}}(P_3,P_4,-Q_2).
  \label{eq:two_heavy_pair_partial_wave_sewing}
\end{equation}
{
The topology of these two auxiliary-current sewings is shown in Fig.~\ref{fig:two_heavy_pair_sewing}. The labels \((Q_1,J_{12})\) and \((Q_2,J_{34})\) identify the two current positions. When \(\mathcal X\) is empty, \(Q_2=-Q_1\), and the familiar single-transfer four-point kinematics is recovered.
}
\FloatBarrier
For a four-point process with only heavy external legs, momentum conservation gives $Q_1+Q_2=0$. The central block therefore depends on a single transfer $Q\equiv Q_1=-Q_2$. Sewing contracts its two sets of current indices with those of the heavy-pair tensors. The result is a local four-point amplitude with no auxiliary external state; its transfer dependence remains, and the heavy-pair tensors retain the other external kinematic information.

In the nonrelativistic limit, Clebsch--Gordan coefficients couple the spin tensors of the two heavy pairs with recoil-momentum tensors to form rotational scalars. For elastic scattering of two spin-$\frac12$ particles, examples are $\boldsymbol\sigma_A\!\cdot\!\boldsymbol\sigma_B$ and $(\boldsymbol\sigma_A\!\cdot\!\mathbf q) (\boldsymbol\sigma_B\!\cdot\!\mathbf q)$, where the Pauli matrices act on particles $A,B$ and $\mathbf q$ is the spatial part of $Q$. All spin and momentum indices are contracted, but the second structure still depends on recoil. This scalar contraction does not restrict the scattering to total angular momentum $J=0$.

\subsection{Selection rules from unitarity cuts}
\label{subsec:selection-rules}
\label{subsec:partial-wave-rge}

We now use the angular-momentum basis to identify cut contributions to operator mixing that vanish before loop integration. Unlike auxiliary-current sewing, a unitarity cut connects two amplitudes through physical on-shell intermediate states and integrates over their phase space. The angular integral tests whether the two amplitudes contain compatible partial waves in the chosen cut channel. Equation~\eqref{eq:partial_wave_orthogonality} makes different total angular momenta orthogonal: a contribution vanishes if the two sides have no common $j$~\cite{Jiang:2020sdh,Baratella:2020lzz}.

For distinguishable scalar two-particle states, this mechanism is visible directly in a Legendre expansion. Suppose the two cut factors in the same channel are
\begin{equation}
  A_L(\theta)=a_0P_0(\cos\theta)+a_2P_2(\cos\theta), \qquad A_R(\theta)=b_1P_1(\cos\theta)+b_2P_2(\cos\theta).
\end{equation}
Here the crossing or complex conjugation appropriate to the chosen unitarity convention is suppressed. The angular part of the two-body phase-space projection is proportional to
\begin{equation}
  \int_{-1}^{1}d\cos\theta\, A_L(\theta)A_R(\theta) = \frac{2}{5}\,a_2b_2,
  \label{eq:toy_partial_wave_inner_product}
\end{equation}
because
\begin{equation}
  \int_{-1}^{1}dz\,P_\ell(z)P_{\ell'}(z) = \frac{2}{2\ell+1}\delta_{\ell\ell'} .
\end{equation}
Only the shared $j=2$ component contributes. If either $a_2$ or $b_2$ is zero, the angular overlap vanishes even though both amplitudes can be nonzero separately. A common $j$ is necessary, but helicity, particle statistics, and internal quantum numbers can still exclude that component. The following examples show how these additional conditions enter.

Helicity first limits which angular momenta can occur on each side. Through the correspondence in Sec.~\ref{sec:amplitude_operator_bases}, a partial-wave amplitude $\mathcal B^{j,a\to b}$ represents an operator direction $\mathcal O^{j,ab}$ with the same channel angular momentum. Its matrix elements can therefore contribute only through compatible intermediate states. For two massless particles in the center-of-mass frame, define the helicity difference $\Delta h=h_{12}=h_1-h_2$. A Wigner $d$-function with this beam-axis projection exists only for
\begin{equation}
  j\geq |\Delta h|.
  \label{eq:selection_rule_A_revised}
\end{equation}
{
The same \(j\) must occur on both sides of the cut. For an external $F^+F^-$ pair, \(|\Delta h|=2\), whereas a scalar pair has \(\Delta h=0\). Any common partial wave must therefore have \(j\geq2\), and its angular overlap is built from \(d^j_{20}(\theta)\). The first kinematically allowed function is
}
\begin{equation}
  d^2_{20}(\theta)\propto \sin^2\theta ,
  \label{eq:first_nonzero_d20}
\end{equation}
{ up to normalization and sign conventions. A purely \(j=0\) scalar-side contact, such as a constant scalar form factor in this routing, therefore has no overlap with the opposite-helicity vector pair. This zero applies to the specified cut channel. Reassigning external legs in a crossed channel changes the partial-wave projection and requires a separate test~\cite{Jiang:2020sdh,Baratella:2020lzz}. }

Even an angular momentum allowed by helicity can be forbidden by exchange symmetry. For two identical massless particles with the same gauge quantum numbers and helicity, the exchange parity of the CG coefficient in Eq.~\eqref{eq:two_massless_cg_revised}, together with the internal tensor, must give the required Bose or Fermi symmetry. For identical scalars in a symmetric internal channel this eliminates odd \(j\). For two real photons, equal helicities require even \(j\) by Bose symmetry, while opposite helicities require \(j\geq 2\) since \(|h_1-h_2|=2\). Together these statements exclude \(j=1\), the Landau--Yang theorem~\cite{Landau:1948kw,Yang:1950rg}. Ref.~\cite{Jiang:2020sdh} applies angular-momentum selection rules of this kind to EFT amplitudes.

For two scalars, we can write the exchange projector explicitly. In the center-of-mass frame, let \(\mu\) be the magnetic projection, \(\hat p\) the unit relative-momentum direction, and \(Y_{j\mu}\) the spherical harmonic. The partial-wave state is schematically
\begin{equation}
  |j,\mu\rangle \propto \int d\Omega_{\hat p}\, Y_{j\mu}(\hat p)\, |\phi(\hat p)\phi(-\hat p)\rangle .
  \label{eq:identical_exchange_partial_wave_state}
\end{equation}
Exchanging the two identical particles, represented by the operator \(\mathsf P_{12}\), sends \(\hat p\to-\hat p\). Since \(Y_{j\mu}(-\hat p)=(-1)^jY_{j\mu}(\hat p)\), the Bose-symmetrized state is
\begin{equation}
  |j,\mu\rangle_{\rm Bose} = \frac12\bigl(1+\mathsf P_{12}\bigr)|j,\mu\rangle =
  \frac12\bigl[1+(-1)^j\bigr]|j,\mu\rangle .
  \label{eq:identical_exchange_projector}
\end{equation}
Odd \(j\) components are therefore projected out before a Wilson coefficient is assigned in this symmetric scalar channel. For same-helicity identical gauge bosons, the spinor CG coefficient carries the corresponding exchange parity, with the internal representation and gauge constraints imposed before a physical basis or loop cut is identified.

These overlap conditions constrain the UV terms that generate running. For four-point amplitudes, partial-wave orthogonality reduces the one-loop angular integral to products of coefficients with a shared $J$. { For a target partial wave \(J\), Ref.~\cite{Baratella:2020lzz} gives the schematic result below. External-state, internal-symmetry, and crossing sums are suppressed:
\begin{equation}
  (\gamma C)_r^J \sim -\frac{1}{8\pi^2} \sum_{\rm channels} a_L^J a_R^J
  +{\rm IR\ subtractions}.
  \label{eq:partial_wave_gamma_revised}
\end{equation}
Here \(a_L^J\) and \(a_R^J\) are the angular-expansion coefficients of the cut factors, and \(C\) is the Wilson-coefficient vector. The quantity \((\gamma C)_r^J\) is the \(J\)-projected UV contribution to target amplitude \(r\). To obtain the operator anomalous-dimension matrix \(\gamma^{\mathcal O}_{rs}\), use the normalization, crossing terms, IR subtraction, and coefficient-running conventions of Sec.~\ref{sec:rge-onshell}. This equation displays only the angular projection: shared partial waves are required. }

A concrete SMEFT application is the selection of four-fermion directions that can renormalize a dipole-like contact. The source must have an angular component that overlaps the renormalizable SM amplitude in the cut. {In the all-outgoing convention of Ref.~\cite{Baratella:2020lzz}, the target states are \((1_e,2_{\ell_j},3_{W_-^a},4_{H_i^\dagger})\) and the two source directions have states \((1_e,2_{\ell_i},3_u,4_{q_j})\). Take legs 1 and 2 as the \(s\)-channel pair. The dimension-six contacts are }
\begin{align}
  \mathcal{A}_{WH\ell e} &= \frac{C_{WH\ell e}}{\Lambda^2} \langle31\rangle\langle32\rangle(T^a)_{ij},\\
  \mathcal{A}_{e\ell uq,0} &= \frac{C_{e\ell uq,0}}{\Lambda^2} \langle12\rangle\langle34\rangle\epsilon_{ij},\\
  \mathcal{A}_{e\ell uq,1} &= \frac{C_{e\ell uq,1}}{2\Lambda^2} \left(\langle23\rangle\langle41\rangle
  +\langle13\rangle\langle42\rangle\right)\epsilon_{ij}.
\end{align}
{ The tensors $(T^a)_{ij}$ and $\epsilon_{ij}$ belong to $SU(2)$; $C_{e\ell uq,0}$ and $C_{e\ell uq,1}$ label the two four-fermion partial-wave directions. We use the exchange \(1\leftrightarrow2\) to classify their kinematics, without imposing identical-particle symmetry. The antisymmetric \(\mathcal A_{e\ell uq,0}\) contains only \(j=0\). The symmetric \(\mathcal A_{e\ell uq,1}\) and the target \(\mathcal A_{WH\ell e}\) contain \(j=1\).

The cut also requires a renormalizable SM amplitude connecting the two external-state assignments. Up to the crossing or complex conjugation appropriate to the cut, it is
\begin{equation}
  \mathcal A_{\rm SM} (1_{\bar\psi_R},2_{\bar\psi_{L i}},3_{W_-^a},4_{H_j}) = y_\psi g_2(T^a)_{ij}
  \frac{\langle13\rangle\langle43\rangle} {\langle14\rangle\langle12\rangle}.
  \label{eq:sm_partial_wave_dipole_bridge}
\end{equation}
Its \(s\)-channel coefficients obey~\cite{Baratella:2020lzz}
\begin{equation}
  a_{\rm SM}^{J=0}=0, \qquad a_{\rm SM}^{J\geq1} = \frac{y_\psi g_2(T^a)_{ij}}{\sqrt{J(J+1)}} .
  \label{eq:sm_partial_wave_dipole_coefficients}
\end{equation}
The local source and target contacts stop at \(J=1\), so only the \(J=1\) coefficient of the nonlocal SM amplitude can enter the mixing. Angular orthogonality permits the \(j=1\) direction $\mathcal{A}_{e\ell uq,1}$ to mix into $\mathcal{A}_{WH\ell e}$ and excludes the \(j=0\) direction $\mathcal{A}_{e\ell uq,0}$. We can thus select the four-fermion direction before carrying out the remaining phase-space and internal-index algebra. }

A zero established in one routing is a statement about that cut contribution. To establish a zero in the full mixing by these selection rules, every allowed routing and crossed channel must be excluded, including the gauge and flavor contractions. Factorizable UV terms from lower-point counterterms must also be included: conversion to a physical operator basis can turn them into local contributions not tested by contact-polynomial overlap alone ~\cite{Jiang:2020sdh}. Helicity-weight and operator-length constraints give further restrictions in the holomorphic nonrenormalization cases~\cite{Cheung:2015aba,Bern:2019wie,Jiang:2020sdh}.

\subsection{UV spin constraints on EFT coefficients}
\label{subsec:partial-wave-summary}

Which combinations of Wilson coefficients can a heavy particle of given spin generate at tree level? At fixed field content and EFT order, the change from a contact basis to a partial-wave basis is linear. It exposes the exchanged spin in the channel in which the particle propagates~\cite{Jiang:2020sdh,Shu:2021generalPartialWaves}.

First isolate the exchange contribution in a specified channel $\mathcal I$, with heavy spins in the set $\mathcal S_{\rm UV}$. The spin fixes the angular-momentum sector of the pole residue. Its normalization depends on the couplings at the two ends of the propagator. Independent analytic terms, including any local remainder from an off-shell completion, are assumed absent or matched separately. Expanding the selected pure-spin exchanges well below their masses then restricts the local amplitude at the chosen EFT order to
\begin{equation}
  \mathcal A^{\rm loc}_{\mathcal I} = \sum_{j\in\mathcal S_{\rm UV}}\sum_{a,b}
  c^{j}_{ab}\,\mathcal B^{j,a\to b}_{\mathcal I} .
  \label{eq:uv_spin_selected_eft_subspace}
\end{equation}
{ The labels \(a,b\) distinguish states with the same \(j\), including internal representations when needed.} Thus the spin hypothesis selects a subspace of local amplitudes. To express this restriction in an ordinary basis, write $\mathcal A^{\rm loc}=\sum_i C_i\mathcal B_i$ for the same exchange contribution, and expand each basis element in partial waves:
\begin{equation}
  \mathcal B_i =\sum_{j,a,b}R^{j,ab}{}_{i}\, \mathcal B_{\mathcal I}^{j,a\to b}.
  \label{eq:uv_spin_basis_rotation}
\end{equation}
The entries $R^{j,ab}{}_{i}$ specify the spin-$j$ component of $\mathcal B_i$. The corresponding coefficient in the amplitude is $\sum_i R^{j,ab}{}_{i}C_i$, which vanishes for every excluded spin:
\begin{equation}
  \sum_i R^{j,ab}{}_{i}C_i=0, \qquad j\notin\mathcal S_{\rm UV}.
  \label{eq:uv_spin_wilson_relations}
\end{equation}
A UV spin assumption thus constrains linear combinations of Wilson coefficients. Identical-particle, gauge and flavor conditions can reduce the allowed subspace further. Li, Ni, Xiao and Yu resolved the local amplitudes into states of definite spin and gauge representation in each channel. They used this $j$-basis to classify candidate tree-level UV resonances~\cite{Li:2022abx} and applied it systematically to dimension-eight SMEFT operators~\cite{Li:2023pfw}. The same basis conversion applies to massive channels and, after the reduction in Subsec.~\ref{subsec:auxiliary-current-partial-waves}, to nonrelativistic spin and recoil structures.

An isolated $s$-channel exchange between scalar states illustrates this spin selection. A scalar coupled to nonderivative currents gives an $s$-wave, a vector coupled to a distinguishable scalar current gives a $p$-wave, and a traceless spin-two coupling gives a quadratic angular structure. For an explicit vector example, take a massless complex scalar $\phi$ with interaction $i g_VV_\mu\,\phi^\dagger\overleftrightarrow{\partial^\mu}\phi$. The vector has mass $M_V$ and coupling $g_V$. Its $s$-channel numerator has angular dependence
\begin{equation}
  \mathcal N_V\propto t-u=s\cos\theta ,
  \label{eq:vector_resonance_pwave_numerator}
\end{equation}
{
and the leading local term from the heavy propagator is therefore
}
\begin{equation}
  \mathcal A_V^{\rm loc} \propto \frac{g_V^2}{M_V^2}(t-u) =\frac{g_V^2s}{M_V^2}P_1(\cos\theta).
  \label{eq:vector_resonance_pwave_contact}
\end{equation}
Only $P_1$ occurs, so this leading contact lies in a single $j=1$ direction. Any basis decomposition of this contribution must obey the relations in Eq.~\eqref{eq:uv_spin_wilson_relations} for $j\neq1$. For neutral identical scalars, Bose symmetry instead excludes this odd partial wave. The vector-current example therefore uses distinguishable particle and antiparticle states.

Crossing provides a different reason why the full amplitude need not have the spin content of one isolated exchange. An exchange that has definite spin in the $t$ or $u$ channel need not be a single partial wave when expanded in the $s$ channel. To see this explicitly, consider the crossing-symmetric amplitude for identical massless scalars generated by a heavy scalar $X$, with derivative coupling normalized so that
\begin{equation}
  \mathcal{A}_X(s,t,u) = g_X^2 \left[ \frac{s^2}{M_X^2-s} + \frac{t^2}{M_X^2-t}
  + \frac{u^2}{M_X^2-u} \right].
  \label{eq:scalar_chain_heavy_exchange}
\end{equation}
Here $M_X$ is the heavy mass and $g_X$ has mass dimension $-1$. The residue of each pole is spin zero in its own channel. At $|s|,|t|,|u|\ll M_X^2$, expanding the propagators in $s/M_X^2$, $t/M_X^2$, and $u/M_X^2$ gives the leading local term
\begin{equation}
  \mathcal{A}_{\rm loc}^{(8)} = \frac{g_X^2}{M_X^2}(s^2+t^2+u^2)+\cdots .
  \label{eq:scalar_chain_local}
\end{equation}
{
For massless external scalars, \(s+t+u=0\). At fixed center-of-mass energy,
}
\begin{equation}
  t=-\frac{s}{2}(1-\cos\theta), \qquad u=-\frac{s}{2}(1+\cos\theta),
  \label{eq:scalar_chain_center_of_mass}
\end{equation}
{
so the local polynomial decomposes as
}
\begin{equation}
  s^2+t^2+u^2 = s^2\left[ \frac{5}{3}P_0(\cos\theta) + \frac{1}{3}P_2(\cos\theta) \right].
  \label{eq:scalar_chain_partial_waves}
\end{equation}
The local amplitude thus contains both $j=0$ and $j=2$ in the $s$ channel, although the only exchanged particle is a scalar. The $j=2$ component comes from the crossed $t^2+u^2$ terms, not from a spin-two UV state. Equation~\eqref{eq:uv_spin_wilson_relations} consequently constrains the selected exchange contribution in its specified channel; crossed contributions and separately matched contact terms must be included before interpreting the complete coefficient vector. Once that full local amplitude is known, its partial waves also determine the possible cut overlaps discussed in Subsec.~\ref{subsec:selection-rules}.

\section{Collider EFT from amplitudes}
\label{sec:collider-helicity-eft}

Which combinations of Wilson coefficients can a collider measurement resolve at linear order? The contact bases of Secs.~\ref{sec:amplitude_operator_bases}--\ref{sec:massive_eft_bases} specify the allowed helicity and internal-symmetry structures. A parametrization in terms of couplings can make their gauge-symmetry relations explicit~\cite{Gupta:2014rxa}. To infer sensitivity we need the interference with the SM for the measured final state, including the cuts and reconstruction used in the fit~\cite{LHCEFTWG:2022observables}.

In diboson production, radiation or off-shell kinematics can change which helicity amplitudes overlap. Resolving a decay angle can recover an interference term even with the hard production amplitudes held fixed. The angular projections below use the conventions of Sec.~\ref{sec:partial-waves-selection}.

\subsection{Hard functions and the collider EFT expansion}
\label{subsec:scet-helicity-hard-functions}

A collider prediction separates the short-distance interaction from lower-scale radiation and the measurement. The finite helicity amplitude supplies the first ingredient. Soft-collinear effective theory (SCET) makes this separation explicit when a factorization theorem applies: a process with well-separated energetic directions is matched onto gauge-invariant collinear fields, with one sector per direction. Choosing fields of definite helicity gives the hard Lagrangian~\cite{Bauer:2000yr,Moult:2015aoa}
\begin{equation}
  \mathcal L_{\rm hard}^{(0)} = \sum_{\{\lambda_i\},\kappa} \int[d\tilde p]\,
  {\mathcal C_{\lambda_1\cdots\lambda_N}^{\kappa}} (\{\tilde p_i\},\mu)
  O_{\lambda_1\cdots\lambda_N}^{\kappa}(\{\tilde p_i\}),
  \label{eq:scet_helicity_hard_lagrangian}
\end{equation}
{
where $\lambda_i$ label helicities, $\kappa$ labels a color basis, $[d\tilde p]$ integrates the large momentum labels of the collinear fields, and $\mu$ is the renormalization scale. The quantity $\mathcal C$ is the SCET hard coefficient multiplying the indicated operator. After the SCET renormalization factor removes the universal infrared poles of the full-theory amplitude, this coefficient is its finite helicity amplitude in the chosen infrared subtraction scheme, color basis, and phase convention,
}
\begin{equation}
  {\mathcal C_{\lambda_1\cdots\lambda_N}^{\kappa}} =-i\,A_{\lambda_1\cdots\lambda_N,{\rm fin}}^{\kappa},
  \label{eq:scet_coefficients_from_helicity_amplitudes}
\end{equation}
{ in the convention of Ref.~\cite{Moult:2015aoa}, where $A$ includes the overall Feynman-rule factor $i$. The invariant amplitude $\mathcal A$ used below omits that factor. }

A SMEFT coefficient $C_i^{(d)}$ multiplies a local interaction in the underlying Lagrangian. The SCET coefficient $\mathcal C$ describes a particular hard channel and receives contributions from all insertions that enter that channel. Beam, jet, and soft functions describe the lower-scale factors when the observable admits a factorized prediction.

The heavy-top limit of $gg\to H$ gives a simple example of this amplitude-to-operator map~\cite{Moult:2015aoa}. At leading power, one collinear gluon field lies in each beam direction. Projecting each field onto helicity gives
\begin{equation}
  \mathcal B_{i\pm}^{A} =-\varepsilon_{\mp\mu}(n_i,\bar n_i) \mathcal B_{n_i\perp,\omega_i}^{A\mu},
  \label{eq:scet_gluon_helicity_building_block}
\end{equation}
{
where $n_i$ and $\bar n_i$ are conjugate lightlike reference vectors for sector $i$, $\omega_i$ is the large label momentum, and $\mathcal B_{n_i\perp,\omega_i}^{A\mu}$ is the gauge-invariant transverse collinear gluon field. Contracting it with the polarization vector of the opposite label produces a field that creates a gluon of helicity $\pm$. The leading hard basis is therefore
}
\begin{equation}
  O_{++}^{AB} =\frac12\mathcal B_{1+}^{A}\mathcal B_{2+}^{B}H, \qquad O_{--}^{AB}
  =\frac12\mathcal B_{1-}^{A}\mathcal B_{2-}^{B}H,
  \label{eq:scet_ggH_helicity_operators}
\end{equation}
{
with color tensor $\delta^{AB}$; $A,B$ are adjoint $SU(3)_c$ indices, and the factor $1/2$ is the conventional normalization for the two gluon fields. In the all-outgoing convention the incoming gluons are crossed to outgoing legs. Because the scalar Higgs carries no spin, the two back-to-back gluons must have zero total angular momentum along the beam axis. This selects equal labels in the all-outgoing helicity basis and excludes $O_{+-}$ and $O_{-+}$ at leading power. The matching coefficients are consequently
}
\begin{equation}
  {\mathcal C_{++}=-iA_{\rm fin}(1^+,2^+;H)}, \qquad {\mathcal C_{--}=-iA_{\rm fin}(1^-,2^-;H)},
  \qquad {\mathcal C_{+-}=\mathcal C_{-+}=0} .
  \label{eq:scet_ggH_matching_coefficients}
\end{equation}
{ At subleading power, definite-helicity fields also organize multiple fields in one collinear sector, transverse-momentum insertions, and ultrasoft building blocks~\cite{Kolodrubetz:2016uim,Feige:2017zci}. For the interference analysis below we can work directly with the partonic amplitudes. We do not assume a SCET factorization theorem for every observable. }

To predict a cross section, the EFT expansion must be carried through the squaring of the amplitude. Assume hard scales below the cutoff $\Lambda$ and set odd-dimensional interactions to zero. Single dimension-six and dimension-eight insertions define $\mathcal A_6$ and $\mathcal A_8$. At the same inverse-cutoff order as $\mathcal A_8$, the amplitude can also contain two dimension-six insertions~\cite{LHCEFTWG:2022truncation}:
\begin{equation}
  \begin{aligned}
    \mathcal A
    &=\mathcal A_{\rm SM}
    +\frac{\mathcal A_6}{\Lambda^2}
    +\frac{\mathcal A_8+\mathcal A_{6,6}}{\Lambda^4}+\cdots,\\
    \mathcal A_d&=\sum_i C_i^{(d)}\mathcal A_i^{(d)},\qquad d=6,8 .
  \end{aligned}
  \label{eq:collider_amplitude_expansion}
\end{equation}
The quantity $\mathcal A_{6,6}$ contains double insertions and the quadratic input-parameter and normalization shifts required by the scheme~\cite{Criado:2018sdb}. It is an amplitude contribution, so it enters the cross section by interfering with the SM. The term $|\mathcal A_6|^2$ instead comes from squaring the single-insertion amplitude. Both are quadratic in the dimension-six coefficients and of order $\Lambda^{-4}$, but they describe different contributions. The distinction between one dimension-eight insertion and two dimension-six insertions also enters the running in Eq.~\eqref{eq:dimension_eight_rge_structure}.

At a phase-space point $\Phi$, products such as $\mathcal A_X\mathcal A_Y^*$ below are shorthand for the standard initial-state average and the sums over unresolved final-state helicities and colors. For each partonic channel, let $\mathcal N(\Phi)$ collect its flux, parton luminosity, and phase-space factors in the chosen differential convention; the hadronic prediction sums these channel contributions with their respective luminosities. The differential cross section is
\begin{align}
  \frac{d\sigma}{d\Phi} &=\frac{d\sigma_{\rm SM}}{d\Phi} +\frac{2\mathcal N(\Phi)}{\Lambda^2}
  \operatorname{Re}\!\left[ \mathcal A_{\rm SM}\mathcal A_6^* \right] \notag\\
  &\quad+\frac{\mathcal N(\Phi)}{\Lambda^4}\left[ |\mathcal A_6|^2 +2 \operatorname{Re}\!\left[
  \mathcal A_{\rm SM}(\mathcal A_8+\mathcal A_{6,6})^* \right]\right]+\cdots .
  \label{eq:collider_cross_section_expansion}
\end{align}
All amplitudes in Eq.~\eqref{eq:collider_cross_section_expansion} are evaluated at the same $\Phi$. The $\Lambda^{-2}$ term gives linear sensitivity to dimension-six coefficients only if the SM and EFT amplitudes interfere. SM couplings have a separate perturbative expansion, so this EFT expansion is also evaluated at a specified SM order.

\subsection{Helicity interference and EFT power counting}
\label{subsec:observable-expansion-noninterference}

Consider the high-energy production of two transverse gauge bosons. The helicities produced by a triple gauge interaction can be read off from its three-point amplitude. For the electroweak operator
\[
  O_{3W}\sim f^{IJK}W^I{}_{\mu}{}^{\nu}W^J{}_{\nu}{}^{\rho} W^K{}_{\rho}{}^{\mu},
\]
{ up to the normalization conventions of Refs.~\cite{Azatov:2016sqh,Falkowski:2016cxu}, locality and little-group scaling allow only all-plus and all-minus three-vector structures, }
\begin{equation}
  \mathcal A_{F^3}(1^+,2^+,3^+) =c_{F^3}[12][23][31], \qquad \mathcal A_{F^3}(1^-,2^-,3^-)
  =\widetilde c_{F^3}\langle12\rangle\langle23\rangle\langle31\rangle .
  \label{eq:f3_all_plus_collider}
\end{equation}

{
This chiral support persists when the vertex is embedded in high-energy diboson production. For tree-level $q\bar q\to V_TV_T$ at leading power, the $O_{3W}$ insertion populates the same-helicity transverse sectors $(\pm\pm)$, whereas the leading SM amplitude populates $(\pm\mp)$ ~\cite{Azatov:2016sqh,Falkowski:2016cxu,Panico:2017frx,Aoude:2019interference}. Summing the helicities of stable final-state bosons therefore gives
}
\begin{equation}
  \sum_{\lambda_1,\lambda_2} \mathcal A^{\rm SM}_{\lambda_1\lambda_2} \mathcal A^{(6)*}_{\lambda_1\lambda_2}
  =0 \quad\text{at leading power}, \qquad \mathcal A^{(6)}\ne0 .
  \label{eq:helicity_noninterference_sum}
\end{equation}
The zero is a statement about the tree-level, leading-power production amplitudes with stable bosons. There are two physically different ways to obtain interference beyond this limit: mass effects, loops, or radiation can produce overlapping hard amplitudes, while resolved decays can retain relative helicity phases lost in the stable-boson sum.

The first mechanism can lift the suppression without making the linear term large. In an inclusive $WW$ benchmark at 13 TeV, $c_W/\Lambda^2=1\,{\rm TeV}^{-2}$ multiplies the field-strength-cubed operator, denoted $O_W$ in that calculation~\cite{Degrande:2020evl}. The interference changes from $0.171\,\mathrm{pb}$ at LO to $-0.77\,\mathrm{pb}$ at NLO QCD, while the SM rate changes from $71.0\,\mathrm{pb}$ to $104\,\mathrm{pb}$. The sign refers to the linear correction, not a separate event rate. Despite the change at NLO, its magnitude stays below one percent of the SM rate in this setup. Polarized $WZ$ calculations at NLO QCD, matched to parton showers, retain the helicity information for polarization templates~\cite{Haisch:2025polarized}.

Vector decays expose the relative helicity phase without changing the hard production process. In the narrow-width limit, let $h_i$ be the helicity of the $i$th intermediate vector boson and $\lambda_i$ the helicity difference of its two decay fermions. The angles $(\theta_i,\phi_i)$ are measured in that vector's rest frame, with the polar axis chosen along its production direction. Suppressing couplings and normalization factors, the diboson amplitude is
\begin{equation}
  \mathcal M =\sum_{h_1,h_2} \mathcal A_{h_1h_2} D_{h_1}^{(1)}(\theta_1,\phi_1) D_{h_2}^{(2)}(\theta_2,\phi_2),
  \qquad D_h(\theta,\phi)\sim e^{ih\phi}d^1_{h,\lambda}(\theta),
  \label{eq:decay_helicity_phase}
\end{equation}
{
Here $\mathcal A_{h_1h_2}$ is the production amplitude and $d^1_{h,\lambda}$ is a spin-one Wigner function. Multiplying two helicity components in the squared amplitude gives
}
\begin{equation}
  \mathcal A_{h_1h_2} \mathcal A_{h'_1h'_2}^{*} e^{i(h_1-h'_1)\phi_1+i(h_2-h'_2)\phi_2}
  d^1_{h_1,\lambda_1}d^1_{h'_1,\lambda_1} d^1_{h_2,\lambda_2}d^1_{h'_2,\lambda_2}.
  \label{eq:offdiagonal_decay_interference}
\end{equation}
The decay amplitudes turn a relative production-helicity phase into an observable azimuthal dependence. Integration over a complete azimuth removes terms with $h_i\neq h'_i$; retaining the angle instead preserves their cosine and sine harmonics. Azatov, Elias-Mir\'o, Reyimuaji and Venturini showed how resolving the azimuth of the $Z$ decay plane in $WZ$ production recovers interference~\cite{Azatov:2017kzw}. Panico, Riva and Wulzer analyzed the decay harmonics and their sensitivity to reconstruction ambiguities~\cite{Panico:2017frx}. For the leading transverse interference in $W\gamma$ and $WZ$, the two production amplitudes differ by a flip from $+1$ to $-1$ on a decaying vector. This gives $|\Delta h|=2$. At tree level, neglecting absorptive phases, the CP-even $O_{3W}$ gives a $\cos2\phi$ modulation and its CP-odd dual gives $\sin2\phi$, with process-dependent polar-angle factors.

\begin{figure}[!htb]
  \centering
  \includegraphics[width=0.94\linewidth]{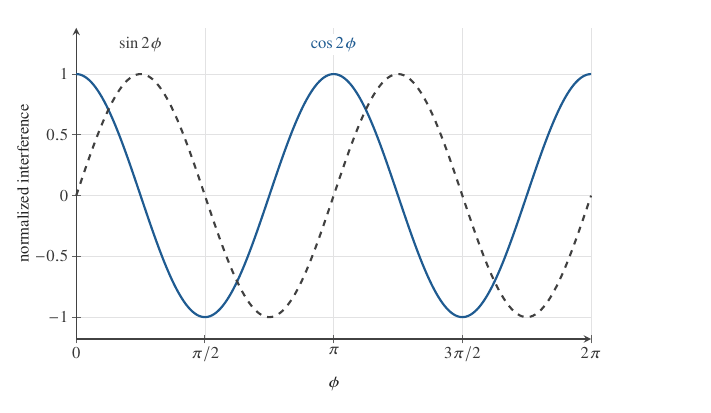}
  \caption{Azimuthal helicity-interference harmonics. The directly labelled curves show the CP-even $\cos(2\phi)$ and CP-odd $\sin(2\phi)$ components for $0\leq\phi\leq2\pi$. Their orthogonal Fourier moments provide matched observables for the two helicity structures; the plot is schematic and contains no data or fit. Each component is normalized to unit amplitude; its physical normalization and polar-angle dependence are process dependent. The harmonics are shown before reconstruction ambiguities or angular foldings are applied.}
  \label{fig:azimuthal_interference_harmonics}
\end{figure}

Figure~\ref{fig:azimuthal_interference_harmonics} shows both harmonics. Each has zero azimuthal average, but a moment weighted by the same harmonic is nonzero. The two weights distinguish the modulations when the azimuth is fully resolved.

{
{The harmonic is useful only if it survives event reconstruction. A reconstruction ambiguity averages different candidate angles and can erase one harmonic while preserving another.} In boosted leptonic $W\gamma$ production, the twofold neutrino reconstruction ambiguity approaches $\phi\leftrightarrow\pi-\phi$~\cite{Panico:2017frx}. At leading power in this limit, equal averaging gives
\begin{equation}
  \frac{\cos2\phi+\cos2(\pi-\phi)}{2}=\cos2\phi, \qquad \frac{\sin2\phi+\sin2(\pi-\phi)}{2}=0.
  \label{eq:decay_reconstruction_folding}
\end{equation}
Equal averaging preserves the CP-even interference and cancels the leading CP-odd harmonic. Finite boosts or unequal reconstruction weights can modify this folding. In fully leptonic decays, the $Z$ charged-lepton plane in $WZ$ production can retain both components~\cite{Panico:2017frx}.
}

A binned asymmetry can measure the surviving modulation without reconstructing the full angular distribution. { In boosted hadronic diboson decays, jet-substructure axes reconstruct decay planes up to discrete angular foldings~\cite{Aoude:2019interference}. Two regions in one quadrant, replicated in the symmetry-related quadrants, define the asymmetry}
\begin{equation}
  A_\phi=\frac{N(A)-N(B)}{N(A)+N(B)}, \qquad A:\ \phi_V\in[\pi/4,\pi/2],
  \qquad B:\ \phi_V\in[0,\pi/4].
  \label{eq:azimuthal_asymmetry_example}
\end{equation}
{
Here $N(A)$ and $N(B)$ include the replicated angular regions. The interference changes sign between the two sets, whereas the dominant SM and squared-EFT terms are much flatter under the same folding. Their difference therefore retains linear interference that largely cancels in the inclusive sum, while their sum supplies the normalization.
}

If the measurement removes the term of order $\Lambda^{-2}$, its leading EFT correction can come from the three terms of order $\Lambda^{-4}$ in Eq.~\eqref{eq:collider_cross_section_expansion},
\begin{equation}
  \frac{1}{\Lambda^4} \left( |\mathcal A_6|^2
  +2\operatorname{Re}[\mathcal A_{\rm SM}(\mathcal A_8+\mathcal A_{6,6})^*] \right).
  \label{eq:dim6sq_dim8_interference}
\end{equation}
{
The first term and the interference involving $\mathcal A_{6,6}$ are both quadratic in the dimension-six coefficients. The interference involving $\mathcal A_8$ probes independent dimension-eight interactions that can occupy different helicity and angular-momentum sectors ~\cite{LHCEFTWG:2022truncation}.
}

The possible dimension-eight interference can be seen directly from its local helicity structures. Representative diboson contact classes are~\cite{Degrande:2023iob}
\begin{equation}
  {F_LF_R\psi\psi^\dagger D}, \qquad {F_LF_L\psi\psi^\dagger D}, \qquad {\psi\psi^\dagger\phi^2D^3} .
  \label{eq:dim8_diboson_classes}
\end{equation}
{ Here $F_L$ and $F_R$ are the chiral electroweak field-strength spinors of Sec.~\ref{sec:amplitude_operator_bases}; $\psi$ is a fermion, $\phi$ the Higgs field, and $D$ a covariant derivative. Hermitian conjugate classes are understood. The first two classes occupy distinct transverse helicity sectors. The fermion--Higgs class with three derivatives also supplies momentum dependence for longitudinal channels. After electroweak symmetry breaking, these contacts can give $q\bar q\to VV$ amplitudes with angular components overlapping the SM. For representative high-energy $WW$ and $WZ$ partonic channels, the largest energy-growing part of the differential interference is schematically }
\begin{equation}
  { 2\operatorname{Re} \!\left(\mathcal A_{\rm SM}\mathcal A_8^*\right)
  =\hat s^2\,\mathcal F_8(\cos\theta;C_i^{(8)},\text{charges})+\cdots,}
  \label{eq:dim8_diboson_core_scaling}
\end{equation}
{ with the common factor $\Lambda^{-4}$ still to be restored. The function $\mathcal F_8$ includes the channel's angular projection, electroweak charges, and operator normalization. It can vanish for a coefficient direction or angular integral~\cite{Degrande:2023iob}, so the available growth $\hat s^2$ does not guarantee a nonzero inclusive projection. The dimension-six noninterference result cannot be applied automatically at dimension eight. {A prediction that keeps only the squared dimension-six contribution therefore needs a quantitative comparison with the dimension-eight and double-insertion terms, a power-counting argument for suppressing them, or an uncertainty assigned to their omission.} }

{ Helicity mismatch, CP symmetry, and angular projections impose different restrictions. Orthogonal external-helicity amplitudes have no overlap. A CP-even observable removes interference with a CP-odd amplitude if both the initial ensemble and measurement are CP symmetric. Angular and internal-symmetry projections can separate partial waves or gauge representations. An angular weight can retain a phase lost to integration, but cannot supply an internal quantum number absent from the channel. The local basis fixes the available helicity and $(J,R)$ sectors; the measurement selects their pairings with the SM. }

\subsection{From amplitudes to fiducial observables}
\label{subsec:finite-width-offshell-associated-jets}

A fiducial measurement selects the decay products of an unstable vector boson. How far can we use on-shell production and decay amplitudes to describe these events? For a resonant $W$ with propagator denominator $D_W$, the narrow-width approximation gives
\begin{equation}
  D_W(p^2)=p^2-m_W^2+i m_W\Gamma_W, \qquad |D_W(p^2)|^{-2}dp^2 \longrightarrow
  \frac{\pi}{m_W\Gamma_W}\delta(p^2-m_W^2)dp^2 .
  \label{eq:nwa_delta_collider}
\end{equation}
The delta function puts the resonance on shell in the phase-space integral. This is the limit used in the production-and-decay description of Eq.~\eqref{eq:decay_helicity_phase}. It assumes $\Gamma_W/m_W\ll1$ and a weight that varies slowly across the pole. In SMEFT the pole position, width, and numerator can all shift. A consistent expansion of the resonant contribution keeps those shifts at the same EFT order; freezing the delta function at the SM pole before expanding can lose terms from a shift of that pole~\cite{Helset:2017mlf}.

Terms odd about the pole, singly resonant diagrams, and off-shell phase space can carry interference absent from the stable-boson $2\to2$ result. Where these effects matter, the fiducial prediction requires the full gauge-invariant process. Its on-shell limit provides a check near the resonance.

In electroweak vector-boson fusion (VBF) with two forward jets, the quark currents that radiate the vector bosons are part of the hard $2\to4$ amplitude. Replacing it by an effective $WW\to\ell\ell$ subprocess can discard interference carried by those currents, even before any integration over decay angles. Ref.~\cite{Hwang:2023wad} isolates this effect in the simpler $2\to3$ process
\begin{equation}
  {u\gamma\to d\nu e^+} .
  \label{eq:toy_vbf_interference}
\end{equation}
{
Let $k=p_\nu+p_{e^+}$ and let $\hat s$ be the squared partonic center-of-mass energy. The dimensionless variable $z$ is defined by
}
\begin{equation}
  k^2=(2z-1)\hat s, \qquad \frac12\le z\le1 .
  \label{eq:vbf_toy_z_fraction}
\end{equation}
The $W$ pole lies at $z=(1+m_W^2/\hat s)/2$, close to $1/2$ at high energy. Increasing $z$ well beyond this value probes the off-shell lepton pair. Let $\phi$ be the relative azimuth of the production and lepton planes about $k$. The dimensionless triple-gauge coupling $\lambda_Z$ is proportional to $m_W^2C_{3W}/\Lambda^2$; the dimension-six relation $\lambda_\gamma=\lambda_Z$ makes it relevant to the photon-initiated process~\cite{Hwang:2023wad}. Near the pole, production and decay factorize and the leading interference is an azimuthal harmonic. Suppressing the common normalization gives
\begin{equation}
  \frac{d\hat\sigma_{\rm int}}{d\phi} \propto \lambda_Z\cos2\phi \left(2-\log\frac{\hat s}{m_W^2}\right)+\cdots,
  \label{eq:vbf_resonant_cos2phi_interference}
\end{equation}
{
whose integral over a complete azimuthal period vanishes. Far off shell, one displayed helicity channel, $u_L\gamma_L\to d\nu e^+$, instead gives
}
\begin{equation}
  {
  \begin{aligned}
    \frac{d\hat\sigma_{\rm int}}{d\phi}
    &\propto
    \frac{\lambda_Z e^2g^4}{m_W^2}
    \left[-\frac29-\frac{\pi^2}{6}\cos\phi\right.\\
    &\hspace{4.1cm}\left.
    +\frac{\pi^2-26+22L-6L^2}{18}\cos2\phi\right],\\[-2pt]
    L&=\log\frac{\hat s}{m_W^2}.
  \end{aligned}}
  \label{eq:vbf_offshell_inclusive_interference}
\end{equation}
The proportionality sign omits a common phase-space normalization. The distinction from the near-pole result is the constant $-2/9$: it survives azimuthal integration, whereas both cosine terms integrate to zero. The off-shell process with the associated current can thus give a nonzero inclusive interference without an angular weight.

In the full dilepton-plus-dijet process, a related variable can select events with more energy flowing into the dilepton system. Here $z=E_{\ell\ell}/\sqrt{\hat s}$ is its energy fraction in the partonic center-of-mass frame. The dijet system carries the fraction $1-z$, and its three-momentum balances that of the dilepton system. The difference of the two squared energies therefore gives $m_{\ell\ell}^2-m_{jj}^2=(2z-1)\hat s$, and hence~\cite{Hwang:2023wad}
\begin{equation}
  \mathcal H_{\rm VBF} = \frac{m_{\ell\ell}^2-m_{jj}^2} {p_T^2(jj)\cosh^2\eta_{jj}+m_{jj}^2}
  =\frac{2z-1}{(1-z)^2}.
  \label{eq:vbfhardness_definition_review}
\end{equation}
{ Here $p_T(jj)$ and $\eta_{jj}$ are the dijet system's transverse momentum and pseudorapidity in that frame, making the denominator its squared energy. A laboratory-frame pseudorapidity defines a different cut, for which the equality in terms of $z$ generally fails. In the stated two-system kinematics, $\mathcal H_{\rm VBF}$ grows monotonically with $z$ over $1/2\le z<1$. A positive value puts more than half the partonic energy into the dilepton system. The illustrative cut $\mathcal H_{\rm VBF}>5$ corresponds to $z\gtrsim0.71$ and selects a region with more visible energy-growing interference. It {also reduces the event rate, so a larger interference fraction does not alone imply a stronger coefficient bound. The sensitivity depends on the surviving SM background and squared dimension-six term as well. The amplitude motivates the cut; its benefit is determined by the full fiducial calculation.} }

{Once the full amplitude is specified, the remaining question is which of its bilinears the observable measures. A common description uses a measurement kernel $\mathbf W$~\cite{Moult:2015aoa,Panico:2017frx}:
\begin{equation}
  \sigma[\mathbf W] =\sum_{\lambda,\lambda'}\int d\Phi\, \mathbf W_{\lambda\lambda'}(\Phi)
  \mathcal A_\lambda(\Phi) \mathcal A_{\lambda'}^*(\Phi).
  \label{eq:observable_projector_helicity_matrix}
\end{equation}
The label $\lambda$ includes helicity, color, and any resolved internal or angular-momentum channel. A real observable requires $\mathbf W_{\lambda\lambda'}= \mathbf W_{\lambda'\lambda}^{*}$. The kernel contains cuts, binning, decay information, jet definitions, and angular weights. Inclusive rates are often diagonal in helicity; decay angles can retain off-diagonal phases. The selected interference therefore depends on the amplitude together with $\mathbf W$. An ordinary event rate has a positive-semidefinite kernel; signed moments and asymmetries may use an indefinite one.

Consider two production helicities, with the SM populating $A_+$ and the EFT interaction populating $A_-$. If the helicities are summed incoherently, the inclusive kernel
\begin{equation}
  \mathbf W_{\rm inc}
  =
  \begin{pmatrix}
    1&0\\
    0&1
  \end{pmatrix}
  \label{eq:inclusive_two_channel_projector}
\end{equation}
keeps $|A_+|^2+|A_-|^2$ but drops their cross term. A decay that analyzes both helicities can instead support a signed moment with an off-diagonal kernel. With $\varphi$ denoting the phase selected by the moment, a schematic example is
\begin{equation}
  \mathbf W_{\rm int}
  =
  \begin{pmatrix}
    0&e^{-i\varphi}\\
    e^{i\varphi}&0
  \end{pmatrix},
  \label{eq:interference_two_channel_projector}
\end{equation}
which selects
\begin{equation}
  \sigma[\mathbf W_{\rm int}] \propto 2\operatorname{Re}\!\left(e^{-i\varphi}A_+A_-^*\right).
  \label{eq:projector_interference_term}
\end{equation}
{A resolved decay supplies a physical analyzer of the relative helicity phase, so an angular moment can realize this type of off-diagonal projection. The matrices are schematic: an event weight cannot by itself mix orthogonal unobserved internal states. This differs from the off-shell and associated-current examples, which change the amplitude overlap before the measurement is applied.} }

Once decays and the sums over unresolved labels have been included, an event weight $w(\Phi)$ can act on the resulting differential distribution. It weights the measured kinematics; it cannot undo a sum that has already erased the phase. With flux and luminosity factors absorbed into the measure or weight, the corresponding bilinear is
\begin{equation}
  \langle X,Y\rangle_w =\int d\Phi\,w(\Phi)X(\Phi)Y^*(\Phi),
  \label{eq:observable_weighted_inner_product}
\end{equation}
Products of amplitudes here include the sums over unresolved states. Inserting the EFT expansion gives the weighted cross section
\begin{align}
  \sigma[w] &=\langle\mathcal A_{\rm SM},\mathcal A_{\rm SM}\rangle_w +\frac{2}{\Lambda^2}\operatorname{Re}
  \langle\mathcal A_{\rm SM},\mathcal A_6\rangle_w \notag\\
  &\quad+\frac{1}{\Lambda^4}\left[ \langle\mathcal A_6,\mathcal A_6\rangle_w
  +2\operatorname{Re} \langle\mathcal A_{\rm SM},\mathcal A_8+\mathcal A_{6,6}\rangle_w \right]+\cdots .
  \label{eq:observable_truncation_ledger}
\end{align}
The second term gives linear information. If it vanishes while $\langle\mathcal A_6,\mathcal A_6\rangle_w$ remains nonzero, the observable still receives a squared dimension-six contribution. Its dominance depends on the other terms at $\Lambda^{-4}$ and the assumed UV power counting. A different weight can recover a linear overlap erased by integration, as the following angular example shows.

Consider a schematic angular distribution in which the interference oscillates while the displayed SM and quadratic terms are independent of $\phi$:
\begin{equation}
  \frac{d\sigma}{d\phi} =B +\frac{C_6}{\Lambda^2}I\cos2\phi +\frac{C_6^2}{\Lambda^4}Q
  +\cdots, \qquad 0\le\phi<2\pi,
  \label{eq:one_angle_projector_distribution}
\end{equation}
where $B$ is the leading SM distribution, $I$ is the off-diagonal interference, and $Q$ is the squared dimension-six term. The inclusive rate is
\begin{equation}
  \int_0^{2\pi}d\phi\,\frac{d\sigma}{d\phi} =2\pi B+2\pi\frac{C_6^2}{\Lambda^4}Q+\cdots,
\end{equation}
where the displayed EFT correction is quadratic in the dimension-six coefficient. The moment with the matching harmonic gives
\begin{equation}
  \int_0^{2\pi}d\phi\,\cos2\phi\, \frac{d\sigma}{d\phi} =\pi\frac{C_6}{\Lambda^2}I+\cdots .
  \label{eq:one_angle_projector_moment}
\end{equation}
The unweighted integral loses the linear term because $\cos2\phi$ has zero mean. The weighted integral instead contains $\cos^2 2\phi$, with integral $\pi$. This recovers linear sensitivity in the example. It does not project onto a single EFT order: the omitted $\Lambda^{-4}$ interference terms in Eq.~\eqref{eq:observable_truncation_ledger} can share the same harmonic.

An angular moment targets a known harmonic. An optimal weight uses the full phase-space dependence of the linear correction relative to the SM event density. To construct it, take real independent coefficient coordinates, using real and imaginary parts when a coefficient is complex. A Hermitian operator basis with real coefficients is equivalent. Then
\begin{equation}
  {
  \begin{aligned}
    \frac{d\sigma}{d\Phi}
    &=f_0(\Phi)+\sum_i\frac{C_i^{(6)}}{\Lambda^2}f_i(\Phi)
    +\mathcal O(\Lambda^{-4}),\\
    f_0(\Phi)&=\frac{d\sigma_{\rm SM}}{d\Phi},\\
    f_i(\Phi)&=2\mathcal N(\Phi)\operatorname{Re}
    [\mathcal A_{\rm SM}\mathcal A_i^{(6)*}] .
  \end{aligned}}
  \label{eq:optimal_observable_expansion}
\end{equation}
For $\theta_i=C_i^{(6)}/\Lambda^2$, the derivative of the log differential event intensity at the SM point is $f_i/f_0$. The extended likelihood adds the rate term $-\mathcal L\sigma_i$ to the sum of these per-event weights, where $\mathcal L$ is the integrated luminosity and $\sigma_i=\int d\Phi\,f_i$. In the absence of detector smearing and nuisance parameters, this gives the weight and Fisher matrix~\cite{Brehmer:2016nyr}
\begin{equation}
  w_i^{\rm int}(\Phi)=\frac{f_i(\Phi)}{f_0(\Phi)}, \qquad \mathcal I_{ij}=\mathcal L\int d\Phi\,
  \frac{f_i(\Phi)f_j(\Phi)}{f_0(\Phi)} .
  \label{eq:interference_weight_inner_product}
\end{equation}
The ratio weights each event by the local interference relative to the SM density~\cite{Diehl:1997ft}. If the likelihood uses only the normalized shape, the derivative of the normalization subtracts the fractional change of the total rate:
\begin{equation}
  \begin{aligned}
    w_i^{\rm int,shape}(\Phi)
    &=\frac{f_i(\Phi)}{f_0(\Phi)}-\frac{\sigma_i}{\sigma_0},\\
    \sigma_0&=\int d\Phi\,f_0(\Phi),
    \quad
    \sigma_i=\int d\Phi\,f_i(\Phi).
  \end{aligned}
  \label{eq:shape_interference_subtraction}
\end{equation}

The diboson harmonics of Sec.~\ref{subsec:observable-expansion-noninterference} make these weights concrete. The CP-even $O_{3W}$ interaction and its CP-odd dual give the respective linear corrections~\cite{Panico:2017frx}
\begin{align}
  f_{\rm CP-even}(\Phi) &=F_{\rm even}(s,\theta,\ldots)\cos2\phi, \notag\\
  f_{\rm CP-odd}(\Phi) &=F_{\rm odd}(s,\theta,\ldots)\sin2\phi,
  \label{eq:o3w_interference_harmonics}
\end{align}
{
where $F_{\rm even}$ and $F_{\rm odd}$ contain the remaining kinematics, couplings, and phase-space factors. A $\phi$-dependent acceptance can mix these harmonics and must be included in the full measurement kernel. Before that mixing, the corresponding interference weights contain
}
\begin{equation}
  w_{\rm even}^{\rm int} \simeq\frac{F_{\rm even}\cos2\phi}{f_0}, \qquad w_{\rm odd}^{\rm int}
  \simeq\frac{F_{\rm odd}\sin2\phi}{f_0}.
  \label{eq:o3w_interference_weights}
\end{equation}
The Fourier moments keep the angular factors alone, omitting the kinematic weights $F_{\rm even}/f_0$ and $F_{\rm odd}/f_0$. For complete azimuthal coverage, or after correcting acceptance to restore orthogonality, the cosine projection gives
\begin{equation}
  \int_0^{2\pi}d\phi\,f_{\rm CP-even}=0, \qquad \int_0^{2\pi}d\phi\,\cos2\phi\,f_{\rm CP-even}
  =\pi F_{\rm even},
  \label{eq:o3w_cos2_projector}
\end{equation}
{ with the sine moment selecting the CP-odd component. The weight retains the helicity phase erased by the inclusive rate. The asymmetry in Eq.~\eqref{eq:azimuthal_asymmetry_example} performs a coarser version of this projection.

{These projections use amplitudes crossed into a common partonic channel and expressed in a common helicity and color basis. Their weighted products determine linear sensitivity; energy growth alone does not. The full fiducial simulation then determines how much of the proposed interference information survives parton showers, jet definitions, acceptance, and reconstruction~\cite{LHCEFTWG:2024simulation}. Changing that measurement prescription changes $\mathbf W$ or $w$ and hence the coefficient combination constrained by the fit.} }

Optimizing the measurement does not enlarge the domain of the EFT expansion. A useful separate diagnostic is perturbative partial-wave unitarity~\cite{Corbett:2014ora}. Using the ordered distinguishable-scalar convention $\Delta\mathcal A=16\pi\sum_J(2J+1)a_J(s)P_J(\cos\theta)$, a single dimension-six contribution $\Delta\mathcal A=C_6(s/\Lambda^2)P_J(\cos\theta)$ gives
\begin{equation}
  a_J^{(6)}(s) =\frac{C_6}{16\pi(2J+1)}\frac{s}{\Lambda^2}, \qquad \sqrt{s}\lesssim
  \left[\frac{8\pi(2J+1)}{|C_6|}\right]^{1/2}\Lambda,
  \label{eq:collider_dim6_unitarity_scale}
\end{equation}
{ The Legendre form assumes a scalar elastic channel with $m=m'=0$. General helicity amplitudes use the Wigner-$d$ functions of Sec.~\ref{sec:partial-waves-selection}. The second relation follows from the tree-level elastic estimate $|\operatorname{Re}a_J|\lesssim1/2$. Coupled channels require diagonalization of the partial-wave matrix, and another normalization changes the numerical prefactor. This scale signals a possible loss of perturbative unitarity in the helicity and partial-wave channel retained by the observable. It gives only an upper estimate of the energy range. The fitted energy must also stay below the mass gap or cutoff controlling the local expansion; the partial-wave estimate does not determine that cutoff. }

For a dimension-eight contribution $C_8s^2P_J/\Lambda^4$, the estimate scales as $\sqrt{s}\lesssim[8\pi(2J+1)/|C_8|]^{1/4}\Lambda$. With coupled channels, the most restrictive partial-wave eigenvalue sets the perturbative limit. A fit also needs an energy range in which neglected EFT orders are under control. Bins beyond that range are not controlled EFT predictions without further input; a form factor, for example, introduces an additional UV assumption~\cite{LHCEFTWG:2022truncation}.

For a diboson tail dominated by $|\mathcal A_6|^2$, two checks are particularly useful within this energy range. Evaluating a decay-angle moment with the same event selection tests how much linear interference the inclusive rate has lost. Comparing the full final-state calculation with its narrow-width limit tests whether off-shell contributions change the overlap itself. In either case the terms in Eq.~\eqref{eq:dim6sq_dim8_interference} must be assessed for the observable actually fitted.

\FloatBarrier

\section{Gravitational EFT for compact objects}
\label{sec:classical-gravity-amplitudes}

In a weak-field encounter of two compact objects, the deflection angle and the momentum carried away by gravitational waves depend on the same gravitational and worldline couplings. They require different amplitude data. The conservative deflection can be extracted from elastic scattering after accounting for the iteration of lower-order interactions. Radiation requires amplitudes with real gravitons in the final state~\cite{Goldberger:2004jt,Cheung:2018wkq,Kosower:2018adc,Kalin:2020fhe}. These weak-field calculations supply input to waveform models and complement black-hole perturbation theory and numerical relativity.

We use physical incoming and outgoing momenta for the massive objects and emitted gravitons. To compare with the all-outgoing conventions of Sec.~\ref{sec:onshell-foundations}, one must cross the incoming legs. The external particles are on shell even though the potential gravitons mediating the near-zone interaction are off shell.

\subsection{EFT scales and amplitude data}
\label{subsec:gravity-eft-scales}

Two kinds of short-distance information enter compact-object scattering. Bulk operators modify graviton self-interactions, whereas worldline operators describe the properties and response of an individual object. Their coefficients are matched to different physics and need not share a cutoff. At momenta below the bulk cutoff $\Lambda$, the bulk action can be written as
\begin{equation}
  S_{\rm bulk} = \int d^4x\sqrt{-g} \left[ \frac{2}{\kappa_{\rm grav}^2} \left( R
  + \frac{c_3}{\Lambda^4}R_{\mu\nu}{}^{\rho\sigma} R_{\rho\sigma}{}^{\alpha\beta} R_{\alpha\beta}{}^{\mu\nu}
  \right) +\cdots \right].
  \label{eq:bulk_gravity_eft_action}
\end{equation}
Here \(\kappa_{\rm grav}^2=32\pi G_N\). Since \([\kappa_{\rm grav}^{-2}]=2\) and \([R]=2\), \(R^3/\Lambda^4\) has the same mass dimension as the Einstein--Hilbert term inside the brackets. The displayed parity-even cubic-curvature contraction is one representative; the ellipsis includes other parity choices and operators with more derivatives. In four-dimensional vacuum gravity, curvature-squared terms reduce to Ricci-dependent terms removable from on-shell amplitudes or to the topological Gauss--Bonnet combination. Cubic curvature therefore supplies a leading example of a local correction to pure-graviton amplitudes, affecting both conservative and radiative two-body dynamics~\cite{Donoghue:1994dn,Endlich:2017tqa,Sennett:2019bpc}. Its coefficient belongs to the bulk gravitational theory and is independent of the choice of compact objects.

When each black hole or neutron star is much smaller than the orbital separation, its interior can be integrated out and the object represented by a worldline. The point-mass term gives the universal long-wavelength coupling. For two nonspinning objects, the first terms that depend on internal structure are
\begin{equation}
  S = S_{\rm bulk} -\sum_a m_a\int d\tau_a +\sum_a\int d\tau_a \left[ c_{E,a}E_{\mu\nu}E^{\mu\nu}
  +c_{B,a}B_{\mu\nu}B^{\mu\nu} +\cdots \right].
  \label{eq:worldline_tidal_action}
\end{equation}
Here \(\tau_a\) is the proper time along worldline \(a\), while \(E_{\mu\nu}\) and \(B_{\mu\nu}\) are the electric and magnetic parts of the Weyl tensor on that worldline. The operators multiplying \(c_{E,a}\) and \(c_{B,a}\), together with their higher-multipole and higher-derivative extensions, are ordered by the ratio of the object size to the external wavelength. In the displayed action, $[d\tau]=-1$ and $[E_{\mu\nu}]=[B_{\mu\nu}]=2$, so $[c_{E,a}]=[c_{B,a}]=-3$. Dimensionless Love numbers are obtained only after the appropriate powers of the object's radius and $G_N$ have been extracted; their numerical normalization is fixed in Eq.~\eqref{eq:tidal_deformability_love}. Matching to a black-hole solution, a neutron-star model, or an appropriate scattering amplitude fixes them~\cite{Goldberger:2004jt,Bern:2020uwk}.

The bulk expansion counts powers of graviton momentum relative to \(\Lambda\), and the worldline expansion counts powers of the object size relative to the orbital separation or radiation wavelength. A second iteration of the Newton potential, for example, changes neither the bulk nor the worldline operators. It contributes at a higher order in \(G_N\). The post-Minkowskian (PM) expansion orders the dynamics in powers of \(G_N\) at fixed velocity. The post-Newtonian (PN) expansion also uses the small orbital velocity.

The low-velocity limit makes a further distinction visible: gravitons transmitting the near-zone force have different momentum scaling from gravitons escaping as radiation. Let $r$ be the orbital separation and $v\ll1$ the relative velocity. A mode transferring momentum across the orbit during an orbital time has the potential scaling
\begin{equation}
  k^0\sim \frac{v}{r}, \qquad |\mathbf k|\sim \frac{1}{r},
  \label{eq:potential_mode_scaling}
\end{equation}
For \(v\ll1\), this gives \(k^2=(k^0)^2-|\mathbf k|^2\sim-1/r^2\), so a potential graviton is off shell and mediates the near-zone force. A radiation graviton instead satisfies \(k^0\sim |\mathbf k|\sim v/r\) and can propagate on shell to null infinity. These are momentum regions, not different external graviton species. Radiation-region effects can also enter the conservative dynamics through tails, so the elastic observable is not exhausted by near-zone exchange at every order ~\cite{Goldberger:2004jt,Goldberger:2005cd}.

The elastic four-point amplitude \(\mathcal M_4(p_1,p_2\to p'_1,p'_2)\) gives conservative scattering data. With one outgoing graviton \(k^2=0\), the five-point amplitude \(\mathcal M_5(p_1,p_2\to p'_1,p'_2,k)\) instead gives the leading radiation kernel. Gravitational Compton scattering \(\mathcal M_4(p,k\to p',k')\), with \(k^2=k'^2=0\), probes a single object and also provides a building block for two-body unitarity cuts. Its poles follow from one-graviton couplings, including spin-induced multipoles. Its independent local terms encode two-graviton response, including the tidal coefficients in Eq.~\eqref{eq:worldline_tidal_action}. These terms use the massive local basis of Sec.~\ref{sec:massive_eft_bases}, with coefficients fixed by matching to a black-hole or stellar model ~\cite{Saketh:2022xjb,Ivanov:2022qqt,BenShahar:2023spin}.

\subsection{Elastic scattering and conservative dynamics}
\label{subsec:newton-potential-example}
\label{subsec:pm-matching-classical-loops}

For elastic scattering, let \(q=p'_1-p_1=-(p'_2-p_2)\) be the momentum transfer. In the classical small-angle regime, \(|q|\) is small compared with the masses and the center-of-mass energy. Nonanalytic dependence on \(q^2\), generated by massless propagation, controls the long-range interaction: for example, \(1/\mathbf q^2\), \(1/|\mathbf q|\), and \(\log\mathbf q^2\) Fourier transform to power-law tails in position space. A polynomial in \(q^2\), by contrast, Fourier transforms to a contact term and is local at the scale being resolved~\cite{Donoghue:1994dn,Cheung:2018wkq}. Finite-size coefficients first enter local worldline or Compton vertices; sewing such vertices to massless propagators can subsequently generate nonanalytic terms in a higher-point or loop amplitude. This distinction parallels the separation of hard local information from infrared propagation in Sec.~\ref{sec:matching-onshell}.

For one-graviton exchange between two heavy scalars, Eq.~\eqref{eq:factorization_residue_foundations} fixes the pole residue by on-shell factorization. In the nonrelativistic limit this gives
\begin{equation}
  \mathcal M_{\rm tree}(\mathbf q) \simeq \frac{16\pi G_Nm_1^2m_2^2}{\mathbf q^2},
  \qquad \mathbf q=\mathbf p_{\rm out}-\mathbf p_{\rm in},
  \label{eq:newton_tree_amplitude}
\end{equation}
in the \(S=1+iT\) convention of Sec.~\ref{sec:onshell-foundations} ~\cite{Donoghue:1994dn,Cheung:2018wkq}. With relativistically normalized one-particle states, Born matching reads
\begin{equation}
  \widetilde V(\mathbf q) = -\frac{\mathcal M_{\rm tree}(\mathbf q)}{4E_1E_2} \simeq
  -\frac{4\pi G_Nm_1m_2}{\mathbf q^2},
  \label{eq:born_potential_matching}
\end{equation}
The factor $4E_1E_2$ converts the two relativistic state normalizations. Fourier transforming the remaining pole gives
\begin{equation}
  V_N(r) = \int\frac{d^3\mathbf q}{(2\pi)^3} e^{i\mathbf q\cdot\mathbf r}\widetilde V(\mathbf q) =
  -\frac{G_Nm_1m_2}{r}.
  \label{eq:newton_potential_from_amplitude}
\end{equation}

The pole residue, state normalization, and Fourier transform determine the long-range potential in this calculation. The local response coefficients of Eq.~\eqref{eq:worldline_tidal_action} remain independent matching data.

To obtain a directly comparable scattering observable, integrate the force along the leading straight-line trajectory $\mathbf r(t)=\mathbf b+\mathbf vt$, where $\mathbf b\cdot\mathbf v=0$ and $b=|\mathbf b|$ is the impact parameter. The accumulated transverse impulse is
\begin{equation}
  |\Delta\mathbf p_\perp| = \int_{-\infty}^{\infty}dt\, \frac{G_Nm_1m_2b}{(b^2+v^2t^2)^{3/2}} =
  \frac{2G_Nm_1m_2}{bv}.
  \label{eq:newton_impulse_from_potential}
\end{equation}
Dividing by \(p=\mu v\), where \(\mu=m_1m_2/(m_1+m_2)\), gives the leading small-angle result
\begin{equation}
  \chi_N = \frac{|\Delta\mathbf p_\perp|}{p} = \frac{2G_N(m_1+m_2)}{bv^2}.
  \label{eq:newton_scattering_angle}
\end{equation}
The scattering angle is gauge invariant, whereas a potential depends on the choice of canonical variables. Amplitude, worldline, Hamiltonian, and effective-one-body calculations can therefore be compared through the angle.

At higher orders, a loop amplitude contains both new interactions and repeated action of forces already determined. Extracting a new potential requires separating these contributions. The PM expansion retains arbitrary velocity and counts powers of \(G_N\); an \(L\)-loop elastic amplitude contributes at order \(G_N^{L+1}\) in the potential region. At sufficiently high PM order, a complete conservative observable also needs radiation-region and tail terms. A PN expansion further expands the result at small velocity. Generalized unitarity, Eq.~\eqref{eq:generalized_unitarity_sewing}, constructs loop integrands from tree amplitudes, with the classical contribution selected by its \(\hbar\) and momentum-region scaling. In a chosen Hamiltonian representation, the instantaneous potential-region part has the schematic expansion
\begin{equation}
  V(\mathbf p,\mathbf r) = \sum_{n\geq1}c_n(\mathbf p^2) \left(\frac{G_N}{r}\right)^n,
  \label{eq:pm_potential_expansion}
\end{equation}
Determining \(c_n\) from the \(n\)th-order amplitude requires subtracting lower-order rescattering. At fixed state normalization, and after projection onto the classical long-range part, the matching condition is
{
\begin{equation}
  \left[ \mathcal M^{(n)}_{\rm full,cl} -\mathcal M^{(n)}_{\rm EFT,iter} \right]_{\rm long\ range} =
  \mathcal M^{(n)}_{\rm EFT,new},
  \label{eq:pm_matching_condition}
\end{equation}
}
where ``iter'' is generated entirely by potentials already fixed at lower orders, while ``new'' contains the order-\(G_N^n\) interaction to be determined~\cite{Cheung:2018wkq,Bern:2019nnu}.

The first nontrivial example occurs at 2PM. The one-loop amplitude contains both a new classical interaction and the second Born iteration of the leading potential. To display the subtraction in the low-velocity limit, use two insertions of \(\widetilde V_N\) separated by a free two-body propagator. For incoming and outgoing relative momenta, define the nonrelativistic energy by \(E_{\rm NR}=\mathbf p_{\rm in}^2/(2\mu) =\mathbf p_{\rm out}^2/(2\mu)\). The corresponding iteration is
\begin{equation}
  T_{\rm NR,iter}^{(2)}(\mathbf p_{\rm in},\mathbf p_{\rm out}) = \int\frac{d^3\boldsymbol\ell}{(2\pi)^3} \frac{
  \widetilde V_N(\mathbf p_{\rm out}-\boldsymbol\ell) \widetilde V_N(\boldsymbol\ell-\mathbf p_{\rm in})}
  {E_{\rm NR}-\boldsymbol\ell^2/(2\mu)+i0},
  \label{eq:pm_second_born_iteration}
\end{equation}

The numerator applies the Newton potential twice; the denominator propagates the intermediate two-body state. Every factor is already fixed at leading order, so this term contains no new Wilson coefficient. Before subtracting it from a relativistic amplitude, the state normalization must also be converted. The nonrelativistic transition kernel has mass dimension $-2$, whereas the relativistic four-point amplitude has dimension zero. The Born convention of Eq.~\eqref{eq:born_potential_matching} relates them by $T_{\rm NR}=-\mathcal M/(4E_1E_2)$. Thus the iterated contribution to be subtracted in relativistic normalization is $\mathcal M_{\rm EFT,iter}^{(2)}=-4E_1E_2T_{\rm NR,iter}^{(2)}$. At the same low-velocity accuracy, the new long-range contribution is
\begin{equation}
  \widetilde V_{2{\rm PM}}(\mathbf q) = -\frac{1}{4E_1E_2} \left[ \mathcal M_{\rm full,cl}^{\rm 1-loop}(\mathbf q)
  -\mathcal M_{\rm EFT,iter}^{(2)}(\mathbf q) \right]_{\rm nonanalytic}.
  \label{eq:pm_iteration_subtraction_example}
\end{equation}
For example, a surviving term proportional to \(1/|\mathbf q|\) Fourier transforms into a \(1/r^2\) potential. The subtraction is representation dependent, but the final scattering angle is not; eikonal and observable-based formulations account for the same lower-order iterations without first defining a potential. Full-velocity PM matching uses the relativistic two-body energy denominator and the complete leading-PM potential instead of their Newtonian limits ~\cite{Cheung:2018wkq}.

The Kosower--Maybee--O'Connell (KMOC) formalism accounts for these iterations directly in the impulse, without choosing a potential. Let \(|\psi\rangle\) be an incoming two-body wave-packet state, \(P_1^\mu\) the momentum operator of body 1, and \(S=1+iT\) the scattering operator. The change in the expectation value of the momentum of body 1 is
\begin{equation}
  \Delta p_1^\mu = \langle\psi|S^\dagger P_1^\mu S|\psi\rangle -\langle\psi|P_1^\mu|\psi\rangle,
  \label{eq:kmoc_impulse_definition}
\end{equation}
Unitarity allows the subtraction to be written as $S^\dagger[P_1^\mu,S]$. Expanding $S=1+iT$ then gives one term linear in $T$ and one quadratic in amplitudes:
\begin{equation}
  \Delta p_1^\mu = \langle\psi|i[P_1^\mu,T]|\psi\rangle +\langle\psi|T^\dagger[P_1^\mu,T]|\psi\rangle.
  \label{eq:kmoc_impulse_two_terms}
\end{equation}
The second term is a momentum-weighted unitarity cut. It accounts for products of lower-order amplitudes in the observable, rather than a new independent interaction. Beyond leading order, it combines with the linear term to cancel the super-classical iteration terms and retain the physical classical impulse. For sharply peaked wave packets in the classical regime, the momentum transfer is small compared with the massive external momenta. Suppressing the common wave-packet normalization, the leading term reduces to
\begin{equation}
  \Delta p_1^\mu\big|_{\rm LO} = \int \hat d^4q\, \hat\delta(2p_1\!\cdot q)\, \hat\delta(2p_2\!\cdot q)\,
  e^{-ib\cdot q}\, iq^\mu\mathcal M_4(q),
  \label{eq:schematic_impulse_amplitude}
\end{equation}
where \(\hat d^4q=d^4q/(2\pi)^4\), \(\hat\delta(x)=2\pi\delta(x)\), and \(b^\mu\) is the impact parameter ~\cite{Kosower:2018adc}. The two delta functions impose the classical on-shell kinematics of the massive trajectories: the exact conditions for \(p_1+q\) and \(p_2-q\) give \(p_i\cdot q=0\) at leading order in the transfer. The integral is therefore transverse to the two incoming momenta. The Fourier phase trades this transverse momentum for the impact parameter. The eikonal representation organizes the same elastic information in an impact-parameter phase:
{
\begin{equation}
  \delta_{\rm eik}(b) \sim \int\frac{d^2\mathbf q_\perp}{(2\pi)^2} e^{-i\mathbf q_\perp\cdot\mathbf b}
  \mathcal M_{\rm cl}(\mathbf q_\perp), \qquad \Delta p_\perp^\mu =
  -\frac{\partial\delta_{\rm eik}}{\partial b_\mu}+\cdots .
  \label{eq:eikonal_impulse_derivative}
\end{equation}
} The proportionality in the first relation depends on normalization and iteration conventions~\cite{Kosower:2018adc,Kalin:2020fhe}. The eikonal phase exponentiates repeated long-range interactions. Differentiating it with respect to \(b^\mu\) brings down the transferred momentum and gives the impulse. A potential, eikonal phase, impulse, or scattering angle can thus represent the same conservative scattering data. Worldline quantum field theory takes the classical limit around fluctuating worldlines; its retarded worldline integrands can be recovered from the sum of cut and uncut KMOC contributions~\cite{Mogull:2020sak,Capatti:2024worldlines}.

\begin{figure}[htbp]
  \centering
  \includegraphics[width=0.72\linewidth]{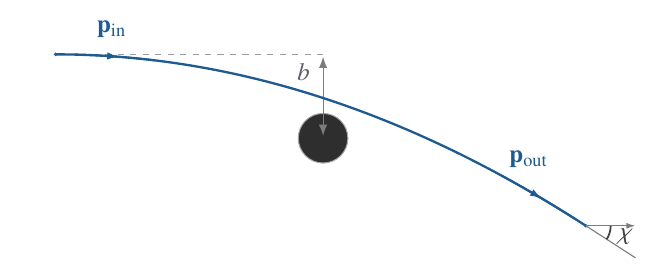}
  \caption{Impact-parameter geometry for an unbound encounter. The curve represents the relative trajectory in a test-body-style drawing, with the central disk denoting the compact object. The perpendicular separation between the incoming asymptote and the center is the impact parameter $b$, while $\chi$ is the angle between the outgoing tangent and the incoming forward direction. The blue arrows indicate the asymptotic momenta $p_{\rm in}$ and $p_{\rm out}$.}
  \label{fig:classical_deflection_geometry}
\end{figure}

Figure~\ref{fig:classical_deflection_geometry} shows the impact parameter and scattering angle for the unbound encounter discussed above.

The subtraction of lower-order iterations is only one part of the higher-order calculation. At 4PM, amplitude and worldline results also distinguish the potential and radiation regions ~\cite{Bern:2021dqo,Dlapa:2021npj}. At 5PM the amplitude calculation gives the potential-region radial action and scattering angle for nonspinning point masses. Its zeroth-, first-, and second-self-force (0SF, 1SF, and 2SF) terms exhaust the mass-ratio dependence of that contribution ~\cite{Bern:2025gpm}. This completeness statement concerns the potential region; radiation-region terms are still needed for the full observable. The complementary worldline calculation through 2SF illustrates why the conservative prescription and the treatment of tail and memory terms must also be specified when comparing results ~\cite{Driesse:2026conservative5pm}.

To pass from an unbound encounter to a bound orbit, consider the radial action, the integral of the radial momentum along the orbit. It depends on the energy and angular momentum. Its angular-momentum derivative gives the deflection in scattering. Analytic continuation of the local-in-time dynamics to negative binding energy gives bound-orbit invariants such as periastron advance and orbital period. These invariants can be used to reconstruct a Hamiltonian or effective-one-body description ~\cite{Kalin:2019rwq,Kalin:2020fhe}.

Conservative tails starting at 4PM require separate treatment. They depend on the radiation history, which differs for a single encounter and a bound orbit. The local part can be continued using the radial action; the hereditary part must be evaluated with the bound-orbit history. Explicit calculations of the nonlocal scattering tail extend through 5PM and tenth self-force order~\cite{Dlapa:2026nonlocal5pm}.

\subsection{Radiation amplitudes and waveforms}
\label{subsec:kmoc-observables}
\label{subsec:gravity-radiation-waveforms}

Elastic deflection does not specify the gravitational waves emitted during the encounter. At leading radiative order, that information comes from the five-point amplitude with one real outgoing graviton. Its classical impact-parameter transform defines a radiation kernel. Two different observables use this kernel: squaring it and integrating over graviton phase space gives radiated momentum, while a linear Fourier transform retains the phase needed for a waveform~\cite{Kosower:2018adc,Bautista:2021inx,Herrmann:2021lqe}.

In the KMOC language, assume that the incoming two-body state contains no radiation, so that \(K^\mu|\psi\rangle_{\rm in}=0\). The total radiated momentum \(R^\mu\) is then the expectation value of the radiation momentum operator \(K^\mu\),
\begin{equation}
  R^\mu \equiv \langle K^\mu\rangle = {}_{\rm in}\!\langle\psi|S^\dagger K^\mu S|\psi\rangle_{\rm in} =
  {}_{\rm in}\!\langle\psi|T^\dagger K^\mu T|\psi\rangle_{\rm in}.
  \label{eq:kmoc_radiated_momentum_operator}
\end{equation}
Here \(R^\mu\) is the inclusive radiated four-momentum, while \({\cal R}_h\) below is a helicity-resolved radiation kernel. The last equality uses the absence of incoming radiated gravitons: the identity contribution and terms linear in \(T\) vanish because \(K^\mu\) annihilates the incoming state.

To connect the operator expectation value to amplitudes, first construct the kernel for a graviton of fixed momentum and helicity. At the first nontrivial radiative order, let \(q_i=p'_i-p_i\) be the momentum transfer to body \(i\). Momentum conservation then gives \(q_1+q_2+k=0\). Suppressing the common wave-packet normalization, the helicity-\(h\) radiation kernel is the impact-parameter transform of the physical five-point amplitude:
\begin{align}
  {\cal R}_h(k;b) &= \int \hat d^4q_1\,\hat d^4q_2\, e^{-ib\cdot q_1} \hat\delta\!\left((p_1+q_1)^2-m_1^2\right)
  \hat\delta\!\left((p_2+q_2)^2-m_2^2\right) \nonumber\\
  &\qquad\times \hat\delta^{(4)}(q_1+q_2+k)\, {\cal M}_5(p_1,p_2\to p_1+q_1,p_2+q_2,k^h),
  \label{eq:kmoc_source_radiation_kernel}
\end{align}
Here \(b^\mu\) is the incoming impact parameter from the elastic problem. The two massive-particle delta functions keep the recoiling outgoing objects on shell. The outgoing states are taken on their positive-energy branches. The four-dimensional delta function enforces total momentum conservation. At leading order in the classical soft-transfer expansion, the massive-particle constraints become \(\hat\delta(2p_i\cdot q_i)\), since \(q_i^2\) in the delta-function argument contributes at higher order~\cite{Kosower:2018adc}. The transform gives the classical source for a graviton with definite \((k,h)\). At this order, the momentum carried by one-graviton radiation is
\begin{equation}
  R^\mu_{1g} = \sum_h\int d\Phi(k)\,k^\mu \big|{\cal R}_h(k;b)\big|^2 .
  \label{eq:kmoc_source_kernel_square}
\end{equation}
Here \(d\Phi(k)\) is the one-graviton Lorentz-invariant phase-space measure. Each mode contributes its momentum \(k^\mu\) times its emission probability. Contributions to the same kernel \({\cal R}_h(k;b)\) still interfere before the square is taken; the result is insensitive to an overall phase of that mode.

Beyond this order, the operator definition organizes the sum over outgoing states. Loop--tree interference, cut contributions, states with additional real quanta, and recoil corrections enter at their respective orders. The retarded radiation-reaction content and infrared cancellations require the complete sum at the order in question, not just the tree-level five-point amplitude.

The waveform needs precisely the information the inclusive momentum does not retain: how the phases of different modes combine in time. For observation direction \(\hat{\mathbf n}\), the kernel is evaluated at \(k^\mu=\omega(1,\hat{\mathbf n})\), with the impact parameter held fixed. A linear Fourier transform in the graviton frequency \(\omega\) gives the field at retarded time \(u\) and observer distance \(R_{\rm obs}\):
\begin{equation}
  h^{\rm rad}_{\mu\nu}(u,\hat{\mathbf n}) \sim \frac{1}{R_{\rm obs}} \sum_h\int_0^\infty d\omega\,
  e^{-i\omega u}\varepsilon^h_{\mu\nu}(\hat{\mathbf n}) {\cal R}_h(\omega,\hat{\mathbf n})
  +\text{c.c.},
  \label{eq:radiation_kernel_to_waveform}
\end{equation}
The factor \(1/R_{\rm obs}\) gives the radiative falloff; adding the complex conjugate makes the metric perturbation real. The tensors $\varepsilon^h_{\mu\nu}$ are transverse graviton polarizations. A helicity projection can be complex, whereas projecting the real field gives the measured plus and cross strains. The overall normalization depends on the polarization and state conventions.

Equation~\eqref{eq:radiation_kernel_to_waveform} describes an unbound encounter. A waveform for a bound system also needs its orbital motion. At leading order, analytic continuation of the scattering waveform has been checked against a post-Newtonian calculation of bound multipoles at large eccentricity ~\cite{Adamo:2024boundwaveforms}. This check is distinct from computing the integrated flux or radiated momentum. Amplitude results give the complete radiated momentum at 3PM and radiation-reaction and flux contributions at 4PM~\cite{Herrmann:2021lqe,Dlapa:2022rr}. Higher-order radiative observables can involve tails and nonlinear memory. These weak-field results constrain waveform models but do not by themselves describe the inspiral, merger, and ringdown.

\subsection{Spin and finite-size response}
\label{subsec:spin-finite-size-gravity}

The point-mass approximation leaves two kinds of compact-object structure to be matched. Spin-induced multipoles exist for an isolated rotating body; tidal multipoles are induced by an external field. On shell, the former enter one-graviton couplings and their factorization poles, while independent two-graviton contacts describe tidal response. We discuss the spin couplings first. Let \(S_{\mu\nu}\) be the antisymmetric spin tensor, \(\Omega^{\mu\nu}\) its angular velocity, \(S^\mu\) the associated spin vector after choosing a spin supplementary condition, and \(D_\lambda\) the covariant derivative. In one common normalization, the rotational kinetic term and leading spin-induced curvature couplings are~\cite{Levi:2014gsa}
\begin{equation}
  S_{\rm spin} = \int d\tau \left[ \frac12 S_{\mu\nu}\Omega^{\mu\nu} +\frac{C_{ES^2}}{2m}E_{\mu\nu}S^\mu S^\nu
  +\frac{C_{BS^3}}{6m^2}D_\lambda B_{\mu\nu} S^\mu S^\nu S^\lambda +\cdots \right].
  \label{eq:spin_worldline_action}
\end{equation}
The terms quadratic and cubic in spin encode the spin-induced quadrupole and octupole, respectively. Their operator normalizations can depend on the spin supplementary condition; the physical moments obtained after matching do not. For a Kerr black hole the moments are fixed by the mass and spin:
{
\begin{equation}
  M_\ell+iJ_\ell = m(ia)^\ell, \qquad a=\frac{|\mathbf S|}{m},
  \label{eq:kerr_multipoles}
\end{equation}
}
where $M_\ell$ and $J_\ell$ are the mass and current multipole moments, and \(a\) is the Kerr spin length in the rest frame. For example, \(\ell=2\) gives the mass quadrupole \(M_2=-ma^2\) even in the absence of an applied tidal field. The corresponding covariant spin-length vector is \(a^\mu=S^\mu/m\). In the standard normalization this pattern implies \(C_{ES^2}=1\) ~\cite{Vines:2017hyw}.

Massive little-group tensors organize the same spin couplings directly in an on-shell three-point amplitude. The spin-independent factor sets the graviton helicity weight; a symmetric tensor acting on the massive spin indices generates the spin dependence. In the anti-chiral basis used for the holomorphic classical limit, the minimally coupled three-point amplitude for a spin-\(S\) particle and a positive-helicity graviton \((h=2)\) is
\begin{equation}
  A_S^{(+2)} = \alpha(mx)^2 \left(1-\frac{|\lambda][\lambda|}{m}\right)^{\otimes 2S}.
  \label{eq:guevara_spinS_three_point}
\end{equation}
In the conventions of Ref.~\cite{Guevara:2017csg}, the graviton momentum is \(K=|\lambda]\langle\lambda|\), with massless spinors chosen as \(\langle k|=\langle\lambda|/\sqrt{x}\) and \([k|=\sqrt{x}[\lambda|\). The dimensionless variable \(x\) is fixed by the three-point kinematics through \([k|p=mx\langle k|\). Under the convention $|k\rangle\to t|k\rangle$, $|k]\to t^{-1}|k]$ of Sec.~\ref{sec:onshell-foundations}, this identity gives $x\to t^{-2}x$. Thus $(mx)^2$ has weight $t^{-4}$, as required for helicity $+2$; the auxiliary $\lambda$ spinors remain fixed. In these conventions \(\alpha=\kappa_{\rm grav}/2=\sqrt{8\pi G_N}\).

To read off the spin dependence, view \(X=|\lambda][\lambda|/m\) as a matrix acting on one anti-chiral spinor slot. The spin-\(S\) state has \(2S\) symmetrized slots. Choosing \(n\) of them on which \(X\) acts gives the binomial coefficient in the term of degree \(n\):
\begin{equation}
  (1-X)^{\otimes 2S} = 1-2SX+\binom{2S}{2}X^{\otimes2} -\binom{2S}{3}X^{\otimes3}+\cdots,
  \qquad X=\frac{|\lambda][\lambda|}{m}.
  \label{eq:spin_operator_binomial}
\end{equation}
The tensor expansion makes the multipole content explicit. Equation~\eqref{eq:spin_operator_binomial} leaves identity operators on unshown tensor slots implicit. Equal terms combine only after projection onto the totally symmetric spin-\(S\) representation. A spin-one state, for example, has two slots and gives \((1-X)^{\otimes2}=1\otimes1-(X\otimes1+1\otimes X)+X\otimes X\), abbreviated as \(1-2X+X\otimes X\) on symmetric states. After matching in the holomorphic classical limit, the three terms give spin-independent, spin-linear, and spin-quadratic interactions. Successive powers generate the multipole tower through order \(2S\)~\cite{Guevara:2017csg}, corresponding to the worldline multipole expansion. Sewing a vertex from each body across a graviton pole gives an elastic residue whose terms are homogeneous in each body's spin, {
\begin{equation}
  {\cal M}_{4,\mathrm{pole}} \sim \frac{1}{q^2} \sum_{m,n\geq0}c_m^{(1)}c_n^{(2)} {\cal I}^{(1)}_m(p_1,p_2,q,S_1)
  {\cal I}^{(2)}_n(p_1,p_2,q,S_2),
  \label{eq:guevara_spin_four_point_residue}
\end{equation}
}
Equation~\eqref{eq:guevara_spin_four_point_residue} displays only the graviton pole and the number of spin insertions; it suppresses the parity-dependent Lorentz contractions. Here \({\cal I}^{(a)}_m\) is homogeneous of degree \(m\) in \(S_a\): a linear spin--orbit term contains a contraction of the form \(\epsilon_{\mu\nu\rho\sigma}p_1^\mu p_2^\nu q^\rho S_a^\sigma\), whereas a spin-induced quadrupole contains \(q_\mu q_\nu S_a^{\langle\mu}S_a^{\nu\rangle}\), with angle brackets denoting the symmetric trace-free projection transverse to the body's velocity. The \(c_m^{(a)}\) are schematic coefficients of the spin-induced multipoles of body \(a\), including the worldline coefficients such as \(C_{ES^2}\) and \(C_{BS^3}\) in a specified normalization. The omitted kinematic factors are fixed by Lorentz invariance and, after conversion to classical spin variables, by the chosen spin supplementary condition. Covariantly, the successive terms contain rank-\(n\) spin-induced multipole tensors of the form
{
\begin{equation}
  {\cal Q}_{S^n}^{\mu_1\cdots\mu_n} q_{\mu_1}\cdots q_{\mu_n}, \qquad t=q^2\to0,
  \label{eq:spin_multipole_amplitude_structure}
\end{equation}
} Here \({\cal Q}_{S^n}\) is built from \(n\) powers of the spin vector, with a transverse symmetric trace-free projection. In the center-of-mass frame, these contractions give momentum-dependent spin multipoles. A finite-spin elementary representation ends at \(2S\). For a classical rotating body, the large-spin/coherent-state limit allows the full Kerr tower to be resummed. This relates the massive little-group tensors to the worldline multipoles~\cite{Guevara:2017csg,Vines:2017hyw,BenShahar:2023spin}.

The spin-induced tower does not exhaust the object's response to gravity. Pole sewing fixes the long-range consequences of its one-graviton couplings, but genuinely local Compton terms remain independent matching data. Those terms begin with the curvature-squared operators in Eq.~\eqref{eq:worldline_tidal_action} and encode induced tidal response. For the electric quadrupole, a common normalization defines~\cite{Hinderer:2007mb}
\begin{equation}
  Q_{ij}=-\lambda_E E_{ij}, \qquad \lambda_E=\frac{2}{3G_N}k_2R^5,
  \label{eq:tidal_deformability_love}
\end{equation}
Here \(R\) is the object's radius and \(k_2\) its dimensionless quadrupolar Love number. The relation between \(\lambda_E\) and \(c_E\) depends on the normalization of the worldline action. Magnetic response and higher multipoles are defined analogously; higher time derivatives describe frequency dependence. Lower-point couplings determine the Compton factorization poles, while finite-size matching fixes the genuine local terms. Sewing the Compton amplitude into a two-body process changes the scattering angle, bound-orbit dynamics, and emitted radiation~\cite{Bern:2020uwk,Saketh:2022xjb}.

In asymptotically flat four-dimensional vacuum general relativity, Kerr black holes have vanishing conservative linear static tidal Love numbers in the standard worldline matching scheme. Neutron stars generally have nonzero Love numbers set by their internal equation of state~\cite{Ivanov:2022qqt,Hinderer:2007mb}. These coefficients change the orbital phase and waveform during a neutron-star inspiral, allowing gravitational-wave data to constrain tidal deformability, stellar radii, and the equation of state~\cite{Abbott:2018exr}. Spin-induced multipoles also affect precession and waveform phasing, providing tests of the Kerr no-hair pattern.

A static Love number captures only the conservative, zero-frequency limit of this response. Horizon absorption, viscous neutron-star response, and dynamical tides are dissipative or frequency dependent. Worldline EFT represents them through dynamical operators and retarded correlation functions; matching to a low-frequency absorption cross section fixes the absorptive part ~\cite{Goldberger:2005cd}. On shell, this information appears in imaginary parts, cuts, and nonlocal frequency dependence of the Compton or radiative amplitude.

Once the bulk and worldline coefficients have been matched, they enter the elastic, emission and Compton amplitudes. For the local interactions the relation to the classical observables is
\begin{equation}
  \begin{aligned}
    \{\text{compact-object or UV data}\}
    &\xrightarrow{\ \mathrm{matching}\ }
    \{c_{\rm bulk},c_{\rm wl}\}
    \\
    &\xrightarrow{\ \mathrm{on\text{-}shell\ construction}\ }
    \{\mathcal M_4^{\rm elastic},\mathcal M_5^{\rm rad},
    \mathcal M_4^{\rm Compton}\}
    \\
    &\xrightarrow{\ \mathrm{observable\ map}\ }
    \{\chi,\Delta p^\mu,R^\mu,h_{\mu\nu}^{\rm rad},\ldots\}.
  \end{aligned}
  \label{eq:gravity_eft_to_observables_chain}
\end{equation}
The Compton amplitude enters the construction of the two-body amplitudes. The elastic amplitude then determines the conservative scattering angle, while the emission amplitude gives the leading radiation kernel. To predict an inspiral one still has to translate the scattering data to bound motion and evolve the orbit, including the radiation history in the tail terms.

\section{Positivity and the S-matrix bootstrap}
\label{sec:positivity-consistency}

Matching and running determine the low-energy coefficients for a specified UV theory. In forward elastic scattering we can also constrain them without specifying the heavy particles and their couplings. Analyticity and crossing relate certain Taylor coefficients of the amplitude to integrals of total cross sections. Since these cross sections are nonnegative, the relations bound the combinations of Wilson coefficients that enter the physical amplitude. Field redefinitions of the kind discussed in Sec.~\ref{sec:amplitude_operator_bases} leave this bound unchanged.

{For the forward argument we take stable external particles, subtract known low-energy one-particle poles and require a gap between the expansion point and the first multiparticle threshold. Locality and microscopic causality give analyticity away from poles and cuts. Crossing relates the two cuts, and the optical theorem expresses the forward absorptive part on the physical cut as a sum of absolute squares. A polynomial high-energy bound determines how many subtractions are needed to remove the contour at infinity; the Froissart--Martin bound is the standard gapped example. Taking a massless limit also requires an infrared regulator and a subtraction prescription fixed before the limit~\cite{Froissart:1961ux,Martin:1966ax,Adams:2006sv}. }

\subsection{Dispersion relations and positivity}
\label{subsec:forward-positivity}

\begin{figure}[htbp]
  \centering
  \definecolor{dispersionblue}{RGB}{79,135,163}
  \begin{tikzpicture}[x=1.0cm,y=1.0cm]
    \draw[->] (-5.2,0) -- (5.4,0) node[right] {$\operatorname{Re}s$};
    \draw[->] (0,-2.15) -- (0,2.2) node[above] {$\operatorname{Im}s$};
    \draw[line width=2.1pt,dispersionblue!80] (-5.0,0) -- (-2.25,0);
    \draw[line width=2.1pt,dispersionblue!80] (2.25,0) -- (5.0,0);
    \fill (0,0) circle (1.3pt);
    \node[below] at (0,-0.45) {$s_0=2m^2$};
    \node[below left] at (-2.25,-0.08) {$s=0$};
    \node[below right] at (2.25,-0.08) {$s=4m^2$};
    \node[above] at (-3.55,0.1) {crossed cut};
    \node[above] at (3.55,0.1) {physical cut};
    \draw[dispersionblue,thick,->]
      (0.62,0) arc[start angle=0,end angle=330,radius=0.62];
    \node[dispersionblue] at (0.9,0.9) {EFT contour};
    \draw[gray!75,dashed,thick]
      (0,0) ellipse[x radius=4.75,y radius=1.85];
    \node[gray!55!black,fill=white,inner sep=1pt] at (0,-1.82)
      {large contour $\to0$};
    \draw[dispersionblue,->] (2.5,0.18) -- (4.35,0.18);
    \draw[dispersionblue,->] (4.35,-0.18) -- (2.5,-0.18);
    \draw[dispersionblue,->] (-2.5,-0.18) -- (-4.35,-0.18);
    \draw[dispersionblue,->] (-4.35,0.18) -- (-2.5,0.18);
  \end{tikzpicture}
  \caption{Contour deformation for the twice-subtracted forward dispersion relation. The expansion point $s_0=2m^2$ lies between the crossed cut, $s\leq0$, and the physical cut, $s\geq4m^2$. Crossing maps the former to the latter, unitarity makes the absorptive part on the physical cut nonnegative, and the assumed high-energy bound removes the large contour.}
  \label{fig:positivity_dispersion_contour}
\end{figure}
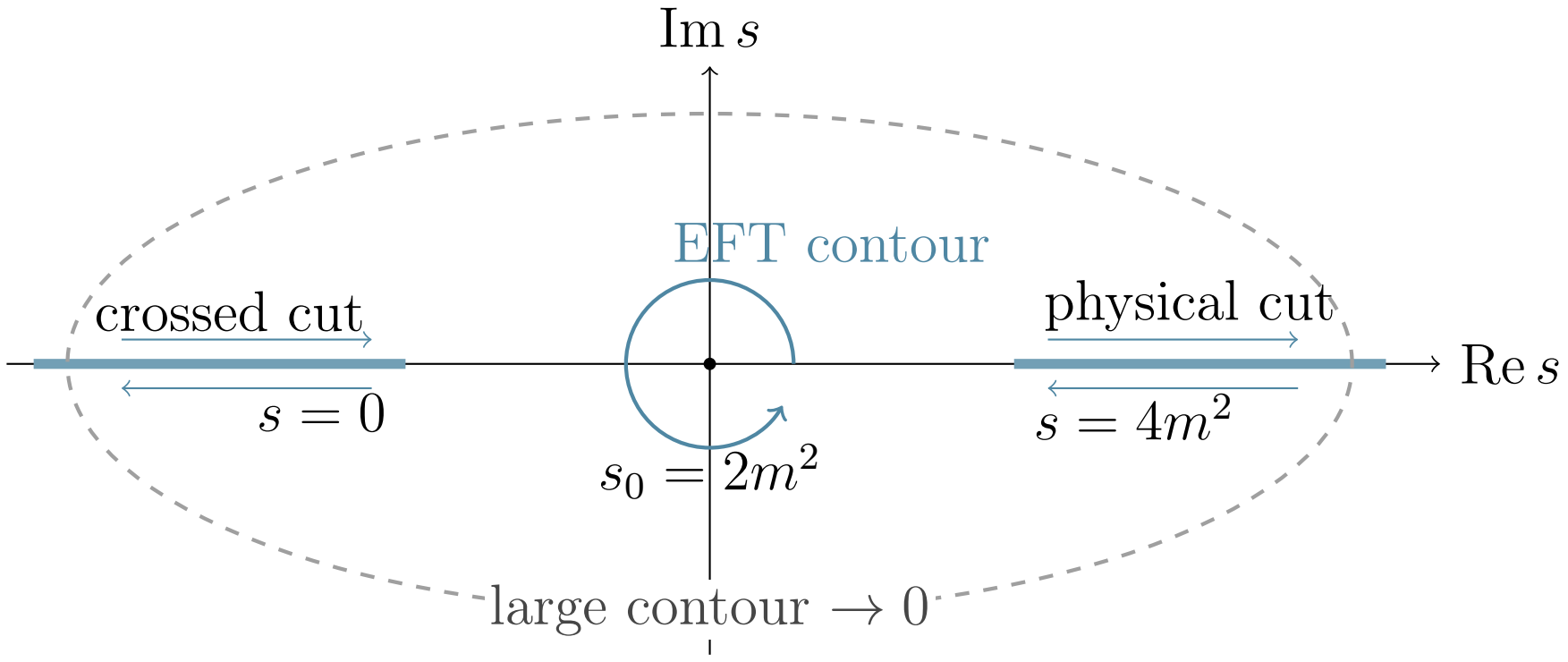

Consider identical stable scalars of mass $m$, and let \(F(s,t)\) denote the corresponding pole-subtracted scalar amplitude, with the infrared prescription fixed as above. In the forward limit, the right-hand cut begins at \(s=4m^2\), while the crossed cut lies at \(s\leq0\). The crossing-symmetric subtraction point \(s=2m^2\) lies between them. Cauchy's theorem extracts the second Taylor coefficient from a small contour around this point~\cite{deRham:2017avq}:
\begin{equation}
  a_2 \equiv \left.\frac12\frac{\partial^2 F(s,0)}{\partial s^2}\right|_{s=2m^2} = \frac{1}{2\pi i} \oint_{s=2m^2}
  \frac{F(s,0)}{(s-2m^2)^3}\,ds .
  \label{eq:positivity_cauchy_contour}
\end{equation}
{
Figure~\ref{fig:positivity_dispersion_contour} shows the contour step behind the derivation: the small contour measures the low-energy coefficient, whereas the deformed contour measures the discontinuities on the two physical cuts.
}

The large contour vanishes under the assumed high-energy bound. With \(x=s-2m^2\), crossing sends \(x\to-x\) and exchanges the upper and lower edges of the cuts. The discontinuity and the cubic denominator both change sign, so the two cut integrals are equal. This gives the factor of two in
\begin{equation}
  a_2 = \frac{2}{\pi} \int_{2m^2}^{\infty} \frac{dx}{x^3}\, \operatorname{Im}F(2m^2+x+i0,0) \geq0 .
  \label{eq:positivity_forward_dispersion}
\end{equation}
{
The equality replaces a local Taylor coefficient by measurable spectral data; the inequality then follows from the optical theorem. It is strict when the chosen initial state has a nonzero total cross section in the integration range. The frequently used crossing variable
}
\begin{equation}
  \nu\equiv\frac{s-u}{2} =s-2m^2+\frac{t}{2}
  \label{eq:positivity_crossing_variable}
\end{equation}
{
centers the expansion at the crossing-symmetric point: \(s\leftrightarrow u\) sends \(\nu\to-\nu\). Thus Eq.~\eqref{eq:positivity_forward_dispersion} is equivalently the positivity of \(\tfrac12\partial_\nu^2F(0,0)\); the variable \(\nu\) simply makes crossing manifest.
}

For a real scalar, consider the leading contribution from \(\mathcal L_{\rm EFT}\supset c(\partial_\mu\phi\partial^\mu\phi)^2/\Lambda^4\). The local polynomial can be displayed in massless kinematics. The dispersion relation itself is evaluated with \(m\ne0\) before taking the massless limit:
\begin{equation}
  \mathcal A_4 = \frac{2c}{\Lambda^4}(s^2+t^2+u^2)+\cdots, \qquad \mathcal A_4(s,0,-s) =
  \frac{4c}{\Lambda^4}s^2+\cdots, \qquad c\geq0 .
  \label{eq:scalar_c_positive}
\end{equation}
The two calculations identify the same coefficient. At finite mass each pairwise momentum contraction replaces \(s,t,u\) by \(s-2m^2,t-2m^2,u-2m^2\) in the corresponding squared term. At \(t=0\), the \(s\)- and \(u\)-channel terms still give \(4c/\Lambda^4\) as the coefficient of \(\nu^2\). The mass changes the analytic domain but not this coefficient of the displayed contact. Comparing it with the positive spectral integral gives the tree-level sign bound. In this example $c<0$ also permits superluminal fluctuations on suitable backgrounds, relating the dispersive obstruction to microscopic causality~\cite{Adams:2006sv}.

Tree-level exchange shows explicitly how this positive coefficient can arise from heavy-state data. Take a heavy scalar \(X\) of mass \(M\) coupled through a real derivative interaction with three-point amplitude \(\mathcal A_3(X,\phi_i,\phi_j)=g_{X\phi\phi}\,p_i\!\cdot p_j\). The product of two on-shell vertices fixes each pole residue. For the displayed derivative interaction, the exchange numerator away from the pole is also specified. In massless kinematics, with no independent four-scalar contact at this order, the sum is
\begin{equation}
  \begin{aligned}
    \mathcal A_{4,\mathrm{exch}}^X
    &=
    \frac{g_{X\phi\phi}^2}{4}
    \left(
    \frac{s^2}{M^2-s}
    +\frac{t^2}{M^2-t}
    +\frac{u^2}{M^2-u}
    \right),
    \\
    &=
    \frac{g_{X\phi\phi}^2}{4M^2}(s^2+t^2+u^2)
    +\mathcal O(g_{X\phi\phi}^2p^6/M^4).
  \end{aligned}
  \label{eq:heavy_scalar_positive_matching}
\end{equation}
The derivative coupling has mass dimension $[g_{X\phi\phi}]=-1$. Expanding below the heavy pole and matching to Eq.~\eqref{eq:scalar_c_positive} gives \(c_X/\Lambda^4=g_{X\phi\phi}^2/(8M^2)>0\): the square of the on-shell coupling supplies a positive tree-level spectral weight. The general bound applies to the complete physical amplitude, including all heavy states and independent local terms~\cite{DeAngelis:2023bmd}. This is the hard matching of Subsec.~\ref{subsec:matching-hard-soft}, with the numerical factor obtained by comparing the two displayed amplitudes.

\subsection{Positivity regions for EFT coefficients}
\label{subsec:positivity-cone}

With several species or polarizations, different initial states probe different combinations of the same EFT coefficients. Their bounds must hold simultaneously, so the result is an allowed region rather than a separate sign choice for each operator. For a fixed physical two-particle state \(\Psi\), including its physical polarizations and flavor superposition, expand the local amplitude in the nonredundant on-shell basis constructed in Secs.~\ref{sec:amplitude_operator_bases}--\ref{sec:massive_eft_bases}:

\begin{equation}
  {\mathcal A_{\rm loc}(s,t;\Psi) = \sum_\alpha C_\alpha B_\alpha(s,t;\Psi).}
  \label{eq:local_basis_for_positivity}
\end{equation}

{
At a fixed order in the low-energy expansion, the pole- and infrared-subtracted forward derivative acts linearly on Eq.~\eqref{eq:local_basis_for_positivity}. It therefore constrains a definite combination of the \(C_\alpha\), determined by the external state \(\Psi\). Starting from an off-shell Lagrangian gives the same combination after projection onto the independent local amplitudes; EOM- or field-redefinition-related coefficients are not separate S-matrix directions.
}

The origin of these correlations is already visible in the unitarity cut. All external-state choices couple to a common set of intermediate states. For two-particle channel labels $\mathsf a$ and $\mathsf b$,
\begin{equation}
  \operatorname{Abs}_s\mathcal A_{\mathsf b\to\mathsf a} \equiv
  \frac{1}{2i}\operatorname{Disc}_s\mathcal A_{\mathsf b\to\mathsf a} = \frac12\sum_X\int d\Pi_X\,
  \mathcal A_{\mathsf b\to X}\mathcal A_{\mathsf a\to X}^{*} .
  \label{eq:positivity_unitarity_cut}
\end{equation}
{
All legs on the right-hand side are physical, \(X\) runs over all allowed intermediate states, and \(d\Pi_X\) is their on-shell phase-space measure. For a coherent two-particle state \(\lvert\Psi\rangle=\sum_{ij}z_{ij}\lvert ij\rangle\), the diagonal absorptive part becomes a sum of absolute squares,
}
\begin{equation}
  {\operatorname{Abs}_s\mathcal A_{\Psi\to\Psi} = \frac12\sum_X\int d\Pi_X \left|
  \sum_{ij}z_{ij}\mathcal A_{ij\to X} \right|^2 \geq0 .}
  \label{eq:positivity_coherent_cut}
\end{equation}
{
Equation~\eqref{eq:positivity_coherent_cut} is the multichannel version of the optical theorem: no individual off-diagonal amplitude need be positive, but every diagonal expectation value of the absorptive matrix is nonnegative. For spinning particles, crossing is simplest in a transversity basis; in a helicity basis the corresponding crossing matrix must be retained explicitly ~\cite{deRham:2017zjm}.
}

Equation~\eqref{eq:positivity_coherent_cut} concerns the direct cut only. The forward dispersion relation also contains a crossed cut, which exchanges labels between the initial and final states. For a product preparation, this gives another elastic matrix element in the crossed channel. For a general entangled preparation, the crossed contraction need not have that form. Thus positivity of the direct-cut matrix alone does not make the matrix of forward derivatives positive semidefinite on the full two-particle space. With paired labels \(\mathsf a=(i,j)\) and the appropriate crossing projection understood, define

\begin{equation}
  {M_{\mathsf a\mathsf b} = \left. \frac12\partial_\nu^2 \mathcal A^{\rm sub}_{\mathsf b\to\mathsf a}(\nu,0)
  \right|_{\nu=0}.}
  \label{eq:positivity_channel_matrix}
\end{equation}
{
Here \(\mathcal A^{\rm sub}\) is the physical amplitude after the isolated known low-energy one-particle poles and the specified infrared contributions have been subtracted. In the conventional elastic construction, each incoming particle is independently prepared in a one-particle superposition, \(\lvert a\rangle=\sum_i a_i\lvert i\rangle\) and \(\lvert b\rangle=\sum_j b_j\lvert j\rangle\). For every resulting product vector \(v_{\mathsf a}=a_i b_j\), the dispersion relation requires
}
\begin{equation}
  v_{\mathsf a}^*M_{\mathsf a\mathsf b}v_{\mathsf b}\geq0 .
  \label{eq:quartic_superposition_positive}
\end{equation}

For each fixed product state, this inequality is linear in the local amplitude coefficients. Intersecting all such half-spaces gives a convex cone. The form is quartic in $a_i,b_j$ because each appears once in the incoming state and once in its conjugate. This \emph{elastic positivity} condition tests factorized vectors $v_{ij}=a_i b_j$; positive semidefiniteness on arbitrary paired-label vectors is a different condition.

The spectral construction asks whether the coefficients admit a positive spectral decomposition compatible with crossing. For generic EFTs with three or more light modes, elastic product-state tests can miss constraints already at leading forward order~\cite{Li:2021lpe}. The resulting \emph{extremal positivity} cone can therefore be smaller than the region allowed by elastic positivity. Nonforward derivatives and higher moments supply further information.

For a specified class of tree-level exchanges, generators can be labeled by spin and internal representation~\cite{ZhangZhou:2020convex,Yamashita:2020gtt,RemmenRodd:2020flavor,ArkaniHamed:2020blm}. An interior point generally admits several positive decompositions. Near an extremal ray, the range of spins, gauge representations and coupling patterns compatible with the coefficient vector can narrow~\cite{Zhang:2021eeo}.

Four-photon scattering provides a two-coefficient example of this geometry. Use the two independent physical helicity amplitudes \(\Phi_1=\mathcal A(++\!\to\!++)\) and \(\Phi_2=\mathcal A(++\!\to\!--)\). With parity imposed, their leading order-\(p^4\) local terms are
\begin{align}
  \Phi_1(++\!\to\!++)&=g_2s^2+\mathcal O(p^6), \nonumber\\
  \Phi_2(++\!\to\!--)&=f_2(s^2+t^2+u^2)+\mathcal O(p^6).
  \label{eq:photon_phi_low_energy}
\end{align}
Forward dispersion relations test the combinations \(g_2+f_2\) and \(g_2-f_2\), not the helicity-flipping coefficient \(f_2\) alone. Both combinations must be nonnegative, giving \(g_2\geq|f_2|\)~\cite{Haring:2022photon}. In the normalization
\begin{equation}
  \mathcal L_8
  =
  c_1(F_{\mu\nu}F^{\nu\mu})^2
  +c_2F_{\mu\nu}F^{\nu\rho}F_{\rho\sigma}F^{\sigma\mu},
  \qquad
  \begin{aligned}
    g_2&=2(4c_1+3c_2),\\
    f_2&=2(4c_1+c_2),
  \end{aligned}
  \label{eq:photon_g2_f2_to_c1c2}
\end{equation}
the same physical inequality becomes
\begin{equation}
  c_2\geq0, \qquad 2c_1+c_2\geq0 .
  \label{eq:photon_F4_positive_wedge}
\end{equation}
The difference \(g_2-f_2=4c_2\) gives one edge of the wedge; the sum \(g_2+f_2=8(2c_1+c_2)\) gives the other. The operator coordinates change the form of the inequalities, not the physical amplitudes being tested. The same translation enters bounds on chiral \(\pi\pi\) amplitudes, flavor EFTs, and dimension-eight electroweak vector-boson scattering~\cite{ManoharMateu:2008pi,RemmenRodd:2020flavor,ZhangZhou:2018vbs}.

Electroweak channels enlarge the same construction. In the dimension-eight anomalous quartic gauge-coupling sector, the electroweak polarization and channel inequalities must hold simultaneously. Their intersection occupies a small convex part of a normalized coefficient domain~\cite{Bi:2019aqgc,ChangChenZhou:2026aqgc}. Its volume depends on the coordinates and measures theoretical restriction; it is not an experimental confidence level. A fit must intersect this region with the likelihood, using the same amplitude or operator convention for both.

Flavor gives a different physical use of correlated bounds: constraints on measured flavor-conserving interactions can limit less accessible flavor-changing ones. For dimension-eight four-fermion amplitudes, flavor-superposition positivity gives Cauchy--Schwarz-type relations between flavor-conserving and flavor-violating directions. In a representative right-handed-lepton operator class, denote the amplitude coefficient by \(c^{e,1}_{mnpq}\), with flavor indices \(m,n,p,q\in\{1,2\}\). The two-flavor relation of Ref.~\cite{RemmenRodd:2020flavor} is
\begin{equation}
  {|c^{e,1}_{1112}|^2\leq c^{e,1}_{1111}c^{e,1}_{2112}, \qquad |c^{e,1}_{1112}|=\widetilde\Lambda^{-4},\quad
  c^{e,1}_{1111}\sim c^{e,1}_{2112}=\Lambda^{-4} \quad\Longrightarrow\quad \widetilde\Lambda\geq\Lambda .}
  \label{eq:positivity_flavor_transfer}
\end{equation}
The first inequality is the amplitude constraint. Under the common scale assignment displayed on its right, it implies that the flavor-violating interaction cannot have a lower suppression scale than the two flavor-conserving ones. The scale interpretation uses that assignment; the coefficient inequality does not require equal flavor-conserving coefficients.

\begin{figure}[!htb]
  \centering
  \includegraphics[width=0.98\linewidth]{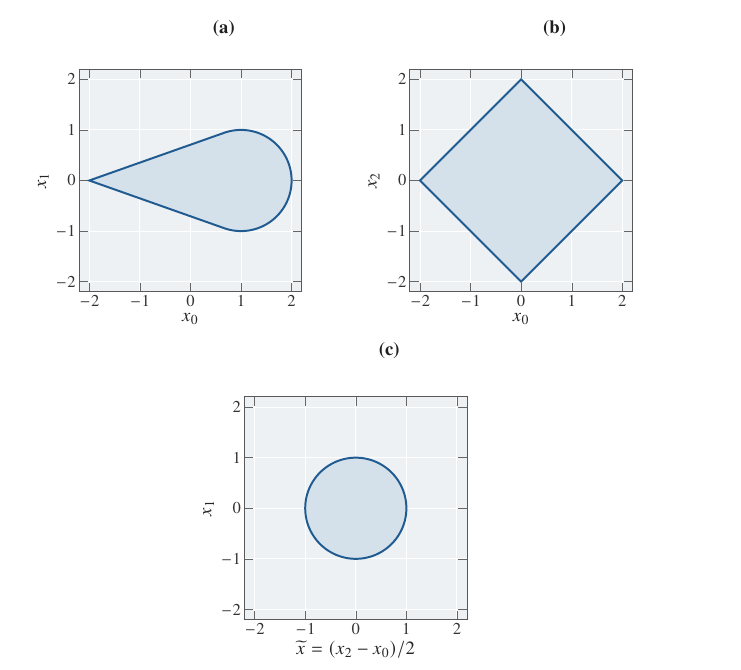}
  \caption{Flavor correlations from positivity. Projections of the two-flavor coefficient region in the CP-symmetric toy model of Ref.~\cite{RemmenRodd:2020flavor}. In its notation, $c=c_{1111}=c_{2222}=c_{1221}$ and $c_0=c_{1122}$ conserve flavor, whereas $c_1=c_{1112}=c_{1222}$ and $c_2=c_{1212}$ violate flavor by one and two units. The plotted variables are $x_i=c_i/c$ and $\widetilde{x}=(x_2-x_0)/2$, with $c>0$. Blue regions show the closures of the allowed projections; gray regions are excluded. Panel (a) is the convex hull of $(-2,0)$ and $(x_0-1)^2+x_1^2\leq1$; panel (b) satisfies $|x_0|+|x_2|\leq2$; panel (c) satisfies $\widetilde{x}^{\,2}+x_1^2\leq1$. Boundaries denote limiting saturation. Redrawn and rearranged from Fig.~1 of that reference, published under CC BY 4.0; the coefficient region is unchanged.}
  \label{fig:flavor_positivity_region}
\end{figure}

Figure~\ref{fig:flavor_positivity_region} places this inequality inside the larger two-flavor positivity region. Each panel is a projection: coefficients not displayed on its axes are allowed to vary. The curved and planar boundaries therefore show correlations that would be lost by imposing separate bounds on individual coefficients.

{
The original analysis related flavor-conserving LEP information to the coefficient probed by \(\mu\to3e\). The model-independent statement is Eq.~\eqref{eq:positivity_flavor_transfer}; any numerical scale bound also depends on the experimental likelihood and a common EFT normalization.
}

\FloatBarrier

\subsection{Complex forward limits and multipositivity}
\label{subsec:complex-forward-multipositivity}

Four-point bounds do not directly probe a contact that first appears at five points. A different test uses the fact that the same intermediate state can couple to clusters of different multiplicity. A complex forward limit allows nontrivial kinematic deformations while preserving the norm-square relation for a cluster and its conjugate. In the all-incoming convention the conjugate cluster of $(p_1,\ldots,p_n)$ is $(-\bar p_n,\ldots,-\bar p_1)$, with a bar denoting complex conjugation. The cluster momentum at the exchanged pole stays real. Individual momenta may be complex, but on the diagonal the two factors are still Hermitian conjugates~\cite{Cheung:2025multipositivity}.

The elementary algebra is the same as for the unitarity sum of squares, but now the labels distinguish clusters of external particles. For clusters containing \(a\) or \(b\) particles, let \(g_a^{k\sigma}\) be the amplitude coupling the cluster to an exchanged state of mass \(M_k\) and polarization \(\sigma\). With compatible conjugate kinematics, the coefficients of \(1/(M_k^2-s)\) form a Gram matrix,
\begin{equation}
  { R_{ab}^{(k)}=\sum_\sigma g_a^{k\sigma} (g_b^{k\sigma})^*, \qquad R^{(k)}\succeq0 .}
  \label{eq:multipositivity_residue_gram}
\end{equation}
The diagonal entries are norms; the mixed entry is an overlap and need not have a definite sign. To translate this relation to EFT data, consider a single channel at tree level in which the dispersion relation has no boundary contribution at the derivative orders of interest. Let \(\lambda_r^{(N)}\) be the coefficient of \(s^r\) in that channel of the low-energy \(N\)-point amplitude. A pole \(1/(M_k^2-s)\) contributes the weight \(M_k^{-2r-2}\) to this coefficient. The resulting moments obey
\begin{equation}
  {
  \begin{aligned}
    \lambda_i^{(2n)}&=\sum_{k,\sigma}
    \frac{|g_n^{k\sigma}|^2}{M_k^{2i+2}},
    &\lambda_j^{(2m)}&=\sum_{k,\sigma}
    \frac{|g_m^{k\sigma}|^2}{M_k^{2j+2}},\\
    \lambda_{(i+j)/2}^{(n+m)}&=\sum_{k,\sigma}
    \frac{g_n^{k\sigma}(g_m^{k\sigma})^*}{M_k^{i+j+2}},
    &\left|\lambda_{(i+j)/2}^{(n+m)}\right|^2
    &\leq\lambda_i^{(2n)}\lambda_j^{(2m)} .
  \end{aligned}}
  \label{eq:multipositivity_moments}
\end{equation}
The mixed moment is the inner product of the vectors with entries \(g_n^{k\sigma}/M_k^{i+1}\) and \(g_m^{k\sigma}/M_k^{j+1}\), so its squared magnitude is bounded by the product of their squared norms. Here \(i+j\) is even so that the mixed derivative order is integral, and spectator invariants are held fixed. Taking \(n=2,m=3\) then bounds the squared magnitude of a five-point coefficient by a product of four- and six-point coefficients. This mechanism is applied to planar tree-level pion amplitudes in large-\(N_c\) QCD with \(N_f\geq3\) light flavors, relating the anomalous Wess--Zumino--Witten interaction to nonanomalous higher-derivative chiral couplings~\cite{Cheung:2026chiralMultipositivity}. Their complex kinematics isolate the required channel, and their Regge assumption removes the contour at infinity. Extending this argument to nonplanar amplitudes or loops requires additional analytic control.

\subsection{Loops and improved positivity bounds}
\label{subsec:positivity-rge}

Light-particle loops change what a positivity bound constrains. At tree level in a gapped theory, the forward second derivative often isolates a local dimension-eight contact. At loop level, light-particle cuts add nonanalytic terms, while the split between a running coefficient and its loop matrix element depends on the renormalization scheme. Positivity must therefore be applied to the complete regulated amplitude, with its pole and infrared subtractions fixed, rather than to an isolated \(C_\alpha(\mu)\)~\cite{Bellazzini:2020moments,ChalaSantiago:2021loop}.

An improved bound uses more information than the sign of the full spectral integral. If the EFT can compute the spectrum from the first threshold up to \(\nu=\mu_{\rm sep}^2\), we can subtract that contribution explicitly. The scale \(\mu_{\rm sep}\) marks the end of this spectral interval. It has a different role from the renormalization scale \(\mu\), which separates a running coefficient from its loop matrix element. Let \(B_\Psi\) be the channel analogue of the pole-subtracted forward derivative \(a_2\) in Eq.~\eqref{eq:positivity_cauchy_contour}, and let \(\nu_{\rm th}\) be the first threshold in the centered crossing variable. For a self-crossing channel, set $\rho_\Psi^+(\nu)=\operatorname{Im}\mathcal A_\Psi(\nu+i0,0)$. For a product state with a distinct crossed channel, $\rho_\Psi^+$ instead denotes the average of the direct and crossed absorptive parts, with the spin and flavor crossing factors included. For channels to which elastic positivity applies, both contributions are nonnegative. Using the same subtraction prescription on both sides gives

\begin{equation}
  {
  \begin{aligned}
    B_{\Psi,\rm imp}(\mu_{\rm sep})
    &\equiv B_\Psi-
    \frac{2}{\pi}
    \int_{\nu_{\rm th}}^{\mu_{\rm sep}^2}
    \frac{d\nu'}{\nu'^3}\,
    \rho_{\Psi,\rm EFT}^+(\nu')
    \\
    &=\frac{2}{\pi}\int_{\mu_{\rm sep}^2}^{\infty}
    \frac{d\nu'}{\nu'^3}\,
    \rho_\Psi^+(\nu')
    \geq0 .
  \end{aligned}}
  \label{eq:improved_positivity_bound}
\end{equation}

The inequality now says that \(B_\Psi\) must be at least as large as the calculable low-energy integral, not merely nonnegative. The equality with the remaining spectral integral is exact only if the subtracted spectrum is exact. Using a truncated EFT introduces an error of the omitted EFT and loop orders. The infrared term is computed from physical on-shell EFT cuts as in Secs.~\ref{sec:matching-onshell} and~\ref{sec:rge-onshell}. At the stated perturbative order, these cuts must include products of lower-dimensional operators, including terms quadratic in dimension-six SMEFT coefficients~\cite{Bellazzini:2020moments,ChalaSantiago:2021loop}.

The relation to running coefficients is particularly useful when the matching condition fixes the starting point of the flow. In that restricted case, a positivity inequality can constrain entries of the anomalous-dimension matrix. Consider a target coefficient \(c_T\leq0\) that is absent at tree level in a specified weakly coupled UV class, so \(c_T(\Lambda)=0\) at tree level. In this leading-logarithmic test we isolate the generated logarithm rather than finite one-loop matching terms. Assume also that pairs of dimension-six interactions do not renormalize this target in the channel under study. At a lower scale \(\mu<\Lambda\), \(c_T(\mu)=\dot c_T\ln(\mu/\Lambda)/(16\pi^2)+\cdots\); because the logarithm is negative, \(c_T(\mu)\leq0\) requires \(\dot c_T\geq0\). Now let one source direction \(r_1\) be unconstrained, let a second obey \(r_2\leq0\), and write
\begin{equation}
  \dot c_T=\alpha_1r_1+\alpha_2r_2, \qquad \dot c_X\equiv16\pi^2\mu\frac{dc_X}{d\mu},
  \label{eq:positivity_rge_linear_flow}
\end{equation}
When the two source directions can be varied independently subject to these restrictions, test each with the other set to zero. Either sign of \(r_1\) is allowed, so a nonzero \(\alpha_1\) would violate \(\dot c_T\geq0\) for one sign. With \(r_2\leq0\), the second term is nonnegative only for \(\alpha_2\leq0\):
\begin{equation}
  \alpha_1=0, \qquad \alpha_2\leq0 .
  \label{eq:positivity_rge_sign_test}
\end{equation}
{
This pattern is realized for mixing from \(e^2\phi^2D^3\) into \(e^2B^2D\) in a positivity-adapted dimension-eight SMEFT basis. Here \(e\) is a charged-lepton singlet, \(\phi\) the Higgs doublet, \(B_{\mu\nu}\) the hypercharge field strength, and \(D\) a covariant derivative. One \(e^2\phi^2D^3\) combination is unconstrained and therefore cannot mix into the target; the sign-definite combination mixes with the sign in Eq.~\eqref{eq:positivity_rge_sign_test}~\cite{Chala:2023rky}. This sign test relies on the assumed tree-level matching and the absence of competing dimension-six contributions. In general, at fixed \(\mu_{\rm sep}\), the renormalization-scale dependence cancels between the running coefficients and light-particle terms in the improved bound to the order calculated. A coefficient can cross its tree-level sign boundary without violating the amplitude bound.
}

The second derivative in Eq.~\eqref{eq:positivity_forward_dispersion} measures a single moment of the absorptive spectrum. Taking further derivatives with respect to energy increases the inverse powers of energy in the integral. Derivatives with respect to \(t\) probe the angular dependence through the partial waves of Sec.~\ref{sec:partial-waves-selection}. Together these moments give linear and nonlinear inequalities relating different orders of the EFT expansion~\cite{Bellazzini:2020moments,ArkaniHamed:2020blm}.

Crossing forces some linear combinations of moments to vanish. To distinguish these \emph{null constraints} from a simple forward identity, consider again the pole-subtracted amplitude for identical scalars. In the variable of Eq.~\eqref{eq:positivity_crossing_variable} the forward amplitude is even, \(F(\nu,0)=F(-\nu,0)\), so
\begin{equation}
  \left.\partial_\nu^{2n+1}F(\nu,0)\right|_{\nu=0}=0, \qquad n=0,1,\ldots .
  \label{eq:simple_null_constraint}
\end{equation}
The odd derivatives vanish by $s\leftrightarrow u$ symmetry alone. This identity gives no additional positivity inequality. Away from the forward limit, imposing $s\leftrightarrow t$ crossing as well gives linear relations among moments of different partial waves. Tolley, Wang and Zhou~\cite{Tolley:2020gtv} and Caron-Huot and Van Duong~\cite{Caron-Huot:2020cmc} used these relations for scalar scattering. Du, Zhang and Zhou extended the construction to multiple fields, where crossing also permutes the species assigned to the external legs~\cite{Du:2021byy}. Positivity of the spectral moments uses only linear consequences of unitarity~\cite{Bellazzini:2020moments,ArkaniHamed:2020blm}. A finite truncation enforces only the crossing relations retained in it.

\Needspace{8\baselineskip}

\subsection{Numerical bootstrap and validity}
\label{subsec:numerical-smatrix-bootstrap}

A positive spectral density retains only part of unitarity. The numerical bootstrap also limits its magnitude through the probability bound in each angular-momentum channel. For identical scalars of mass \(m\) in four dimensions, take \(\cos\theta=1+2t/(s-4m^2)\), let \(P_J\) be a Legendre polynomial, and use \(\rho(s)=\sqrt{1-4m^2/s}\) for the two-body phase-space factor. We choose the normalization
\begin{equation}
  \begin{aligned}
    \mathcal A(s,t)
    & =
    32\pi\sum_{\substack{J\geq0\\J\ {\rm even}}}(2J+1)a_J(s)P_J(\cos\theta),
    \\
    S_J(s)&=1+2i\rho(s)a_J(s).
  \end{aligned}
  \label{eq:bootstrap_partial_wave_expansion}
\end{equation}
{
Here $a_J$ and $S_J$ are the partial-wave amplitude and elastic S-matrix element, respectively. The factor $32\pi$ includes the identical-boson normalization, and Bose symmetry removes odd $J$. Equivalently, $a_J=(64\pi)^{-1}\int_{-1}^{1}dz\,P_J(z)\mathcal A(s,t(z))$ for even $J$. An ordered distinguishable-particle channel convention instead uses $16\pi$ with the same definition $S_J=1+2i\rho a_J$ ~\cite{Paulos:2017fhb,EliasMiro:2022xaa}. Above threshold, probability can remain in the elastic channel or flow into inelastic channels, so unitarity places \(S_J\) inside the unit disk:
}
\begin{equation}
  |S_J(s)|\leq1 \qquad\Longleftrightarrow\qquad \operatorname{Im}a_J(s)\geq\rho(s)|a_J(s)|^2 .
  \label{eq:bootstrap_nonlinear_unitarity}
\end{equation}
For example, if \(a_J=i b\) at some energy above threshold, positivity of the absorptive part gives \(b\geq0\). The disk condition also gives \(b\leq1/\rho(s)\). The numerical bootstrap keeps this nonlinear constraint on the partial waves while requiring them to come from a single analytic, crossing-symmetric amplitude. The allowed Taylor coefficients are then obtained from that amplitude, not from independent choices of \(a_J\) in each channel.

Primal and dual calculations give different kinds of evidence. A primal amplitude that satisfies all the constraints realizes its EFT point. A dual functional nonnegative on every allowed amplitude but negative at a proposed EFT point rules that point out. At finite numerical resolution, these conclusions require different checks. Restricting the amplitude ansatz limits what the primal search can find; imposing unitarity only on an energy grid or on finitely many partial waves can also admit spurious solutions. Increasing the numerical cutoffs tests convergence, but a rigorous claim requires control of the constraints outside the sampled domain.

For photons, forward positivity gives the wedge in Eq.~\eqref{eq:photon_F4_positive_wedge}, while nonlinear unitarity further bounds ratios involving higher-order low-energy coefficients. Some directions remain unbounded without additional spectral or asymptotic assumptions~\cite{Haring:2022photon,EliasMiro:2022xaa,Paulos:2017fhb}.

Complementary primal and dual bounds have been used to study the four-dimensional gapped scalar S-matrix island. Its boundary arcs have distinct patterns of virtual states, resonances, and Regge behavior~\cite{EliasMiro:2026scalarPhases}. The gap between explicit primal amplitudes and dual exclusion also reflects different analyticity assumptions. These boundary patterns alone do not identify a unique microscopic theory. In the Higgs sector, a numerical bootstrap analysis gives two-sided bounds on a low-energy amplitude coefficient whose relation to a dimension-six Wilson coefficient depends on additional assumptions~\cite{EliasMiro:2023fqi}. The bounded coefficient need not be positive.

Numerical convergence and physical scope are separate. Even a converged result applies only to the chosen asymptotic states, spectrum, and high-energy assumptions. A maximally analytic ansatz that excludes additional physical-sheet singularities, for example, assumes more than the fixed-$t$ analyticity needed for the elementary forward bound~\cite{Paulos:2017fhb}.

The choice of external states is especially important when applying such bounds to collider processes. Unstable particles are not asymptotic states. Bounds involving them require stable external states or a controlled narrow-width or inclusive prescription; an arbitrary off-shell leg cannot be assigned positivity~\cite{Aoki:2023tmu}.

Massless particles require a separate infrared analysis. Soft and collinear thresholds can make the expansion point nonanalytic, so one must first define an infrared-safe, pole-subtracted quantity. Long-range exchange is more severe because the forward limit itself is singular. For example, graviton exchange in a fixed elastic channel has an external-state-dependent numerator \(K(s,u)\) and the schematic form
\begin{equation}
  \mathcal A_{\rm grav}(s,t) = G_N\frac{K(s,u)}{t} +\mathcal A_{\rm local}(s,t)+\cdots .
  \label{eq:graviton_forward_pole_caveat}
\end{equation}

The \(1/t\) pole comes from long-range propagation, not from the local coefficient to be bounded. It obstructs taking the forward limit in Eq.~\eqref{eq:positivity_forward_dispersion}. Subtracting or regulating it requires a dispersive argument with the corresponding high-energy Regge assumptions; it is not equivalent to simply dropping \(1/t\) in the EFT. Such dispersion relations can constrain gravitational EFT or worldline-response coefficients of the type introduced in Sec.~\ref{sec:classical-gravity-amplitudes}~\cite{Bellazzini:2019xts,Alberte:2020jsk}.

Caron-Huot et al.\ integrated dispersive sum rules against weight functions of the momentum transfer to probe small impact parameters in weakly coupled gravity~\cite{Caron-Huot:2021rmr}. In four dimensions their estimate depends logarithmically on an infrared cutoff. Under different infrared assumptions, reflection at the boundary of a flat half-space yields an infrared-finite bound on local four-scalar Wilson coefficients, including the leading gravitational correction, subject to channel-positivity conditions~\cite{Dong:2026IRFinite}. Gravitational amplitudes also constrain the cutoff scales of anomalous pseudoscalar couplings through the chiral--gravitational anomaly and the coupled pseudoscalar--photon--graviton system~\cite{Dong:2024omo,Dong:2025dpy}.

To apply a dispersive bound in a collider fit (Sec.~\ref{sec:collider-helicity-eft}), we first express both results in the same coefficient basis and at the same scale. The measurement may leave a combination poorly constrained even though crossing relates it to a tightly bounded channel. Conversely, a point inside the dispersively allowed region need not admit a UV completion. Additional channels, higher-point amplitudes or nonlinear unitarity can exclude it.

\Needspace{5\baselineskip}
\section{Conclusions and outlook}
\label{sec:synthesis-outlook}

On-shell methods are often introduced as a way of calculating scattering amplitudes in a given theory. In much of the work reviewed here, it is the interactions themselves that we wish to determine. New information about short distances enters through local terms that the poles and cuts of an amplitude leave undetermined. Once fixed by matching or experiment, a local interaction can in turn contribute to the pole residues of higher-point amplitudes and the discontinuities of loop amplitudes.

For both massless and massive particles, the local amplitudes used to classify independent interactions now provide explicit bases for matching and renormalization. An advantage of working with physical states is that one can often explain restrictions on the running that are hard to anticipate from the symmetries of the Lagrangian alone. Two independent interactions may fail to mix at a given loop order simply because none of the available intermediate states carry the required quantum numbers.

For heavy particles near rest, a relativistic amplitude basis gives us a starting point for nonrelativistic power counting. Which of the methods used in SMEFT and HEFT extend to more general nonrelativistic systems or to fields in curved spacetime?

When we infer the couplings from data, the choice of observable can matter more than the precision of the measurement. At a collider, an interference term that integrates to zero in the total rate may be visible in the decay-angle distribution of the same events. In gravitational scattering we can calculate both the energy spectrum and the waveform from the radiation amplitudes. The spectrum alone cannot tell us the relative phases needed to reconstruct the waveform.

What can we predict about one process by measuring another? Symmetry protects some relations between processes. Others hold only because the same few couplings enter at leading order. Distinguishing these cases is a priority for higher-order EFT calculations. We can predict some corrections from couplings already measured. Others depend on new local interactions.

Dispersion relations and the S-matrix bootstrap can limit this additional freedom without specifying a microscopic theory. How tightly analyticity, crossing, and unitarity constrain the combinations of couplings accessible to experiment remains an open question, particularly in the presence of light thresholds or long-range forces.

\Needspace{3\baselineskip}
In an EFT fit, a physical amplitude basis and the selection rules help identify which combinations of coefficients a measurement probes. We can then fit the same data with and without these bounds to see which limits they tighten. Quantitative bounds would help us decide when a discrepancy between processes can be accommodated by higher-order corrections and when we should reconsider which degrees of freedom are light and how they realize the symmetries of the theory.

\section*{Acknowledgements}
\phantomsection
\addcontentsline{toc}{section}{Acknowledgements}

Z.D. is supported by the European Research Council (ERC) under grant agreement No.~101039756. T.M. is supported in part by the Chinese Academy of Sciences Pioneer Initiative ``Talent Introduction Plan'' (grant No.~E4ER6601A2), the Fundamental Research Funds for the Central Universities (grant No.~E4EQ6602X2), and the National Natural Science Foundation of China (grant No.~E514660101). J.S. is supported by the National Natural Science Foundation of China under grant No.~12647107.

\bibliographystyle{elsarticle-num}
\bibliography{main}

@article{Wilson:1970ag,
    author = "Wilson, Kenneth G.",
    title = "{The Renormalization Group and Strong Interactions}",
    reportNumber = "SLAC-PUB-0807",
    doi = "10.1103/PhysRevD.3.1818",
    journal = "Phys. Rev. D",
    volume = "3",
    pages = "1818",
    year = "1971"
}

@article{Appelquist:1974tg,
    author = "Appelquist, Thomas and Carazzone, J.",
    title = "{Infrared Singularities and Massive Fields}",
    reportNumber = "Print-74-1486 (HARVARD)",
    doi = "10.1103/PhysRevD.11.2856",
    journal = "Phys. Rev. D",
    volume = "11",
    pages = "2856",
    year = "1975"
}

@article{Weinberg:1978kz,
    author = "Weinberg, Steven",
    editor = "Deser, S.",
    title = "{Phenomenological Lagrangians}",
    reportNumber = "HUTP-78-A051A",
    doi = "10.1016/0378-4371(79)90223-1",
    journal = "Physica A",
    volume = "96",
    number = "1-2",
    pages = "327--340",
    year = "1979"
}

@article{Polchinski:1983gv,
    author = "Polchinski, Joseph",
    title = "{Renormalization and Effective Lagrangians}",
    reportNumber = "HUTP-83-A018",
    doi = "10.1016/0550-3213(84)90287-6",
    journal = "Nucl. Phys. B",
    volume = "231",
    pages = "269--295",
    year = "1984"
}

@article{Georgi:1993mps,
    author = "Georgi, H.",
    title = "{Effective field theory}",
    doi = "10.1146/annurev.ns.43.120193.001233",
    journal = "Ann. Rev. Nucl. Part. Sci.",
    volume = "43",
    pages = "209--252",
    year = "1993"
}

@article{Cheung:2015aba,
    author = "Cheung, Clifford and Shen, Chia-Hsien",
    title = "{Nonrenormalization Theorems without Supersymmetry}",
    eprint = "1505.01844",
    archivePrefix = "arXiv",
    primaryClass = "hep-ph",
    reportNumber = "CALT-2015-024",
    doi = "10.1103/PhysRevLett.115.071601",
    journal = "Phys. Rev. Lett.",
    volume = "115",
    number = "7",
    pages = "071601",
    year = "2015"
}

@article{Azatov:2017kzw,
    author = "Azatov, A. and Elias-Mir{\'o}, J. and Reyimuaji, Y. and Venturini, E.",
    title = "{Novel measurements of anomalous triple gauge couplings for the LHC}",
    eprint = "1707.08060",
    archivePrefix = "arXiv",
    primaryClass = "hep-ph",
    reportNumber = "SISSA-35-2017-FISI",
    doi = "10.1007/JHEP10(2017)027",
    journal = "JHEP",
    volume = "10",
    pages = "027",
    year = "2017"
}

@article{Panico:2017frx,
    author = "Panico, Giuliano and Riva, Francesco and Wulzer, Andrea",
    title = "{Diboson interference resurrection}",
    eprint = "1708.07823",
    archivePrefix = "arXiv",
    primaryClass = "hep-ph",
    reportNumber = "CERN-TH-2017-185",
    doi = "10.1016/j.physletb.2017.11.068",
    journal = "Phys. Lett. B",
    volume = "776",
    pages = "473--480",
    year = "2018"
}

@article{Li:2022tec,
    author = "Li, Hao-Lin and Ren, Zhe and Xiao, Ming-Lei and Yu, Jiang-Hao and Zheng, Yu-Hui",
    title = "{Operators for generic effective field theory at any dimension: on-shell amplitude basis construction}",
    eprint = "2201.04639",
    archivePrefix = "arXiv",
    primaryClass = "hep-ph",
    doi = "10.1007/JHEP04(2022)140",
    journal = "JHEP",
    volume = "04",
    pages = "140",
    year = "2022"
}

@article{Jiang:2020sdh,
    author = "Jiang, Minyuan and Shu, Jing and Xiao, Ming-Lei and Zheng, Yu-Hui",
    title = "{Partial Wave Amplitude Basis and Selection Rules in Effective Field Theories}",
    eprint = "2001.04481",
    archivePrefix = "arXiv",
    primaryClass = "hep-ph",
    doi = "10.1103/PhysRevLett.126.011601",
    journal = "Phys. Rev. Lett.",
    volume = "126",
    number = "1",
    pages = "011601",
    year = "2021"
}

@article{Baratella:2020lzz,
    author = "Baratella, Pietro and Fernandez, Clara and von Harling, Benedict and Pomarol, Alex",
    title = "{Anomalous Dimensions of Effective Theories from Partial Waves}",
    eprint = "2010.13809",
    archivePrefix = "arXiv",
    primaryClass = "hep-ph",
    reportNumber = "TUM-HEP-1291/20",
    doi = "10.1007/JHEP03(2021)287",
    journal = "JHEP",
    volume = "03",
    pages = "287",
    year = "2021"
}

@article{Xu:1986xb,
    author = "Xu, Zhan and Zhang, Da-Hua and Chang, Lee",
    title = "{Helicity Amplitudes for Multiple Bremsstrahlung in Massless Nonabelian Gauge Theories}",
    reportNumber = "TUTP-86/9a, TUTP-84-3, TUTP-84-4, TUTP-84-5",
    doi = "10.1016/0550-3213(87)90479-2",
    journal = "Nucl. Phys. B",
    volume = "291",
    pages = "392--428",
    year = "1987"
}

@article{Mangano:1990by,
    author = "Mangano, Michelangelo L. and Parke, Stephen J.",
    title = "{Multiparton Amplitudes in Gauge Theories}",
    eprint = "hep-th/0509223",
    archivePrefix = "arXiv",
    reportNumber = "FERMILAB-PUB-90-113-T",
    doi = "10.1016/0370-1573(91)90091-Y",
    journal = "Phys. Rept.",
    volume = "200",
    pages = "301--367",
    year = "1991"
}

@inproceedings{Dixon:1996wi,
    author = "Dixon, Lance J.",
    title = "{Calculating scattering amplitudes efficiently}",
    booktitle = "{Theoretical Advanced Study Institute in Elementary Particle Physics (TASI 95): QCD and Beyond}",
    eprint = "hep-ph/9601359",
    archivePrefix = "arXiv",
    reportNumber = "SLAC-PUB-7106",
    pages = "539--584",
    month = "1",
    year = "1996"
}

@misc{Elvang:2013cua,
    author = "Elvang, Henriette and Huang, Yu-tin",
    title = "{Scattering Amplitudes}",
    eprint = "1308.1697",
    archivePrefix = "arXiv",
    primaryClass = "hep-th",
    month = "8",
    year = "2013"
}

@inproceedings{Cheung:2017pzi,
    author = "Cheung, Clifford",
    title = "{TASI lectures on scattering amplitudes.}",
    booktitle = "{Theoretical Advanced Study Institute in Elementary Particle Physics}: {Anticipating the Next Discoveries in Particle Physics}",
    eprint = "1708.03872",
    archivePrefix = "arXiv",
    primaryClass = "hep-ph",
    reportNumber = "CALT-TH-2017-041",
    doi = "10.1142/9789813233348_0008",
    pages = "571--623",
    year = "2018"
}

@article{Parke:1986gb,
    author = "Parke, Stephen J. and Taylor, T. R.",
    title = "{An Amplitude for $n$ Gluon Scattering}",
    reportNumber = "FERMILAB-PUB-86-042-T",
    doi = "10.1103/PhysRevLett.56.2459",
    journal = "Phys. Rev. Lett.",
    volume = "56",
    pages = "2459",
    year = "1986"
}

@article{Witten:2003nn,
    author = "Witten, Edward",
    title = "{Perturbative gauge theory as a string theory in twistor space}",
    eprint = "hep-th/0312171",
    archivePrefix = "arXiv",
    doi = "10.1007/s00220-004-1187-3",
    journal = "Commun. Math. Phys.",
    volume = "252",
    pages = "189--258",
    year = "2004"
}

@article{Cachazo:2004kj,
    author = "Cachazo, Freddy and Svrcek, Peter and Witten, Edward",
    title = "{MHV vertices and tree amplitudes in gauge theory}",
    eprint = "hep-th/0403047",
    archivePrefix = "arXiv",
    doi = "10.1088/1126-6708/2004/09/006",
    journal = "JHEP",
    volume = "09",
    pages = "006",
    year = "2004"
}

@article{Britto:2004ap,
    author = "Britto, Ruth and Cachazo, Freddy and Feng, Bo",
    title = "{New recursion relations for tree amplitudes of gluons}",
    eprint = "hep-th/0412308",
    archivePrefix = "arXiv",
    doi = "10.1016/j.nuclphysb.2005.02.030",
    journal = "Nucl. Phys. B",
    volume = "715",
    pages = "499--522",
    year = "2005"
}

@article{Britto:2005fq,
    author = "Britto, Ruth and Cachazo, Freddy and Feng, Bo and Witten, Edward",
    title = "{Direct proof of tree-level recursion relation in Yang-Mills theory}",
    eprint = "hep-th/0501052",
    archivePrefix = "arXiv",
    doi = "10.1103/PhysRevLett.94.181602",
    journal = "Phys. Rev. Lett.",
    volume = "94",
    pages = "181602",
    year = "2005"
}

@article{Bern:1994zx,
    author = "Bern, Zvi and Dixon, Lance J. and Dunbar, David C. and Kosower, David A.",
    title = "{One loop n point gauge theory amplitudes, unitarity and collinear limits}",
    eprint = "hep-ph/9403226",
    archivePrefix = "arXiv",
    reportNumber = "SLAC-PUB-6415, SACLAY-SPH-T-94-20, UCLA-TEP-94-4, SWAT-94-17",
    doi = "10.1016/0550-3213(94)90179-1",
    journal = "Nucl. Phys. B",
    volume = "425",
    pages = "217--260",
    year = "1994"
}

@article{Britto:2004nc,
    author = "Britto, Ruth and Cachazo, Freddy and Feng, Bo",
    title = "{Generalized unitarity and one-loop amplitudes in N=4 super-Yang-Mills}",
    eprint = "hep-th/0412103",
    archivePrefix = "arXiv",
    doi = "10.1016/j.nuclphysb.2005.07.014",
    journal = "Nucl. Phys. B",
    volume = "725",
    pages = "275--305",
    year = "2005"
}

@article{Henning:2017fpj,
    author = "Henning, Brian and Lu, Xiaochuan and Melia, Tom and Murayama, Hitoshi",
    title = "{Operator bases, $S$-matrices, and their partition functions}",
    eprint = "1706.08520",
    archivePrefix = "arXiv",
    primaryClass = "hep-th",
    doi = "10.1007/JHEP10(2017)199",
    journal = "JHEP",
    volume = "10",
    pages = "199",
    year = "2017"
}

@article{Henning:2015alf,
    author = "Henning, Brian and Lu, Xiaochuan and Melia, Tom and Murayama, Hitoshi",
    title = "{2, 84, 30, 993, 560, 15456, 11962, 261485, ...: Higher dimension operators in the SM EFT}",
    eprint = "1512.03433",
    archivePrefix = "arXiv",
    primaryClass = "hep-ph",
    reportNumber = "UCB-PTH-15-14, IPMU15-0207",
    doi = "10.1007/JHEP08(2017)016",
    journal = "JHEP",
    volume = "08",
    pages = "016",
    year = "2017",
    note = "[Erratum: JHEP 09, 019 (2019)]"
}

@article{Shadmi:2018xan,
    author = "Shadmi, Yael and Weiss, Yaniv",
    title = "{Effective Field Theory Amplitudes the On-Shell Way: Scalar and Vector Couplings to Gluons}",
    eprint = "1809.09644",
    archivePrefix = "arXiv",
    primaryClass = "hep-ph",
    doi = "10.1007/JHEP02(2019)165",
    journal = "JHEP",
    volume = "02",
    pages = "165",
    year = "2019"
}

@article{Henning:2019enq,
    author = "Henning, Brian and Melia, Tom",
    title = "{Constructing effective field theories via their harmonics}",
    eprint = "1902.06754",
    archivePrefix = "arXiv",
    primaryClass = "hep-ph",
    doi = "10.1103/PhysRevD.100.016015",
    journal = "Phys. Rev. D",
    volume = "100",
    number = "1",
    pages = "016015",
    year = "2019"
}

@article{Ma:2019gtx,
    author = "Ma, Teng and Shu, Jing and Xiao, Ming-Lei",
    title = "{Standard model effective field theory from on-shell amplitudes*}",
    eprint = "1902.06752",
    archivePrefix = "arXiv",
    primaryClass = "hep-ph",
    doi = "10.1088/1674-1137/aca200",
    journal = "Chin. Phys. C",
    volume = "47",
    number = "2",
    pages = "023105",
    year = "2023"
}

@article{Li:2020gnx,
    author = "Li, Hao-Lin and Ren, Zhe and Shu, Jing and Xiao, Ming-Lei and Yu, Jiang-Hao and Zheng, Yu-Hui",
    title = "{Complete set of dimension-eight operators in the standard model effective field theory}",
    eprint = "2005.00008",
    archivePrefix = "arXiv",
    primaryClass = "hep-ph",
    doi = "10.1103/PhysRevD.104.015026",
    journal = "Phys. Rev. D",
    volume = "104",
    number = "1",
    pages = "015026",
    year = "2021"
}

@article{Murphy:2020rsh,
    author = "Murphy, Christopher W.",
    title = "{Dimension-8 operators in the Standard Model Effective Field Theory}",
    eprint = "2005.00059",
    archivePrefix = "arXiv",
    primaryClass = "hep-ph",
    doi = "10.1007/JHEP10(2020)174",
    journal = "JHEP",
    volume = "10",
    pages = "174",
    year = "2020"
}

@article{Low:2019ynd,
    author = "Low, Ian and Yin, Zhewei",
    title = "{Soft Bootstrap and Effective Field Theories}",
    eprint = "1904.12859",
    archivePrefix = "arXiv",
    primaryClass = "hep-th",
    doi = "10.1007/JHEP11(2019)078",
    journal = "JHEP",
    volume = "11",
    pages = "078",
    year = "2019"
}

@article{Low:2022qny,
    author = "Low, Ian and Shu, Jing and Xiao, Ming-Lei and Zheng, Yu-Hui",
    title = "{Amplitude/operator basis in chiral perturbation theory}",
    eprint = "2209.00198",
    archivePrefix = "arXiv",
    primaryClass = "hep-ph",
    doi = "10.1007/JHEP01(2023)031",
    journal = "JHEP",
    volume = "01",
    pages = "031",
    year = "2023"
}

@article{Cheung:2014dqa,
    author = "Cheung, Clifford and Kampf, Karol and Novotny, Jiri and Trnka, Jaroslav",
    title = "{Effective Field Theories from Soft Limits of Scattering Amplitudes}",
    eprint = "1412.4095",
    archivePrefix = "arXiv",
    primaryClass = "hep-th",
    reportNumber = "CALT-TH-2014-167",
    doi = "10.1103/PhysRevLett.114.221602",
    journal = "Phys. Rev. Lett.",
    volume = "114",
    number = "22",
    pages = "221602",
    year = "2015"
}

@article{Cheung:2015ota,
    author = "Cheung, Clifford and Kampf, Karol and Novotny, Jiri and Shen, Chia-Hsien and Trnka, Jaroslav",
    title = "{On-Shell Recursion Relations for Effective Field Theories}",
    eprint = "1509.03309",
    archivePrefix = "arXiv",
    primaryClass = "hep-th",
    reportNumber = "CALT-TH-2015-047",
    doi = "10.1103/PhysRevLett.116.041601",
    journal = "Phys. Rev. Lett.",
    volume = "116",
    number = "4",
    pages = "041601",
    year = "2016"
}

@article{Cheung:2016drk,
    author = "Cheung, Clifford and Kampf, Karol and Novotny, Jiri and Shen, Chia-Hsien and Trnka, Jaroslav",
    title = "{A Periodic Table of Effective Field Theories}",
    eprint = "1611.03137",
    archivePrefix = "arXiv",
    primaryClass = "hep-th",
    reportNumber = "CALT-TH-2016-032",
    doi = "10.1007/JHEP02(2017)020",
    journal = "JHEP",
    volume = "02",
    pages = "020",
    year = "2017"
}

@article{Cheung:2018oki,
    author = "Cheung, Clifford and Kampf, Karol and Novotny, Jiri and Shen, Chia-Hsien and Trnka, Jaroslav and Wen, Congkao",
    title = "{Vector Effective Field Theories from Soft Limits}",
    eprint = "1801.01496",
    archivePrefix = "arXiv",
    primaryClass = "hep-th",
    reportNumber = "CALT-TH-2017-074",
    doi = "10.1103/PhysRevLett.120.261602",
    journal = "Phys. Rev. Lett.",
    volume = "120",
    number = "26",
    pages = "261602",
    year = "2018"
}

@article{Arkani-Hamed:2017jhn,
    author = "Arkani-Hamed, Nima and Huang, Tzu-Chen and Huang, Yu-tin",
    title = "{Scattering amplitudes for all masses and spins}",
    eprint = "1709.04891",
    archivePrefix = "arXiv",
    primaryClass = "hep-th",
    reportNumber = "NCTS-TH/1714, NCTS-TH-1714",
    doi = "10.1007/JHEP11(2021)070",
    journal = "JHEP",
    volume = "11",
    pages = "070",
    year = "2021"
}

@article{Durieux:2019eor,
    author = "Durieux, Gauthier and Kitahara, Teppei and Shadmi, Yael and Weiss, Yaniv",
    title = "{The electroweak effective field theory from on-shell amplitudes}",
    eprint = "1909.10551",
    archivePrefix = "arXiv",
    primaryClass = "hep-ph",
    doi = "10.1007/JHEP01(2020)119",
    journal = "JHEP",
    volume = "01",
    pages = "119",
    year = "2020"
}

@article{Durieux:2020gip,
    author = "Durieux, Gauthier and Kitahara, Teppei and Machado, Camila S. and Shadmi, Yael and Weiss, Yaniv",
    title = "{Constructing massive on-shell contact terms}",
    eprint = "2008.09652",
    archivePrefix = "arXiv",
    primaryClass = "hep-ph",
    reportNumber = "MITP/20-046",
    doi = "10.1007/JHEP12(2020)175",
    journal = "JHEP",
    volume = "12",
    pages = "175",
    year = "2020"
}

@article{Dong:2021vxo,
    author = "Dong, Zi-Yu and Ma, Teng and Shu, Jing",
    title = "{Constructing on-shell operator basis for all masses and spins}",
    eprint = "2103.15837",
    archivePrefix = "arXiv",
    primaryClass = "hep-ph",
    doi = "10.1103/PhysRevD.107.L111901",
    journal = "Phys. Rev. D",
    volume = "107",
    number = "11",
    pages = "L111901",
    year = "2023"
}

@article{Dong:2022genericMassSpin,
    author = "Dong, Zi-Yu and Ma, Teng and Shu, Jing and Zheng, Yu-Hui",
    title = "{Constructing generic effective field theory for all masses and spins}",
    eprint = "2202.08350",
    archivePrefix = "arXiv",
    primaryClass = "hep-ph",
    doi = "10.1103/PhysRevD.106.116010",
    journal = "Phys. Rev. D",
    volume = "106",
    number = "11",
    pages = "116010",
    year = "2022"
}

@article{DeAngelis:2022amplitudebases,
    author = "De Angelis, Stefano",
    title = "{Amplitude bases in generic EFTs}",
    eprint = "2202.02681",
    archivePrefix = "arXiv",
    primaryClass = "hep-th",
    reportNumber = "QMUL-PH-22-05, SAGEX-22-18-E",
    doi = "10.1007/JHEP08(2022)299",
    journal = "JHEP",
    volume = "08",
    pages = "299",
    year = "2022"
}

@article{Dong:2022mcv,
    author = "Dong, Zi-Yu and Ma, Teng and Shu, Jing and Zhou, Zi-Zheng",
    title = "{The new formulation of higgs effective field Theory}",
    eprint = "2211.16515",
    archivePrefix = "arXiv",
    primaryClass = "hep-ph",
    doi = "10.1007/JHEP09(2023)101",
    journal = "JHEP",
    volume = "09",
    pages = "101",
    year = "2023"
}

@article{Liu:2023jbq,
    author = "Liu, Hongkai and Ma, Teng and Shadmi, Yael and Waterbury, Michael",
    title = "{An EFT hunter{\textquoteright}s guide to two-to-two scattering: HEFT and SMEFT on-shell amplitudes}",
    eprint = "2301.11349",
    archivePrefix = "arXiv",
    primaryClass = "hep-ph",
    doi = "10.1007/JHEP05(2023)241",
    journal = "JHEP",
    volume = "05",
    pages = "241",
    year = "2023"
}

@article{Balkin:2021dko,
    author = "Balkin, Reuven and Durieux, Gauthier and Kitahara, Teppei and Shadmi, Yael and Weiss, Yaniv",
    title = "{On-shell Higgsing for EFTs}",
    eprint = "2112.09688",
    archivePrefix = "arXiv",
    primaryClass = "hep-ph",
    reportNumber = "CERN-TH-2021-212",
    doi = "10.1007/JHEP03(2022)129",
    journal = "JHEP",
    volume = "03",
    pages = "129",
    year = "2022"
}

@article{Grober:2025multiHiggs,
    author = "Gr{\"o}ber, Ramona and Rossia, Alejo N. and Ryczkowski, Micha{\l}",
    title = "{Multi-Higgs amplitudes bootstrapped: dissecting SMEFT and HEFT}",
    eprint = "2509.02680",
    archivePrefix = "arXiv",
    primaryClass = "hep-ph",
    reportNumber = "COMETA-2025-34",
    doi = "10.1007/JHEP02(2026)245",
    journal = "JHEP",
    volume = "02",
    pages = "245",
    year = "2026"
}

@article{Jenkins:1990jv,
    author = "Jenkins, Elizabeth Ellen and Manohar, Aneesh V.",
    title = "{Baryon chiral perturbation theory using a heavy fermion Lagrangian}",
    reportNumber = "UCSD-PTH-90-23",
    doi = "10.1016/0370-2693(91)90266-S",
    journal = "Phys. Lett. B",
    volume = "255",
    pages = "558--562",
    year = "1991"
}

@article{Aoude:2020onz,
    author = "Aoude, Rafael and Haddad, Kays and Helset, Andreas",
    title = "{On-shell heavy particle effective theories}",
    eprint = "2001.09164",
    archivePrefix = "arXiv",
    primaryClass = "hep-th",
    reportNumber = "SAGEX-20-02-E, MITP/20-002",
    doi = "10.1007/JHEP05(2020)051",
    journal = "JHEP",
    volume = "05",
    pages = "051",
    year = "2020"
}

@misc{Dong:2026StaticRecoil,
    author = "Dong, Ziyu and Ma, Teng and Yang, Chengjie and Zhou, Zizheng",
    title = "{Static-Recoil Factorization in Heavy-Baryon Chiral EFTs}",
    eprint = "2607.12037",
    archivePrefix = "arXiv",
    primaryClass = "hep-ph",
    month = "7",
    year = "2026"
}

@article{Beneke:1997zp,
    author = "Beneke, M. and Smirnov, Vladimir A.",
    title = "{Asymptotic expansion of Feynman integrals near threshold}",
    eprint = "hep-ph/9711391",
    archivePrefix = "arXiv",
    reportNumber = "CERN-TH-97-315",
    doi = "10.1016/S0550-3213(98)00138-2",
    journal = "Nucl. Phys. B",
    volume = "522",
    pages = "321--344",
    year = "1998"
}

@article{Cohen:2020fcu,
    author = "Cohen, Timothy and Lu, Xiaochuan and Zhang, Zhengkang",
    title = "{Functional Prescription for EFT Matching}",
    eprint = "2011.02484",
    archivePrefix = "arXiv",
    primaryClass = "hep-ph",
    reportNumber = "CALT-TH-2020-047",
    doi = "10.1007/JHEP02(2021)228",
    journal = "JHEP",
    volume = "02",
    pages = "228",
    year = "2021"
}

@article{Cohen:2020qvb,
    author = "Cohen, Timothy and Lu, Xiaochuan and Zhang, Zhengkang",
    title = "{STrEAMlining EFT Matching}",
    eprint = "2012.07851",
    archivePrefix = "arXiv",
    primaryClass = "hep-ph",
    reportNumber = "CALT-TH-2020-056",
    doi = "10.21468/SciPostPhys.10.5.098",
    journal = "SciPost Phys.",
    volume = "10",
    number = "5",
    pages = "098",
    year = "2021"
}

@misc{LiZhou:2023OnshellMatching,
    author = "Li, Xu and Zhou, Shun",
    title = "{One-loop Matching and Running via On-shell Amplitudes}",
    eprint = "2309.10851",
    archivePrefix = "arXiv",
    primaryClass = "hep-ph",
    month = "9",
    year = "2023"
}

@article{Chala:2024EfficientOnshell,
    author = "Chala, Mikael and L{\'o}pez Miras, Javier and Santiago, Jos{\'e} and Vilches, Fuensanta",
    title = "{Efficient on-shell matching}",
    eprint = "2411.12798",
    archivePrefix = "arXiv",
    primaryClass = "hep-ph",
    doi = "10.21468/SciPostPhys.18.6.185",
    journal = "SciPost Phys.",
    volume = "18",
    number = "6",
    pages = "185",
    year = "2025"
}

@misc{Dong:2025EffOnshell,
    author = "Dong, Ziyu and Li, Cihang and Ma, Teng and Shu, Jing and Zhou, Zizheng",
    title = "{An Efficient On-shell Framework for EFT Matching}",
    eprint = "2507.17829",
    archivePrefix = "arXiv",
    primaryClass = "hep-ph",
    month = "7",
    year = "2025"
}

@article{Caron-Huot:2016cwu,
    author = "Caron-Huot, Simon and Wilhelm, Matthias",
    title = "{Renormalization group coefficients and the S-matrix}",
    eprint = "1607.06448",
    archivePrefix = "arXiv",
    primaryClass = "hep-th",
    doi = "10.1007/JHEP12(2016)010",
    journal = "JHEP",
    volume = "12",
    pages = "010",
    year = "2016"
}

@article{Jiang:2020mhe,
    author = "Jiang, Minyuan and Ma, Teng and Shu, Jing",
    title = "{Renormalization Group Evolution from On-shell SMEFT}",
    eprint = "2005.10261",
    archivePrefix = "arXiv",
    primaryClass = "hep-ph",
    doi = "10.1007/JHEP01(2021)101",
    journal = "JHEP",
    volume = "01",
    pages = "101",
    year = "2021"
}

@article{Aebischer:2025bosonic,
    author = "Aebischer, Jason and Bresciani, Luigi C. and Selimovic, Nudzeim",
    title = "{Anomalous dimension of a general effective gauge theory. Part I. Bosonic sector}",
    eprint = "2502.14030",
    archivePrefix = "arXiv",
    primaryClass = "hep-ph",
    reportNumber = "CERN-TH-2025-032",
    doi = "10.1007/JHEP08(2025)209",
    journal = "JHEP",
    volume = "08",
    pages = "209",
    year = "2025"
}

@article{Wu:2025hly,
    author = "Wu, Chao and Xiao, Ming-Lei and Yu, Jiang-Hao and Zheng, Yu-Hui",
    title = "{On-shell renormalization of dim-8 SMEFT from complete amplitude basis. Part I. Four-fermion operators}",
    eprint = "2512.21724",
    archivePrefix = "arXiv",
    primaryClass = "hep-ph",
    doi = "10.1007/JHEP08(2026)225",
    journal = "JHEP",
    volume = "08",
    pages = "225",
    year = "2026"
}

@article{DasBakshi:2026dim8fermions,
    author = "Das Bakshi, Supratim and Chala, Mikael and Ren, Zhe",
    title = "{Renormalization of the SMEFT to dimension eight: Fermionic interactions II}",
    eprint = "2606.19202",
    archivePrefix = "arXiv",
    primaryClass = "hep-ph",
    doi = "10.1007/JHEP10(2026)211",
    journal = "JHEP",
    volume = "10",
    pages = "211",
    year = "2026"
}

@article{Li:2022abx,
    author = "Li, Hao-Lin and Ni, Yu-Han and Xiao, Ming-Lei and Yu, Jiang-Hao",
    title = "{The bottom-up EFT: complete UV resonances of the SMEFT operators}",
    eprint = "2204.03660",
    archivePrefix = "arXiv",
    primaryClass = "hep-ph",
    doi = "10.1007/JHEP11(2022)170",
    journal = "JHEP",
    volume = "11",
    pages = "170",
    year = "2022"
}

@article{Li:2023pfw,
    author = "Li, Hao-Lin and Ni, Yu-Han and Xiao, Ming-Lei and Yu, Jiang-Hao",
    title = "{Complete UV resonances of the dimension-8 SMEFT operators}",
    eprint = "2309.15933",
    archivePrefix = "arXiv",
    primaryClass = "hep-ph",
    doi = "10.1007/JHEP05(2024)238",
    journal = "JHEP",
    volume = "05",
    pages = "238",
    year = "2024"
}

@article{Azatov:2016sqh,
    author = "Azatov, Aleksandr and Contino, Roberto and Machado, Camila S. and Riva, Francesco",
    title = "{Helicity selection rules and noninterference for BSM amplitudes}",
    eprint = "1607.05236",
    archivePrefix = "arXiv",
    primaryClass = "hep-ph",
    reportNumber = "CERN-TH-2016-165",
    doi = "10.1103/PhysRevD.95.065014",
    journal = "Phys. Rev. D",
    volume = "95",
    number = "6",
    pages = "065014",
    year = "2017"
}

@article{Falkowski:2016cxu,
    author = "Falkowski, Adam and Gonzalez-Alonso, Martin and Greljo, Admir and Marzocca, David and Son, Minho",
    title = "{Anomalous Triple Gauge Couplings in the Effective Field Theory Approach at the LHC}",
    eprint = "1609.06312",
    archivePrefix = "arXiv",
    primaryClass = "hep-ph",
    reportNumber = "ZU-TH-34-16",
    doi = "10.1007/JHEP02(2017)115",
    journal = "JHEP",
    volume = "02",
    pages = "115",
    year = "2017"
}

@article{Aoude:2019interference,
    author = "Aoude, Rafael and Shepherd, William",
    title = "{Jet Substructure Measurements of Interference in Non-Interfering SMEFT Effects}",
    eprint = "1902.11262",
    archivePrefix = "arXiv",
    primaryClass = "hep-ph",
    reportNumber = "MITP/19-011",
    doi = "10.1007/JHEP08(2019)009",
    journal = "JHEP",
    volume = "08",
    pages = "009",
    year = "2019"
}

@article{Degrande:2023iob,
    author = "Degrande, C{\'e}line and Li, Hao-Lin",
    title = "{Impact of dimension-8 SMEFT operators on diboson productions}",
    eprint = "2303.10493",
    archivePrefix = "arXiv",
    primaryClass = "hep-ph",
    doi = "10.1007/JHEP06(2023)149",
    journal = "JHEP",
    volume = "06",
    pages = "149",
    year = "2023"
}

@article{Hwang:2023wad,
    author = "Hwang, Haeyun and Min, Ui and Park, Junghyeon and Son, Minho and Yoo, Jae Hyeok",
    title = "{Anomalous triple gauge couplings in electroweak dilepton tails at the LHC and interference resurrection}",
    eprint = "2301.13663",
    archivePrefix = "arXiv",
    primaryClass = "hep-ph",
    doi = "10.1007/JHEP08(2023)069",
    journal = "JHEP",
    volume = "08",
    pages = "069",
    year = "2023"
}

@misc{LHCEFTWG:2022truncation,
    author = "Brivio, Ilaria and others",
    title = "{Truncation, validity, uncertainties}",
    eprint = "2201.04974",
    archivePrefix = "arXiv",
    primaryClass = "hep-ph",
    reportNumber = "CERN-LHCEFTWG-2021-002, CERN-LPCC-2022-01",
    month = "1",
    year = "2022"
}

@article{Goldberger:2004jt,
    author = "Goldberger, Walter D. and Rothstein, Ira Z.",
    title = "{An Effective field theory of gravity for extended objects}",
    eprint = "hep-th/0409156",
    archivePrefix = "arXiv",
    reportNumber = "UCSD-PTH-04-17, CMU-HEP-04-06",
    doi = "10.1103/PhysRevD.73.104029",
    journal = "Phys. Rev. D",
    volume = "73",
    pages = "104029",
    year = "2006"
}

@article{Cheung:2018wkq,
    author = "Cheung, Clifford and Rothstein, Ira Z. and Solon, Mikhail P.",
    title = "{From Scattering Amplitudes to Classical Potentials in the Post-Minkowskian Expansion}",
    eprint = "1808.02489",
    archivePrefix = "arXiv",
    primaryClass = "hep-th",
    reportNumber = "CALT-TH-2018-031",
    doi = "10.1103/PhysRevLett.121.251101",
    journal = "Phys. Rev. Lett.",
    volume = "121",
    number = "25",
    pages = "251101",
    year = "2018"
}

@article{Kosower:2018adc,
    author = "Kosower, David A. and Maybee, Ben and O'Connell, Donal",
    title = "{Amplitudes, Observables, and Classical Scattering}",
    eprint = "1811.10950",
    archivePrefix = "arXiv",
    primaryClass = "hep-th",
    doi = "10.1007/JHEP02(2019)137",
    journal = "JHEP",
    volume = "02",
    pages = "137",
    year = "2019"
}

@article{Bern:2019nnu,
    author = "Bern, Zvi and Cheung, Clifford and Roiban, Radu and Shen, Chia-Hsien and Solon, Mikhail P. and Zeng, Mao",
    title = "{Scattering Amplitudes and the Conservative Hamiltonian for Binary Systems at Third Post-Minkowskian Order}",
    eprint = "1901.04424",
    archivePrefix = "arXiv",
    primaryClass = "hep-th",
    reportNumber = "CALT-TH 2019-002, UCLA/TEP/2019/101",
    doi = "10.1103/PhysRevLett.122.201603",
    journal = "Phys. Rev. Lett.",
    volume = "122",
    number = "20",
    pages = "201603",
    year = "2019"
}

@article{Bern:2021dqo,
    author = "Bern, Zvi and Parra-Martinez, Julio and Roiban, Radu and Ruf, Michael S. and Shen, Chia-Hsien and Solon, Mikhail P. and Zeng, Mao",
    title = "{Scattering Amplitudes and Conservative Binary Dynamics at ${\cal O}(G^4)$}",
    eprint = "2101.07254",
    archivePrefix = "arXiv",
    primaryClass = "hep-th",
    reportNumber = "CALT-TH-2021-004, FR-PHENO-2021-03, OUTP-21-03P",
    doi = "10.1103/PhysRevLett.126.171601",
    journal = "Phys. Rev. Lett.",
    volume = "126",
    number = "17",
    pages = "171601",
    year = "2021"
}

@article{Bern:2025gpm,
    author = "Bern, Zvi and Herrmann, Enrico and Roiban, Radu and Ruf, Michael S. and Smirnov, Alexander V. and Smith, Sid and Zeng, Mao",
    title = "{Scattering Amplitudes and Conservative Binary Dynamics at $O(G^5)$ without Self-Force Truncation}",
    eprint = "2512.23654",
    archivePrefix = "arXiv",
    primaryClass = "hep-th",
    doi = "10.1103/zjcp-ssrw",
    journal = "Phys. Rev. Lett.",
    volume = "137",
    number = "2",
    pages = "021402",
    year = "2026"
}

@article{Adams:2006sv,
    author = "Adams, Allan and Arkani-Hamed, Nima and Dubovsky, Sergei and Nicolis, Alberto and Rattazzi, Riccardo",
    title = "{Causality, analyticity and an IR obstruction to UV completion}",
    eprint = "hep-th/0602178",
    archivePrefix = "arXiv",
    reportNumber = "CERN-PH-TH-2006-033, HUTP-06-A0005",
    doi = "10.1088/1126-6708/2006/10/014",
    journal = "JHEP",
    volume = "10",
    pages = "014",
    year = "2006"
}

@article{Remmen:2020vts,
    author = "Remmen, Grant N. and Rodd, Nicholas L.",
    title = "{Signs, spin, SMEFT: Sum rules at dimension six}",
    eprint = "2010.04723",
    archivePrefix = "arXiv",
    primaryClass = "hep-ph",
    doi = "10.1103/PhysRevD.105.036006",
    journal = "Phys. Rev. D",
    volume = "105",
    number = "3",
    pages = "036006",
    year = "2022"
}

@article{Bellazzini:2020moments,
    author = "Bellazzini, Brando and Elias Mir{\'o}, Joan and Rattazzi, Riccardo and Riembau, Marc and Riva, Francesco",
    title = "{Positive moments for scattering amplitudes}",
    eprint = "2011.00037",
    archivePrefix = "arXiv",
    primaryClass = "hep-th",
    doi = "10.1103/PhysRevD.104.036006",
    journal = "Phys. Rev. D",
    volume = "104",
    number = "3",
    pages = "036006",
    year = "2021"
}

@article{ArkaniHamed:2020blm,
    author = "Arkani-Hamed, Nima and Huang, Tzu-Chen and Huang, Yu-tin",
    title = "{The EFT-Hedron}",
    eprint = "2012.15849",
    archivePrefix = "arXiv",
    primaryClass = "hep-th",
    reportNumber = "NCTS-TH/2014, CALT-TH 2020-061",
    doi = "10.1007/JHEP05(2021)259",
    journal = "JHEP",
    volume = "05",
    pages = "259",
    year = "2021"
}

@article{Tolley:2020gtv,
    author = "Tolley, Andrew J. and Wang, Zi-Yue and Zhou, Shuang-Yong",
    title = "{New positivity bounds from full crossing symmetry}",
    eprint = "2011.02400",
    archivePrefix = "arXiv",
    primaryClass = "hep-th",
    doi = "10.1007/JHEP05(2021)255",
    journal = "JHEP",
    volume = "05",
    pages = "255",
    year = "2021"
}

@article{Caron-Huot:2020cmc,
    author = "Caron-Huot, Simon and Van Duong, Vincent",
    title = "{Extremal Effective Field Theories}",
    eprint = "2011.02957",
    archivePrefix = "arXiv",
    primaryClass = "hep-th",
    doi = "10.1007/JHEP05(2021)280",
    journal = "JHEP",
    volume = "05",
    pages = "280",
    year = "2021"
}

@article{Du:2021byy,
    author = "Du, Zong-Zhe and Zhang, Cen and Zhou, Shuang-Yong",
    title = "{Triple crossing positivity bounds for multi-field theories}",
    eprint = "2111.01169",
    archivePrefix = "arXiv",
    primaryClass = "hep-th",
    reportNumber = "USTC-ICTS/PCFT-21-42",
    doi = "10.1007/JHEP12(2021)115",
    journal = "JHEP",
    volume = "12",
    pages = "115",
    year = "2021"
}

@article{Remmen:2024hep,
    author = "Remmen, Grant N. and Rodd, Nicholas L.",
    title = "{Positively identifying Higgs effective field theory or standard model effective field theory}",
    eprint = "2412.07827",
    archivePrefix = "arXiv",
    primaryClass = "hep-ph",
    doi = "10.1103/vj7j-zj11",
    journal = "Phys. Rev. D",
    volume = "113",
    number = "3",
    pages = "036027",
    year = "2026"
}

@article{ChangChenZhou:2026aqgc,
    author = "Chang, Fu-Ming and Chen, Zhuo-Yan and Zhou, Shuang-Yong",
    title = "{Full positivity bounds for anomalous quartic gauge couplings in SMEFT}",
    eprint = "2604.00107",
    archivePrefix = "arXiv",
    primaryClass = "hep-ph",
    reportNumber = "USTC-ICTS/PCFT-26-11",
    doi = "10.1007/JHEP11(2026)057",
    journal = "JHEP",
    volume = "11",
    pages = "057",
    year = "2026"
}

@article{Paulos:2017fhb,
    author = "Paulos, Miguel F. and Penedones, Joao and Toledo, Jonathan and van Rees, Balt C. and Vieira, Pedro",
    title = "{The S-matrix bootstrap. Part III: higher dimensional amplitudes}",
    eprint = "1708.06765",
    archivePrefix = "arXiv",
    primaryClass = "hep-th",
    reportNumber = "CERN-TH-2017-162",
    doi = "10.1007/JHEP12(2019)040",
    journal = "JHEP",
    volume = "12",
    pages = "040",
    year = "2019"
}

@article{EliasMiro:2022xaa,
    author = "Elias Miro, Joan and Guerrieri, Andrea and Gumus, Mehmet Asim",
    title = "{Bridging positivity and S-matrix bootstrap bounds}",
    eprint = "2210.01502",
    archivePrefix = "arXiv",
    primaryClass = "hep-th",
    doi = "10.1007/JHEP05(2023)001",
    journal = "JHEP",
    volume = "05",
    pages = "001",
    year = "2023"
}

@article{Peng:2025rnh,
    author = "Peng, Guangzhuo and Shao, Long-Qi and Tokareva, Anna and Xu, Yongjun",
    title = "{Running EFT-hedron with null constraints at loop level}",
    eprint = "2501.09717",
    archivePrefix = "arXiv",
    primaryClass = "hep-th",
    doi = "10.1007/JHEP03(2026)163",
    journal = "JHEP",
    volume = "03",
    pages = "163",
    year = "2026"
}

@article{Bellazzini:2025longrange,
    author = "Bellazzini, B. and Berman, J. and Isabella, G. and Riva, F. and Romano, M. and Sciotti, F.",
    title = "{Positivity with long-range interactions}",
    eprint = "2512.13780",
    archivePrefix = "arXiv",
    primaryClass = "hep-th",
    doi = "10.1007/JHEP07(2026)235",
    journal = "JHEP",
    volume = "07",
    pages = "235",
    year = "2026"
}

@article{Wigner:1939cj,
    author = "Wigner, Eugene P.",
    editor = "Kim, Y. S. and Zachary, W. W.",
    title = "{On Unitary Representations of the Inhomogeneous Lorentz Group}",
    doi = "10.2307/1968551",
    journal = "Annals Math.",
    volume = "40",
    pages = "149--204",
    year = "1939"
}

@article{Kleiss:1985yh,
    author = "Kleiss, R. and Stirling, W. James",
    title = "{Spinor Techniques for Calculating p anti-p ---{\ensuremath{>}} W+- / Z0 + Jets}",
    reportNumber = "CERN-TH-4186-85",
    doi = "10.1016/0550-3213(85)90285-8",
    journal = "Nucl. Phys. B",
    volume = "262",
    pages = "235--262",
    year = "1985"
}

@article{Dittmaier:1998nn,
    author = "Dittmaier, Stefan",
    title = "{Weyl-van der Waerden formalism for helicity amplitudes of massive particles}",
    eprint = "hep-ph/9805445",
    archivePrefix = "arXiv",
    reportNumber = "CERN-TH-98-143",
    doi = "10.1103/PhysRevD.59.016007",
    journal = "Phys. Rev. D",
    volume = "59",
    pages = "016007",
    year = "1998"
}

@article{Badger:2005zh,
    author = "Badger, S. D. and Glover, E. W. Nigel and Khoze, V. V. and Svrcek, P.",
    title = "{Recursion relations for gauge theory amplitudes with massive particles}",
    eprint = "hep-th/0504159",
    archivePrefix = "arXiv",
    reportNumber = "IPPP-05-13, DCPT-05-26, PUPT-2158",
    doi = "10.1088/1126-6708/2005/07/025",
    journal = "JHEP",
    volume = "07",
    pages = "025",
    year = "2005"
}

@article{Arkani-Hamed:2008bsc,
    author = "Arkani-Hamed, Nima and Kaplan, Jared",
    title = "{On Tree Amplitudes in Gauge Theory and Gravity}",
    eprint = "0801.2385",
    archivePrefix = "arXiv",
    primaryClass = "hep-th",
    doi = "10.1088/1126-6708/2008/04/076",
    journal = "JHEP",
    volume = "04",
    pages = "076",
    year = "2008"
}

@article{Arkani-Hamed:2008owk,
    author = "Arkani-Hamed, Nima and Cachazo, Freddy and Kaplan, Jared",
    title = "{What is the Simplest Quantum Field Theory?}",
    eprint = "0808.1446",
    archivePrefix = "arXiv",
    primaryClass = "hep-th",
    doi = "10.1007/JHEP09(2010)016",
    journal = "JHEP",
    volume = "09",
    pages = "016",
    year = "2010"
}

@article{Weinberg:1965nx,
    author = "Weinberg, Steven",
    title = "{Infrared photons and gravitons}",
    doi = "10.1103/PhysRev.140.B516",
    journal = "Phys. Rev.",
    volume = "140",
    pages = "B516--B524",
    year = "1965"
}

@article{Kosower:1999xi,
    author = "Kosower, David A.",
    title = "{All order collinear behavior in gauge theories}",
    eprint = "hep-ph/9901201",
    archivePrefix = "arXiv",
    reportNumber = "SACLAY-SPH-T-98-144",
    doi = "10.1016/S0550-3213(99)00251-5",
    journal = "Nucl. Phys. B",
    volume = "552",
    pages = "319--336",
    year = "1999"
}

@article{Adler:1964um,
    author = "Adler, Stephen L.",
    title = "{Consistency conditions on the strong interactions implied by a partially conserved axial vector current}",
    doi = "10.1103/PhysRev.137.B1022",
    journal = "Phys. Rev.",
    volume = "137",
    pages = "B1022--B1033",
    year = "1965"
}

@article{Kampf:2019soft,
    author = "Kampf, Karol and Novotny, Jiri and Shifman, Mikhail and Trnka, Jaroslav",
    title = "{New Soft Theorems for Goldstone Boson Amplitudes}",
    eprint = "1910.04766",
    archivePrefix = "arXiv",
    primaryClass = "hep-th",
    doi = "10.1103/PhysRevLett.124.111601",
    journal = "Phys. Rev. Lett.",
    volume = "124",
    number = "11",
    pages = "111601",
    year = "2020"
}

@article{Dai:2020cpk,
    author = "Dai, Lin and Low, Ian and Mehen, Thomas and Mohapatra, Abhishek",
    title = "{Operator Counting and Soft Blocks in Chiral Perturbation Theory}",
    eprint = "2009.01819",
    archivePrefix = "arXiv",
    primaryClass = "hep-ph",
    doi = "10.1103/PhysRevD.102.116011",
    journal = "Phys. Rev. D",
    volume = "102",
    pages = "116011",
    year = "2020"
}

@article{Bianchi:2016viy,
    author = "Bianchi, Massimo and Guerrieri, Andrea L. and Huang, Yu-tin and Lee, Chao-Jung and Wen, Congkao",
    title = "{Exploring soft constraints on effective actions}",
    eprint = "1605.08697",
    archivePrefix = "arXiv",
    primaryClass = "hep-th",
    doi = "10.1007/JHEP10(2016)036",
    journal = "JHEP",
    volume = "10",
    pages = "036",
    year = "2016"
}

@article{Weinberg:1979sa,
    author = "Weinberg, Steven",
    title = "{Baryon and Lepton Nonconserving Processes}",
    reportNumber = "HUTP-79-A050",
    doi = "10.1103/PhysRevLett.43.1566",
    journal = "Phys. Rev. Lett.",
    volume = "43",
    pages = "1566--1570",
    year = "1979"
}

@article{Grzadkowski:2010es,
    author = "Grzadkowski, B. and Iskrzynski, M. and Misiak, M. and Rosiek, J.",
    title = "{Dimension-Six Terms in the Standard Model Lagrangian}",
    eprint = "1008.4884",
    archivePrefix = "arXiv",
    primaryClass = "hep-ph",
    reportNumber = "IFT-9-2010, TTP10-35",
    doi = "10.1007/JHEP10(2010)085",
    journal = "JHEP",
    volume = "10",
    pages = "085",
    year = "2010"
}

@article{Chala:2021green,
    author = "Chala, Mikael and D{\'\i}az-Carmona, {\'A}lvaro and Guedes, Guilherme",
    title = "{A Green{\textquoteright}s basis for the bosonic SMEFT to dimension 8}",
    eprint = "2112.12724",
    archivePrefix = "arXiv",
    primaryClass = "hep-ph",
    doi = "10.1007/JHEP05(2022)138",
    journal = "JHEP",
    volume = "05",
    pages = "138",
    year = "2022"
}

@article{Ren:2022wqb,
    author = "Ren, Zhe and Yu, Jiang-Hao",
    title = "{A complete set of the dimension-8 Green{\textquoteright}s basis operators in the Standard Model effective field theory}",
    eprint = "2211.01420",
    archivePrefix = "arXiv",
    primaryClass = "hep-ph",
    doi = "10.1007/JHEP02(2024)134",
    journal = "JHEP",
    volume = "02",
    pages = "134",
    year = "2024"
}

@article{Alonso:2015fsp,
    author = "Alonso, Rodrigo and Jenkins, Elizabeth E. and Manohar, Aneesh V.",
    title = "{A Geometric Formulation of Higgs Effective Field Theory: Measuring the Curvature of Scalar Field Space}",
    eprint = "1511.00724",
    archivePrefix = "arXiv",
    primaryClass = "hep-ph",
    reportNumber = "CERN-PH-TH-2015-257",
    doi = "10.1016/j.physletb.2016.01.041",
    journal = "Phys. Lett. B",
    volume = "754",
    pages = "335--342",
    year = "2016"
}

@article{Alonso:2016oah,
    author = "Alonso, Rodrigo and Jenkins, Elizabeth E. and Manohar, Aneesh V.",
    title = "{Geometry of the Scalar Sector}",
    eprint = "1605.03602",
    archivePrefix = "arXiv",
    primaryClass = "hep-ph",
    reportNumber = "CERN-TH-2016-116",
    doi = "10.1007/JHEP08(2016)101",
    journal = "JHEP",
    volume = "08",
    pages = "101",
    year = "2016"
}

@article{Cohen:2021ucp,
    author = "Cohen, Timothy and Craig, Nathaniel and Lu, Xiaochuan and Sutherland, Dave",
    title = "{Unitarity violation and the geometry of Higgs EFTs}",
    eprint = "2108.03240",
    archivePrefix = "arXiv",
    primaryClass = "hep-ph",
    doi = "10.1007/JHEP12(2021)003",
    journal = "JHEP",
    volume = "12",
    pages = "003",
    year = "2021"
}

@article{Cheung:2021yog,
    author = "Cheung, Clifford and Helset, Andreas and Parra-Martinez, Julio",
    title = "{Geometric soft theorems}",
    eprint = "2111.03045",
    archivePrefix = "arXiv",
    primaryClass = "hep-th",
    reportNumber = "CALT-TH-2021-038",
    doi = "10.1007/JHEP04(2022)011",
    journal = "JHEP",
    volume = "04",
    pages = "011",
    year = "2022"
}

@article{Cohen:2022uuw,
    author = "Cohen, Timothy and Craig, Nathaniel and Lu, Xiaochuan and Sutherland, Dave",
    title = "{On-Shell Covariance of Quantum Field Theory Amplitudes}",
    eprint = "2202.06965",
    archivePrefix = "arXiv",
    primaryClass = "hep-th",
    doi = "10.1103/PhysRevLett.130.041603",
    journal = "Phys. Rev. Lett.",
    volume = "130",
    number = "4",
    pages = "041603",
    year = "2023"
}

@article{Cohen:2024bml,
    author = "Cohen, Timothy and Lu, Xiaochuan and Zhang, Zhengkang",
    title = "{What is the geometry of effective field theories?}",
    eprint = "2410.21378",
    archivePrefix = "arXiv",
    primaryClass = "hep-th",
    reportNumber = "CERN-TH-2024-176",
    doi = "10.1103/PhysRevD.111.085012",
    journal = "Phys. Rev. D",
    volume = "111",
    number = "8",
    pages = "085012",
    year = "2025"
}

@article{CohenLiZhang:2025geometry,
    author = "Cohen, Timothy and Li, Xu-Xiang and Zhang, Zhengkang",
    title = "{Geometric building blocks of effective field theory amplitudes}",
    eprint = "2509.20449",
    archivePrefix = "arXiv",
    primaryClass = "hep-th",
    reportNumber = "CERN-TH-2025-188",
    doi = "10.1007/JHEP02(2026)076",
    journal = "JHEP",
    volume = "02",
    pages = "076",
    year = "2026"
}

@article{Dugan:1990df,
    author = "Dugan, Michael J. and Grinstein, Benjamin",
    title = "{On the vanishing of evanescent operators}",
    reportNumber = "HUTP-90-A072",
    doi = "10.1016/0370-2693(91)90680-O",
    journal = "Phys. Lett. B",
    volume = "256",
    pages = "239--244",
    year = "1991"
}

@article{Herrlich:1994kh,
    author = "Herrlich, Stefan and Nierste, Ulrich",
    title = "{Evanescent operators, scheme dependences and double insertions}",
    eprint = "hep-ph/9412375",
    archivePrefix = "arXiv",
    reportNumber = "TUM-T31-66-94, PSI-PR-94-37",
    doi = "10.1016/0550-3213(95)00474-7",
    journal = "Nucl. Phys. B",
    volume = "455",
    pages = "39--58",
    year = "1995"
}

@article{Aebischer:2022evanescent,
    author = "Aebischer, Jason and Buras, Andrzej J. and Kumar, Jacky",
    title = "{Simple rules for evanescent operators in one-loop basis transformations}",
    eprint = "2202.01225",
    archivePrefix = "arXiv",
    primaryClass = "hep-ph",
    reportNumber = "AJB-22-1",
    doi = "10.1103/PhysRevD.107.075007",
    journal = "Phys. Rev. D",
    volume = "107",
    number = "7",
    pages = "075007",
    year = "2023"
}

@article{FuentesMartin:2022evanescent,
    author = "Fuentes-Mart{\'\i}n, Javier and K{\"o}nig, Matthias and Pag{\`e}s, Julie and Thomsen, Anders Eller and Wilsch, Felix",
    title = "{Evanescent operators in one-loop matching computations}",
    eprint = "2211.09144",
    archivePrefix = "arXiv",
    primaryClass = "hep-ph",
    reportNumber = "MITP-22-091, TUM-HEP-1428/22, ZU-TH-48/22",
    doi = "10.1007/JHEP02(2023)031",
    journal = "JHEP",
    volume = "02",
    pages = "031",
    year = "2023"
}

@article{Corbett:2024fkk,
    author = "Corbett, Tyler and Desai, Jay and Eboli, O. J. P. and Gonzalez-Garcia, M. C.",
    title = "{Dimension-eight operator basis for universal standard model effective field theory}",
    eprint = "2404.03720",
    archivePrefix = "arXiv",
    primaryClass = "hep-ph",
    reportNumber = "YITP-SB-2024-04, UWThPh 2024-7",
    doi = "10.1103/PhysRevD.110.033003",
    journal = "Phys. Rev. D",
    volume = "110",
    number = "3",
    pages = "033003",
    year = "2024"
}

@misc{Henning:2019mcv,
    author = "Henning, Brian and Melia, Tom",
    title = "{Conformal-helicity duality \& the Hilbert space of free CFTs}",
    eprint = "1902.06747",
    archivePrefix = "arXiv",
    primaryClass = "hep-th",
    month = "2",
    year = "2019"
}

@article{Dong:2024darkphoton,
    author = "Dong, Ziyu and Ma, Teng and Yang, Chengjie and Zhou, Zizheng",
    title = "{Dark photons and high spin particles: complete EFT operator basis}",
    eprint = "2412.20096",
    archivePrefix = "arXiv",
    primaryClass = "hep-ph",
    doi = "10.1007/JHEP07(2025)104",
    journal = "JHEP",
    volume = "07",
    pages = "104",
    year = "2025"
}

@article{Sun:2022ssa,
    author = "Sun, Hao and Xiao, Ming-Lei and Yu, Jiang-Hao",
    title = "{Complete NLO operators in the Higgs effective field theory}",
    eprint = "2206.07722",
    archivePrefix = "arXiv",
    primaryClass = "hep-ph",
    doi = "10.1007/JHEP05(2023)043",
    journal = "JHEP",
    volume = "05",
    pages = "043",
    year = "2023"
}

@article{Sun:2022snw,
    author = "Sun, Hao and Xiao, Ming-Lei and Yu, Jiang-Hao",
    title = "{Complete NNLO operator bases in Higgs effective field theory}",
    eprint = "2210.14939",
    archivePrefix = "arXiv",
    primaryClass = "hep-ph",
    doi = "10.1007/JHEP04(2023)086",
    journal = "JHEP",
    volume = "04",
    pages = "086",
    year = "2023"
}

@article{Durieux:2019siw,
    author = "Durieux, Gauthier and Machado, Camila S.",
    title = "{Enumerating higher-dimensional operators with on-shell amplitudes}",
    eprint = "1912.08827",
    archivePrefix = "arXiv",
    primaryClass = "hep-ph",
    reportNumber = "MITP/19-090",
    doi = "10.1103/PhysRevD.101.095021",
    journal = "Phys. Rev. D",
    volume = "101",
    number = "9",
    pages = "095021",
    year = "2020"
}

@article{Song:2023lxf,
    author = "Song, Huayang and Sun, Hao and Yu, Jiang-Hao",
    title = "{Effective field theories of axion, ALP and dark photon}",
    eprint = "2305.16770",
    archivePrefix = "arXiv",
    primaryClass = "hep-ph",
    doi = "10.1007/JHEP01(2024)161",
    journal = "JHEP",
    volume = "01",
    pages = "161",
    year = "2024"
}

@article{Li:2023dhk,
    author = "Li, Hao-Lin and Ren, Zhe and Xiao, Ming-Lei and Yu, Jiang-Hao and Zheng, Yu-Hui",
    title = "{On-shell operator construction in the effective field theory of gravity}",
    eprint = "2305.10481",
    archivePrefix = "arXiv",
    primaryClass = "gr-qc",
    doi = "10.1007/JHEP10(2023)019",
    journal = "JHEP",
    volume = "10",
    pages = "019",
    year = "2023"
}

@misc{Li:2020zfq,
    author = "Li, Hao-Lin and Shu, Jing and Xiao, Ming-Lei and Yu, Jiang-Hao",
    title = "{Depicting the Landscape of Generic Effective Field Theories}",
    eprint = "2012.11615",
    archivePrefix = "arXiv",
    primaryClass = "hep-ph",
    month = "12",
    year = "2020"
}

@article{Aoude:2019tzn,
    author = "Aoude, Rafael and Machado, Camila S.",
    title = "{The Rise of SMEFT On-shell Amplitudes}",
    eprint = "1905.11433",
    archivePrefix = "arXiv",
    primaryClass = "hep-ph",
    doi = "10.1007/JHEP12(2019)058",
    journal = "JHEP",
    volume = "12",
    pages = "058",
    year = "2019"
}

@article{Goldberg:2024vvp,
    author = "Goldberg, Jared M. and Liu, Hongkai and Shadmi, Yael",
    title = "{Dimension-8 SMEFT contact-terms for vector-pair production via on-shell Higgsing}",
    eprint = "2407.07945",
    archivePrefix = "arXiv",
    primaryClass = "hep-ph",
    doi = "10.1007/JHEP12(2024)057",
    journal = "JHEP",
    volume = "12",
    pages = "057",
    year = "2024"
}

@article{Buchalla:2013rka,
    author = "Buchalla, Gerhard and Cat{\`a}, Oscar and Krause, Claudius",
    title = "{Complete Electroweak Chiral Lagrangian with a Light Higgs at NLO}",
    eprint = "1307.5017",
    archivePrefix = "arXiv",
    primaryClass = "hep-ph",
    reportNumber = "LMU-ASC-42-13, LMU-ASC{\textasciitilde}42-13",
    doi = "10.1016/j.nuclphysb.2014.01.018",
    journal = "Nucl. Phys. B",
    volume = "880",
    pages = "552--573",
    year = "2014",
    note = "[Erratum: Nucl.Phys.B 913, 475--478 (2016)]"
}

@article{Henning:2014wua,
    author = "Henning, Brian and Lu, Xiaochuan and Murayama, Hitoshi",
    title = "{How to use the Standard Model effective field theory}",
    eprint = "1412.1837",
    archivePrefix = "arXiv",
    primaryClass = "hep-ph",
    reportNumber = "UCB-PTH-14-40, IPMU14-0353",
    doi = "10.1007/JHEP01(2016)023",
    journal = "JHEP",
    volume = "01",
    pages = "023",
    year = "2016"
}

@article{Henning:2016lyp,
    author = "Henning, Brian and Lu, Xiaochuan and Murayama, Hitoshi",
    title = "{One-loop Matching and Running with Covariant Derivative Expansion}",
    eprint = "1604.01019",
    archivePrefix = "arXiv",
    primaryClass = "hep-ph",
    reportNumber = "IPMU16-0042",
    doi = "10.1007/JHEP01(2018)123",
    journal = "JHEP",
    volume = "01",
    pages = "123",
    year = "2018"
}

@article{Han:2017cfr,
    author = "Han, Huayong and Huo, Ran and Jiang, Minyuan and Shu, Jing",
    title = "{Standard Model Effective Field Theory: Integrating out Neutralinos and Charginos in the MSSM}",
    eprint = "1712.07825",
    archivePrefix = "arXiv",
    primaryClass = "hep-ph",
    doi = "10.1103/PhysRevD.97.095003",
    journal = "Phys. Rev. D",
    volume = "97",
    number = "9",
    pages = "095003",
    year = "2018"
}

@article{Ossola:2006us,
    author = "Ossola, Giovanni and Papadopoulos, Costas G. and Pittau, Roberto",
    title = "{Reducing full one-loop amplitudes to scalar integrals at the integrand level}",
    eprint = "hep-ph/0609007",
    archivePrefix = "arXiv",
    doi = "10.1016/j.nuclphysb.2006.11.012",
    journal = "Nucl. Phys. B",
    volume = "763",
    pages = "147--169",
    year = "2007"
}

@article{Badger:2008cm,
    author = "Badger, S. D.",
    title = "{Direct Extraction Of One Loop Rational Terms}",
    eprint = "0806.4600",
    archivePrefix = "arXiv",
    primaryClass = "hep-ph",
    reportNumber = "IPHT-T08-106",
    doi = "10.1088/1126-6708/2009/01/049",
    journal = "JHEP",
    volume = "01",
    pages = "049",
    year = "2009"
}

@article{DelleRose:2022ygn,
    author = "Delle Rose, Luigi and von Harling, Benedict and Pomarol, Alex",
    title = "{Wilson coefficients and natural zeros from the on-shell viewpoint}",
    eprint = "2201.10572",
    archivePrefix = "arXiv",
    primaryClass = "hep-ph",
    doi = "10.1007/JHEP05(2022)120",
    journal = "JHEP",
    volume = "05",
    pages = "120",
    year = "2022"
}

@article{DeAngelis:2023bmd,
    author = "De Angelis, Stefano and Durieux, Gauthier",
    title = "{EFT matching from analyticity and unitarity}",
    eprint = "2308.00035",
    archivePrefix = "arXiv",
    primaryClass = "hep-ph",
    reportNumber = "CERN-TH-2023-150",
    doi = "10.21468/SciPostPhys.16.3.071",
    journal = "SciPost Phys.",
    volume = "16",
    number = "3",
    pages = "071",
    year = "2024"
}

@article{Bern:2010qa,
    author = "Bern, Zvi and Carrasco, John Joseph and Dennen, Tristan and Huang, Yu-tin and Ita, Harald",
    title = "{Generalized Unitarity and Six-Dimensional Helicity}",
    eprint = "1010.0494",
    archivePrefix = "arXiv",
    primaryClass = "hep-th",
    reportNumber = "UCLA-10-TEP-107, SU-ITP-10-29",
    doi = "10.1103/PhysRevD.83.085022",
    journal = "Phys. Rev. D",
    volume = "83",
    pages = "085022",
    year = "2011"
}

@article{Elias-Miro:2013mua,
    author = "Elias-Miro, J. and Espinosa, J. R. and Masso, E. and Pomarol, A.",
    title = "{Higgs windows to new physics through d=6 operators: constraints and one-loop anomalous dimensions}",
    eprint = "1308.1879",
    archivePrefix = "arXiv",
    primaryClass = "hep-ph",
    doi = "10.1007/JHEP11(2013)066",
    journal = "JHEP",
    volume = "11",
    pages = "066",
    year = "2013"
}

@article{Baratella:2020dvw,
    author = "Baratella, Pietro and Fernandez, Clara and Pomarol, Alex",
    title = "{Renormalization of Higher-Dimensional Operators from On-shell Amplitudes}",
    eprint = "2005.07129",
    archivePrefix = "arXiv",
    primaryClass = "hep-ph",
    doi = "10.1016/j.nuclphysb.2020.115155",
    journal = "Nucl. Phys. B",
    volume = "959",
    pages = "115155",
    year = "2020"
}

@article{Jenkins:2013zja,
    author = "Jenkins, Elizabeth E. and Manohar, Aneesh V. and Trott, Michael",
    title = "{Renormalization Group Evolution of the Standard Model Dimension Six Operators I: Formalism and lambda Dependence}",
    eprint = "1308.2627",
    archivePrefix = "arXiv",
    primaryClass = "hep-ph",
    doi = "10.1007/JHEP10(2013)087",
    journal = "JHEP",
    volume = "10",
    pages = "087",
    year = "2013"
}

@article{Jenkins:2013wua,
    author = "Jenkins, Elizabeth E. and Manohar, Aneesh V. and Trott, Michael",
    title = "{Renormalization Group Evolution of the Standard Model Dimension Six Operators II: Yukawa Dependence}",
    eprint = "1310.4838",
    archivePrefix = "arXiv",
    primaryClass = "hep-ph",
    reportNumber = "CERN-PH-TH/2015-247",
    doi = "10.1007/JHEP01(2014)035",
    journal = "JHEP",
    volume = "01",
    pages = "035",
    year = "2014"
}

@article{Alonso:2013hga,
    author = "Alonso, Rodrigo and Jenkins, Elizabeth E. and Manohar, Aneesh V. and Trott, Michael",
    title = "{Renormalization Group Evolution of the Standard Model Dimension Six Operators III: Gauge Coupling Dependence and Phenomenology}",
    eprint = "1312.2014",
    archivePrefix = "arXiv",
    primaryClass = "hep-ph",
    reportNumber = "CERN-PH-TH-2013-305, CERN-PH-TH/2013-305",
    doi = "10.1007/JHEP04(2014)159",
    journal = "JHEP",
    volume = "04",
    pages = "159",
    year = "2014"
}

@article{Aebischer:2025fermionic,
    author = "Aebischer, Jason and Bresciani, Luigi C. and Selimovic, Nudzeim",
    title = "{Anomalous dimension of a general effective gauge theory. Part II. Fermionic sector}",
    eprint = "2512.16890",
    archivePrefix = "arXiv",
    primaryClass = "hep-ph",
    doi = "10.1007/JHEP09(2026)159",
    journal = "JHEP",
    volume = "09",
    pages = "159",
    year = "2026"
}

@article{Alonso:2014rga,
    author = "Alonso, Rodrigo and Jenkins, Elizabeth E. and Manohar, Aneesh V.",
    title = "{Holomorphy without Supersymmetry in the Standard Model Effective Field Theory}",
    eprint = "1409.0868",
    archivePrefix = "arXiv",
    primaryClass = "hep-ph",
    doi = "10.1016/j.physletb.2014.10.045",
    journal = "Phys. Lett. B",
    volume = "739",
    pages = "95--98",
    year = "2014"
}

@article{Bern:2019wie,
    author = "Bern, Zvi and Parra-Martinez, Julio and Sawyer, Eric",
    title = "{Nonrenormalization and Operator Mixing via On-Shell Methods}",
    eprint = "1910.05831",
    archivePrefix = "arXiv",
    primaryClass = "hep-ph",
    reportNumber = "UCLA/TEP/2019/105, CERN-TH-2019-160",
    doi = "10.1103/PhysRevLett.124.051601",
    journal = "Phys. Rev. Lett.",
    volume = "124",
    number = "5",
    pages = "051601",
    year = "2020"
}

@article{EliasMiro:2020tdv,
    author = "Elias Mir{\'o}, Joan and Ingoldby, James and Riembau, Marc",
    title = "{EFT anomalous dimensions from the S-matrix}",
    eprint = "2005.06983",
    archivePrefix = "arXiv",
    primaryClass = "hep-ph",
    doi = "10.1007/JHEP09(2020)163",
    journal = "JHEP",
    volume = "09",
    pages = "163",
    year = "2020"
}

@misc{Bresciani:2026allorderhelicity,
    author = "Bresciani, Luigi C. and Selimovic, Nudzeim",
    title = "{All-Order Helicity Selection Rules in Effective Field Theories}",
    eprint = "2609.20914",
    archivePrefix = "arXiv",
    primaryClass = "hep-ph",
    month = "9",
    year = "2026"
}

@article{Bern:2020ikv,
    author = "Bern, Zvi and Parra-Martinez, Julio and Sawyer, Eric",
    title = "{Structure of two-loop SMEFT anomalous dimensions via on-shell methods}",
    eprint = "2005.12917",
    archivePrefix = "arXiv",
    primaryClass = "hep-ph",
    doi = "10.1007/JHEP10(2020)211",
    journal = "JHEP",
    volume = "10",
    pages = "211",
    year = "2020"
}

@article{Chala:2021bosonicD8RGE,
    author = "Chala, Mikael and Guedes, Guilherme and Ramos, Maria and Santiago, Jose",
    title = "{Towards the renormalisation of the Standard Model effective field theory to dimension eight: Bosonic interactions I}",
    eprint = "2106.05291",
    archivePrefix = "arXiv",
    primaryClass = "hep-ph",
    doi = "10.21468/SciPostPhys.11.3.065",
    journal = "SciPost Phys.",
    volume = "11",
    pages = "065",
    year = "2021"
}

@article{DasBakshi:2022bosonicD8RGE,
    author = "Das Bakshi, Supratim and Chala, Mikael and D{\'\i}az-Carmona, {\'A}lvaro and Guedes, Guilherme",
    title = "{Towards the renormalisation of the Standard Model effective field theory to dimension eight: bosonic interactions II}",
    eprint = "2205.03301",
    archivePrefix = "arXiv",
    primaryClass = "hep-ph",
    doi = "10.1140/epjp/s13360-022-03194-5",
    journal = "Eur. Phys. J. Plus",
    volume = "137",
    number = "8",
    pages = "973",
    year = "2022"
}

@article{DasBakshi:2024fermionicD8RGE,
    author = "Bakshi, S. D. and Chala, M. and D{\'\i}az-Carmona, {\'A}. and Ren, Z. and Vilches, F.",
    title = "{Renormalization of the SMEFT to dimension eight: Fermionic interactions I}",
    eprint = "2409.15408",
    archivePrefix = "arXiv",
    primaryClass = "hep-ph",
    doi = "10.1007/JHEP12(2024)214",
    journal = "JHEP",
    volume = "12",
    pages = "214",
    year = "2024"
}

@article{AccettulliHuber:2021uoa,
    author = "Accettulli Huber, Manuel and De Angelis, Stefano",
    title = "{Standard Model EFTs via on-shell methods}",
    eprint = "2108.03669",
    archivePrefix = "arXiv",
    primaryClass = "hep-th",
    reportNumber = "QMUL-PH-21-32, SAGEX-21-17-E",
    doi = "10.1007/JHEP11(2021)221",
    journal = "JHEP",
    volume = "11",
    pages = "221",
    year = "2021"
}

@misc{DasBakshi:2026xnc,
    author = "Das Bakshi, Supratim and Ren, Zhe",
    title = "{Renormalization of the SMEFT to Dimension Eight: Fermionic Interactions III}",
    eprint = "2612.11160",
    archivePrefix = "arXiv",
    primaryClass = "hep-ph",
    reportNumber = "ANL-208506, IRMP-CP3-26-43",
    month = "12",
    year = "2026"
}

@article{Henriksson:2025vyi,
    author = "Henriksson, Johan and Kousvos, Stefanos R. and Roosmale Nepveu, Jasper",
    title = "{EFT meets CFT: multiloop renormalization of higher-dimensional operators in general {\ensuremath{\phi}}$^{4}$ theories}",
    eprint = "2511.16740",
    archivePrefix = "arXiv",
    primaryClass = "hep-th",
    reportNumber = "CERN-TH-2025-258",
    doi = "10.1007/JHEP05(2026)005",
    journal = "JHEP",
    volume = "05",
    pages = "005",
    year = "2026"
}

@misc{Chala:2025crd,
    author = "Chala, Mikael and L{\'o}pez Miras, Javier",
    title = "{New insights into two-loop running in effective field theories}",
    eprint = "2512.04064",
    archivePrefix = "arXiv",
    primaryClass = "hep-ph",
    month = "12",
    year = "2025"
}

@article{Shu:2021generalPartialWaves,
    author = "Shu, Jing and Xiao, Ming-Lei and Zheng, Yu-Hui",
    title = "{Constructing the general partial wave and renormalization in effective field theory}",
    eprint = "2111.08019",
    archivePrefix = "arXiv",
    primaryClass = "hep-th",
    doi = "10.1103/PhysRevD.107.095040",
    journal = "Phys. Rev. D",
    volume = "107",
    number = "9",
    pages = "095040",
    year = "2023"
}

@article{Jacob:1959at,
    author = "Jacob, M. and Wick, G. C.",
    title = "{On the General Theory of Collisions for Particles with Spin}",
    doi = "10.1016/0003-4916(59)90051-X",
    journal = "Annals Phys.",
    volume = "7",
    number = "4",
    pages = "404--428",
    year = "1959"
}

@article{Landau:1948kw,
    author = "Landau, L. D.",
    title = "{On the angular momentum of a system of two photons}",
    journal = "Dokl. Akad. Nauk SSSR",
    volume = "60",
    number = "2",
    pages = "207--209",
    year = "1948"
}

@article{Yang:1950rg,
    author = "Yang, Chen-Ning",
    title = "{Selection Rules for the Dematerialization of a Particle Into Two Photons}",
    doi = "10.1103/PhysRev.77.242",
    journal = "Phys. Rev.",
    volume = "77",
    pages = "242--245",
    year = "1950"
}

@article{Gupta:2014rxa,
    author = "Gupta, Rick S. and Pomarol, Alex and Riva, Francesco",
    title = "{BSM Primary Effects}",
    eprint = "1405.0181",
    archivePrefix = "arXiv",
    primaryClass = "hep-ph",
    doi = "10.1103/PhysRevD.91.035001",
    journal = "Phys. Rev. D",
    volume = "91",
    number = "3",
    pages = "035001",
    year = "2015"
}

@misc{LHCEFTWG:2022observables,
    author = "Castro, N. and Cranmer, K. and Gritsan, A. V. and Howarth, J. and Magni, G. and Mimasu, K. and Rojo, J. and Roskes, J. and Vryonidou, E. and You, T.",
    title = "{LHC EFT WG Report: Experimental Measurements and Observables}",
    eprint = "2211.08353",
    archivePrefix = "arXiv",
    primaryClass = "hep-ph",
    reportNumber = "CERN-LHCEFTWG-2022-001, CERN-LPCC-2022-05",
    month = "11",
    year = "2022"
}

@article{Bauer:2000yr,
    author = "Bauer, Christian W. and Fleming, Sean and Pirjol, Dan and Stewart, Iain W.",
    title = "{An Effective field theory for collinear and soft gluons: Heavy to light decays}",
    eprint = "hep-ph/0011336",
    archivePrefix = "arXiv",
    reportNumber = "UCSD-PTH-00-28",
    doi = "10.1103/PhysRevD.63.114020",
    journal = "Phys. Rev. D",
    volume = "63",
    pages = "114020",
    year = "2001"
}

@article{Moult:2015aoa,
    author = "Moult, Ian and Stewart, Iain W. and Tackmann, Frank J. and Waalewijn, Wouter J.",
    title = "{Employing Helicity Amplitudes for Resummation}",
    eprint = "1508.02397",
    archivePrefix = "arXiv",
    primaryClass = "hep-ph",
    reportNumber = "MIT-CTP-4303, NIKHEF-2014-022, INT-PUB-11-044, DESY-15-065",
    doi = "10.1103/PhysRevD.93.094003",
    journal = "Phys. Rev. D",
    volume = "93",
    number = "9",
    pages = "094003",
    year = "2016"
}

@article{Kolodrubetz:2016uim,
    author = "Kolodrubetz, Daniel W. and Moult, Ian and Stewart, Iain W.",
    title = "{Building Blocks for Subleading Helicity Operators}",
    eprint = "1601.02607",
    archivePrefix = "arXiv",
    primaryClass = "hep-ph",
    reportNumber = "MIT-CTP-4748",
    doi = "10.1007/JHEP05(2016)139",
    journal = "JHEP",
    volume = "05",
    pages = "139",
    year = "2016"
}

@article{Feige:2017zci,
    author = "Feige, Ilya and Kolodrubetz, Daniel W. and Moult, Ian and Stewart, Iain W.",
    title = "{A Complete Basis of Helicity Operators for Subleading Factorization}",
    eprint = "1703.03411",
    archivePrefix = "arXiv",
    primaryClass = "hep-ph",
    reportNumber = "MIT-CTP-4597",
    doi = "10.1007/JHEP11(2017)142",
    journal = "JHEP",
    volume = "11",
    pages = "142",
    year = "2017"
}

@article{Criado:2018sdb,
    author = "Criado, J. C. and P{\'e}rez-Victoria, M.",
    title = "{Field redefinitions in effective theories at higher orders}",
    eprint = "1811.09413",
    archivePrefix = "arXiv",
    primaryClass = "hep-ph",
    doi = "10.1007/JHEP03(2019)038",
    journal = "JHEP",
    volume = "03",
    pages = "038",
    year = "2019"
}

@article{Degrande:2020evl,
    author = "Degrande, C{\'e}line and Durieux, Gauthier and Maltoni, Fabio and Mimasu, Ken and Vryonidou, Eleni and Zhang, Cen",
    title = "{Automated one-loop computations in the standard model effective field theory}",
    eprint = "2008.11743",
    archivePrefix = "arXiv",
    primaryClass = "hep-ph",
    reportNumber = "CERN-TH-2020-140, CP3-20-42",
    doi = "10.1103/PhysRevD.103.096024",
    journal = "Phys. Rev. D",
    volume = "103",
    number = "9",
    pages = "096024",
    year = "2021"
}

@article{Haisch:2025polarized,
    author = "Haisch, Ulrich and Linder, Jakob and Pelliccioli, Giovanni and Re, Emanuele and Zanderighi, Giulia",
    title = "{Polarized-boson pairs at NLO in the SMEFT}",
    eprint = "2507.21768",
    archivePrefix = "arXiv",
    primaryClass = "hep-ph",
    reportNumber = "COMETA-2025-27, MPP-2025-136, LAPTH-027/25",
    doi = "10.1007/JHEP11(2025)080",
    journal = "JHEP",
    volume = "11",
    pages = "080",
    year = "2025"
}

@article{Helset:2017mlf,
    author = "Helset, Andreas and Trott, Michael",
    title = "{On interference and non-interference in the SMEFT}",
    eprint = "1711.07954",
    archivePrefix = "arXiv",
    primaryClass = "hep-ph",
    doi = "10.1007/JHEP04(2018)038",
    journal = "JHEP",
    volume = "04",
    pages = "038",
    year = "2018"
}

@article{Brehmer:2016nyr,
    author = "Brehmer, Johann and Cranmer, Kyle and Kling, Felix and Plehn, Tilman",
    title = "{Better Higgs boson measurements through information geometry}",
    eprint = "1612.05261",
    archivePrefix = "arXiv",
    primaryClass = "hep-ph",
    doi = "10.1103/PhysRevD.95.073002",
    journal = "Phys. Rev. D",
    volume = "95",
    number = "7",
    pages = "073002",
    year = "2017"
}

@article{Diehl:1997ft,
    author = "Diehl, M. and Nachtmann, O.",
    title = "{Anomalous three gauge couplings in e+ e- ---{\ensuremath{>}} W+ W- and 'optimal' strategies for their measurement}",
    eprint = "hep-ph/9702208",
    archivePrefix = "arXiv",
    reportNumber = "HD-THEP-97-03, CPTH-S494-0197",
    doi = "10.1007/BF01245807",
    journal = "Eur. Phys. J. C",
    volume = "1",
    pages = "177--190",
    year = "1998"
}

@article{LHCEFTWG:2024simulation,
    author = "Belvedere, Alberto and others",
    title = "{LHC EFT WG note: SMEFT predictions, event reweighting, and simulation}",
    eprint = "2406.14620",
    archivePrefix = "arXiv",
    primaryClass = "hep-ph",
    reportNumber = "CERN-LHCEFTWG-2024-001, CERN-LPCC-2024-001",
    doi = "10.21468/SciPostPhysCommRep.4",
    journal = "SciPost Phys. Comm. Rep.",
    pages = "4",
    year = "2024"
}

@article{Corbett:2014ora,
    author = "Corbett, Tyler and {\'E}boli, O. J. P. and Gonzalez-Garcia, M. C.",
    title = "{Unitarity Constraints on Dimension-Six Operators}",
    eprint = "1411.5026",
    archivePrefix = "arXiv",
    primaryClass = "hep-ph",
    reportNumber = "YITP-SB-14-46",
    doi = "10.1103/PhysRevD.91.035014",
    journal = "Phys. Rev. D",
    volume = "91",
    number = "3",
    pages = "035014",
    year = "2015"
}

@article{Kalin:2020fhe,
    author = "K{\"a}lin, Gregor and Porto, Rafael A.",
    title = "{Post-Minkowskian Effective Field Theory for Conservative Binary Dynamics}",
    eprint = "2006.01184",
    archivePrefix = "arXiv",
    primaryClass = "hep-th",
    reportNumber = "DESY20-077, SLAC-PUB-17529",
    doi = "10.1007/JHEP11(2020)106",
    journal = "JHEP",
    volume = "11",
    pages = "106",
    year = "2020"
}

@article{Donoghue:1994dn,
    author = "Donoghue, John F.",
    title = "{General relativity as an effective field theory: The leading quantum corrections}",
    eprint = "gr-qc/9405057",
    archivePrefix = "arXiv",
    reportNumber = "UMHEP-408",
    doi = "10.1103/PhysRevD.50.3874",
    journal = "Phys. Rev. D",
    volume = "50",
    pages = "3874--3888",
    year = "1994"
}

@article{Endlich:2017tqa,
    author = "Endlich, Solomon and Gorbenko, Victor and Huang, Junwu and Senatore, Leonardo",
    title = "{An effective formalism for testing extensions to General Relativity with gravitational waves}",
    eprint = "1704.01590",
    archivePrefix = "arXiv",
    primaryClass = "gr-qc",
    doi = "10.1007/JHEP09(2017)122",
    journal = "JHEP",
    volume = "09",
    pages = "122",
    year = "2017"
}

@article{Sennett:2019bpc,
    author = "Sennett, Noah and Brito, Richard and Buonanno, Alessandra and Gorbenko, Victor and Senatore, Leonardo",
    title = "{Gravitational-Wave Constraints on an Effective Field-Theory Extension of General Relativity}",
    eprint = "1912.09917",
    archivePrefix = "arXiv",
    primaryClass = "gr-qc",
    doi = "10.1103/PhysRevD.102.044056",
    journal = "Phys. Rev. D",
    volume = "102",
    number = "4",
    pages = "044056",
    year = "2020"
}

@article{Bern:2020uwk,
    author = "Bern, Zvi and Parra-Martinez, Julio and Roiban, Radu and Sawyer, Eric and Shen, Chia-Hsien",
    title = "{Leading Nonlinear Tidal Effects and Scattering Amplitudes}",
    eprint = "2010.08559",
    archivePrefix = "arXiv",
    primaryClass = "hep-th",
    reportNumber = "CALT-TH/2020-041",
    doi = "10.1007/JHEP05(2021)188",
    journal = "JHEP",
    volume = "05",
    pages = "188",
    year = "2021"
}

@article{Goldberger:2005cd,
    author = "Goldberger, Walter D. and Rothstein, Ira Z.",
    title = "{Dissipative effects in the worldline approach to black hole dynamics}",
    eprint = "hep-th/0511133",
    archivePrefix = "arXiv",
    doi = "10.1103/PhysRevD.73.104030",
    journal = "Phys. Rev. D",
    volume = "73",
    pages = "104030",
    year = "2006"
}

@article{Saketh:2022xjb,
    author = "Saketh, M. V. S. and Vines, Justin",
    title = "{Scattering of gravitational waves off spinning compact objects with an effective worldline theory}",
    eprint = "2208.03170",
    archivePrefix = "arXiv",
    primaryClass = "gr-qc",
    doi = "10.1103/PhysRevD.106.124026",
    journal = "Phys. Rev. D",
    volume = "106",
    number = "12",
    pages = "124026",
    year = "2022"
}

@article{Ivanov:2022qqt,
    author = "Ivanov, Mikhail M. and Zhou, Zihan",
    title = "{Vanishing of Black Hole Tidal Love Numbers from Scattering Amplitudes}",
    eprint = "2209.14324",
    archivePrefix = "arXiv",
    primaryClass = "hep-th",
    doi = "10.1103/PhysRevLett.130.091403",
    journal = "Phys. Rev. Lett.",
    volume = "130",
    number = "9",
    pages = "091403",
    year = "2023"
}

@article{BenShahar:2023spin,
    author = "Ben-Shahar, Maor",
    title = "{Scattering of spinning compact objects from a worldline EFT}",
    eprint = "2311.01430",
    archivePrefix = "arXiv",
    primaryClass = "hep-th",
    reportNumber = "UUITP-31/23",
    doi = "10.1007/JHEP03(2024)108",
    journal = "JHEP",
    volume = "03",
    pages = "108",
    year = "2024"
}

@article{Mogull:2020sak,
    author = "Mogull, Gustav and Plefka, Jan and Steinhoff, Jan",
    title = "{Classical black hole scattering from a worldline quantum field theory}",
    eprint = "2010.02865",
    archivePrefix = "arXiv",
    primaryClass = "hep-th",
    reportNumber = "UUITP-37/20, HU-EP-20/22-RTG",
    doi = "10.1007/JHEP02(2021)048",
    journal = "JHEP",
    volume = "02",
    pages = "048",
    year = "2021"
}

@article{Capatti:2024worldlines,
    author = "Capatti, Zeno and Zeng, Mao",
    title = "{Classical worldlines from scattering amplitudes}",
    eprint = "2412.10864",
    archivePrefix = "arXiv",
    primaryClass = "hep-th",
    doi = "10.1103/PhysRevD.111.125002",
    journal = "Phys. Rev. D",
    volume = "111",
    number = "12",
    pages = "125002",
    year = "2025"
}

@article{Dlapa:2021npj,
    author = "Dlapa, Christoph and K{\"a}lin, Gregor and Liu, Zhengwen and Porto, Rafael A.",
    title = "{Dynamics of binary systems to fourth Post-Minkowskian order from the effective field theory approach}",
    eprint = "2106.08276",
    archivePrefix = "arXiv",
    primaryClass = "hep-th",
    reportNumber = "DESY 21-093, DESY-21-093, MPP-2021-83",
    doi = "10.1016/j.physletb.2022.137203",
    journal = "Phys. Lett. B",
    volume = "831",
    pages = "137203",
    year = "2022"
}

@article{Driesse:2026conservative5pm,
    author = "Driesse, Mathias and Jakobsen, Gustav Uhre and Mogull, Gustav and Nega, Christoph and Plefka, Jan and Sauer, Benjamin and Usovitsch, Johann",
    title = "{Conservative Black Hole Scattering at Fifth Post-Minkowskian and Second Self-Force Order}",
    eprint = "2601.16256",
    archivePrefix = "arXiv",
    primaryClass = "hep-th",
    reportNumber = "HU-EP-26/04-RTG",
    doi = "10.1103/4dvk-nglx",
    journal = "Phys. Rev. Lett.",
    volume = "137",
    number = "8",
    pages = "081402",
    year = "2026"
}

@article{Kalin:2019rwq,
    author = "K{\"a}lin, Gregor and Porto, Rafael A.",
    title = "{From Boundary Data to Bound States}",
    eprint = "1910.03008",
    archivePrefix = "arXiv",
    primaryClass = "hep-th",
    reportNumber = "DESY 19-167, UUITP-40/19, DESY-19-167",
    doi = "10.1007/JHEP01(2020)072",
    journal = "JHEP",
    volume = "01",
    pages = "072",
    year = "2020"
}

@article{Dlapa:2026nonlocal5pm,
    author = "Dlapa, Christoph and K{\"a}lin, Gregor and Liu, Zhengwen and Porto, Rafael A.",
    title = "{Nonlocal-in-time tail effects in gravitational scattering to fifth post-Minkowskian and tenth self-force orders}",
    eprint = "2604.25916",
    archivePrefix = "arXiv",
    primaryClass = "hep-th",
    reportNumber = "DESY 26-055",
    doi = "10.1103/wkp4-vy6g",
    journal = "Phys. Rev. D",
    volume = "114",
    number = "2",
    pages = "024029",
    year = "2026"
}

@article{Bautista:2021inx,
    author = "Bautista, Yilber Fabian and Siemonsen, Nils",
    title = "{Post-Newtonian waveforms from spinning scattering amplitudes}",
    eprint = "2110.12537",
    archivePrefix = "arXiv",
    primaryClass = "hep-th",
    doi = "10.1007/JHEP01(2022)006",
    journal = "JHEP",
    volume = "01",
    pages = "006",
    year = "2022"
}

@article{Herrmann:2021lqe,
    author = "Herrmann, Enrico and Parra-Martinez, Julio and Ruf, Michael S. and Zeng, Mao",
    title = "{Radiative classical gravitational observables at $ \mathcal{O} $(G$^{3}$) from scattering amplitudes}",
    eprint = "2104.03957",
    archivePrefix = "arXiv",
    primaryClass = "hep-th",
    doi = "10.1007/JHEP10(2021)148",
    journal = "JHEP",
    volume = "10",
    pages = "148",
    year = "2021"
}

@article{Adamo:2024boundwaveforms,
    author = "Adamo, Tim and Gonzo, Riccardo and Ilderton, Anton",
    title = "{Gravitational bound waveforms from amplitudes}",
    eprint = "2402.00124",
    archivePrefix = "arXiv",
    primaryClass = "hep-th",
    doi = "10.1007/JHEP05(2024)034",
    journal = "JHEP",
    volume = "05",
    pages = "034",
    year = "2024"
}

@article{Dlapa:2022rr,
    author = "Dlapa, Christoph and K{\"a}lin, Gregor and Liu, Zhengwen and Neef, Jakob and Porto, Rafael A.",
    title = "{Radiation Reaction and Gravitational Waves at Fourth Post-Minkowskian Order}",
    eprint = "2210.05541",
    archivePrefix = "arXiv",
    primaryClass = "hep-th",
    doi = "10.1103/PhysRevLett.130.101401",
    journal = "Phys. Rev. Lett.",
    volume = "130",
    number = "10",
    pages = "101401",
    year = "2023"
}

@article{Levi:2014gsa,
    author = "Levi, Michele and Steinhoff, Jan",
    title = "{Leading order finite size effects with spins for inspiralling compact binaries}",
    eprint = "1410.2601",
    archivePrefix = "arXiv",
    primaryClass = "gr-qc",
    doi = "10.1007/JHEP06(2015)059",
    journal = "JHEP",
    volume = "06",
    pages = "059",
    year = "2015"
}

@article{Vines:2017hyw,
    author = "Vines, Justin",
    title = "{Scattering of two spinning black holes in post-Minkowskian gravity, to all orders in spin, and effective-one-body mappings}",
    eprint = "1709.06016",
    archivePrefix = "arXiv",
    primaryClass = "gr-qc",
    doi = "10.1088/1361-6382/aaa3a8",
    journal = "Class. Quant. Grav.",
    volume = "35",
    number = "8",
    pages = "084002",
    year = "2018"
}

@article{Guevara:2017csg,
    author = "Guevara, Alfredo",
    title = "{Holomorphic Classical Limit for Spin Effects in Gravitational and Electromagnetic Scattering}",
    eprint = "1706.02314",
    archivePrefix = "arXiv",
    primaryClass = "hep-th",
    doi = "10.1007/JHEP04(2019)033",
    journal = "JHEP",
    volume = "04",
    pages = "033",
    year = "2019"
}

@article{Hinderer:2007mb,
    author = "Hinderer, Tanja",
    title = "{Tidal Love numbers of neutron stars}",
    eprint = "0711.2420",
    archivePrefix = "arXiv",
    primaryClass = "astro-ph",
    doi = "10.1086/533487",
    journal = "Astrophys. J.",
    volume = "677",
    pages = "1216--1220",
    year = "2008",
    note = "[Erratum: Astrophys.J. 697, 964 (2009)]"
}

@article{Abbott:2018exr,
    author = "Abbott, B. P. and others",
    collaboration = "LIGO Scientific, Virgo",
    title = "{GW170817: Measurements of neutron star radii and equation of state}",
    eprint = "1805.11581",
    archivePrefix = "arXiv",
    primaryClass = "gr-qc",
    reportNumber = "LIGO-P1800115",
    doi = "10.1103/PhysRevLett.121.161101",
    journal = "Phys. Rev. Lett.",
    volume = "121",
    number = "16",
    pages = "161101",
    year = "2018"
}

@article{Froissart:1961ux,
    author = "Froissart, Marcel",
    title = "{Asymptotic behavior and subtractions in the Mandelstam representation}",
    doi = "10.1103/PhysRev.123.1053",
    journal = "Phys. Rev.",
    volume = "123",
    pages = "1053--1057",
    year = "1961"
}

@article{Martin:1966ax,
    author = "Martin, Andre",
    title = "{Extension of the axiomatic analyticity domain of scattering amplitudes by unitarity. 1.}",
    doi = "10.1007/BF02720568",
    journal = "Nuovo Cim. A",
    volume = "42",
    pages = "930--953",
    year = "1966"
}

@article{deRham:2017avq,
    author = "de Rham, Claudia and Melville, Scott and Tolley, Andrew J. and Zhou, Shuang-Yong",
    title = "{Positivity bounds for scalar field theories}",
    eprint = "1702.06134",
    archivePrefix = "arXiv",
    primaryClass = "hep-th",
    doi = "10.1103/PhysRevD.96.081702",
    journal = "Phys. Rev. D",
    volume = "96",
    number = "8",
    pages = "081702",
    year = "2017"
}

@article{deRham:2017zjm,
    author = "de Rham, Claudia and Melville, Scott and Tolley, Andrew J. and Zhou, Shuang-Yong",
    title = "{UV complete me: Positivity Bounds for Particles with Spin}",
    eprint = "1706.02712",
    archivePrefix = "arXiv",
    primaryClass = "hep-th",
    doi = "10.1007/JHEP03(2018)011",
    journal = "JHEP",
    volume = "03",
    pages = "011",
    year = "2018"
}

@article{Li:2021lpe,
    author = "Li, Xu and Xu, Hao and Yang, Chengjie and Zhang, Cen and Zhou, Shuang-Yong",
    title = "{Positivity in Multifield Effective Field Theories}",
    eprint = "2101.01191",
    archivePrefix = "arXiv",
    primaryClass = "hep-ph",
    reportNumber = "USTC-ICTS/PCFT-21-01",
    doi = "10.1103/PhysRevLett.127.121601",
    journal = "Phys. Rev. Lett.",
    volume = "127",
    number = "12",
    pages = "121601",
    year = "2021"
}

@article{ZhangZhou:2020convex,
    author = "Zhang, Cen and Zhou, Shuang-Yong",
    title = "{Convex Geometry Perspective on the (Standard Model) Effective Field Theory Space}",
    eprint = "2005.03047",
    archivePrefix = "arXiv",
    primaryClass = "hep-ph",
    reportNumber = "USTC-ICTS/PCFT-20-14",
    doi = "10.1103/PhysRevLett.125.201601",
    journal = "Phys. Rev. Lett.",
    volume = "125",
    number = "20",
    pages = "201601",
    year = "2020"
}

@article{Yamashita:2020gtt,
    author = "Yamashita, Kimiko and Zhang, Cen and Zhou, Shuang-Yong",
    title = "{Elastic positivity vs extremal positivity bounds in SMEFT: a case study in transversal electroweak gauge-boson scatterings}",
    eprint = "2009.04490",
    archivePrefix = "arXiv",
    primaryClass = "hep-ph",
    reportNumber = "USTC-ICTS/PCFT-20-29",
    doi = "10.1007/JHEP01(2021)095",
    journal = "JHEP",
    volume = "01",
    pages = "095",
    year = "2021"
}

@article{RemmenRodd:2020flavor,
    author = "Remmen, Grant N. and Rodd, Nicholas L.",
    title = "{Flavor Constraints from Unitarity and Analyticity}",
    eprint = "2004.02885",
    archivePrefix = "arXiv",
    primaryClass = "hep-ph",
    doi = "10.1103/PhysRevLett.125.081601",
    journal = "Phys. Rev. Lett.",
    volume = "125",
    number = "8",
    pages = "081601",
    year = "2020",
    note = "[Erratum: Phys.Rev.Lett. 127, 149901 (2021)]"
}

@article{Zhang:2021eeo,
    author = "Zhang, Cen",
    title = "{SMEFTs living on the edge: determining the UV theories from positivity and extremality}",
    eprint = "2112.11665",
    archivePrefix = "arXiv",
    primaryClass = "hep-ph",
    doi = "10.1007/JHEP12(2022)096",
    journal = "JHEP",
    volume = "12",
    pages = "096",
    year = "2022"
}

@article{Haring:2022photon,
    author = "H{\"a}ring, Kelian and Hebbar, Aditya and Karateev, Denis and Meineri, Marco and Penedones, Jo{\~a}o",
    title = "{Bounds on photon scattering}",
    eprint = "2211.05795",
    archivePrefix = "arXiv",
    primaryClass = "hep-th",
    reportNumber = "CERN-TH-2022-161",
    doi = "10.1007/JHEP10(2024)103",
    journal = "JHEP",
    volume = "10",
    pages = "103",
    year = "2024"
}

@article{ManoharMateu:2008pi,
    author = "Manohar, Aneesh V. and Mateu, Vicent",
    title = "{Dispersion Relation Bounds for pi pi Scattering}",
    eprint = "0801.3222",
    archivePrefix = "arXiv",
    primaryClass = "hep-ph",
    reportNumber = "IFIC-08-01, FTUV-07-0121",
    doi = "10.1103/PhysRevD.77.094019",
    journal = "Phys. Rev. D",
    volume = "77",
    pages = "094019",
    year = "2008"
}

@article{ZhangZhou:2018vbs,
    author = "Zhang, Cen and Zhou, Shuang-Yong",
    title = "{Positivity bounds on vector boson scattering at the LHC}",
    eprint = "1808.00010",
    archivePrefix = "arXiv",
    primaryClass = "hep-ph",
    reportNumber = "USTC-ICTS-18-13",
    doi = "10.1103/PhysRevD.100.095003",
    journal = "Phys. Rev. D",
    volume = "100",
    number = "9",
    pages = "095003",
    year = "2019"
}

@article{Bi:2019aqgc,
    author = "Bi, Qi and Zhang, Cen and Zhou, Shuang-Yong",
    title = "{Positivity constraints on aQGC: carving out the physical parameter space}",
    eprint = "1902.08977",
    archivePrefix = "arXiv",
    primaryClass = "hep-ph",
    reportNumber = "USTC-ICTS-19-01",
    doi = "10.1007/JHEP06(2019)137",
    journal = "JHEP",
    volume = "06",
    pages = "137",
    year = "2019"
}

@article{Cheung:2025multipositivity,
    author = "Cheung, Clifford and Remmen, Grant N.",
    title = "{Multipositivity bounds for scattering amplitudes}",
    eprint = "2505.05553",
    archivePrefix = "arXiv",
    primaryClass = "hep-th",
    reportNumber = "CALT-TH 2025-010",
    doi = "10.1103/wt4x-2149",
    journal = "Phys. Rev. D",
    volume = "112",
    number = "1",
    pages = "016017",
    year = "2025"
}

@misc{Cheung:2026chiralMultipositivity,
    author = "Cheung, Clifford and Jeong, Jaehoon and Ko, Pyungwon and Pomarol, Alex and Remmen, Grant N. and Sciotti, Francesco",
    title = "{Multipositivity Constrains the Chiral Lagrangian}",
    eprint = "2605.21582",
    archivePrefix = "arXiv",
    primaryClass = "hep-th",
    reportNumber = "CALT-TH 2026-019, KIAS-Q26009",
    month = "5",
    year = "2026"
}

@article{ChalaSantiago:2021loop,
    author = "Chala, Mikael and Santiago, Jose",
    title = "{Positivity bounds in the standard model effective field theory beyond tree level}",
    eprint = "2110.01624",
    archivePrefix = "arXiv",
    primaryClass = "hep-ph",
    doi = "10.1103/PhysRevD.105.L111901",
    journal = "Phys. Rev. D",
    volume = "105",
    number = "11",
    pages = "L111901",
    year = "2022"
}

@article{Chala:2023rky,
    author = "Chala, Mikael and Li, Xu",
    title = "{Positivity restrictions on the mixing of dimension-eight SMEFT operators}",
    eprint = "2309.16611",
    archivePrefix = "arXiv",
    primaryClass = "hep-ph",
    doi = "10.1103/PhysRevD.109.065015",
    journal = "Phys. Rev. D",
    volume = "109",
    number = "6",
    pages = "065015",
    year = "2024"
}

@article{EliasMiro:2026scalarPhases,
    author = "Elias Miro, Joan and Guerrieri, Andrea and Gumus, Mehmet As{\i}m",
    title = "{Phases of the Scalar S-Matrix Island}",
    eprint = "2605.06613",
    archivePrefix = "arXiv",
    primaryClass = "hep-th",
    doi = "10.1103/h98h-5fcr",
    journal = "Phys. Rev. Lett.",
    volume = "137",
    number = "24",
    pages = "241602",
    year = "2026"
}

@article{EliasMiro:2023fqi,
    author = "Elias Miro, Joan and Guerrieri, Andrea L. and Gumus, Mehmet Asim",
    title = "{Extremal Higgs couplings}",
    eprint = "2311.09283",
    archivePrefix = "arXiv",
    primaryClass = "hep-ph",
    doi = "10.1103/PhysRevD.110.016007",
    journal = "Phys. Rev. D",
    volume = "110",
    number = "1",
    pages = "016007",
    year = "2024"
}

@article{Aoki:2023tmu,
    author = "Aoki, Katsuki and Huang, Yu-tin",
    title = "{Anomalous thresholds for the S-matrix of unstable particles}",
    eprint = "2312.13520",
    archivePrefix = "arXiv",
    primaryClass = "hep-th",
    reportNumber = "YITP-23-167",
    doi = "10.1007/JHEP09(2024)045",
    journal = "JHEP",
    volume = "09",
    pages = "045",
    year = "2024"
}

@article{Bellazzini:2019xts,
    author = "Bellazzini, Brando and Lewandowski, Matthew and Serra, Javi",
    title = "{Positivity of Amplitudes, Weak Gravity Conjecture, and Modified Gravity}",
    eprint = "1902.03250",
    archivePrefix = "arXiv",
    primaryClass = "hep-th",
    doi = "10.1103/PhysRevLett.123.251103",
    journal = "Phys. Rev. Lett.",
    volume = "123",
    number = "25",
    pages = "251103",
    year = "2019"
}

@article{Alberte:2020jsk,
    author = "Alberte, Lasma and de Rham, Claudia and Jaitly, Sumer and Tolley, Andrew J.",
    title = "{Positivity Bounds and the Massless Spin-2 Pole}",
    eprint = "2007.12667",
    archivePrefix = "arXiv",
    primaryClass = "hep-th",
    reportNumber = "Imperial/TP/2020/LA/02",
    doi = "10.1103/PhysRevD.102.125023",
    journal = "Phys. Rev. D",
    volume = "102",
    number = "12",
    pages = "125023",
    year = "2020"
}

@article{Caron-Huot:2021rmr,
    author = "Caron-Huot, Simon and Maz{\'a}{\v{c}}, Dalimil and Rastelli, Leonardo and Simmons-Duffin, David",
    title = "{Sharp boundaries for the swampland}",
    eprint = "2102.08951",
    archivePrefix = "arXiv",
    primaryClass = "hep-th",
    doi = "10.1007/JHEP07(2021)110",
    journal = "JHEP",
    volume = "07",
    pages = "110",
    year = "2021"
}

@misc{Dong:2026IRFinite,
    author = "Dong, Ziyu",
    title = "{Infrared-Finite Positivity Bounds in 4D Gravity}",
    eprint = "2610.19149",
    archivePrefix = "arXiv",
    primaryClass = "hep-th",
    month = "10",
    year = "2026"
}

@article{Dong:2024omo,
    author = "Dong, Zi-Yu and Ma, Teng and Pomarol, Alex and Sciotti, Francesco",
    title = "{Bootstrapping the chiral-gravitational anomaly}",
    eprint = "2411.14422",
    archivePrefix = "arXiv",
    primaryClass = "hep-th",
    doi = "10.1007/JHEP05(2025)114",
    journal = "JHEP",
    volume = "05",
    pages = "114",
    year = "2025"
}

@article{Dong:2025dpy,
    author = "Dong, Ziyu and Jeong, Jaehoon and Pomarol, Alex",
    title = "{Causal bounds on EFTs with anomalies with a pseudoscalar, photons, and gravitons}",
    eprint = "2510.12138",
    archivePrefix = "arXiv",
    primaryClass = "hep-th",
    reportNumber = "KIAS-Q25016",
    doi = "10.1007/JHEP02(2026)102",
    journal = "JHEP",
    volume = "02",
    pages = "102",
    year = "2026"
}

\end{document}